\documentclass[a4paper,11pt]{article}

\usepackage[T1]{fontenc}
\usepackage[left=2.5cm, right=2.5cm, top=2.5cm, bottom=2.5cm]{geometry}
\usepackage{amsmath, amssymb, amsthm, array, braket, colortbl}
\usepackage{dsfont}
\usepackage[dvipsnames]{xcolor}
\usepackage[breakable, skins]{tcolorbox}
\usepackage{hyperref}
\usepackage{pgfplots}\pgfplotsset{compat=1.18}
\usetikzlibrary{arrows.meta, angles, calc, decorations.markings,
  patterns, positioning, quotes, decorations.pathmorphing}
\usetikzlibrary{matrix, backgrounds, fit}
\numberwithin{equation}{section}
\numberwithin{figure}{section}
\graphicspath{{images/}}

\newcommand{\id}{\mathds{1}}
\DeclareMathOperator{\Tr}{Tr}
\newcommand{\proj}[1]{\ket{#1}\!\bra{#1}}
\newcommand{\av}[1]{\langle#1\rangle}
\newcommand{\thalf}{\tfrac{1}{2}}
\newcommand{\half}{\frac12}
\renewcommand{\leq}{\leqslant}
\renewcommand{\geq}{\geqslant}

\definecolor{primary}{RGB}{255,153,0}
\definecolor{secondary}{RGB}{51,102,136}
\definecolor{cGreen}{RGB}{46,139,87}
\definecolor{cPlum}{RGB}{142,68,173}
\definecolor{cTeal}{RGB}{0,128,128}
\definecolor{cNote}{RGB}{70,130,160}
\hypersetup{linkcolor=cNote, urlcolor=cNote, colorlinks=true}

\renewcommand\part[2][]{%
  \clearpage
  \refstepcounter{part}%
  \addcontentsline{toc}{part}{\protect\numberline{\Roman{part}}#2}%
  \thispagestyle{empty}%
  \null\vspace*{0.18\textheight}%
  \begingroup
    \centering
    {\color{secondary}\large\scshape Lecture \Roman{part}}\par
    \vspace{0.9em}%
    {\color{secondary!60!black}\rule{0.32\textwidth}{0.4pt}}\par
    \vspace{1.0em}%
    {\Huge\bfseries #2\par}%
  \endgroup
  #1%
  \vfill
  \clearpage
}

\newcommand\backpart[2][]{%
  \clearpage
  \addcontentsline{toc}{part}{#2}%
  \thispagestyle{empty}%
  \null\vspace*{0.18\textheight}%
  \begingroup
    \centering
    {\color{secondary!60!black}\rule{0.32\textwidth}{0.4pt}}\par
    \vspace{1.0em}%
    {\Huge\bfseries #2\par}%
  \endgroup
  #1%
  \vfill
  \clearpage
}

\newcommand{\en}[2][0pt]{%
  \begin{tcolorbox}[breakable, sharp corners, boxrule=0.4pt,
    colback=cNote!6, colframe=cNote!60!black,
    boxsep=4pt, before skip=6pt, after skip=6pt, fontupper=\small]%
  #2\end{tcolorbox}}

\theoremstyle{definition}
\newtheorem{example}{Example}[section]
\newtheorem*{remark}{Remark}
\tcolorboxenvironment{example}{breakable, enhanced jigsaw,
  boxrule=0pt, sharp corners, colback=white, colframe=white,
  borderline west={2pt}{0pt}{cTeal},
  left=10pt, right=6pt, top=3pt, bottom=3pt, boxsep=2pt,
  before skip=8pt, after skip=8pt}
\tcolorboxenvironment{remark}{
  enhanced,
   colback=white,
  colframe=black,
  boxrule=0.5pt,
  arc=3pt,
  left=6pt, right=6pt, top=6pt, bottom=6pt}
\newenvironment{idea}
  {\medskip
  \begin{tcolorbox}[
  colframe=green!60!black,
  enhanced,
  colback=cTeal!3,
  boxrule=0.5pt,
  arc=3pt,
  left=6pt, right=6pt, top=6pt, bottom=6pt]}
  {\end{tcolorbox}\medskip}

  \newenvironment{mybox}
  {\medskip
  \begin{tcolorbox}[
  breakable,
  enhanced,
  colback=white,
  colframe=black,
  boxrule=0.5pt,
  arc=3pt,
  left=6pt, right=6pt, top=6pt, bottom=6pt]}
  {\end{tcolorbox}\medskip}

\renewenvironment{comment}
  {\begin{tcolorbox}[breakable, enhanced, arc=0pt, boxrule=0pt,
    colback=white, colframe=white,
    borderline west={1.5pt}{0pt}{gray!55},
    left=10pt, right=6pt, top=3pt, bottom=3pt, boxsep=2pt,
    before skip=8pt, after skip=8pt,
    fontupper=\small\color{black!85}]}
  {\end{tcolorbox}}
\newcommand{\com}[1]{\begin{comment}#1\end{comment}}

\newenvironment{exa}
  {\begin{tcolorbox}[breakable, enhanced, arc=0pt, boxrule=0pt,
    colback=white, colframe=white,
    borderline west={2pt}{0pt}{cTeal},
    left=10pt, right=6pt, top=3pt, bottom=3pt, boxsep=2pt,
    before skip=8pt, after skip=8pt,
    fontupper=\small\color{black!85}]}
  {\end{tcolorbox}}
\newcommand{\ex}[1]{\begin{exa}#1\end{exa}}

\definecolor{cRed}{RGB}{178,34,34}
\newcommand{\toolicon}{\tikz[baseline=-2.5pt]{%
  \foreach \a in {0,45,...,315}
    \fill[cRed, rotate=\a] (0.10,-0.035) rectangle (0.17,0.035);
  \draw[cRed, line width=1.2pt] (0,0) circle (0.10);}}
\newenvironment{tools}[1][]
  {\begin{tcolorbox}[breakable, enhanced, arc=0pt, boxrule=0pt,
    colback=white, colframe=white,
    borderline west={2pt}{0pt}{cRed},
    left=10pt, right=6pt, top=3pt, bottom=3pt, boxsep=2pt,
    before skip=8pt, after skip=8pt,
    fontupper=\small\color{black!85}]%
  \noindent\toolicon\enspace
  \if\relax\detokenize{#1}\relax\ignorespaces
  \else{\color{cRed}\bfseries\scshape #1}\par\smallskip\fi}
  {\end{tcolorbox}}

\newcommand{\tol}[2][]{\begin{tools}[#1]#2\end{tools}}   

\newcounter{question}
\newcommand{\Q}{%
  \refstepcounter{question}%
  \par\medskip\noindent
  \tikz[baseline=(qbox.base)]\node[draw=secondary, rounded corners=2pt,
      inner xsep=4pt, inner ysep=2pt, line width=0.5pt,
      font=\small\bfseries\color{secondary}] (qbox) {\thequestion};\enspace
  \ignorespaces}

\tikzset{
  every picture/.style=thick,
  dot/.style={fill, circle, minimum size=5pt, inner sep=0pt},
  middlearrow/.style 2 args={decoration={markings, mark=at position #2
    with {\arrow{#1}}}, postaction=decorate},
  beamsplitter/.pic={
    \draw[fill=gray!10](-.4,-.4)--(-.4,.4)--(.4,.4);
    \draw[fill=gray!40](-.4,-.4)--(.4,-.4)--(.4,.4);
    \draw(-.4,-.4)--(.4,.4);},
  pics/measure left/.style args={#1}{code={
    \draw[fill=gray!15](0,-.5) arc(-90:90:.5)--cycle;
    \node[anchor=mid] at (.22,0) {#1};}},
  pics/measure top/.style args={#1}{code={
    \draw[fill=gray!15](.5,0) arc(0:180:.5)--cycle;
    \node[anchor=mid] at (0,.22) {#1};}},
  coin/.style={circle, draw=secondary!80!black, fill=secondary!12,
    minimum size=1.0cm, inner sep=0pt, font=\small},
  agree/.style={secondary, thick},
  disagree/.style={primary!90!black, very thick},
  small diagram/.style={x=0.75cm, y=0.75cm,
    coin/.append style={minimum size=0.82cm, font=\scriptsize}}
}

\pgfplotsset{
  frontplot/.style={
    ymin=0,
    ytick={0, 0.25, 0.5, 0.75, 1},
    grid=both,
    minor x tick num=1,
    minor y tick num=1,
    major grid style={gray!28, thin},
    minor grid style={gray!14, very thin},
    every tick label/.append style={font=\scriptsize},
    label style={font=\small},
    title style={font=\small},
    legend style={font=\scriptsize, draw=gray!40, fill=white, fill opacity=0.85,
      text opacity=1},
    legend cell align=left,
    declare function={
      hb(\p) = -(\p)*ln(\p)/ln(2) - (1-(\p))*ln(1-(\p))/ln(2);
      hs(\p) = hb(min(max(\p, 1e-9), 1 - 1e-9));
    },
  },
  fpdot/.style={only marks, mark=*, mark size=2.2pt, forget plot},
}

\title{\LARGE\bfseries Bell's Inequalities:\\[4pt]
  From Curiosity to Security\\[10pt]
  \large\mdseries Lecture notes from the \href{https://www.oist.jp/conference/osp2026}{Okinawa School in Physics}, September 2026}
\author{Artur Ekert\\[2pt]
  \normalsize Mathematical Institute, University of Oxford\\
  \normalsize Centre for Quantum Technologies, National University of Singapore\\
  \normalsize Okinawa Institute of Science and Technology}
\date{\today}

\begin{document}


\maketitle

\begin{center}
  \begin{tikzpicture}[baseline=(drawing.base)]
    \node[inner sep=15pt, outer sep=5pt] (drawing)
      {\includegraphics[scale=0.2]{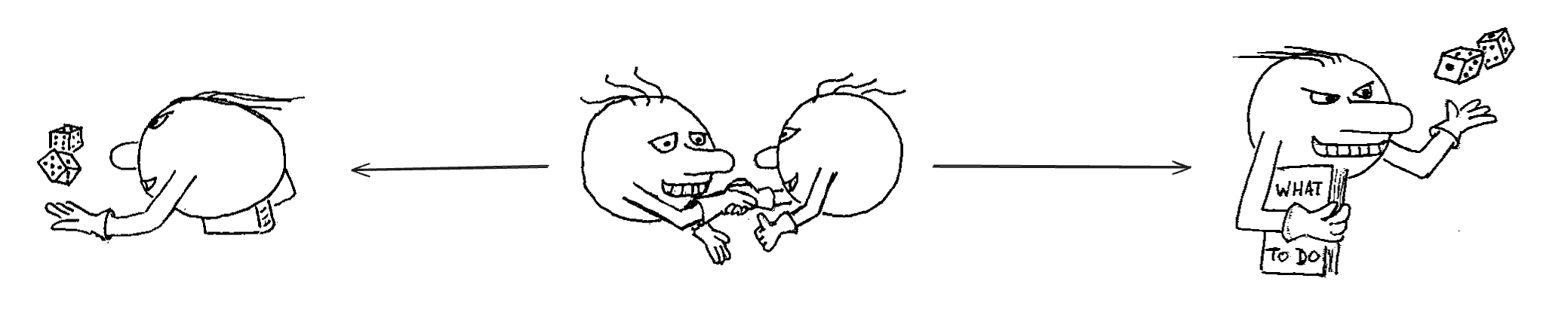}};
    \draw[overlay, black!45, line width=0.4pt]
      (drawing.south west) rectangle (drawing.north east);
  \end{tikzpicture}
\end{center}
\medskip

On 4 December 1926,
\href{https://en.wikipedia.org/wiki/Albert_Einstein}{Albert Einstein}
wrote to his lifelong friend and colleague
\href{https://en.wikipedia.org/wiki/Max_Born}{Max Born}:

\medskip
\noindent
\begin{minipage}[t]{0.47\textwidth}
\raggedright
\textit{Die Quantenmechanik ist sehr achtunggebietend. Aber eine innere Stimme
sagt mir, daß das noch nicht der wahre Jakob ist. Die Theorie liefert viel,
aber dem Geheimnis des Alten bringt sie uns kaum näher. Jedenfalls bin ich
überzeugt, daß der nicht würfelt.}
\end{minipage}%
\hfill
\begin{minipage}[t]{0.45\textwidth}
\raggedright
\textit{Quantum mechanics is very impressive. But an inner voice tells me that
this is not yet the real thing. The theory says a great deal, but it hardly
brings us any closer to the secret of the Old One. In any case, I am convinced
that He does not play dice.}
\end{minipage}
\medskip

Einstein's \emph{``Old One''} (\emph{der Alte}) was his characteristic
metaphor for the underlying laws of nature---less a theological statement than
a poetic insistence that the universe ought to make sense. A century later, we
are reasonably confident that quantum theory is ``the real thing''---or at
least the best explanation we have---and the Old One, it appears, is perfectly
happy to play dice. Ironically, the very features Einstein took as symptoms of
incompleteness---irreducible randomness and ``spooky'' nonlocal
correlations---have become central both to our modern understanding of quantum
theory and to emerging quantum technologies. His spirited objections, far from
burying the subject, paved the way for the most secure forms of communication
ever devised: device-independent cryptography and randomness certification,
the subject of these lectures.

\vspace{0.5cm}
\hrule
\vspace{0.5cm}
{\footnotesize
\textcopyright\; The drawing above is by
\href{https://www.kenyon.edu/directory/benjamin-schumacher/}{Ben Schumacher}
and is reproduced with his permission. Ben is one of the pioneers of quantum
information science, best known for Schumacher compression---the quantum
analogue of Shannon's noiseless coding theorem. It was he who named quantum
bits ``qubits''; the word stuck, entered the Oxford English Dictionary, and the
rest of us have been using it ever since.\par}
\newpage

These lectures were originally given to graduate students in physics, which
inevitably sets the level of exposition. I shall assume that you are
comfortable with the basics of quantum theory and with the bits of information
theory (pun intended). Still, I will explain the necessary background as we go
along, or at least point you to sources where the details can be found, and I
will try to keep the discussion as self-contained as possible. You are, of
course, encouraged to use AI tools to aid your understanding; you may even
stumble upon insights that elude more conventional approaches and discover new
things on your own.

The emphasis is on concepts and intuition rather than on mathematical
technique. The mathematics is relatively simple; what matters most is the
interpretation and the explanatory power that comes with it. In fact
(spoiler!), I can state the main mathematical result of these lectures
right now. It is this one simple equation:
\begin{mybox}
\[
  R(Q,\omega) \;=\; 1 - h(Q)
  - h\!\left( \tfrac{1}{2} + \tfrac{1}{2}\sqrt{16\,\omega(\omega-1)+3} \right).
\]
\end{mybox}
The context is as follows. Two users are given devices---black boxes, in effect---that accept binary inputs and produce binary outputs. They follow a certain protocol, at the end of which each user holds a binary string. These two raw strings are then turned into two shorter strings that are identical and secret, that is, known to the two users and to nobody else. We call such strings cryptographic keys.

The left-hand side of the formula is the \emph{secret-key rate}: the length of the final secret string divided by the length of the raw strings. In other words, it is the number of perfectly secret bits that the two users can distil per raw bit, in the limit of very long strings. When $R$ is not positive, no secret key can be distilled.

The rate $R$ depends on two parameters, $Q$ and $\omega$, both of which can be estimated from the data collected by the two users. Roughly, $Q$, the error rate, tells us how much the two raw strings differ, while $\omega$, the success rate in a Bell test (just a buzzword for now, to be explained in detail soon), tells us how secret they are. Being fractions, both $Q$ and $\omega$ lie between $0$ and $1$. In fact, we may restrict the error rate $Q$ to the interval $[0,\tfrac{1}{2}]$ without any loss of generality. As for $\omega$, the formula makes sense only within a narrow window of values; finding that window, and understanding why it lies where it does, is a large part of the story. It turns out that $R$ can be positive only if the two devices make good use of an inherently quantum resource called entanglement.

Here, $h(p) = -p \log_2 p - (1-p) \log_2 (1-p)$ is the binary entropy
function, plotted below on the left. On the right, we show the key rate as a
function of $\omega$ for three values of~$Q$.

\begin{center}
\begin{minipage}[t]{0.48\textwidth}
\centering
\begin{tikzpicture}
\begin{axis}[
  frontplot,
  width=0.96\linewidth, height=5.2cm,
  ymax=1.08,
  title={Binary entropy},
  xlabel={probability $p$},
  ylabel={$h(p)$},
  xmin=0, xmax=1,
  xtick={0, 0.25, 0.5, 0.75, 1},
  xticklabels={0, $\tfrac14$, $\tfrac12$, $\tfrac34$, 1},
]
\draw[gray!55, dashed, thin] (axis cs:0.5, 0) -- (axis cs:0.5, 1);
\addplot[primary, very thick, samples=300, domain=0.0001:0.9999] {hb(x)};
\addplot[fpdot, primary!80!black] coordinates {(0, 0) (0.5, 1) (1, 0)};
\end{axis}
\end{tikzpicture}
\end{minipage}%
\hfill
\begin{minipage}[t]{0.48\textwidth}
\centering
\begin{tikzpicture}
\begin{axis}[
  frontplot,
  width=0.96\linewidth, height=5.2cm,
  ymax=1.08,
  title={Key rate},
  xlabel={success rate $\omega$},
  ylabel={$R(Q,\omega)$},
  xmin=0.70, xmax=0.88,
  xtick={0.70, 0.75, 0.8, 0.8536},
  xticklabels={0.70, $\tfrac34$, 0.80, $\cos^2\!\tfrac{\pi}{8}$},
  legend pos=north west,
  legend style={inner sep=1pt, row sep=-1pt},
  legend image post style={xscale=0.6},
  reverse legend,
  declare function={eve(\w) = hb(0.5 + 0.5*sqrt(16*(\w)^2 - 16*(\w) + 3));},
]
\draw[gray!55, dashed, thin] (axis cs:0.75, 0)   -- (axis cs:0.75, 1);
\draw[gray!55, dashed, thin] (axis cs:0.8536, 0) -- (axis cs:0.8536, 1);
\addplot[cPlum, very thick, samples=300, domain=0.75:0.8535]
  {max(0, 1 - hb(0.2) - eve(x))};
\addlegendentry{$Q=0.2$}
\addplot[cGreen, very thick, samples=300, domain=0.75:0.8535]
  {max(0, 1 - hb(0.1) - eve(x))};
\addlegendentry{$Q=0.1$}
\addplot[secondary, very thick, samples=300, domain=0.75:0.8535] {1 - eve(x)};
\addlegendentry{$Q=0$}
\addplot[secondary, very thick, domain=0.70:0.75, forget plot] {0};
\addplot[fpdot, secondary!80!black] coordinates {(0.75, 0) (0.8536, 1)};
\addplot[fpdot, cGreen!80!black] coordinates {(0.8138, 0) (0.8536, 0.531)};
\addplot[fpdot, cPlum!80!black]  coordinates {(0.8370, 0) (0.8536, 0.2781)};
\end{axis}
\end{tikzpicture}
\end{minipage}
\end{center}

The binary entropy $h(p)$ quantifies the uncertainty of a binary random
variable that takes one of its two values with probability $p$. It is one of
several measures of uncertainty, and the one that matters when we average over
a long run of trials: it tells us how unpredictable the variable is or, if you
prefer, how ignorant we are, on average and per trial, about its value. A fair
coin is as unpredictable as it gets, so its entropy is maximal,
$h(\tfrac12)=1$ bit. A coin that always lands heads, by contrast, holds no
surprises, and $h(1)=0$. Information is the flip side of uncertainty: whenever
something reduces your uncertainty, you gain information, and the amount you
gain is the difference between your uncertainty before and after.

Now let us look at the right-hand side of the formula more closely. It tells us
how uncertain an eavesdropper---let us call her Eve---remains about each bit
in the raw strings, once errors have been corrected. Take $Q=0$ and
$\omega=\cos^2\frac{\pi}{8}=\frac{2+\sqrt{2}}{4}\approx 0.8536$. Both entropies
on the right-hand side then vanish and $R=1$: Eve's uncertainty is maximal, one
full bit per bit, so she knows nothing about any of them. Every bit is
perfectly secret. However, as soon as $Q>0$ or $\omega<\frac{2+\sqrt{2}}{4}$, the situation
changes. Eve's uncertainty per bit is then $1$ bit minus $h(Q)$, the information revealed in the public discussion needed to locate and correct errors, minus
$h\!\left( \tfrac{1}{2} + \tfrac{1}{2}\sqrt{16\,\omega(\omega-1)+3} \right)$,
the information she may have gained through eavesdropping. The lower the success rate $\omega$, the more she may know; at $\omega=\tfrac34$ the second entropy reaches its maximum of one bit, and no key can be distilled however small the error rate. That is essentially it. You can now use the formula. But the formula alone, even with some explanation, tells you little about the key distribution scenario, the physics that governs it, or the assumptions and other nuances that underlie it. There are many deep questions to explore, and we will tackle them step by step throughout the lectures.

Finally, in case you have already heard about quantum cryptography, let me clarify that what we discuss here is the device-independent approach, which differs from the more traditional, device-dependent protocols. Roughly speaking, there are two types of quantum key distribution, exemplified by two protocols: \href{https://doi.org/10.1016/j.tcs.2014.05.025}{BB84}, proposed by Charles Bennett and Gilles Brassard in 1984 and building on Stephen Wiesner's idea of \href{https://doi.org/10.1145/1008908.1008920}{conjugate coding}, and \href{https://doi.org/10.1103/PhysRevLett.67.661}{E91}, which I proposed in 1991. The first derives its security from the fact that certain polarisations of a photon cannot be reliably distinguished. It tacitly assumes, however, that the devices used to prepare and measure the photons are genuinely quantum, well characterised and working exactly as intended. The users have to rely on certification by trusted agencies and make sure that the devices are free from tampering and hidden flaws. Here we do not want to make any such assumptions: we are paranoid about security and we trust no one. We therefore concentrate on the second protocol, E91, which, in its device-independent form, can do without these assumptions altogether: the devices, in effect, certify themselves. The provenance of the devices is irrelevant---they may even be bought from a technologically more advanced adversary---as long as the two users can feed them their own randomly generated inputs and keep them from communicating with the outside world. In practice, of course, the device-independent approach is more likely to serve as an extra layer of security for devices built in good faith, protecting against attacks that exploit unintentional flaws in their design. Either way, device-independent key distribution offers the most extreme form of security, unattainable by classical means, and the reason it works so well can be traced to the very foundations of quantum theory: its inherent indeterminism and nonlocality.

Last but not least, a word on how the notes are arranged. The main argument
runs through the numbered sections of each lecture, but the text is punctuated
by three kinds of marked passages.

\com{Text marked with a grey bar, like this paragraph, is a comment, aside,
remark, or occasional anecdote. It is part of the story, but not always part of
the main line of argument. You may safely skip it on a first reading, although
I hope you will not always want to.}

\ex{Text marked with a teal bar is where you have a role to play. It may be a
short exercise, a calculation, a question to think about, a prompt to look
something up, or an invitation to interrogate your favourite AI with a barrage
of well-curated questions.}

\tol{A red bar, complete with a little gear, marks a tool of the trade: a
simple mathematical fact or trick that will be used more than once. Each tool
is introduced where it is first needed and quietly reused thereafter, so when a
step in some later derivation looks like magic, look for the gear.}

Each lecture closes with a ``Notes'' section, collecting answers to questions
raised along the way, small clarifications, extra exercises, and pointers to
topics worth chasing further. And at the very end, a \emph{Technical debris}
appendix gathers the longer derivations and technical digressions that would
have interrupted the main story---none of it essential reading, but useful to
have at hand.

These lecture notes can be repetitive at times. I would like to claim that this is intentional: revisiting key concepts and ideas from different angles to reinforce understanding. The truth, though, is more prosaic: the notes followed the lectures and naturally echo the way I presented the material, complete with repetitions, occasional diversions, and a few digressions that seemed like a good idea at the time.

Cleaning all this up and turning it into a coherent, linear narrative was certainly an option, especially with a little help from AI. But I decided to preserve the original, somewhat rambling style, in the hope that it remains informative and feels more natural.



\newpage
\part[{%
  \vspace{2.2em}%
  \begin{center}%
    \includegraphics[width=0.6\textwidth]{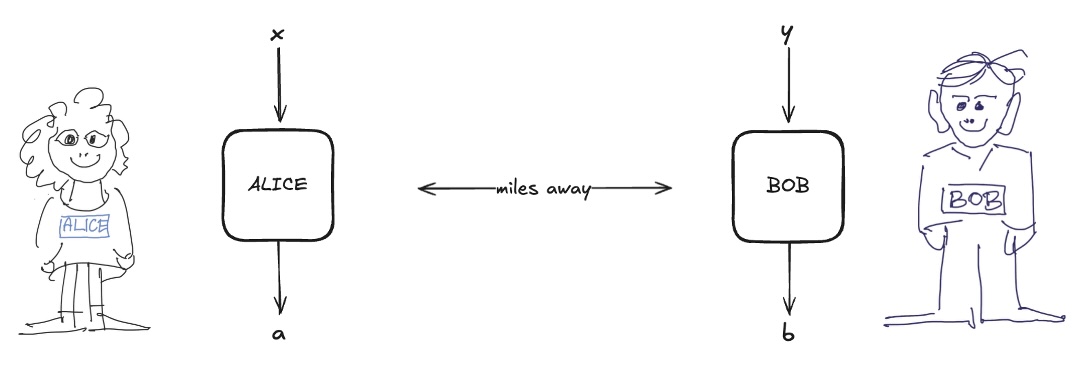}%
  \end{center}%
  \begin{center}%
    \begin{minipage}{0.85\textwidth}%
      \itshape\small
      Among those who make their living out of the science of secrecy, worrying and paranoia are just a sign of professionalism. Can we protect our secrets against those who wield superior technological powers? Can we trust those who provide us with tools for protection? Finally, can we trust ourselves, our freedom of choice, our free will? Amazingly enough, developments in quantum cryptography show that some of these questions can be addressed and discussed in precise and operational terms. More than that, the field has something to offer even to the most paranoid ones---all thanks to new insights into the nature of randomness and nonlocal correlations.%
    \end{minipage}%
  \end{center}%
}]{Mostly about paranoia}

\section{Elusive privacy}
\label{sec:elusive-privacy}
The human desire to communicate in secret is at least as old as writing itself. Mesopotamia, Egypt, India, China and Japan all had their methods, though how cryptology---the art and science of secure communication---actually began is lost to us. What we do know is that in the fifth century BC the Spartans, the most warlike of the Greeks, wound a strip of parchment around a wooden staff, the \href{https://en.wikipedia.org/wiki/Scytale}{scytale}, wrote their message along its length, and unwound it. A receiver with a staff of the same thickness could read the message; anybody else held only a strip of parchment covered with a jumble of letters. Julius Caesar, more prosaically, replaced each letter of his dispatches by the letter three places further down the alphabet, turning COLD into FROG. Substitution ciphers of this kind can be made to look formidable---a general one-to-one substitution of the 26-letter alphabet admits $26!\approx 4\times 10^{26}$ keys, far too many to try one by one---and yet they were broken as early as the ninth century by the Baghdad polymath \href{https://en.wikipedia.org/wiki/Al-Kindi}{al-Kindi}. He noticed that a substituted symbol inherits all the habits of the letter it stands for; in particular, it keeps its frequency. For example, in English, E accounts for nearly $13\%$ of all letters, T for $9\%$ and A for $8\%$, while J, Q, X and Z together make up well under $1\%$. Thus was born \emph{frequency analysis}, the workhorse of classical cryptanalysis ever since.

\begin{center}
\begin{tikzpicture}
\begin{axis}[
    ybar, bar width=8pt, bar shift=0pt,
    width=0.95\textwidth, height=5.5cm,
    symbolic x coords={A,B,C,D,E,F,G,H,I,J,K,L,M,N,O,P,Q,R,S,T,U,V,W,X,Y,Z},
    xtick=data, ymin=0, ymax=14, ytick={0,2,...,12},
    ylabel={frequency (\%)},
    axis lines*=left, enlarge x limits=0.025,
    ymajorgrids, grid style={gray!25},
    tick label style={font=\small}, label style={font=\small},
  ]
  \addplot[fill=secondary!75, draw=none] coordinates {
    (A,8.2) (B,1.5) (C,2.8) (D,4.3) (E,12.7) (F,2.2) (G,2.0) (H,6.1) (I,7.0)
    (J,0.15) (K,0.77) (L,4.0) (M,2.4) (N,6.7) (O,7.5) (P,1.9) (Q,0.10) (R,6.0)
    (S,6.3) (T,9.1) (U,2.8) (V,0.98) (W,2.4) (X,0.15) (Y,2.0) (Z,0.07)};
  \addplot[fill=primary, draw=none] coordinates {(A,8.2) (E,12.7) (T,9.1)};
\end{axis}
\end{tikzpicture}

{\small Relative frequencies of letters in typical English text.}
\end{center}

\noindent Whichever symbol turns up most often in a long enough cryptogram is almost certainly E, the next one probably T, and the message unravels from there.

Code-makers responded by abandoning one-to-one, or \emph{monoalphabetic}, substitution in favour of \emph{polyalphabetic} ciphers, in which the same plaintext letter is replaced by different letters at different positions in the text. This happened in Renaissance Europe, above all in Italy, where secret writing flourished amid the intrigues and poisoned chalices of the princely courts. Polyalphabetic ciphers defeated plain frequency counting and were held to be unbreakable for some three hundred years---until \href{https://en.wikipedia.org/wiki/Charles_Babbage}{Charles Babbage}, in private, and the Prussian officer \href{https://en.wikipedia.org/wiki/Friedrich_Kasiski}{Friedrich Kasiski}, in print, independently found a way to break them. Then came the machines. The electromechanical rotor devices of the twentieth century seemed to make the code-breaker's task hopeless, and the most celebrated of them, the \href{https://en.wikipedia.org/wiki/Enigma_machine}{Enigma}, guarded the communications of the German armed forces before and during the Second World War. Yet even here ingenuity prevailed. In the winter of 1932 a twenty-seven-year-old Polish mathematician, \href{https://en.wikipedia.org/wiki/Marian_Rejewski}{Marian Rejewski}, working for the Polish Cipher Bureau, reconstructed the Enigma's wiring using the theory of permutations and broke the cipher. The work he and his colleagues handed over to the French and the British in July 1939 was carried on at Bletchley Park, by Alan Turing and many others, with consequences everybody knows. The pattern is always the same: every lock, sooner or later, meets its locksmith.

Edgar Allan Poe, an American writer and an amateur cryptographer, put it bluntly:
\begin{quote}
\itshape ``\ldots\ it may be roundly asserted that human ingenuity cannot concoct a cipher which human ingenuity cannot resolve \ldots''
\end{quote}
Is it true? Are we doomed to be deprived of our privacy, no matter how hard we try? If the history of secret communication is any guide, the answer is a resounding ``yes''. There is hardly a shortage of examples illustrating how the most brilliant efforts of code-makers were matched by the ingenuity of code-breakers. Even today, the best that modern cryptography can offer is conditional security: the security of \href{https://en.wikipedia.org/wiki/RSA_(cryptosystem)}{RSA}, one of the most widely used public-key cryptosystems, rests on the presumed difficulty of factoring large integers. But is factoring really hard? Not with quantum technology. Indeed, RSA, and many other public-key cryptosystems, will become insecure once a quantum computer is built. Admittedly, that day is probably a decade or so away, but can anyone prove, or give any reliable assurance, that it is? Confidence in the slowness of technological progress is all that the security of our best ciphers now rests on! Not good.

That said, the situation is not as hopeless as it sounds, and Poe, for once, was wrong. Cryptography became a proper branch of mathematics only in the late 1940s, with the work of \href{https://en.wikipedia.org/wiki/Claude_Shannon}{Claude Shannon} at Bell Laboratories, and one of the first things Shannon proved is that truly unbreakable ciphers exist; better still, one had been in use for thirty years, devised around 1918 by Gilbert Vernam of AT\&T and Major Joseph Mauborgne of the US Army Signal Corps. The requirements for perfectly secure communication are therefore well understood. When mathematical buzzwords are stripped away, all we need to construct a perfect cipher is shared private randomness---more precisely, a sequence of random bits known as a cryptographic key. Any two parties who share a key---we call them Alice and Bob (not their real names, of course)---can then use it to communicate secretly, employing a simple but perfectly secure encryption method known as the \href{https://ieeexplore.ieee.org/document/6534724}{one-time pad}.

\begin{idea}
{\bf One-time pad.} The one-time pad is as close to a perfect cipher as one can get. The message to be communicated is first written in binary and then encrypted by adding it, bit by bit, to the key. For example, given the key $1100101$ Alice can encrypt her binary message, say $1011100$, by combining each bit of the message with the respective bit of the key, according to the rules of addition modulo $2$, that is, $1+1=0$.
\begin{center}
\begin{tabular}{cccccccc}
&1&0&1&1&1&0&0\\
+&1&1&0&0&1&0&1\\ \hline
&0&1&1&1&0&0&1\\
\end{tabular}
\end{center}
The resulting cryptogram, $0111001$, can then be publicly transmitted to Bob, who recovers the message by adding (modulo $2$ again) the cryptogram and the key. Both Alice and Bob must, of course, have identical copies of the key beforehand. For Eve, however, an eavesdropper who has intercepted the cryptogram and knows the general method of encryption but not the key, the message remains hidden. This is due to the randomness in the key: since all possible keys are equally likely, the cryptogram is a uniformly random binary sequence of the same length, whatever the message, and so carries no information about it. The one-time pad is therefore unbreakable, no matter what computational power the adversaries can muster.
\end{idea}

There is a snag, however. All one-time pads suffer from a serious practical drawback, known as  
\begin{center}
  THE KEY DISTRIBUTION PROBLEM.
\end{center}
\noindent Each key bit can be used only once, to encrypt a single message bit. In order to maintain their private communication, Alice and Bob, who may be miles apart, must find a way to keep generating fresh key bits and distributing them between themselves. Solve this key distribution problem, combine it with the one-time pad, and you have constructed a truly unbreakable cipher!

The good news is that it can be done, and one can only be amazed how well quantum physics lends itself to this task. Enter quantum entanglement.

Two distinct particles, for example two photons, may form an entangled state in which they respond to measurements, carried out on each of them separately, in a very coordinated manner. They behave as if they were magically linked, and the link persists even when the particles are far apart and there is not enough time for any signal to pass between them to coordinate their responses. This behaviour, which we shall describe in detail later, cannot be explained by the common causes responsible for the everyday correlations we are accustomed to. While intuitively baffling, quantum entanglement is a direct consequence of the mathematical formalism of quantum theory, and was predicted long before the technology existed to observe it (\href{https://doi.org/10.1017/S0305004100013554}{Schrödinger}, 1935). Today entangled particles are routinely generated in laboratories all over the world and their remarkable properties are the subject of intense research. And they can be put to good use too. Given a sufficient supply of perfectly entangled particles---pay attention now---Alice and Bob can choose measurements which make two identical and random strings of bits pop up at their respective locations, ready to be transformed into cryptographic keys. Moreover, they can run a simple statistical test that reveals any attempt at eavesdropping on the key. 

To be sure, cryptographic keys can also be generated by other quantum means, for example by sending single photons in so-called prepare-and-measure schemes such as \href{https://doi.org/10.1016/j.tcs.2014.05.025}{BB84}; we shall comment on these later. But for the paranoid ones, as we shall see, it is quantum entanglement, together with a little bit of free will, that takes cryptography to an entirely different level. It makes seemingly insane scenarios possible---devices of unknown or dubious provenance, even those that are manufactured by our enemies, can be safely used to generate secure keys. The devices must be handled with care and placed in secure locations, to prevent any leaks of the registered data, but once they are shown to deliver sufficiently strong correlations they can be purchased like the proverbial pig in a poke. This truly remarkable feat goes by the name of \emph{device-independent} cryptography, and it is what we will explore in these lectures.

\section{The power of free choice}
\label{sec:free-choice}

Before we start discussing the technical details, let me give you the gist of how it works. Let us put all practicalities aside, just for a moment, and dream about something that would solve the key distribution problem. For example, imagine that Alice and Bob were given two magically linked coins, which always come out the same side up, either two heads or two tails, with equal probabilities. Alice and Bob can then toss such coins at their respective locations, writing $0$ for heads and $1$ for tails. The resulting binary strings will be random and identical, but will they be secret? Not necessarily. A technologically superior Eve could have manufactured an additional coin, magically linked to the coins held by Alice and Bob. We must be prudent and assume that Eve has all technological marvels that are available to Alice and Bob, and possibly more. This looks like a serious problem but, surprisingly, there is a way around it.

In order to achieve secrecy, we must let Alice and Bob do something that is beyond Eve's control. For example, Alice and Bob may be given a \emph{choice} between two different coins; Alice can toss either coin $A_0$ or coin $A_1$ and Bob either $B_0$ or $B_1$. Each of them can toss only one coin; tossing both $A_0$ and $A_1$ or $B_0$ and $B_1$ is not allowed. Suppose, again, the coins are magically linked; Alice and Bob's coins always come out the same, except when they toss $A_1$ and $B_1$, which always come out opposite. The magic can be succinctly summarised by four conditions, first written down in this form by \href{https://doi.org/10.1007/BF02058098}{Sandu Popescu and Daniel Rohrlich} (1994):
\begin{equation}
\label{eq:magic-coins}
A_0=B_0,\quad A_0=B_1,\quad A_1=B_0,\quad\text{and}\quad A_1\ne B_1.
\end{equation}
These conditions are rather peculiar. Follow the loop $A_0\to B_0\to A_1\to B_1\to A_0$ in the diagram below: three links preserve the value and one flips it, so if you try to assign definite values to $A_0$, $A_1$, $B_0$ and $B_1$ beforehand, at most three of the four conditions can be satisfied.

\[
\begin{tikzpicture}
  \node[coin] (A0) at (0,0)     {$A_0$};
  \node[coin] (A1) at (0,-1.5)  {$A_1$};
  \node[coin] (B0) at (2.6,0)   {$B_0$};
  \node[coin] (B1) at (2.6,-1.5) {$B_1$};
  \draw[agree] (A0) -- (B0);
  \draw[agree] (A0) -- (B1);
  \draw[agree] (A1) -- (B0);
  \draw[disagree] (A1) -- (B1);
\end{tikzpicture}
\]
\begin{center}
\begin{minipage}{0.82\textwidth}
\itshape\small
Magic coins. Blue lines connect coins which always come out the same; the orange line connects coins with opposite outcomes. Alice chooses between $A_0$ and $A_1$, Bob between $B_0$ and $B_1$. 
\end{minipage}
\end{center}

Nevertheless, this does not prevent Alice and Bob from running their coin-toss experiment in perfect agreement with~\eqref{eq:magic-coins}. Remember, each of them can toss only one coin, so in any single round they test only one of the four conditions, never all four at once. Unperformed tosses have no outcomes, hence no contradiction.

Note that if Alice or Bob were able to toss both of their coins they would deprive the other of a free choice. For example, if Alice could toss both $A_0$ and $A_1$ she would leave Bob with no choice but to toss $B_0$ if $A_0=A_1$ and to toss $B_1$ if $A_0\ne A_1$, for these are the only choices compatible with the conditions~\eqref{eq:magic-coins}. (The chronological order of tosses is irrelevant.) We must then conclude that the magic coins cannot be cloned, simply because having a clone $C$ of, say, $A_0$, such that $C=A_0$, and being able to toss it together with $A_1$ would lead to the same contradictions as tossing both $A_0$ and $A_1$. The existence of $C$ deprives Bob of his free choice! The conclusion: if Alice and Bob have free will then the magic correlations must be \emph{monogamous}, that is, nothing else can be correlated with their coins. Neither Eve nor anyone else can manufacture a coin $C$ that will always tally with any of the coins held by Alice or Bob. This turns the tables on Eve.

\section{Key distribution}
\label{sec:magic-key-distribution}
Alice and Bob can now establish a secret key by repeatedly tossing their magic coins and comparing the outcomes of selected tosses. The comparison tests the conditions~\eqref{eq:magic-coins} and so tells them whether the coins have been tampered with: any deviation from the expected correlations would be evidence of eavesdropping. For this we assume that Alice and Bob can communicate over a \emph{public} channel: everyone can listen, but nobody can alter their messages. Think of radio broadcasting, or of an advert in a newspaper.

For each toss Alice and Bob choose randomly, and independently of each other, which coin to toss: Alice is choosing between $A_0$ and $A_1$, Bob between $B_0$ and $B_1$. After the toss they publicly announce their choices (but not the outcomes!). The resulting sequence of data, at this stage, may look like this
\begin{center}
\renewcommand{\arraystretch}{1.25}
\begin{tabular}{lccccccccccc}
\rowcolor{secondary!15} Alice & $A_1$& $A_0$&$A_1$&$A_1$&$A_0$&\cellcolor{secondary!35}$A_1$&$A_1$&$A_1$&$A_0$&$A_1$&$A_1$\\
&1&1&1&0&0&0&1&0&0&1&1\\
\rowcolor{secondary!15} Bob &$B_1$& $B_1$&$B_0$&$B_0$&$B_1$&\cellcolor{secondary!35}$B_1$&$B_0$&$B_1$&$B_0$&$B_0$&$B_0$\\
&0&1&1&0&0&1&1&1&0&1&1
\end{tabular}
\end{center}
where everything on the shaded background is publicly known. For example, after toss number $42$ (the darker column) Alice may say, ``I tossed $A_1$'', and Bob, ``And I tossed $B_1$'', after which Alice records ``Toss $42$: $A_1$, outcome $0$; $B_1$, outcome unknown'' (for she does not know Bob's outcome) and Bob ``Toss $42$: $A_1$, outcome unknown; $B_1$, outcome $1$'' (for he does not know Alice's outcome). Next, Alice and Bob check whether the coins are indeed magically linked, by publicly comparing the outcomes of a randomly selected sample of tosses (the shaded outcome cells below, toss $42$ among them).
\begin{center}
\renewcommand{\arraystretch}{1.25}
\begin{tabular}{lccccccccccc}
\rowcolor{secondary!15} Alice & $A_1$& $A_0$&$A_1$&$A_1$&$A_0$&\cellcolor{secondary!35}$A_1$&$A_1$&$A_1$&$A_0$&$A_1$&$A_1$\\
&1&\cellcolor{secondary!15}1&1&0&0&\cellcolor{secondary!35}0&1&\cellcolor{secondary!15}0&0&\cellcolor{secondary!15}1&1\\
\rowcolor{secondary!15} Bob &$B_1$& $B_1$&$B_0$&$B_0$&$B_1$&\cellcolor{secondary!35}$B_1$&$B_0$&$B_1$&$B_0$&$B_0$&$B_0$\\
&0&\cellcolor{secondary!15}1&1&0&0&\cellcolor{secondary!35}1&1&\cellcolor{secondary!15}1&0&\cellcolor{secondary!15}1&1
\end{tabular}
\end{center}
For example, Alice may announce, ``In toss $42$ I obtained $0$'', and Bob may answer, ``And I got $1$''. This is what they expect from the magic correlations, so they tick off this record as ``passed''. Any deviation from the magic correlations indicates interference with the coins, possibly an attempt at eavesdropping, which forces Alice and Bob to abandon the protocol and start the key distribution from scratch. However, if, after sufficiently many checks, Alice and Bob do not find any disagreement with the four conditions~\eqref{eq:magic-coins}, they can be pretty confident that they are tossing untampered magic coins.

In this case, the outcomes of the tosses that were not revealed in the check are both secret and identical---except in the rounds in which Alice chose $A_1$ and Bob $B_1$, where Bob simply flips his bit. The key, in our case $1100101$, is established! Its secrecy is based on the magic correlations and one innocuous but essential assumption---both Alice and Bob can \emph{freely} choose which coins to toss.

It seems that we have already achieved our goal. There is only one ``little'' problem with our otherwise impeccable solution of the key distribution problem: the magic correlations do not exist! We do not know of any physical process that can generate them. The best physical theory we have today, quantum mechanics, puts a fundamental limit on correlations of this kind: try as we may to reproduce the magic coins, we will satisfy the four conditions in no more than about $85\%$ of the rounds. Surprisingly, this is good enough. Welcome to the quantum world!

\section{The quantum of solace}
\label{sec:quantum-solace}

The best we can do in the real world is to approximate the magic correlations. Alice and Bob will observe that in some tosses the outcomes obey the conditions~\eqref{eq:magic-coins} and in others they do not. Think of it as a game: if the outcomes obey the relevant condition, Alice and Bob win that round; otherwise, they lose. In the limit of many tosses, the fraction of winning rounds, which we shall denote by $\omega$, measures how close they are to the ideal magic correlations, for which $\omega=1$. Pre-programmed coins, as we have seen, can satisfy at most three of the four conditions, so with randomly chosen coins they win at most three rounds out of four, $\omega\leq 3/4$. Entangled particles can do better.

In what follows $\omega$, often reparametrised as $S = 8\omega - 4$, will be our main figure of merit, a measure of the strength of the correlations. What we are going to show is summarised in the diagram below.

\[
\begin{tikzpicture}[x=26.5cm, y=1cm,
    rlab/.style={font=\footnotesize, align=center, text width=#1},
    tlab/.style={font=\footnotesize, anchor=north},
    rng/.style={|<->|, thick},
    rnglab/.style={font=\footnotesize, anchor=south}]
  \def\wc{0.25}\def\wq{0.35355}
  \fill[primary!22] (0,0)   rectangle (\wc,1);
  \fill[cGreen!18]  (\wc,0) rectangle (\wq,1);
  \fill[cPlum!14]   (\wq,0) rectangle (0.5,1);
  \draw[black!50] (0,0) rectangle (0.5,1);
  \node[rlab=6cm]   at (0.125,0.5)  {insecure: can be pre-programmed};
  \node[rlab=2.6cm] at (0.3018,0.5) {quantum,\\ potentially secure};
  \node[rlab=3.8cm] at (0.4268,0.5) {not quantum,\\ never observed};
  \draw[primary!80!black, line width=1.4pt] (\wc,-0.12) -- (\wc,1.55);
  \draw[cGreen!60!black,  line width=1.4pt] (\wq,-0.12) -- (\wq,1.55);
  \node[font=\footnotesize, text=primary!80!black, anchor=south east, align=right]
    at (\wc+0.004,1.55) {classical bound\\ $\omega=\frac34$};
  \node[font=\footnotesize, text=cGreen!60!black, anchor=south west, align=left]
    at (\wq-0.004,1.55) {quantum (Tsirelson) bound\\ $\omega=\cos^2\frac{\pi}{8}$};
  \node[font=\scriptsize, text=black!55, anchor=south] at (0,1.05)   {pure noise};
  \node[font=\scriptsize, text=black!55, anchor=south] at (0.5,1.05) {magic coins};
  \draw[->, thick] (0,0) -- (0.53,0) node[right] {$\omega$};
  \foreach \x/\l/\s in {0/\frac12/0, \wc/\frac34/2, \wq/0.854/2\sqrt2, 0.5/1/4}{
    \draw[thick] (\x,0) -- (\x,-0.12);
    \node[tlab] at (\x,-0.14) {$\l$};
    \node[tlab, text=black!55] at (\x,-0.62) {$S=\s$};
  }
  \draw[rng, primary!80!black] (0,-1.55) -- (\wc,-1.55)
    node[rnglab, midway, text=primary!80!black] {achievable classically};
  \draw[rng, cGreen!60!black] (0,-2.3) -- (\wq,-2.3)
    node[rnglab, midway, text=cGreen!60!black] {achievable with quantum devices};
\end{tikzpicture}
\]

When the observed value of $\omega$ does not exceed $\tfrac34$, whoever manufactured the coins---or the equivalent devices that turn binary inputs (the choice of coin) into binary outputs (the outcome of the toss)---could have pre-programmed them. That is, an adversarial Eve may know all the outcomes in advance.

When the observed value of $\omega$ falls within the range $\bigl(\tfrac34, \cos^2\tfrac{\pi}{8}\bigr]$, with $\cos^2\frac{\pi}{8}\approx 0.854$, the correlations are quantum in nature and potentially secure: Eve may still have some information about the outcomes, but she cannot have pre-programmed them. This is the regime in which quantum key distribution and other quantum cryptographic protocols can provide security guarantees. How? This is exactly what we shall explore in the following lectures.

Values of $\omega$ in the range $\bigl(\cos^2\tfrac{\pi}{8}, 1\bigr]$ are beyond the reach of quantum theory. Quantum theory places a clear upper bound on the expected value of $\omega$, known as the Tsirelson bound, $\omega \leq \cos^2\frac{\pi}{8}$. In any real experiment, with its finite number of rounds, statistical fluctuations may occasionally push the observed fraction above it, but the probability of this happening decreases exponentially with the number of rounds, and in the limit of infinitely many rounds we do not expect to see such values at all. The Tsirelson bound will play an important role in what follows, not least because it can be reached in essentially only one way.

\section{Perfection not required}
\label{sec:privacy-amplified}

There are many beautiful experiments in which entangled photons or atoms are generated and measured, demonstrating correlations with $\omega$ in the quantum window between $\tfrac34$ and $\cos^2\frac{\pi}{8}$. Ideally, one would like to achieve the maximum quantum correlations, corresponding to the Tsirelson bound, $\omega = \cos^2(\pi/8)$, but in practice, imperfections and noise prevent reaching this ideal value. As the saying goes, in theory there is no difference between theory and practice, but in practice there is. Entangled photons and atoms are fragile, polarisations may be changed by impurities in optical fibres, atoms may escape from their traps, and detectors may not always fire. In short, there is a lot of noise out there in the real world, and no matter what we do the observed value of $\omega$ will be somewhat below its ideal $\cos^2(\pi/8)$. And, being paranoid, we do not take any chances. We assume that all noise is due to eavesdropping, so that Eve may know part of the key. 

Two techniques come to the rescue: error correction and privacy amplification. Error correction allows Alice and Bob to reconcile their keys, ensuring that they share the same string of bits despite the noise. Privacy amplification then reduces the partial information that Eve may have about the key, distilling a shorter but highly secure key from the original one. Both are based on taking parities of carefully selected bits, and both are carried out over the public channel.
\[
\begin{tikzpicture}[>=Latex, thick, font=\footnotesize,
    stage/.style={draw=secondary, fill=secondary!10, rounded corners=3pt,
      align=center, minimum width=2.6cm, minimum height=1.3cm, inner sep=3pt},
    est/.style={draw=primary!80!black, fill=primary!15, rounded corners=3pt,
      align=center, minimum width=3.4cm, minimum height=1.1cm, inner sep=3pt},
    final/.style={draw=cGreen!60!black, fill=cGreen!18, rounded corners=3pt,
      align=center, minimum width=1.7cm, minimum height=1.3cm, inner sep=3pt},
    data/.style={font=\scriptsize\itshape, text=black!65, align=center}]
  \node[stage] (kd) at (0,0)    {\textbf{key}\\ \textbf{distribution}\\[1pt] \scriptsize entangled pairs};
  \node[stage] (ec) at (4.1,0)  {\textbf{error}\\ \textbf{correction}\\[1pt] \scriptsize public parities};
  \node[stage] (pa) at (8.2,0)  {\textbf{privacy}\\ \textbf{amplification}\\[1pt] \scriptsize public hashing};
  \node[final] (sk) at (11.6,0) {\textbf{secret}\\ \textbf{key}};
  \draw[->] (kd) -- node[data, above] {raw keys} (ec);
  \draw[->] (ec) -- node[data, above] {identical} node[data, below] {keys} (pa);
  \draw[->] (pa) -- node[data, above] {shorter} (sk);
  \node[est] (pe) at (4.1,-2.6) {\textbf{parameter estimation}\\[1pt] \scriptsize sample of tosses $\to$ $\omega$, QBER};
  \draw[->] (kd.south) |- (pe.west);
  \draw[->, dashed] (pe.north) -- node[data, right] {errors} (ec.south);
  \draw[->, dashed] (pe.east) -| node[data, pos=0.72, right] {Eve's\\ information} (pa.south);
  \node[data, anchor=north] at (pe.south) {abort if $\omega\leq\frac34$};
\end{tikzpicture}
\]

{\bf Error correction.} Suppose Alice and Bob share a binary string but suspect that some of the bits differ, due to noise or eavesdropping. They can publicly reveal the parities of selected subsets of their strings to detect and correct discrepancies (Note~\ref{q:bisection} at the end of this lecture gives a simple example). Error correction leaks some information to Eve, but it is necessary to ensure that Alice and Bob end up with identical keys. 

{\bf Privacy amplification.} The basic idea is quite simple. Imagine you have two bits and you know that your adversary knows at most one of them, but you do not know which one. Add the two bits together (modulo $2$); the resulting bit will be secret. Needless to say, there are better ways of doing this, but the essence is the same. Alice and Bob can choose, publicly, a length-reducing ``hash function'' and apply it to the partially compromised key. For example, if the input consists of 1,000 bits about which Eve knows at most 200 bits (it does not matter which ones), Alice and Bob can distil nearly 800 highly secret bits as output.

It is important to stress that, for the two techniques to work, Alice and Bob must estimate the degree of discrepancy between their raw keys and place an upper bound on the amount of information that Eve could have obtained during the key distribution and error correction phases. This can be derived from the observed value of $\omega$, usually supplemented by another parameter called the quantum bit error rate (QBER), the fraction of positions in which Alice's and Bob's raw keys differ. Placing an upper bound on Eve's information is crucial, and this is something that only quantum theory can provide. In the classical world there is absolutely nothing Alice and Bob can measure to reliably bound all the information available to an adversary. 

\section{Trust me, I am your quantum device}

The most paradoxical part of the whole scheme is that Alice and Bob need not care about the provenance of their cryptographic kit---it could have been manufactured and pre-programmed by Eve. Should they dissect it into pieces, scrutinise it and make sure that it does exactly what it is supposed to do?  Amazingly enough, they do not have to. Once Alice and Bob verify the non-classical origins of their correlated bits ($\omega>3/4$) they do not have to be bothered with any technical details regarding their crypto-devices. As long as the devices are placed in secure locations that prevent any leaks of sensitive information, the inner workings of the contraption that generated the key bits are irrelevant.

Device-independent security is a game-changer. It really is. No more worries about the dodgy provenance of cryptographic hardware, its technical imperfections, or hidden malicious implants. We can now entertain the possibility of protecting our privacy with a cryptographic kit purchased from just about anyone, including an adversary with superior technology and full knowledge of the inner workings of the devices. One can also think about device independence as a good guiding principle for those honest souls who design quantum cryptographic systems. It helps to avoid unintentional flaws in the design that may render their products insecure---a danger that is quite real. 

This leaves us with just one more thing to sort out before we can trumpet to the world the arrival of the ultimate cipher. Should Alice and Bob trust their own judgement, that is, should they trust themselves? We can hardly get more paranoid than that. Do we have free will or are we held to ransom by a greater force? What if we are manipulated?

We have already stressed the power of free choice. Decisions such as which coin to toss or which polarisation to measure must be made freely (randomly) and independently by each user. If the words ``free will'' sound too esoteric then think about random number generators that in practice make such choices. But where is their randomness coming from? What if these random number generators are of dubious provenance, possibly manufactured by the same person who offered the key distribution kit? It is evident that without ``local privacy'' there is no ``shared privacy''. For if everything is predetermined, if all possible choices we make (with the help of tweaked random number generators or otherwise) are predictable or pre-programmed by our adversaries, then there is nothing that we can build our privacy on. That said, in such a superdeterministic universe there is no reason to conceal anything anyway.

\section{What lies ahead}
\label{sec:what-lies-ahead}

The story told above is a spoiler, and a deliberately impressionistic one; the rest of these lectures turn it, step by step, into mathematics. We shall weave together two narratives. The first is curiosity-driven research into the nature of randomness in quantum theory, so you will hear about Bell inequalities and their implications for the foundations of quantum mechanics. The second is the age-old human desire to protect information and to design a perfect cipher, so you will hear how to quantify randomness and secrecy in cryptographic protocols. The fusion of the two gives us the best ciphers proposed to date. Last but not least, as we shall adumbrate in \emph{Randomness you can trust, devices you cannot}, device-independent cryptography is no longer just an abstract construct: progress in quantum technology over the last few years has turned it into proof-of-principle experiments, and these may soon become viable commercial products.

\section*{Notes}

\Q {\bf Alice, Bob \& Eve.}
The now-standard convention of referring to communicating parties as
\emph{Alice} and \emph{Bob} was popularised in the 1970s by
\href{https://en.wikipedia.org/wiki/Ron_Rivest}{Rivest},
\href{https://en.wikipedia.org/wiki/Adi_Shamir}{Shamir}, and
\href{https://en.wikipedia.org/wiki/Leonard_Adleman}{Adleman} in their
work on public-key cryptography, most notably in the context of the
\href{https://en.wikipedia.org/wiki/RSA_(cryptosystem)}{RSA
cryptosystem}. Rather than speaking abstractly of a ``sender'' and a
``receiver'', they introduced a simple narrative: Alice wishes to send
a message to Bob, while an adversary---later named \emph{Eve},
for eavesdropper---may attempt to intercept it. This modest bit of
storytelling turned out to be remarkably effective, making
cryptographic protocols much easier to describe. The convention was
eagerly adopted by the quantum information community, and today it is
hard to imagine explaining much of anything in the field without
Alice, Bob, and the occasional Eve. The three of them are the
protagonists of the cryptographic narrative that follows---though, to
be honest, they are rather short on character development.

\Q\label{q:bisection} {\bf Error correction by bisection.}
Here is a simple example of an interactive error-correction scheme that
Alice and Bob can follow when they hold binary strings of the same length
that differ in a small fraction of positions. Their aim is to make Bob's
string agree with Alice's without publicly revealing every bit. The basic
tool is a \emph{parity check}: Alice announces the sum of selected bits
modulo two, and Bob tells her whether his corresponding sum agrees.
A mismatch means that these bits contain an odd number of errors;
agreement means an even number, possibly zero.
\begin{enumerate}
\item \emph{Shuffle and divide.} They publicly choose a random permutation
and apply it to both strings, spreading the errors among new positions.
They then divide their strings into matching blocks, small enough that
each is unlikely to contain more than one error.
\item \emph{Find a faulty block.} They compare the parity of each block.
If the parities agree, they leave the block for now. If they differ,
there is at least one error to find.
\item \emph{Locate an error by bisection.} They split a faulty block into
two halves and compare the parity of the first half. If it differs,
they continue searching that half; otherwise, they search the second.
Each check halves the region to search. Eventually only one bit remains,
and Bob flips it.
\item \emph{Repeat and check.} Even numbers of errors can escape a parity
check, so they reshuffle and repeat, using larger blocks as fewer errors
remain. Finally, they compare parities of random subsets, again using
bisection to correct any discrepancy. Several successive checks without
a mismatch give increasing confidence that their strings agree.
\end{enumerate}

Earlier checks can be reused. If a corrected bit belongs to a block
whose parities previously agreed, that block now has a parity mismatch
and can be searched again. This backtracking is the central idea of the
\href{https://doi.org/10.1007/3-540-48285-7_35}{\emph{Cascade} protocol}. Eve hears the entire exchange, so privacy amplification must account for
the information revealed. If too much is disclosed, Eve's observations
and the public discussion together may leave no secret key to extract.

\Q {\bf So, you want to be a cryptologist?} Cryptography is not only about
Alice sending secret messages to Bob while Eve listens in somewhere in
between. It is just as much about puzzles like this one. Three friends would
like to know the average of their salaries, but none of them is willing to
reveal their own salary to the others. How can they do it?

Hint: let the first friend pick a random number, drawn from a range much
larger than any salary and known only to her, add it to her salary, and pass
the sum, privately, to the second friend. He adds his salary and passes the
new total on to the third, who adds hers and hands the result back to the
first. She now knows something that the others do not; take it from there.

Once you have a protocol, try to break it. What happens if someone lies about
their salary, or misreports a sum along the way? What can any two of the
friends learn if they collude? (Careful: with only three players, the average
itself tells any two of them the salary of the third. No protocol can prevent
that---why not?) Questions of this kind are the bread and butter of
\emph{secure multiparty computation}.

\Q {\bf A padlock that fails.} Here is a charming idea for sending a key to someone you have never met. Alice puts the key in a box, locks it with her padlock and sends it to Bob. Bob cannot open it, but he adds his own padlock and sends the box back. Alice removes her padlock and returns the box, now locked only with Bob's, and Bob opens it. Let us implement it with bits. The key is a bit string $K$; Alice and Bob independently choose uniformly random strings $A$ and $B$ of the same length, and use them as padlocks:
\[
\begin{tikzpicture}[>=Latex, thick, font=\small]
  \node[font=\normalsize\bfseries] (al) at (0,0)   {Alice};
  \node[font=\normalsize\bfseries] (bo) at (7,0)   {Bob};
  \draw[black!30] (0,-0.35) -- (0,-2.75);
  \draw[black!30] (7,-0.35) -- (7,-2.75);
  \draw[->, secondary] (0,-0.8)  -- node[above] {$K\oplus A$} (7,-0.8);
  \draw[<-, secondary] (0,-1.55) -- node[above] {$K\oplus A\oplus B$} (7,-1.55);
  \draw[->, secondary] (0,-2.3)  -- node[above] {$K\oplus B$} (7,-2.3);
  \node[font=\scriptsize, text=black!60, anchor=east] at (-0.15,-1.55) {removes $A$};
  \node[font=\scriptsize, text=black!60, anchor=west] at (7.15,-0.8)  {adds $B$};
  \node[font=\scriptsize, text=black!60, anchor=west] at (7.15,-2.3)  {removes $B$, reads $K$};
\end{tikzpicture}
\]
Here $\oplus$ denotes bitwise addition modulo two. Neither padlock is ever disclosed, and each transmitted string, taken on its own, is uniformly random. Why is the protocol nevertheless insecure against an eavesdropper, Eve, who listens to the whole exchange? How can she recover $K$?

\Q {\bf Change the group, save the protocol.} The padlock idea is sound; the XOR padlocks are not. A good padlock must \emph{commute}, so that Alice can take hers off even though Bob's went on later, and it must be \emph{one-way}: easy to put on, practically impossible to take off without the secret. XOR commutes but is anything but one-way. Exponentiation modulo a large prime $p$ is a much better candidate: computing $K^a \bmod p$ is fast (repeated squaring), but recovering $a$ from $K^a$, the \emph{discrete logarithm problem}, has no known efficient classical algorithm.
\begin{enumerate}
\item Replace the three messages by $K^{a}$, $K^{ab}$ and $K^{b}$ (all modulo $p$). Show that Alice can remove her padlock by raising $K^{ab}$ to the power $a^{-1}\bmod(p-1)$, provided $a$ is coprime to $p-1$. (Hint: Fermat's little theorem.) Check with $p=23$, $K=10$, $a=3$, $b=7$: the messages should be $11$, $7$ and $14$. This is Shamir's \href{https://en.wikipedia.org/wiki/Three-pass_protocol}{three-pass protocol}.
\item \href{https://doi.org/10.1109/TIT.1976.1055638}{Diffie and Hellman (1976)} went one step further: the key is never sent at all. Alice and Bob agree publicly on $p$ and a number $g$, keep exponents $a$ and $b$ secret, and announce only $g^a$ and $g^b$. Show that both can compute the same number $g^{ab}$. With $p=23$, $g=5$, $a=6$, $b=15$ you should get $2$. (The \href{https://en.wikipedia.org/wiki/Diffie\%E2\%80\%93Hellman_key_exchange}{Wikipedia article} has a lovely explanation with mixing paints.)
\item Run the same protocol in the additive group modulo $p$, where $g^a$ becomes $a\cdot g$. Why is it then no better than XOR?
\item Explain why both protocols fail against an \emph{active} Eve who sits in the middle, and why they would fail against a quantum computer. (Look up the \href{https://en.wikipedia.org/wiki/Man-in-the-middle_attack}{man-in-the-middle attack} and \href{https://en.wikipedia.org/wiki/Shor\%27s_algorithm}{Shor's algorithm}.)
\end{enumerate}
The moral: the security of these protocols rests on unproven assumptions about the hardness of mathematical problems---exactly the kind of confidence that this lecture set out to leave behind.

\Q {\bf Post-quantum cryptography.} Quantum computers threaten much of today's public-key cryptography,
but mathematicians have not packed up and gone home. In 2016, the US
National Institute of Standards and Technology (NIST) launched an
international \href{https://csrc.nist.gov/projects/post-quantum-cryptography}
{post-quantum cryptography competition} to identify classical algorithms
that could withstand both classical and quantum attacks. The first three
standards appeared in August 2024: ML-KEM for establishing shared secret
keys, and ML-DSA and SLH-DSA for digital signatures. The work continues:
\href{https://www.nist.gov/news-events/news/2025/03/nist-selects-hqc-fifth-algorithm-post-quantum-encryption}
{HQC was selected for standardisation in 2025}, and further signature
schemes are being evaluated. These algorithms run on ordinary computers
and rely on mathematical problems believed to be hard even for quantum
computers. This is a carefully scrutinised belief, not a proof of
security against every possible attack. The next challenge is
\href{https://www.nist.gov/pqc}{putting these standards into practice},
replacing vulnerable cryptography throughout our digital infrastructure.
There is good reason to start now: an eavesdropper can store encrypted messages today and wait for a quantum computer to decrypt them later. This is known as the ``harvest now, decrypt later'' threat.

\Q {\bf From Wiesner's conjugate coding to quantum entanglement.} Quantum cryptography begins, of all places, with the idea of quantum money: \href{https://en.wikipedia.org/wiki/Stephen_Wiesner}{Stephen Wiesner}'s 1970 manuscript \href{https://dl.acm.org/doi/pdf/10.1145/1008908.1008920}{\emph{Conjugate Coding}} sketched unforgeable banknotes and an early form of oblivious transfer. Rejected by a journal at the time, it circulated informally among Wiesner's friends and colleagues until \href{https://en.wikipedia.org/wiki/Charles_H._Bennett_(physicist)}{Charlie Bennett} helped bring it to light in 1983---by which point Wiesner's ideas had already inspired Bennett and \href{https://en.wikipedia.org/wiki/Gilles_Brassard}{Gilles Brassard} to turn conjugate coding into a protocol for quantum key distribution, now universally known as \href{https://doi.org/10.1016/j.tcs.2014.05.025}{BB84}. The BB84 part of the story is somewhat tangential to our narrative here. It has been told many times; an interested reader may consult, for example, the popular article I wrote together with Charlie and Gilles, \href{https://www.scientificamerican.com/article/quantum-cryptography/}{Bennett, Brassard and Ekert, ``Quantum Cryptography,'' \emph{Scientific American} \textbf{267}(4), 50--57 (1992)}. The point is that the security of BB84 rests on the uncertainty principle but presupposes well-characterised devices and the absence of side channels. In these notes we pursue a more ambitious route: certifying security directly from the observed violation of Bell inequalities, without trusting the inner workings of the devices at all. The gap between BB84 and device-independent protocols is not a refinement but a change of paradigm.

\Q {\bf Stephen Wiesner.} \href{https://en.wikipedia.org/wiki/Stephen_Wiesner}{Stephen Wiesner} was a truly remarkable man. Quiet, unassuming and more than a little eccentric, he had a mind that ran decades ahead of its time. As a graduate student at Columbia University in the late 1960s he invented quantum money and conjugate coding, planting the seed from which quantum cryptography grew, and much later, with Charlie Bennett, he discovered \href{https://doi.org/10.1103/PhysRevLett.69.2881}{superdense coding}. Yet he never sought the limelight and cared little for academic careers or recognition; he lived simply, in later years in Israel, on his own terms. Those of us who met him remember a gentle, modest and wonderfully original person---brilliant in the most unassuming way. Every quantum key exchanged today owes something to him.


\newpage
\part[{%
  \vspace{2.2em}%
  \begin{center}%
    \includegraphics[width=0.6\textwidth]{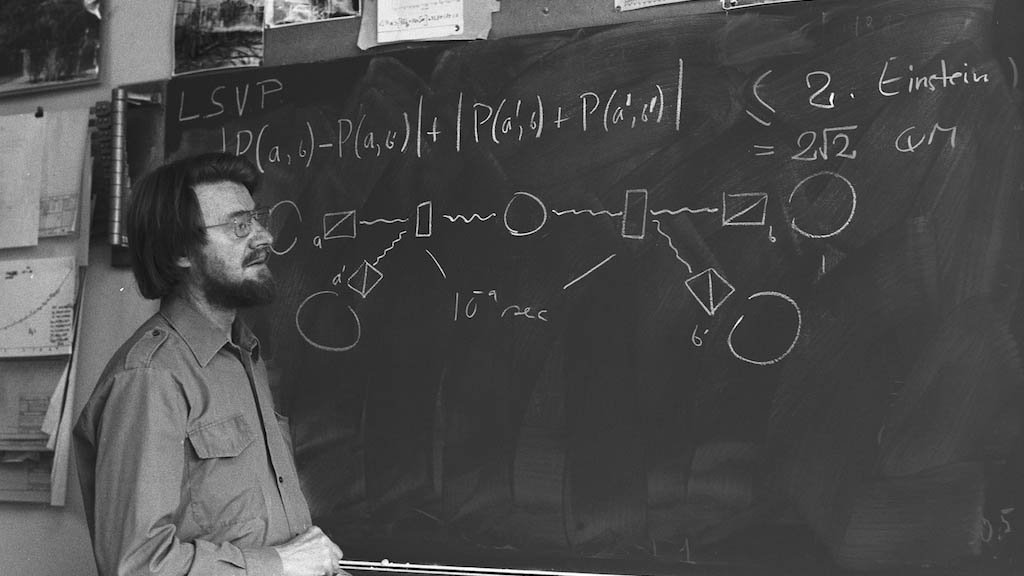}%
  \end{center}%
  \begin{center}%
    \begin{minipage}{0.85\textwidth}%
      \itshape\small
      John Bell in discussion with \href{https://en.wikipedia.org/wiki/Alain_Aspect}{Alain Aspect} about experimental tests of his inequalities. The photograph was taken at CERN in 1982. In the top right corner of the blackboard, the Einstein versus quantum mechanics (QM) dilemma is prominently displayed. The two numbers correspond to the two competing predictions for the CHSH quantity $S$: the local hidden-variable (LHV) bound, $S \le 2$, marked ``Einstein'', and the quantum value, $S = 2\sqrt{2}$, marked ``QM''. \emph{Photo credit: CERN.}%
    \end{minipage}%
  \end{center}%
}]{Mostly about curiosity}

\section{The Almighty Gambler} 
\label{sec:gambler}
The journey of Bell inequalities from rags to riches was a long and eventful one. Proposed by \href{https://journals.aps.org/ppf/abstract/10.1103/PhysicsPhysiqueFizika.1.195}{John Bell in 1964}, these inequalities were designed to challenge a sensible worldview, promoted by Albert Einstein, in which everything has local causes, there are no instantaneous influences between spatially separated objects, and everything is essentially deterministic, with randomness merely reflecting our lack of knowledge about a physical process. Quantum theory, however, did not conform to this worldview, as it predicted certain types of correlations whose explanation required either instantaneous communication or inherent indeterminism, or perhaps both. Einstein did not like it. He viewed quantum theory as incomplete, believing it to be a provisional construct that would eventually be replaced by a more refined theory. He envisioned a theory that would be \textbf{local} (today, we usually use the term \textbf{no-signalling}), meaning that the outcomes of a measurement on a given physical system are determined locally and do not depend on anything happening in distant (space-like separated) regions, and \textbf{deterministic}, meaning that the results of any measurement on any individual system are predetermined. Einstein voiced his views in a series of debates with Niels Bohr in the late 1920s and 1930s, and in his famous 1935 paper, written together with Boris Podolsky and Nathan Rosen (collectively known as EPR), titled \href{https://journals.aps.org/pr/abstract/10.1103/PhysRev.47.777}{Can Quantum-Mechanical Description of Physical Reality Be Considered Complete?}. The paper, interesting as it was, offered no clue as to how the question posed in its title could be answered. 

\begin{mybox}
{\bf Hidden variables.} Quantum mechanics is not deterministic in the following sense: if we prepare two identical systems in the same state and perform the same measurement on each, the results of the measurements may not be the same. This indeterminism is intrinsic because, according to quantum mechanics, the initial quantum states were truly identical. Einstein did not agree with this view and claimed that the two systems, although described by the same quantum state, were not truly identical. He argued that the quantum state of a system does not completely describe it; there are additional, ``hidden'' variables missing from the quantum state. Had we known these variables and how to interpret them, we would have been able to predict the exact results of any measurement. 

As a simple example, consider a photon impinging on a beam-splitter.
The experiment is repeated many times, and each time the whole set-up%
---the photon, the beam-splitter, and the detectors---is prepared in
the same way.
\[
\begin{tikzpicture}[>=Latex, thick]
  \path (0,0) pic {beamsplitter};
  \draw [middlearrow={Latex}{0.6}] (0,0) -- (0,2)    pic {measure top={$R$}};
  \draw [middlearrow={Latex}{0.8}] (-1.1,0) -- (2,0) pic {measure left={$T$}};
  \node [dot, fill=black, minimum size=2.5mm] at (-1.5,0) {};
\end{tikzpicture}
\]
Yet identical preparations can lead to different outcomes: the photon
is sometimes reflected and detected at $R$, sometimes transmitted and
detected at $T$. Is the quantum description incomplete? Perhaps the
preparations are not truly identical?
\end{mybox}

Enter \href{https://en.wikipedia.org/wiki/John_Stewart_Bell}{John Bell}, a Belfast-born physicist working at CERN in Geneva on accelerator designs, who moonlighted by exploring the foundations of quantum theory. Bell had set out to prove Einstein right but ended up demonstrating the opposite: the statistical properties of entangled quantum states cannot be accounted for by any theory that is both local and deterministic---a so-called theory of local hidden variables (LHV). One can retain either locality or determinism, but not both. Bell's result took the form of an {\bf experimentally testable} inequality which, if violated, would refute any theory of local hidden variables. The existence of local hidden variables was no longer a matter for purely philosophical debate; Bell was proposing an actual experiment that could rule them out.

\section{Bell's experiment}
\label{sec:bell-experiment}
Before we say a few words about real experiments, with all their nuts and bolts, let us outline the main idea. The modern perspective on Bell's experiment focuses on specific types of correlations between binary outputs produced by two separated devices. These devices, which we shall often call boxes, may be custom-built and pre-programmed, but once separated they are not allowed to communicate.

We now re-introduce Alice and Bob, who will be our companions throughout these lectures and, with any luck, will make the technical narrative a little more human. So, here we go. One device is given to Alice and one to Bob. Alice's device accepts a binary input $x$ and produces a binary output $a$, while Bob's device accepts a binary input $y$ and produces a binary output $b$. 

\[
\includegraphics[scale=0.7]{alicebob.jpg}
\]

The Bell experiment consists of many rounds. In each round, Alice
and Bob choose their inputs $x$ and $y$ \emph{randomly and
independently} of each other---and to remove any suspicion that the
boxes might somehow anticipate what is coming, they may delegate the
choice to a third party.  This is, in fact, how the experiment is
usually presented in the computer science community: as a game supervised by Victor, the verifier.
In each round, Victor prepares two bits $x, y \in \{0,1\}$ and hands
$x$ to Alice and $y$ to Bob.  Alice must respond with an output bit
$a \in \{0,1\}$; Bob, with an output bit $b \in \{0,1\}$.  They win
the round if their inputs and outputs satisfy some pre-agreed relation.  The
catch is that they are not allowed to communicate during the game,
so Alice has no idea what $y$ is, Bob has no idea what $x$ is, and
each must produce their answer armed with nothing but their own input
and whatever strategy they agreed upon beforehand.

In the most popular version of Bell's experiment, \href{https://doi.org/10.1103/PhysRevLett.23.880}{proposed in 1969}---though in
rather different terminology---by
\href{https://en.wikipedia.org/wiki/John_Clauser}{John Clauser},
\href{https://en.wikipedia.org/wiki/Michael_Horne_(physicist)}{Michael Horne},
\href{https://en.wikipedia.org/wiki/Abner_Shimony}{Abner Shimony}, and
\href{https://en.wikipedia.org/wiki/Richard_Holt_(physicist)}{Richard Holt},
collectively known as CHSH, Alice and Bob win a
round if their outputs satisfy

\begin{idea}
\begin{equation}
\label{eq:chshdef}
a \oplus b = xy .
\end{equation}
\end{idea}
This is a compact way of saying that the output bits $a$ and $b$ must be identical, except when $x = y = 1$, in which case they must differ.

Here are a few rounds of the Bell experiment. Each column is one round: Alice's output is entered in the row of her input $x$, and Bob's in the row of his input $y$. The CHSH condition is satisfied in all rounds except the four marked by the shaded cells.
\newlength{\bellcol}\settowidth{\bellcol}{$\;x\!=\!0\;$}
\newlength{\belldata}\setlength{\belldata}{1.2em}
\[
\begin{tabular}{|p{\bellcol}|*{17}{>{\centering\arraybackslash}p{\belldata}|}c|}
        \hline
 \centering$x\!=\!0$&  &   &   & 1 & \cellcolor{lightgray}1 &\cellcolor{lightgray} & 1 & 0 &   &  \cellcolor{lightgray}  & 0 & 0 &  \cellcolor{lightgray}0 & 1 &  &   & 0 &$\ldots$\\
        \hline
\centering$x\!=\!1$ & 1 & 1 & 0 &  &\cellcolor{lightgray} &\cellcolor{lightgray}0  &   &   & 1 &  \cellcolor{lightgray}1 &   &   &  \cellcolor{lightgray}  &   & 0 & 0 &   &$\ldots$ \\
        \hline
        \multicolumn{19}{c}{}\\[-4pt]
        \hline
 \centering$y\!=\!0$ & 1 &   &   & 1 &  \cellcolor{lightgray}  &   \cellcolor{lightgray} &   & 0 & 1 &  \cellcolor{lightgray}0 &   & 0 &  \cellcolor{lightgray}1 &  & 0 &   & 0 &$\ldots$\\
        \hline
 \centering$y\!=\!1$&  & 0 & 1 &  &  \cellcolor{lightgray}0 &  \cellcolor{lightgray}0 & 1 &   &   & \cellcolor{lightgray}   & 0 &   &   \cellcolor{lightgray} & 1 &   & 1 &  &$\ldots$\\
        \hline
        \multicolumn{19}{c}{}\\[2pt]
        \hline
 \centering\scriptsize CHSH & $\checkmark$ & $\checkmark$ & $\checkmark$ & $\checkmark$ & $\times$ & $\times$ & $\checkmark$ & $\checkmark$ & $\checkmark$ & $\times$ & $\checkmark$ & $\checkmark$ & $\times$ & $\checkmark$ & $\checkmark$ & $\checkmark$ & $\checkmark$ &$\ldots$\\
        \hline
\end{tabular}
 \]
After many rounds Alice and Bob tally up their wins and losses and compute the success rate, $\omega$---the fraction of rounds in which the CHSH condition was satisfied.  Naturally, they would like $\omega$ to be as large as possible, ideally equal to~$1$.  So the question is: can the two devices be cleverly designed and pre-programmed so that Alice and Bob win \emph{every} round?

\section{Einstein's dream}
\label{sec:einstein-dream}
Let us start from Einstein's perspective on this game.
In each round, each box operates independently and responds only to its local input in a prescribed and predictable way.
From the input--output viewpoint, there are only four deterministic response strategies available to each box, corresponding to the four Boolean functions that map one input bit to one output bit. These are: the constant-$0$ function (always outputs~$0$), the constant-$1$ function (always outputs~$1$), the identity function (outputs the input bit), and the negation function (outputs the negation of the input bit). We denote these response functions by $a(x)$ for Alice and $b(y)$ for Bob.

Once the experiment begins, the two boxes cannot communicate, so any correlation between their outputs must come from instructions agreed upon in advance.
The choice of which function each box implements may vary from round to round. For example, Alice and Bob may share a long sequence of quadruples
\[
\lambda =[a(0)\; a(1)\; b(0)\; b(1)],
\]
prepared and loaded into their boxes before the experiment begins.
A shared sequence such as
\[
[0\,0\,1\,1],\; [0\,1\,0\,1],\; [0\,0\,0\,0],\; \ldots
\]
instructs the boxes as follows: in the first round ($\lambda=[0\,0\,1\,1]$), Alice's box evaluates the constant-$0$ function while Bob's box evaluates the constant-$1$ function; in the second round ($\lambda=[0\,1\,0\,1]$), both boxes output the value of their respective inputs; in the third round ($\lambda=[0\,0\,0\,0]$), both evaluate the constant-$0$ function; and so on.
For a fixed value of~$\lambda$, the behaviour is entirely deterministic: Alice's box computes the function $a_\lambda(x)$ and Bob's box computes $b_\lambda(y)$.

Now, let us look at the CHSH condition~\eqref{eq:chshdef}. No pre-programmed boxes can satisfy it in every round, since this would require the simultaneous validity of
\[
a(0) = b(0), \qquad a(1) = b(0), \qquad a(0) = b(1), \qquad a(1) \neq b(1).
\]
These four conditions can be represented graphically, with blue links for outputs that must agree and an orange link for outputs that must differ,
\[
\begin{tikzpicture}
  \node[coin] (A0) at (0,0)     {$a(0)$};
  \node[coin] (A1) at (0,-1.5)  {$a(1)$};
  \node[coin] (B0) at (2.6,0)   {$b(0)$};
  \node[coin] (B1) at (2.6,-1.5) {$b(1)$};
  \draw[agree] (A0) -- (B0);
  \draw[agree] (A0) -- (B1);
  \draw[agree] (A1) -- (B0);
  \draw[disagree] (A1) -- (B1);
\end{tikzpicture}
\]

Follow the loop $a(0)\to b(0)\to a(1)\to b(1)\to a(0)$ in the diagram: three links keep the value and one flips it, so we cannot return to where we started with all four conditions intact. Hence, for any pair of deterministic response functions $a(x)$ and $b(y)$, at most three of the four relations can hold; in fact, depending on the choice of $a(x)$ and $b(y)$, either one or three of them do. Because the inputs $x$ and $y$ are chosen uniformly at random, this implies that the winning probability per round is bounded by

\begin{idea}
\[
\omega \leq \frac{3}{4}.
\]
\end{idea}
This bound does not improve if the deterministic strategies $a_\lambda(x)$ and $b_\lambda(y)$ vary from round to round according to some probability distribution~$p(\lambda)$, since the overall success rate is a convex combination of individual success rates, each at most~$3/4$. Consequently, from Einstein's viewpoint, the fraction of rounds in which the CHSH condition is satisfied cannot exceed~$3/4$. This constraint is the \emph{CHSH inequality}. It is, however, not the way physicists usually present it. The reformulation in terms of games and boxes is relatively recent, and for historical reasons it is customary to work not with the success probability~$\omega$, but with an alternative parameter, denoted~$S$, related to~$\omega$ by
\[
\omega = \tfrac{1}{2} + \tfrac{1}{8} S.
\]
In terms of $S$, which is often called the CHSH quantity, the inequality takes the traditional form

\begin{idea}
\[
S \leq 2.
\]
\end{idea}
In the course of these lectures we will use both $\omega$ and $S$ to characterise the performance of the boxes. The first, $\omega$, has a very clear interpretation as the fraction of rounds in which the CHSH condition is satisfied; the second, $S$, is what physicists have been using for decades, and there is a whole body of literature built around it, so it would be silly not to refer to it. You may think of $S$ as just a different way of expressing $\omega$.

\section{Einstein's nightmare}
\label{sec:einstein-nightmare}
Einstein's dream, appealing as it is, has one ``minor'' problem---this is not what quantum theory predicts. In 1964, John Bell proposed an experiment (a sketch of which we have already seen on his CERN blackboard) that makes this discrepancy explicit. Let us rephrase it in the language of boxes.

Suppose that each box contains a particle---say, a photon or a spin-$\tfrac{1}{2}$ particle---and that the binary inputs correspond to choosing between two measurement settings: angles $\alpha_x$ for Alice and $\beta_y$ for Bob, along which polarisation or spin is measured. Each measurement produces one of two outcomes, which we take as the outputs of the boxes. Here we follow the physicists' habit of labelling the outcome $0$ as $+1$ and the outcome $1$ as $-1$. Quantum theory declares that the particles in the boxes can be prepared in such a way that the probability that Alice and Bob obtain identical outcomes is

\begin{idea}
\begin{equation}
\label{eq:psame}
P(a = b) = \cos^2\!\biggl(\frac{\alpha - \beta}{2}\biggr),
\end{equation}
\end{idea}
where $\alpha$ and $\beta$ denote the measurement angles chosen by Alice and Bob, respectively. For now we simply state this formula---it is an experimentally verified prediction of quantum theory---and postpone its derivation to \emph{Mostly about entanglement}.

\com{Here, and in what follows, we adopt the SU(2) convention, hence the factor of $\tfrac{1}{2}$, which is standard for spin-$\tfrac{1}{2}$ particles. For photons---peculiar spin-$1$ particles---these angles are doubled: when polarisations are measured with polarisers set at angles $\alpha$ and $\beta$, the probability of identical outcomes is $\cos^2(\alpha - \beta)$.}

The difference of the two probabilities, $P(a=b)-P(a\neq b)$, provides a convenient measure of the correlation between the outputs $a$ and $b$. This correlator takes values between $+1$, when the two outputs are always the same, and $-1$, when they are always different. A value of $0$ means that the two possibilities are equally likely, so there is no correlation according to this measure. In our particular case,
\begin{equation}
\label{eq:qcorrelator}
P(a = b) -P(a\neq b)= \cos^2\!\biggl(\frac{\alpha - \beta}{2}\biggr) - \sin^2\!\biggl(\frac{\alpha - \beta}{2}\biggr)=\cos\,(\alpha - \beta).
\end{equation}
The correlator is defined entirely in terms of ``same or different'', so it does not care what names we give to the outcomes; still, some names are more convenient than others. If we choose $a,b\in\{-1,+1\}$ then, for inputs $x$ and $y$, the correlator becomes the expectation value of the product of the outcomes:
\begin{equation}
  \label{eq:correlator}
E_{xy} = \sum_{a,b=\pm1}ab\,P(a,b\mid x,y).
\end{equation}
Here $P(a,b \mid x,y)$ is the conditional probability that the boxes produce outputs $a$ and $b$ given inputs $x$ and $y$. A word of caution: $E_{xy}=0$ does not imply that the outcomes are statistically independent; it only means that the expectation value of their product vanishes. 

Suppose the rounds in the Bell experiment are independent and identically distributed. Each round is then described by the same conditional probabilities $P(a,b \mid x,y)$. For a given choice of inputs $x$ and $y$, the probability of winning that round is $P(a=b\mid x,y)$ for $(x,y)\neq(1,1)$ and $P(a\neq b\mid 1,1)$ for $(x,y)=(1,1)$. Thus 
\[
\omega = \frac{1}{4}\Big[
P(a=b\mid 0,0) + P(a=b\mid 0,1) + P(a=b\mid 1,0)
+ P(a\neq b\mid 1,1)
\Big],
\]
where the factor $\tfrac{1}{4}$ reflects the fact that the four input pairs $(x,y)$ are chosen uniformly at random. Equivalently, the CHSH quantity $S=8\omega -4$ can be written as
\begin{equation}
\label{eq:Sprob}
\begin{aligned}
S = & P (a=b\mid 0,0) - P(a\neq b\mid 0,0) \\
     + & P(a=b\mid 0,1) - P(a\neq b\mid 0,1) \\
    +  &P(a=b\mid 1,0) - P(a\neq b\mid 1,0) \\
    -  &P(a=b\mid 1,1) + P(a\neq b\mid 1,1).
\end{aligned}
\end{equation}
Each row in the expression above represents a correlator \eqref{eq:correlator}, hence the CHSH quantity can be expressed in terms of these correlators as 
\begin{equation}
\label{eq:scorr}
S =E_{00}+E_{01}+E_{10}-E_{11}.
\end{equation}

Suppose Alice and Bob choose the angles
\[
\alpha_0 = 0, \qquad \alpha_1 = \tfrac{\pi}{2}, \qquad
\beta_0 = \tfrac{\pi}{4}, \qquad \beta_1 = -\tfrac{\pi}{4}.
\]
Here, and in what follows, angles are measured from the vertical axis, which we label as the $z$-axis and use as the reference for all measurement directions, with positive angles towards the horizontal $x$-axis, as in the diagram below.
\[
\begin{tikzpicture}[scale=0.4]
  \draw (0,0) circle (2.5);
  \draw[->, secondary] (0,0) -- (90:2.5) node[above] {$\alpha_0$};
  \draw[->, secondary] (0,0) --  (0:2.5) node[right] {$\alpha_1$};
  \begin{scope}[shift={(20,0)}]
    \draw (0,0) circle (2.5);
    \draw[->, primary] (0,0) -- (135:2.5) node[above left]  {$\beta_1$};
    \draw[->, primary] (0,0) --  (45:2.5) node[above right] {$\beta_0$};
  \end{scope}
  \draw[dotted, <->] (4.5,0) -- node[align=center, font=\scriptsize, fill=white, inner sep=2pt] {source} (15.5,0);
\end{tikzpicture}
\]
Then for every input pair $(x, y)$ except $(1, 1)$ we have
\[
P(a = b \mid x, y) = \cos^2\!\biggl(\frac{\alpha_x - \beta_y}{2}\biggr) = \cos^2\frac{\pi}{8},
\]
while for $x = y = 1$,
\[
P(a \neq b \mid 1, 1) = \sin^2\!\biggl(\frac{\alpha_1 - \beta_1}{2}\biggr) = \sin^2\frac{3\pi}{8} = \cos^2\frac{\pi}{8}.
\]
Thus the fraction of rounds in which the CHSH condition is satisfied is
\begin{idea}
\[
\omega = \cos^2\frac{\pi}{8} = \frac{1}{2} + \frac{\sqrt{2}}{4} \approx 0.854,
\]
\end{idea}
which exceeds~$3/4$. To rephrase this in terms of the CHSH quantity $S$, note that \eqref{eq:qcorrelator} gives
\[
E_{xy}= \cos(\alpha_x - \beta_y),
\]
so \eqref{eq:scorr} becomes
\[
S = \cos(\alpha_0-\beta_0) + \cos(\alpha_0-\beta_1) + \cos(\alpha_1-\beta_0) - \cos(\alpha_1-\beta_1),
\]
which, for our choice of $\alpha_x$ and $\beta_y$, gives
\begin{idea}
\[
S = 2\sqrt{2},
\]
\end{idea}
which exceeds $2$. Well, Einstein, we have a problem\ldots  Unfortunately, Einstein did not live long enough to confront this fact. He died in 1955, before both \href{https://en.wikipedia.org/wiki/Bell\%27s_theorem}{Bell's theorem} (1964) and the \href{https://doi.org/10.1103/PhysRevLett.23.880}{CHSH inequality} (1969) were formulated, let alone experimentally tested. 

\section*{Summary}
\begin{idea}
Under any local hidden-variable account, the success probability in the CHSH game cannot exceed $\omega=\tfrac{3}{4}$, equivalently $S\leq 2$. In contrast, quantum theory declares that two boxes can be constructed so that their outcomes show correlations which comfortably violate this bound, reaching
\[
\omega=\cos^2\!\frac{\pi}{8}\approx 0.85,
\qquad
S=2\sqrt{2}.
\]
A violation of the CHSH inequality tells us that the outcomes of the corresponding Bell experiment were not fixed in advance: no local list of instructions could have told each device how to respond. The individual
outcomes are therefore genuinely unpredictable---not merely to Alice and Bob, but to anyone!
\end{idea}

\section*{Notes}

\Q Suppose the two boxes were prepared so that they evaluate the same Boolean function on their respective inputs. The programmers who fed the boxes with instructions of the type
\[
\cdots [0000][1010][1111][0000][0000][0101][1111][0000][1010][1111]\cdots
\]
picked the Boolean function for each round uniformly at random. What are the outputs of the two boxes when Alice's and Bob's inputs are the same? What are the outputs when their inputs differ? What is the success probability in the CHSH game in this case?

\Q {\bf Binary outcomes are special.} Most of the boxes in these lectures produce binary outcomes, which simplifies our analysis a great deal. With only two possible outcomes, a single number suffices to characterise the statistics completely: the two probabilities add up to \(1\), so their difference contains all the remaining information. This is why biases and correlators are so useful. For a single box, we use the difference between the probabilities of its two outcomes, called the \textbf{bias}. It measures how far the output is from being uniformly random. For two boxes, we use the difference between the probabilities that their outcomes are the same and that they are different,
$P(a=b)-P(a\neq b)$,  called the \textbf{correlator}. It measures the tendency of the two outputs to agree or disagree.

Suppose the outcomes are labelled $a,b=\pm 1$. Given the conditional probabilities $P(a,b \mid x, y)$ and the marginals $P(a\mid x)$ and $P(b\mid y)$, the biases are the marginal expectation values
\[
\langle A_x\rangle
=
\sum_a a\,P(a\mid x)
\quad\text{and}\quad
\langle B_y\rangle
=
\sum_b b\,P(b\mid y),
\]
for Alice's and Bob's boxes, respectively. Notice that writing the marginals in this way quietly assumes that the boxes cannot signal to each other: $P(a\mid x)$ does not depend on $y$, and $P(b\mid y)$ does not depend on $x$. We shall have much more to say about such \emph{no-signalling} conditions later. The angle brackets $\av{\cdot}$ are no accident either---they prepare you for the quantum description to come, where we shall write the correlators 

\[
\av{A_xB_y}= \sum_{a,b=\pm1}ab\,P(a,b\mid x,y)=E_{xy}.
\]

Show that for binary outcomes the biases (the marginal expectation values) and the correlators carry the complete statistics of the two boxes:
\[
P(a,b\mid x,y)
=
\frac{1}{4}
\left[
1
+a\langle A_x\rangle
+b\langle B_y\rangle
+ab \av{A_xB_y}
\right].
\]
How many independent parameters are there in the complete statistics of the two boxes? Eight, right, corresponding to the four biases (two for Alice and two for Bob) and the four correlators.

\Q {\bf Variants of CHSH.} In the standard CHSH game Alice and Bob win when $a\oplus b=xy$: their outputs must agree, except when both inputs are $1$, in which case they must differ. There is nothing sacred about this particular choice. We could just as well ask for outputs that agree except when $x=y=0$, or for outputs that differ except when $x=0$ and $y=1$,
\[
\begin{tikzpicture}[small diagram]
  \begin{scope}[]
    \node[coin] (A0) at (0,0)   {$a(0)$};
    \node[coin] (A1) at (0,-1.5) {$a(1)$};
    \node[coin] (B0) at (2.6,0)  {$b(0)$};
    \node[coin] (B1) at (2.6,-1.5) {$b(1)$};
    \draw[disagree] (A0) -- (B0);
    \draw[agree] (A0) -- (B1);
    \draw[agree] (A1) -- (B0);
    \draw[agree] (A1) -- (B1);
  \end{scope}
  \begin{scope}[shift={(8,0)}]
    \node[coin] (A0) at (0,0)   {$a(0)$};
    \node[coin] (A1) at (0,-1.5) {$a(1)$};
    \node[coin] (B0) at (2.6,0)  {$b(0)$};
    \node[coin] (B1) at (2.6,-1.5) {$b(1)$};
    \draw[disagree] (A0) -- (B0);
    \draw[agree] (A0) -- (B1);
    \draw[disagree] (A1) -- (B0);
    \draw[disagree] (A1) -- (B1);
  \end{scope}
  \node[font=\footnotesize] at (1.3,-2.6) {$a\oplus b=xy\oplus x\oplus y\oplus 1$};
  \node[font=\footnotesize] at (9.3,-2.6) {$a\oplus b=xy\oplus y\oplus 1$};
\end{tikzpicture}
\]
and neither of these can be won with certainty by pre-programmed boxes. The diagrams show why. Walk around the loop $a(0)\to b(0)\to a(1)\to b(1)\to a(0)$: a blue link keeps the value, an orange one flips it, and after a full circuit we must be back where we started. So a set of values satisfying all four conditions exists if and only if the number of orange links is even. The standard game has one orange link, the two above have one and three. There are $\binom41+\binom43=8$ ways of placing an odd number of orange links on the four sides of the loop, and these eight games are the variants of CHSH.

They are all the same game in disguise, for they differ only by the way Alice and Bob label their inputs and outputs, which changes nothing in the physics. If Alice flips her output, $0\leftrightarrow1$, then $a$ becomes $a\oplus1$ and the winning condition $a\oplus b=xy$ turns into $a\oplus b=xy\oplus1$. She may also flip her output for one of her two inputs only, and either party may swap the inputs themselves---check that $x\leftrightarrow x\oplus1$ turns $xy$ into $xy\oplus y$. Show that every such relabelling carries the standard winning condition $a\oplus b=xy$ into
\[
a\oplus b
=
xy\oplus\alpha x\oplus\beta y\oplus\gamma,
\qquad
\alpha,\beta,\gamma\in\{0,1\},
\]
and never outside this family. (The two games above have $\alpha=\beta=\gamma=1$ and $\alpha=0$, $\beta=\gamma=1$.)
Here $\alpha$ and $\beta$ record
input-dependent flips of Alice's and Bob's outputs, and $\gamma$ an overall
flip, so there are $2^3=8$ CHSH-type conditions in all---the eight odd loops.  Each carries its own
CHSH quantity,
\[
S_{\alpha\beta\gamma}
=
(-1)^\gamma
\sum_{x,y=0}^1
(-1)^{xy+\alpha x+\beta y}\,E_{xy},
\]
in terms of which that version of the game is won with probability
$\thalf+\tfrac18 S_{\alpha\beta\gamma}$, and the inequality to be respected by
any local behaviour is again $S_{\alpha\beta\gamma}\leq2$.  Flipping $\gamma$
merely changes the sign, $S_{\alpha\beta1}=-S_{\alpha\beta0}$, so the eight
one-sided inequalities are really four two-sided ones,
$|S_{\alpha\beta0}|\leq2$, and the four expressions differ only in which of
the four correlators carries the minus sign, as shown below,
\begin{align*}
  -2\leq{}& {+}E_{00}+E_{01}+E_{10}-E_{11}\leq 2,\\
  -2\leq{}& {+}E_{00}+E_{01}-E_{10}+E_{11}\leq 2,\\
  -2\leq{}& {+}E_{00}-E_{01}+E_{10}+E_{11}\leq 2,\\
  -2\leq{}& {-}E_{00}+E_{01}+E_{10}+E_{11}\leq 2.
\end{align*}
  
For a fixed labelling of the observed data the eight inequalities are
genuinely distinct constraints, even though the games they describe are physically the same.  Every
local behaviour satisfies all eight---can you explain why?  A nonlocal behaviour may violate one of them, but never two at once, and here the algebra is quicker than the argument: add or subtract any two of the four expressions above and all but two of the correlators cancel, leaving $\pm2E_{xy}\pm2E_{x'y'}$, which lies between $-4$ and $4$. Two simultaneous violations would need a sum or difference smaller than $-4$ or greater than $4$.

\newpage

\section*{Mathematical interlude: Pauli and his matrices}
Before we move on, let us step out of the main narrative for a moment and refresh a mathematical tool that we shall be using constantly: the Pauli matrices.

\href{https://en.wikipedia.org/wiki/Wolfgang_Pauli}{Wolfgang Pauli} was one of the central figures in the development of quantum mechanics, as well as one of its most colourful characters. His formidable intellect, sharp tongue and keen sense of humour made him both feared and admired by his colleagues, and inspired countless anecdotes within the physics community.

\com{
Any mention of Pauli must, of course, include the \emph{Pauli effect}: his legendary tendency to make experimental equipment fail merely by being nearby. While this may sound like a superstition, it was taken surprisingly seriously by many physicists of the time. \href{https://en.wikipedia.org/wiki/Rudolf_Peierls}{Rudolf Peierls} recalled that, at one reception, some of his colleagues tried to parody the effect by rigging a chandelier to fall just as Pauli entered the room. Pauli appeared, the mechanism was released---and nothing happened: the rope had jammed. Even an apparatus designed to demonstrate the Pauli effect was apparently subject to it.
} 

In the mid-1920s, quantum mechanics was still a glorious mess of new ideas. While developing the non-relativistic theory of spin, Pauli faced the problem of describing the mysterious ``two-valuedness'' of the electron. In the process, he introduced a particular set of $2\times 2$ matrices with just the right algebraic properties. They are now known as the \emph{Pauli matrices}:

\begin{idea}
\[
\id\equiv\sigma_0=\begin{bmatrix}1&0\\0&1\end{bmatrix},\quad
X\equiv\sigma_x=\begin{bmatrix}0&1\\1&0\end{bmatrix},\quad
Y\equiv\sigma_y=\begin{bmatrix}0&\!-i\\i&\phantom{-}0\end{bmatrix},\quad
Z\equiv\sigma_z=\begin{bmatrix}1&\phantom{-}0\\0&-1\end{bmatrix}.
\]
\end{idea}
Here we have added the identity matrix $\id$ alongside the three Pauli matrices $X, Y, Z$ for completeness. They are probably the most ubiquitous matrices in quantum theory, so let us recall a few of their properties. The identity and the three Pauli matrices form a basis in the space of $2\times 2$ matrices: any such matrix $A$ can be expanded as
\[
A = a_0\id + a_x\sigma_x + a_y\sigma_y + a_z\sigma_z = a_0\id + \vec a\cdot \vec\sigma,
\]
with $\vec a=(a_x,a_y,a_z)$ the \emph{Pauli vector} of $A$. The sigma notation comes from physics; the $X, Y, Z$ notation prevails in quantum information. We shall switch between them as convenience dictates. The sigma notation itself has two flavours: when the subscripts $x, y$ would clash with our binary inputs, we write $\sigma_0, \sigma_1, \sigma_2, \sigma_3$ in place of $\sigma_0, \sigma_x, \sigma_y, \sigma_z$.

The three Pauli matrices are traceless, square to the identity, $X^2 = Y^2 = Z^2 = \id$, and are both Hermitian and unitary. Any two distinct Pauli matrices anticommute, e.g.\ $XZ = -ZX$. These relations can be taken as the defining properties of the Pauli matrices and you will often find them written compactly as
\begin{equation}
\label{eq:levicivi}
\sigma_j\sigma_k = \delta_{jk}\id + i\,\varepsilon_{jk\ell}\,\sigma_\ell ,
\end{equation}
where the indices run over $\{1,2,3\}=\{x,y,z\}$, the Kronecker delta
$\delta_{jk}$ equals $1$ if $j=k$ and $0$ otherwise, and the Levi--Civita
symbol $\varepsilon_{jk\ell}$ equals $+1$ for a cyclic permutation of
$(1,2,3)$, $-1$ for an anticyclic one, and $0$ whenever two indices coincide.
The first term encodes the squares and the anticommutators, the second the commutators, $[\sigma_j,\sigma_k]=2i \varepsilon_{jk\ell}\,\sigma_\ell$. Once you recall that
$(\vec a\times \vec b)_i = \sum_{j,k}\varepsilon_{ijk}a_j b_k$,
a couple of lines turn \eqref{eq:levicivi} into the single most useful identity of Pauli-matrix calculus:
\begin{idea}
\begin{equation}
\label{eq:pauliprod}
(\vec a\cdot\vec\sigma)(\vec b\cdot\vec\sigma) \;=\; (\vec a\cdot\vec b)\,\id + i\,(\vec a\times\vec b)\cdot\vec\sigma.
\end{equation}
\end{idea}
Among many other things, it tells us what the commutator and the anticommutator of two traceless observables $A=\vec a\cdot\vec\sigma$ and $B=\vec b\cdot\vec\sigma$ look like in terms of their Pauli vectors. For unit Pauli vectors,
\[
[A,B] = 2i\,(\vec a\times\vec b)\cdot\vec\sigma = 2i\sin\varphi\;\vec e\cdot\vec\sigma,
\qquad
\{A,B\} = 2\,(\vec a\cdot\vec b)\,\id = 2\cos\varphi\,\id,
\]
where $\varphi$ is the angle between $\vec a$ and $\vec b$, and $\vec e=\vec a\times\vec b/|\vec a\times\vec b|$ the unit vector perpendicular to both. Hence $A$ and $B$ commute precisely when their Pauli vectors are (anti-)parallel, and anticommute precisely when those vectors are orthogonal.

\begin{center}
\tikzset{pauli/.style={scale=0.4}, vec/.style={->, secondary}}
\begin{tikzpicture}[pauli]
  \draw (0,0) circle (2.5);
  \fill (0,0) circle (0.15);
  \draw[vec] (0,0) -- (80:2.5) node[above] {$A$};
  \draw[vec] (0,0) -- (20:2.5) node[right] {$B$};
  \draw[secondary] (20:1.3) arc[start angle=20, end angle=80, radius=1.3];
  \node at (50:1.9) {$\varphi$};
  \node at (0,-4.5) {$A$ and $B$ in general position};
\end{tikzpicture}
\hspace{1.4cm}
\begin{tikzpicture}[pauli]
  \draw (0,0) circle (2.5);
  \fill (0,0) circle (0.15);
  \draw[vec] (0,0) -- (90:2.5) node[above] {$A$};
  \draw[vec] (0,0) --  (0:2.5) node[right] {$B$};
  \draw[secondary] (0:1.3) arc[start angle=0, end angle=90, radius=1.3];
  \node at (45:1.9) {$\tfrac{\pi}{2}$};
  \node at (0,-4.5) {$A$ and $B$ anticommute};
\end{tikzpicture}
\hspace{1.4cm}
\begin{tikzpicture}[pauli]
  \draw (0,0) circle (2.5);
  \fill (0,0) circle (0.15);
  \draw[vec] (0,0) --  (90:2.5) node[above] {$A$};
  \draw[vec] (0,0) -- (270:2.5) node[below] {$B$};
  \draw[secondary] (90:1.3) arc[start angle=90, end angle=-90, radius=1.3];
  \node at (0:1.9) {$\pi$};
  \node at (0,-4.5) {$A$ and $B$ commute};
\end{tikzpicture}
\end{center}
We often label Pauli vectors by the corresponding operators rather than by $\vec a$ and $\vec b$, as in the diagrams above. Identity~\eqref{eq:levicivi} also tells us that the Pauli matrices are orthogonal with respect to the trace (Hilbert--Schmidt) inner product $(A|B)=\Tr(A^\dagger B)$, namely,
\[
\Tr(\sigma_i\sigma_j) \;=\; 2\,\delta_{ij}.
\]
Thus to extract the $i$-th component of the Pauli vector of any $2\times 2$ matrix $A$ one simply takes a trace, $a_i = \tfrac{1}{2}\Tr(\sigma_i A)$, and likewise $a_0 = \tfrac{1}{2}\Tr A$ for the identity component.

\tol{ {\bf The Hilbert--Schmidt inner product demystified.} Nothing
discourages a student quite so efficiently as a grand name attached to a
simple idea.  Believe me, I have been there.  So before the phrase
``Hilbert--Schmidt inner product'' has a chance to intimidate anybody, let us
see what is hiding behind it.

If $A$ and $B$ are vectors with complex components $A_k$ and $B_k$, their inner
product is the familiar
\[
(A|B)= \sum_k A^\star_k B_k.
\]
We habitually picture the components as a column or a row, with $k$ labelling
the position along it.  But the components do not care how we arrange them on
the page.  Let us lay them out in a square array instead, and let the label $k$
be a pair, $k=(i,j)$, giving the row and the column.  Then $A_{ij}$ and
$B_{ij}$ are matrices, and the very same sum reads
\[
(A|B)= \sum_{ij} A^\star_{ij} B_{ij}
     =  \sum_j \Bigl(\sum_i \bigl(A^\dagger\bigr)_{ji} B_{ij}\Bigr)
     =  \Tr \bigl(A^\dagger B\bigr).
\]
That, and nothing more, is the
\href{https://en.wikipedia.org/wiki/Hilbert-Schmidt_operator}{Hilbert--Schmidt}
(or \href{https://en.wikipedia.org/wiki/Frobenius_inner_product}{Frobenius})
inner product on the vector space of matrices: the plain dot product between
two vectors, which has picked up three distinguished surnames along the way. Flatten the two matrices back into long vectors and you have it again. Now that you know, you can look up the more rigorous definition of  \href{https://en.wikipedia.org/wiki/Hilbert-Schmidt_operator}{the Hilbert--Schmidt inner product}.
}

There is more, in fact much more, to Pauli matrices. For example, they also help us to visualise unitary operations as rotations. Any $2\times 2$ unitary matrix, $U\in U(2)$, can be written in the form
\[
U \;=\; e^{i\alpha}\!\left(\cos\tfrac{\theta}{2}\,\id - i\sin\tfrac{\theta}{2}\,\hat n\cdot\vec\sigma\right),
\]
with $\alpha,\theta\in\mathbb R$ and $\hat n\in\mathbb R^3$ a unit vector (so $\hat n\cdot\vec\sigma = n_x\sigma_x + n_y\sigma_y + n_z\sigma_z$). Stripping the global phase leaves the $SU(2)$ part, which we will call a \emph{rotation by angle $\theta$ about $\hat n$},
\[
U(\hat n,\theta) \;=\; \exp\!\left(-i\tfrac{\theta}{2}\,\hat n\cdot\vec\sigma\right)
\;=\; \cos\tfrac{\theta}{2}\,\id - i\sin\tfrac{\theta}{2}\,\hat n\cdot\vec\sigma.
\]
The factor of $\tfrac12$ is the familiar spinorial nuisance: spinors rotate by half the angle and acquire a minus sign under a full $2\pi$ rotation. The geometric content of $U(\hat n,\theta)$ is best described by the identity
\[
U\;  \vec a\cdot \vec\sigma \; U^\dagger = \left( R \vec a\right)  \cdot \vec \sigma
\]
where $R$ is the right-handed rotation about $\hat n$ by angle~$\theta$. Thus unitary conjugation of qubit observables rotates their Pauli vectors exactly as rigid arrows in three-dimensional space.

Last but not least, in what follows we will often use the fact that quantum predictions depend only on the relative orientation of state and observable. Transform both by the same unitary,
\[
\ket\psi \;\to\; U\ket\psi, \qquad A \;\to\; U A U^\dagger,
\]
and the expectation value drops out unchanged,
\[
\bra\psi U^\dagger \,\bigl(U A U^\dagger\bigr)\,U\ket\psi \;=\; \bra\psi A\ket\psi.
\]
If the state is transformed by $U$ and the Pauli vectors of all observables are rotated by the corresponding $R$, the observed statistics do not change. This is what will allow us to choose convenient measurement axes throughout the lectures.

\com{Just to conclude with the Pauli anecdotes. The ultimate intellectual burn in the history of science is often attributed to Pauli. Faced with a piece of work he regarded as hopelessly confused, Pauli is said to have remarked:
\[
\text{``That is not only not right; it is not even wrong''}
\]
or, in his native German, \emph{``Das ist nicht nur nicht richtig; es ist nicht einmal falsch.''} To Pauli, being wrong was still respectable: a wrong theory can at least be tested and disproved. To be \emph{not even wrong} meant that the work was too vague or muddled even to qualify for refutation---essentially telling the author that they had not yet reached the level of incompetence required to be scientifically wrong. The moral of the story: it is fine to be wrong---voice your views, test them, and be prepared to change your mind. Just make sure you are never \emph{not even wrong}.}

\newpage


\part[{%
  \vspace{2.2em}%
  \begin{center}%
    \includegraphics[width=0.75\textwidth]{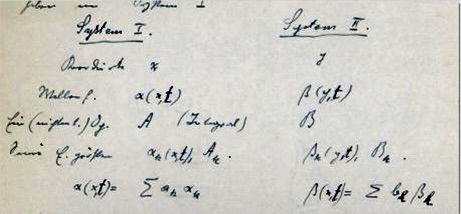}%
  \end{center}%
  \begin{center}%
    \begin{minipage}{0.85\textwidth}%
      \itshape\small
      Schrödinger's note on quantum states of interacting subsystems, dating from 1932--33. It appears to be the earliest known written reference to what we now call entanglement. The note was found in 2004 in the Schrödinger archive in Vienna by Lawrence Ioannou and Matthias Christandl, then my PhD students at DAMTP in Cambridge, who also took this photograph. \emph{Photo credit: Lawrence Ioannou and Matthias Christandl.}%
    \end{minipage}%
  \end{center}%
}]{Mostly about entanglement}

\section{Quantum all the way down}
\label{sec:entanglement}

As you may recall, Einstein regarded the quantum description of the world as
provisional---a placeholder for a deeper theory. That theory, however, never
arrived. A century later, quantum theory remains the best description we have,
and we now know it to be incompatible with any local hidden-variable model of
the kind Einstein favoured. As we have seen, it predicts correlations that
violate the CHSH inequality. In \emph{Mostly about curiosity} we took those correlations
on trust---the key formula~\eqref{eq:psame} was stated rather than derived. It
is time to make amends. The derivation calls for a closer look at the phenomenon
that makes such a violation possible: 
\begin{center}
  quantum entanglement.
\end{center}

I shall assume that you are already familiar with the basic concepts and methods of quantum theory, including the notion of quantum entanglement and all that. Every lecturer makes this assumption, and every lecturer then quietly recaps the material anyway. Let us not break with tradition.

\subsection{Preparations and measurements}

At a purely operational level, quantum theory is a set of rules for answering questions of the following kind: \emph{given a particular preparation, followed by a particular evolution, what are the probabilities of the possible outcomes of a particular measurement?} We therefore need to know how preparations, evolutions and measurements are represented mathematically, and how probabilities are calculated from them. Evolutions are represented by unitary operators, but they will play only a minor role here: the Bell scenario is mainly about preparations and measurements.

The mathematical setting for our discussion is a vector space equipped with an inner product, that is, a Hilbert space---in our case, always finite-dimensional. The result of a preparation is represented by a unit vector $\ket{\psi}$, and an elementary test by another unit vector $\ket{k}$. Their inner product, written $\braket{k|\psi}$, is the probability \emph{amplitude} that an object prepared in state $\ket{\psi}$ passes the test for being in state $\ket{k}$. Following a well-established convention, we read $\braket{k|\psi}$ from right to left. The corresponding probability is obtained by taking the squared absolute value of the amplitude, $|\braket{k|\psi}|^2$.

Once the object passes the test, its previous state $\ket{\psi}$ is replaced by $\ket{k}$. This is the notorious ``collapse of the wavefunction'', best regarded as a mathematical shortcut: at a more complete level of description the measurement is just a complicated unitary evolution of the measured system together with the measuring device, with nothing literally collapsing. The shortcut has nevertheless generated a great deal of philosophical discussion, which we shall avoid here; for our purposes it is simply a convenient rule for updating the state after a measurement. The test itself is more accurately represented by the projector $\proj{k}$, whose action on $\ket{\psi}$ is
\[
\proj{k}\ket{\psi}
= \ket{k}\braket{k|\psi}.
\]
Thus, the vector $\ket{\psi}$ is projected onto the direction $\ket{k}$ and multiplied by the complex amplitude $\braket{k|\psi}$. If the test is passed, the resulting vector is then normalised, leaving the state $\ket{k}$.

\com{The notation I have just used, full of $\ket{\cdot}$ and $\bra{\cdot}$, follows the standard quantum convention that will look familiar to physicists but may look odd to mathematicians or computer scientists. Love it or hate it, and I suggest the former, Dirac's 1939 bra-ket notation is so common that you have no real choice but to learn it if you want to study anything related to quantum theory.
}

A \emph{maximal test} is a measurement that extracts the maximum possible information from a system. If the system can be prepared in $d$ perfectly distinguishable states, then such a measurement has $d$ possible outcomes. We associate with the system a Hilbert space of dimension $d$, so that the $d$ distinguishable states are represented by $d$ orthonormal basis vectors, and the measurement picks out one of them. It also serves as a state preparation, for immediately after the measurement the system is in the basis state announced by the outcome. A maximal test is thus represented by a complete set of mutually orthogonal rank-one projectors,
\[
P_k =\proj{k},
\qquad
P_kP_l=\delta_{kl}P_k,
\qquad
\sum_{k=1}^{d}P_k=\id.
\]
The middle condition says that the projectors are mutually orthogonal, the last that they are complete; together they say that the vectors $\ket{k}$ form an orthonormal basis of the $d$-dimensional Hilbert space, $\braket{k|l}=\delta_{kl}$ and $\sum_k \proj{k}=\id$. We usually put it more briefly and say that we measure the system in the $\ket{k}$ basis. It is then convenient to expand the state in the measurement basis, $\ket{\psi}=\sum_k c_k\ket{k}$ with $c_k=\braket{k|\psi}$, for the probability of outcome $k$ is $|c_k|^2$, and the normalisation $\sum_k |c_k|^2=1$ ensures that the probabilities add up to one, as probabilities should.

\[
\begin{tikzpicture}[>=Latex, thick,
    box/.style={draw, rounded corners=2pt, minimum height=1cm, inner xsep=10pt}]
  \node[box] (P) at (0,0) {preparation};
  \node[box] (M) at (5.4,0) {measurement};
  \node[above=3pt of P] {$\ket{\psi}=\sum_k c_k\ket{k}$};
  \node[above=3pt of M] {$\sum_k \proj{k}$};
  \draw[->] (P) -- (M);
  \draw[->] (M.east) -- ++(2.0,1.3)
      node[right] {$\ket{1}$}
      node[pos=0.75, above, sloped, font=\small] {$|c_1|^2$};
  \draw[->] (M.east) -- ++(2.35,0.45)
      node[right] {$\ket{2}$}
      node[pos=0.75, above, sloped, font=\small] {$|c_2|^2$};
  \node at ($(M.east)+(1.8,-0.5)$) {$\vdots$};
  \draw[->] (M.east) -- ++(2.0,-1.3)
      node[right] {$\ket{d}$}
      node[pos=0.70, below, sloped, font=\small] {$|c_d|^2$};
\end{tikzpicture}
\]

This is what puzzled Einstein. A system can be prepared, again and again, in exactly the same state $\ket{\psi}$ and subjected to exactly the same measurement, yet the outcomes vary from one run to the next: any outcome with a non-zero amplitude $c_k$ may occur. Einstein concluded that $\ket{\psi}$ could not be a complete description of an individual system. There must be, he argued, additional variables, absent from the state vector, whose values determine the outcome. Two systems described by the same $\ket{\psi}$ need not then be physically identical, and the apparent randomness would merely reflect our ignorance of this hidden part of the description. Quantum theory, by contrast, treats the quantum state as a complete description---as complete as a description can be---and this has far-reaching consequences.

\com{A maximal test is based on a complete set of mutually orthogonal rank-one projectors. In fact, any complete set of mutually orthogonal projectors, not necessarily of rank one, defines a measurement: $P_kP_l=\delta_{kl}P_k$, $\sum_kP_k=\id$. The general term we use is \emph{projective measurement}. Projecting onto higher-dimensional subspaces gives fewer outcomes and, in some sense, less information about the system, but it is also less destructive to the initial quantum state---something that turns out to be very useful in quantum error correction.}

\section{Qubits}

In these lectures we shall mostly deal with the simplest quantum systems, for which we single out two perfectly distinguishable states and ignore everything else. We may, for example, focus on an electron's spin, which can point up or down along some prescribed direction, and ignore its position and momentum; or on a photon's polarisation, ignoring its energy; or we may pick two energy levels of an atom and confine the dynamics---and our control---to these two, ignoring all the others. Such ``two-dimensional'' physical systems are called \emph{qubits}.

\com{The term \emph{qubit} was coined by Ben Schumacher, whom you have already met in the front matter of these notes: he drew the cartoon and named the quantum bit. In the early days of quantum information science we were sometimes ``lost for words'', and it was one of those delightful discussions between Ben and another pioneer of the field---Bill Wootters---that gave us the qubit. The new word entered the \emph{Oxford English Dictionary} in 2002, with the dictionary's earliest citation dating back to 1994, in \emph{Nature}---remarkably fast, given that the OED usually waits about a decade before admitting a word. The etymology records it as a compound of \emph{quantum} and \emph{bit}, with a punning allusion to the biblical cubit---Schumacher's little joke, made official.}

We shall speak of $Z$, $X$ and $Y$ measurements, meaning measurements in the eigenbasis of the corresponding Pauli operator, introduced in the mathematical interlude of \emph{Mostly about curiosity}. More generally, when we say that we measure the Pauli observable
\[
A=\vec a\cdot\vec\sigma= a_x X+ a_y Y + a_z Z,
\]
where $\vec a=(a_x,a_y,a_z)$ is a real unit vector, we mean that we project onto the two eigenvectors of $A$. The two outcomes, labelled $\pm 1$, occur with probabilities
\[
\Pr (\pm 1) = \half \bigl(1\pm \bra{\psi}  A\ket{\psi}\bigr).
\]
Can you see why? If not, work it out: use the spectral decomposition of $A$, and start by showing that the bias is $\bra{\psi}  A\ket{\psi} = \Pr(+1)-\Pr(-1)$.

By convention we take the two eigenvectors of $Z$ as the standard basis. They are labelled $\ket{0}$ and $\ket{1}$ and correspond to the eigenvalues $+1$ and $-1$, respectively.

\ex{Consider a qubit prepared in the state
\[
\ket{\psi}=\cos\theta \ket{0}+  e^{i\phi} \sin\theta\ket{1}
\]
and subjected to a $Z$ measurement, i.e.\ a measurement in the standard basis. Here you can read off the two probabilities by taking the modulus squared of the components of $\ket{\psi}$, which gives $\cos^2\theta$ and $\sin^2\theta$, but you may as well follow the formula above and calculate the bias,
\[
\bra{\psi}  Z\ket{\psi} =\cos^2\theta -\sin^2\theta =\cos 2\theta,
\]
which gives
\[
\Pr (\pm 1) = \half (1\pm \cos 2\theta),
\]
that is, $\cos^2\theta$ for the plus sign and $\sin^2\theta$ for the minus sign. Had you performed an $X$ measurement instead, the bias would have been
\[
\bra{\psi} X \ket{\psi} =\cos\theta \sin\theta\, e^{i\phi}  + \mathrm{c.c.} = \sin 2\theta\cos\phi ,
\]
and the two outcomes corresponding to the eigenvalues $\pm 1$ would occur with probabilities
\[
\Pr (\pm 1) = \half (1\pm \sin 2\theta\cos\phi) .
\]
Note that the phase $\phi$, invisible to the $Z$ measurement, is plainly visible to the $X$ measurement. For completeness, let us add the $Y$ measurement. Its bias is
\[
\bra{\psi} Y \ket{\psi} = -i\cos\theta \sin\theta\, e^{i\phi} + \mathrm{c.c.} = \sin 2\theta\sin\phi,
\]
and the outcomes $\pm 1$ occur with probabilities
\[
\Pr (\pm 1) = \half (1\pm \sin 2\theta\sin\phi) .
\]
Taken together, the three biases form a unit vector,
\[
\bigl(\bra{\psi}X\ket{\psi},\,\bra{\psi}Y\ket{\psi},\,\bra{\psi}Z\ket{\psi}\bigr)
=\bigl(\sin 2\theta\cos\phi,\;\sin 2\theta\sin\phi,\;\cos 2\theta\bigr),
\]
pointing in the direction with polar angle $2\theta$ and azimuth $\phi$. This is the Bloch vector of $\ket{\psi}$, and the factor of $2$ is the same half-angle we met in \emph{Mostly about curiosity}: the state is written with $\theta$, the direction in space with $2\theta$.
}

\section{Composite systems}

In classical physics the step from a single object to a composite system is trivial. To describe the state of, say, $42$ point-like particles at a given moment it suffices to specify the position and the momentum of each of them separately. In the classical world the whole is the collection of the parts.

The quantum world is not so accommodating. Consider a pair of qubits and suppose each of them is described by a state vector, the first by $\ket{a}$ and the second by $\ket{b}$. One might think that the most general state of the two is then just such a pair of vectors, written $\ket{a}\otimes\ket{b}$. The tensor product sign $\otimes$ has a mathematical life of its own, to which we shall come in a moment; for now read it as nothing more than a symbol separating the two objects. States of this form are certainly possible, but there are other states that cannot be written this way. They are called \emph{entangled}.

To write down the most general state of two qubits we start, as always, with a basis. For a single qubit we have been using the standard basis $\{\ket{0},\ket{1}\}$; for two qubits we may take $\{\ket{0}\otimes\ket{0}, \ket{0}\otimes\ket{1}, \ket{1}\otimes\ket{0}, \ket{1}\otimes\ket{1} \}$. Within each ket the first symbol refers to the first qubit and the second to the second, and we have tacitly assumed that we can tell the two qubits apart, by their location or by some other means. The most general state of the two qubits is then a normalised linear combination of these four basis states,
\begin{equation}
\label{eq:gentwoqubitstate}
  \ket{\psi} = c_{00}\ket{0}\ket{0} + c_{01}\ket{0}\ket{1} + c_{10}\ket{1}\ket{0} + c_{11}\ket{1}\ket{1},
\end{equation}
where we have dropped the tensor product symbol, as is common practice when dealing with basis vectors. Physical interpretation aside, let us simply count parameters. Six, right? Four complex numbers make eight real parameters, of which one is removed by normalisation and one by the fact that states differing by a global phase are the same state. By the same argument a single qubit needs two real parameters, so a state of the form $\ket{a}\otimes\ket{b}$ needs four. Four is less than six, and so product states cannot exhaust the states of two qubits: entangled states not only exist but, as the counting shows, are the rule rather than the exception.

\ex{
Compare the two states of two qubits,
\[
  \frac{1}{\sqrt 2}\ket{0}\ket{0} + \frac{1}{\sqrt 2}\ket{0}\ket{1}
  \quad \mbox{and} \quad
  \frac{1}{\sqrt 2}\ket{0}\ket{0} + \frac{1}{\sqrt 2}\ket{1}\ket{1}.
\]
For pedagogical reasons we restore the tensor product sign. The first state is \emph{separable}, i.e.\ we can view it as a pair of state vectors, one for each qubit:
\[
  \frac{1}{\sqrt 2}\ket{0}\otimes\ket{0} + \frac{1}{\sqrt 2}\ket{0}\otimes\ket{1}
  = \underbrace{\vphantom{\frac{1}{\sqrt 2}}\ket{0}}_{\text{qubit 1}} \otimes
  \underbrace{\frac{1}{\sqrt 2}(\ket{0}+\ket{1})}_{\text{qubit 2}} =\ket{a}\otimes \ket{b},
\]
where $\ket{a}=\ket{0}$ and $\ket{b}=\frac{1}{\sqrt 2} (\ket{0}+\ket{1})$. The second state admits no such decomposition:
\[
  \frac{1}{\sqrt 2}\ket{0}\otimes\ket{0} + \frac{1}{\sqrt 2}\ket{1}\otimes\ket{1}
  \neq
  \ket{a}\otimes \ket{b}
\]
for any $\ket{a}$ and $\ket{b}$, and so we say that it is \emph{entangled}. 
}

\section*{Mathematical interlude: tensor products}

The formalism behind the quantum theory of composite systems rests on the \emph{tensor product}, which is how we build the Hilbert space of a composite system out of the Hilbert spaces of its parts. Let the states of a system $\mathcal{A}$ be described by vectors in an $n$-dimensional Hilbert space $\mathcal H_A$, and the states of a system $\mathcal{B}$ by vectors in an $m$-dimensional Hilbert space $\mathcal H_B$. The combined system is then described by vectors in the $nm$-dimensional tensor product space $\mathcal{H}_A\otimes\mathcal{H}_B$.

\begin{center}
  \begin{tikzpicture}[
      factor/.style={rounded corners=5pt, minimum width=2.25cm,
        minimum height=1.45cm, align=center, line width=0.8pt},
      space label/.style={font=\small, text=secondary!75!black}
    ]
    \node[factor, draw=primary!80!black, fill=primary!18] (A)
      at (-1.65,0) {\Large$\mathcal A$\\[-1pt]
        \normalfont\small states in $\mathcal H_A$};
    \node[font=\Large, text=secondary!65!black] at (0,0) {$\otimes$};
    \node[factor, draw=secondary, fill=secondary!12] (B)
      at (1.65,0) {\Large$\mathcal B$\\[-1pt]
        \normalfont\small states in $\mathcal H_B$};

    \begin{scope}[on background layer]
      \node[draw=secondary!55, fill=secondary!3, rounded corners=8pt,
        line width=0.8pt, fit=(A)(B), inner xsep=13pt, inner ysep=18pt] (AB) {};
    \end{scope}
    \node[space label, fill=white, inner xsep=5pt]
      at (AB.south) {composite space $\mathcal H_A\otimes\mathcal H_B$};
  \end{tikzpicture}
\end{center}
Given bases $\{\ket{a_1},\ldots,\ket{a_n}\}$ of $\mathcal H_A$ and $\{\ket{b_1},\ldots,\ket{b_m}\}$ of $\mathcal H_B$, we obtain a basis of the tensor product space by taking all the ordered pairs $\ket{a_i}\otimes\ket{b_j}$, for $i=1,\ldots,n$ and $j=1,\ldots,m$. The space $\mathcal{H}_A\otimes\mathcal{H}_B$ then consists of all linear combinations of these product basis vectors,
\begin{equation}
\label{eq:bipartite}
  \ket{\psi}
  = \sum_{ij} c_{ij}\ket{a_i}\otimes\ket{b_j}.
\end{equation}

The tensor product is distributive,
\begin{gather*}
  \ket{a} \otimes \left( \beta_1\ket{b_1} + \beta_2\ket{b_2} \right)
  = \beta_1\ket{a}\otimes\ket{b_1} + \beta_2\ket{a}\otimes\ket{b_2}
\\\left( \alpha_1\ket{a_1} + \alpha_2\ket{a_2} \right) \otimes \ket{b}
  = \alpha_1\ket{a_1}\otimes\ket{b} + \alpha_2\ket{a_2}\otimes\ket{b},
\end{gather*}
and scalars slide freely across it,
\[
  \lambda\,(\ket{a}\otimes\ket{b})
  = (\lambda\ket{a})\otimes\ket{b}
  = \ket{a}\otimes(\lambda\ket{b}),
\]
so that expressions such as $\lambda\ket{a}\otimes\ket{b}$ need no brackets.

The tensor product of two Hilbert spaces is again a Hilbert space: the inner products on $\mathcal{H}_A$ and $\mathcal{H}_B$ induce a natural inner product on $\mathcal{H}_A\otimes\mathcal{H}_B$, defined on product vectors by
\[
  \left( \bra{a'}\otimes\bra{b'} \right) \left( \ket{a}\otimes\ket{b} \right)
  = \braket{a'|a}\braket{b'|b},
\]
and extended by linearity to sums of product vectors. The construction is associative, $({\mathcal{H}}_A \otimes {\mathcal{H}}_B)\otimes {\mathcal{H}}_C = {\mathcal{H}}_A \otimes ({\mathcal{H}}_B\otimes {\mathcal{H}}_C)$, and so carries over to any number of subsystems. If the bases $\{\ket{a_i}\}$ and $\{\ket{b_j}\}$ are orthonormal, then so is the product basis $\{\ket{a_i}\otimes\ket{b_j}\}$.

Some joint states of $\mathcal{A}$ and $\mathcal{B}$ can be written as a single tensor product, $\ket{\psi}=\ket{a}\otimes\ket{b}$ (often written $\ket{a}\ket{b}$, or $\ket{a, b}$, or even $\ket{ab}$), meaning that subsystem $\mathcal{A}$ is in state $\ket{a}$ and subsystem $\mathcal{B}$ in state $\ket{b}$. Expanding $\ket{a}=\sum_i\alpha_i\ket{a_i}$ and $\ket{b}=\sum_j\beta_j\ket{b_j}$ gives $\ket{\psi}=\sum_{ij}\alpha_i\beta_j\ket{a_i}\otimes\ket{b_j}$, so for all such states the coefficients $c_{ij}$ in \eqref{eq:bipartite} have the rather special form $c_{ij}=\alpha_i\beta_j$; the coefficient matrix $C=[c_{ij}]$ has rank one. We call such states \emph{product states}, or \emph{separable} (for state vectors the two terms coincide; for the mixed states we shall meet later, separability is a slightly broader notion). All the others are called \emph{entangled}.

We shall also need the tensor product of two operators. If $A$ acts on $\mathcal{H}_A$ and $B$ on $\mathcal{H}_B$, then $A\otimes B$ acts on $\mathcal{H}_A\otimes\mathcal{H}_B$ and is defined by its action on product vectors,
\[
  (A\otimes B)(\ket{a}\otimes\ket{b}) = (A\ket{a})\otimes (B\ket{b}),
\]
its action on everything else being fixed by linearity:
\[
  (A\otimes B) \left( \sum_{ij} c_{ij}\ket{a_i}\otimes\ket{b_j} \right)
  = \sum_{ij}c_{ij}\, A\ket{a_i}\otimes B\ket{b_j}.
\]
Products of tensor products behave as they should,
\[
  (A\otimes B)(C\otimes D) = AC\otimes BD.
\]
In particular, $A\otimes B=(A\otimes\id)(\id\otimes B)$: Alice acting alone is described by $A\otimes\id$, Bob acting alone by $\id\otimes B$, and the two acting together---each on their own subsystem---by $A\otimes B$. Operators of this form are the only ones we shall need in the Bell scenario.

\section{The Schmidt decomposition}

An arbitrary vector in $\mathcal{H}_A\otimes \mathcal{H}_B$ can be expanded in any prescribed product basis as
\[
  \ket{\psi} = \sum_{ij} c_{ij}\ket{a_i}\ket{b_j}.
\]
If, however, we are free to choose the bases \emph{after} seeing the state, we can do much better. For any given $\ket{\psi}$ there exist orthonormal bases $\{\ket{u_k}\}$ in $\mathcal{H}_A$ and $\{\ket{v_k}\}$ in $\mathcal{H}_B$ such that

\begin{idea}
\[
  \ket{\psi}
  = \sum_{k} d_{k}\ket{u_k}\ket{v_k},
  \qquad d_k\ge 0, \qquad \sum_k d_k^2=1.
\]
\end{idea}
The double sum has collapsed into a single one. This exceedingly useful statement is the \emph{Schmidt decomposition} of $\ket{\psi}$, and the non-negative numbers $d_k$ are its \emph{Schmidt coefficients}. Every bipartite state admits such a form, but do remember that the bases are tailored to the state at hand: given two states $\ket{\psi}$ and $\ket{\phi}$, we generally cannot Schmidt-decompose both in the \emph{same} pair of bases. We often simplify the notation and write the Schmidt decomposition as 
\[
 \ket{\psi} = \sum_{k} d_{k}\ket{k}\ket{k}.
\]
The number of non-zero Schmidt coefficients is called the Schmidt rank or the Schmidt number. It is at most the smaller of $\dim\mathcal{H}_A$ and $\dim\mathcal{H}_B$. The states of Schmidt rank one are precisely the product states; all the others---Schmidt rank two or more---are the entangled ones.

\tol{ {\bf Singular Value Decomposition (SVD)}
The Schmidt decomposition is the singular value decomposition in disguise: \emph{any} $n\times m$ matrix $C$ can be written as
\[
  C = UDV,
\]
where $U$ and $V$ are, respectively, $n\times n$ and $m\times m$ unitary matrices and $D$ is an $n\times m$ diagonal matrix whose entries are real and non-negative, arranged in descending order $d_1\ge d_2\ge \ldots \ge d_{\min{(n,m)}}$ (the rest of the matrix is filled with zeros). The $d_k$ are the \emph{singular values} of $C$.
You can picture the SVD by thinking of $C$ as a linear map from an $m$-dimensional to an $n$-dimensional Euclidean space: it takes the unit ball to an ellipsoid, the singular values are the lengths of the semi-axes of that ellipsoid, and $U$ and $V$ record where those axes point and which vectors in the first space are mapped into them. So $C$ merely rotates the unit ball ($V$), stretches the axes by the factors $d_k$, and rotates the resulting ellipsoid ($U$). In the Dirac notation $C =\sum_k d_k \ket{u_k}\bra{v_k}$, which is not the same as the spectral decomposition $C=\sum_k \lambda_k \proj{u_k}$: the left and the right vectors need not coincide, and $C$ need not be normal, or even square. Applying all this to the coefficient matrix $C=[c_{ij}]$ of $\ket{\psi}$ and absorbing $U$ into Alice's basis and $V$ into Bob's is the whole proof of the Schmidt decomposition.
}

Let us take a look at two qubits; up to a choice of local bases, any pure state of two qubits can be written as

\begin{idea}
\[
\ket{\psi} = \cos\theta \ket{0}\ket{0} + \sin\theta \ket{1}\ket{1},
\qquad 0 \leq \theta \leq \tfrac{\pi}{4}.
\]
\end{idea}
Here we take the Schmidt bases to be the standard bases, i.e.\ the $Z$ eigenbases of the two qubits, and the restriction to $\theta\le\pi/4$ merely fixes the ordering $\cos\theta\ge\sin\theta$. A single parameter, $\theta$, now interpolates between the two extremes: at $\theta=0$ the state is a product state, at $\theta=\pi/4$, when the two Schmidt coefficients are equal, it is \emph{maximally entangled}. This is a remarkably economical state of affairs. Of the six real parameters we counted earlier, five are nothing but a choice of local bases, which Alice and Bob can undo on their own; only $\theta$ carries any information about the state that they cannot change by acting separately.

Now let Alice measure a Pauli observable $A$ on the first qubit and Bob a Pauli observable $B$ on the second. Each outcome is $\pm 1$, so the product of the two outcomes is $+1$ when they agree and $-1$ when they differ, and the expectation value of this product is the correlator we met in \emph{Mostly about curiosity}. That expectation value is exactly $\bra{\psi}A\otimes B\ket{\psi}$. In order to see this, just decompose $A$ and $B$ into their spectral projectors and watch the eigenvalues multiply. Thus,
\[
\bra{\psi}A\otimes B\ket{\psi} = \Pr (\text{same})-\Pr (\text{different}),
\]
or, equivalently,
\[
\Pr (AB=\pm 1) = \half \bigl(1\pm  \bra{\psi}A\otimes B\ket{\psi}\bigr).
\]
We now have everything we need: a state with one parameter, a pair of measurement directions for each party, and a correlator that ties them together. Two questions suggest themselves: is entanglement really necessary for a violation, and, if it is, how large a violation can it deliver? We take them in turn.

\section{Entanglement is necessary but not sufficient}
\label{sec:noviolation}

Recall the quantum version of the Bell experiment. Alice and Bob share a pair of qubits in a state $\ket{\psi}$; on input $x$ Alice measures the observable $A_x$, on input $y$ Bob measures $B_y$, all four observables have eigenvalues $\pm1$, and the relevant correlators are
\[
  E_{xy} = \bra{\psi}\, A_x\otimes B_y \,\ket{\psi},
  \qquad
  S = E_{00} + E_{01} + E_{10} - E_{11}.
\]
Suppose the shared state is a product state, $\ket{\psi}=\ket{a}\otimes\ket{b}$. Then every correlator factorises,
\[
  E_{xy}
  = \bra{a}A_x\ket{a}\,\bra{b}B_y\ket{b}
  = A_x B_y,
\]
where, in a mild but convenient abuse of notation, $A_x=\bra{a}A_x\ket{a}$ and $B_y=\bra{b}B_y\ket{b}$ are real numbers in the interval $[-1,1]$; they are the local biases of the two boxes. The CHSH quantity then obeys (remember, $A_x$ and $B_y$ in the expression below are numbers, not operators),
\[
  S = A_0(B_0+B_1) + A_1(B_0-B_1)
  \;\leq\; |B_0+B_1| + |B_0-B_1|
  \;=\; 2\max\bigl(|B_0|,|B_1|\bigr)
  \;\leq\; 2 .
\]
A product state, no matter how ingenious the choice of observables, behaves exactly like a local hidden-variable model. Shared classical randomness does not help either. If the source prepares the product state $\ket{a_\lambda}\otimes\ket{b_\lambda}$ with probability $p_\lambda$, then the observed CHSH quantity is the average $S=\sum_\lambda p_\lambda S_\lambda$. Since every $S_\lambda$ is bounded by $2$, so is their average. States of this kind---probabilistic mixtures of product states---are called \emph{separable}, and we have just shown that none of them, however cleverly measured, can violate the CHSH inequality. A violation is therefore a certificate of entanglement, and this certificate can be issued without ever opening the boxes: all we need are the input--output statistics.

We have just seen that entanglement is necessary for a CHSH violation. It is not sufficient. In order to see this, take the maximally entangled state $\tfrac{1}{\sqrt{2}}(\ket{00}+\ket{11})$ with
\[
A_0 = Z, \quad A_1 = X, \qquad B_0 = X, \quad B_1 = Z.
\]
The only surviving terms are $\av{Z\otimes Z}=\av{X\otimes X}=1$, so $S=2$: the classical bound is saturated but not beaten. The resulting correlations can be pre-programmed by instructing the boxes to evaluate the same randomly chosen Boolean function (see the Notes of \emph{Mostly about curiosity}), with Bob's inputs swapped. 

Thus a good entangled state can be squandered on bad measurements. Entanglement is a property of the state alone; it merely opens the \emph{possibility} of a violation, and Alice and Bob must still choose their measurements wisely. Worse still, some entangled states cannot be rescued by any choice of measurements. In 1989 \href{https://en.wikipedia.org/wiki/Reinhard_F._Werner}{Reinhard Werner} found mixed entangled states of two qubits---we shall meet them in \emph{About density operators and quantum channels}---whose statistics, for all projective measurements, can be reproduced by a local hidden-variable model, so they never violate the CHSH inequality, however cleverly measured. For pure states the news is much better, as we are about to see.

\section{How much violation can a given state deliver?}
\label{sec:max-pure}

OK, so we have a clear picture of what entanglement is and how it relates to CHSH violations. Given a pure state $\ket{\psi}$ of two qubits, how large a CHSH value can it deliver once Alice and Bob choose their observables as cleverly as they possibly can? Let us work this out.

Thanks to the Schmidt decomposition we may take
\[
\ket{\psi} = \cos\theta \ket{0}\ket{0} + \sin\theta \ket{1}\ket{1},
\qquad 0\le\theta\le\tfrac{\pi}{4},
\]
with no loss of generality. Everything we need to know about the state is then packed into the $3\times 3$ \emph{correlation matrix}
\[
T_{ij}=\bra{\psi} \sigma_i\otimes\sigma_j\ket{\psi},
\]
where, as usual, $\sigma_1\equiv X$, $\sigma_2\equiv Y$ and $\sigma_3\equiv Z$. This is one of the rare occasions on which the $\sigma_i$ notation earns its keep. A short calculation, which you should not deny yourself, shows that $T$ is diagonal,
\begin{equation}
\label{eq:Tpure}
T = \operatorname{diag}\bigl(\sin 2\theta,\; -\sin 2\theta,\; 1\bigr).
\end{equation}
Now express the two observables through their Pauli vectors, $A=\vec a\cdot\vec\sigma$ and $B=\vec b\cdot\vec\sigma$. The correlator becomes a bilinear form,
\begin{equation}
\label{eq:corTpure}
\bra{\psi} A\otimes B\ket{\psi}
= \sum_{i,j=1}^3 a_i\, T_{ij}\, b_j
= \vec a\cdot T\vec b.
\end{equation}

\begin{mybox}
Before we put this machinery to work, let us derive Eq.~\eqref{eq:psame}. Take the maximally entangled state, $\theta=\pi/4$, for which $T=\operatorname{diag}(1,-1,1)$, and let Alice and Bob measure in the $x$--$z$ plane, along the unit vectors $\vec a=(\sin\alpha, 0, \cos\alpha)$ and $\vec b=(\sin\beta, 0, \cos\beta)$, that is, at angles $\alpha$ and $\beta$ from the $z$-axis, exactly as in \emph{Mostly about curiosity}. Then
\[
\bra{\psi}A\otimes B\ket{\psi} \;=\; \vec a\cdot T\vec b \;=\; \sin\alpha\sin\beta + \cos\alpha\cos\beta \;=\; \cos(\alpha-\beta),
\]
and since the correlator is $P(a=b)-P(a\neq b)$, we recover
\[
P(a=b) = \tfrac{1}{2}\bigl(1+\cos(\alpha-\beta)\bigr) = \cos^2\!\biggl(\frac{\alpha-\beta}{2}\biggr).
\]
Promise kept. If you would rather see the same result emerge directly from the formalism, the Notes at the end of this lecture will walk you through it.
\end{mybox}

Now take the CHSH quantity $S$ of Eq.~\eqref{eq:scorr}, with the correlators evaluated on our state, $E_{xy}=\bra{\psi}A_x\otimes B_y\ket{\psi}$, for observables $A_0,A_1,B_0,B_1$ with Pauli vectors $\vec a_0,\vec a_1,\vec b_0,\vec b_1$. Using \eqref{eq:corTpure},
\begin{align}
\label{eq:maxpure}
S &\; =  E_{00} + E_{01} + E_{10} - E_{11}\notag\\
& \; = \bra{\psi}\, A_0\otimes B_0\, \ket{\psi}  +\bra{\psi}\, A_0\otimes B_1\, \ket{\psi}  +\bra{\psi}\, A_1\otimes B_0\, \ket{\psi}  - \bra{\psi}\, A_1\otimes B_1\, \ket{\psi}  \notag\\
& \;=\; \bra{\psi}\, A_0\otimes (B_0+B_1) + A_1\otimes (B_0-B_1)\,\ket{\psi}\notag\\
& \;=\; \vec a_0\cdot T (\vec b_0+\vec b_1) + \vec a_1\cdot T (\vec b_0-\vec b_1).
\end{align}
The state contributes the matrix $T$, the measurements contribute the four unit vectors, and the whole question becomes one of Euclidean geometry in three dimensions.

\subsection{Optimisation}

At this point we are facing an optimisation problem. We want to maximise 
\[
S=\; \vec a_0\cdot T (\vec b_0+\vec b_1) + \vec a_1\cdot T (\vec b_0-\vec b_1)
\]
over the choice of the four unit vectors $\vec a_0, \vec a_1, \vec b_0$ and $\vec b_1$. The correlation matrix $T$ is fixed: it is determined by the state. We shall proceed by using one simple observation over and over again: for vectors of given lengths, the scalar product is largest when the two vectors point in the same direction.

\paragraph{Step 1.} How should Alice choose $\vec a_0$ and $\vec a_1$? Her vectors appear only through scalar products, and for any unit vector $\vec e$ and any vector $\vec v$ we have $\vec e\cdot\vec v\le|\vec v|$, with equality when $\vec e$ points along $\vec v$. So, for whatever Bob does, the best Alice can do is to align $\vec a_0$ with $T(\vec b_0+\vec b_1)$ and $\vec a_1$ with $T(\vec b_0-\vec b_1)$, which leaves
\begin{equation}
\label{eq:aftera}
S \;\le\; |T(\vec b_0+\vec b_1)| + |T(\vec b_0-\vec b_1)|.
\end{equation}

\paragraph{Step 2.} Bob's two vectors are of unit length, hence their sum and their difference are orthogonal---the diagonals of a rhombus always are---and we may write
\[
\vec b_0+\vec b_1 \;=\; 2\cos\beta\,\hat u, \qquad \vec b_0-\vec b_1 \;=\; 2\sin\beta\,\hat v,
\]
where $\hat u$ and $\hat v$ are orthogonal unit vectors and $2\beta\in[0,\pi]$ is the angle between $\vec b_0$ and $\vec b_1$, so that $\cos\beta$ and $\sin\beta$ are both non-negative.
\[
\begin{tikzpicture}[xslant=1,xscale=2.5,yscale=1.7]
    \draw [dashed] (0,0) rectangle   (1,1);
    \draw [<-] (0,1) to (1,0) node[below,xshift=40]{$\vec b_0-\vec b_1= 2\sin\beta\,\hat v$};
  \draw [->] (0,0) to  (1,1) node[above,xshift=40]{$\vec b_0+\vec b_1= 2\cos\beta\,\hat u$};
  \draw [->] (0,0) to ["$\vec b_1$",pos=0.7](1,0);
  \draw [->] (0,0) to ["$\vec b_0$",pos=0.6](0,1);
  \node at (0.3,0.1){$\beta$};
\end{tikzpicture}
\]
With this parametrisation the bound \eqref{eq:aftera} reads
\[
S \;\le\; 2\cos\beta\,|T \hat u| + 2\sin\beta\,|T \hat v|,
\]
and two optimisations remain: over the angle $\beta$, and over the orthonormal pair $\hat u,\hat v$. 

\paragraph{Step 3.} Again, for any unit vector $\vec e$ and any vector $\vec v$ we have $\vec e\cdot\vec v\le|\vec v|$, with equality when $\vec e$ points along $\vec v$. The expression above can be viewed as the scalar product of the unit vector with components $(\cos\beta, \sin\beta)$ and the vector $(2 |T \hat u|, 2 |T \hat v|)$, hence
\[
S \;\le\; 2\sqrt{|T\hat u|^2+|T\hat v|^2}\,.
\]

\paragraph{Step 4.} Finally, which orthonormal pair $\hat u, \hat v$ should we choose to maximise the expression above? Let us complement the pair with a third unit vector $\hat w$, so that the three, $\hat u, \hat v$ and  $\hat w$, form an orthonormal basis of $\mathbb{R}^3$, and let $M=T^{\mathsf T}T$, which for our diagonal $T$ is simply $T^2$. Since $|T\hat e\,|^2=\hat e\cdot M\hat e$ for any vector $\hat e$, summing over the basis gives the trace,
\[
\Tr M= |T\hat u|^2+|T\hat v|^2 + |T\hat w|^2,
\]
which is equal to the sum of the three non-negative eigenvalues of $M$. Thus we can write
\[
|T\hat u|^2+|T\hat v|^2 = \Tr M - \hat w\cdot M\hat w \leq \Tr M- \lambda_{\min}(M),
\]
where $\lambda_{\min}(M)$ is the smallest eigenvalue of $M$ and we have used the fact that, for any unit vector $\hat w$, the quadratic form of a real symmetric matrix is bracketed by its extreme eigenvalues, $\lambda_{\min}\leq \hat w\cdot M\hat w \leq \lambda_{\max}$. Thus the sum $|T\hat u|^2+|T\hat v|^2$ never exceeds the sum of the two largest eigenvalues of $M$, and it reaches this value when $\hat w$ is the eigenvector belonging to the smallest one, that is, when $\hat u$ and $\hat v$ span the plane of the eigenvectors belonging to the two largest eigenvalues. Note that nowhere in Steps~1--4 did we use the fact that $T$ is diagonal; we shall make use of this generality in a moment.

\paragraph{Step 5.} Now we turn to our particular case. We have
\[
M=T^2=\operatorname{diag}\bigl(\sin^2 2\theta,\;\sin^2 2\theta,\;1\bigr),
\]
so the sum of the two largest eigenvalues is $1+\sin^2 2\theta$. The largest eigenvalue, $1$, comes with the eigenvector $\hat z$; the eigenvalue $\sin^2 2\theta$ is doubly degenerate, so any unit vector in the $x$--$y$ plane will do as its partner, and we follow tradition in choosing $\hat x$. 

\paragraph{Step 6.} Putting all the pieces together,
\begin{equation}
\label{eq:puremax}
S \;\le\; 2\sqrt{|T\hat u|^2+|T\hat v|^2}\;\le\; 2\sqrt{|T\hat z|^2+|T\hat x|^2} = 2\sqrt{1+\sin^2 2\theta}.
\end{equation}

The bound is tight, and chasing the equality conditions back through the derivation hands us the optimal settings. The pair is $\hat u=\hat z$, $\hat v=\hat x$; equality in the $\beta$-step requires the unit vector $(\cos\beta,\sin\beta)$ to point along $\bigl(|T\hat z|,|T\hat x|\bigr)$, that is, $\tan\beta=|T\hat x|/|T\hat z|=\sin 2\theta$. Bob's Pauli vectors are then $\vec b_{0,1}=\cos\beta\,\hat z\pm\sin\beta\,\hat x$, and Alice's must be aligned with $T(\vec b_0+\vec b_1)\propto\hat z$ and $T(\vec b_0-\vec b_1)\propto\hat x$, that is, $\vec a_0=\hat z$ and $\vec a_1=\hat x$. We shall return to this bound when we discuss self-testing in \emph{On the importance of being extreme}, and again when we come to randomness certification, so let us record it neatly here.

\begin{idea}
\textbf{Bipartite quantum state:}
\begin{equation}
\label{eq:pstate}
\ket{\psi} = \cos\theta \ket{00} + \sin\theta \ket{11}.
\end{equation}

\textbf{Maximal CHSH violation:}
\begin{equation}
\label{eq:pSmax}
S = 2\sqrt{1+\sin^2 2\theta}.
\end{equation}

\[
\begin{tikzpicture}[scale=0.72]
  \begin{axis}[
    width=11cm,
    height=6.6cm,
    trig format plots=rad,
    xlabel={$\theta$},
    ylabel={$S_{\max}$},
    domain=0:pi/4,
    samples=200,
    xmin=-0.03, xmax=0.84,
    ymin=1.9, ymax=2.98,
    grid=both,
    grid style={line width=0.1pt, draw=gray!20},
    major grid style={line width=0.2pt, draw=gray!40},
    thick,
    tick label style={font=\footnotesize},
    label style={font=\normalsize},
    xtick={0, 0.19634954, 0.39269908, 0.58904862, 0.78539816},
    xticklabels={$0$, $\frac{\pi}{16}$, $\frac{\pi}{8}$, $\frac{3\pi}{16}$, $\frac{\pi}{4}$},
    ytick={2, 2.2, 2.4, 2.6, 2.82842712},
    yticklabels={$2$, $2.2$, $2.4$, $2.6$, $2\sqrt{2}$},
    axis line style={-latex},
  ]
    \addplot[dashed, gray!60, line width=1pt] coordinates {(-0.03,2) (0.84,2)};
    \addplot[dashed, gray!60, line width=1pt] coordinates {(-0.03,2.82842712) (0.84,2.82842712)};
    \addplot[no marks, secondary, line width=1.5pt, smooth]
      {2*sqrt(1+(sin(2*x))^2)};
    \addplot[only marks, mark=*, mark size=2pt, secondary!70!black]
      coordinates {(0,2) (0.78539816,2.82842712)};
    \node[secondary!70!black, font=\footnotesize, anchor=west] at (axis cs:0.40,2.30)
      {$2\sqrt{1+\sin^2 2\theta}$};
    \node[gray!60!black, font=\footnotesize, anchor=west] at (axis cs:0.03,2.90)
      {Tsirelson bound};
  \end{axis}
\end{tikzpicture}
\]

\textbf{Measurement settings:}

\[
\begin{tikzpicture}[scale=1.5]
    \draw [->,secondary,rotate=90] (0,0) -- (1.5,0) node [above] {$A_0$};
    \draw [->,secondary,rotate=0] (0,0) -- (1.5,0) node [right] {$A_1$};
\draw [->,primary,rotate=60] (0,0) -- (1.5,0) node [right] {$B_0$};
\draw [->,primary,rotate=120] (0,0) -- (1.5,0) node [left] {$B_1$};
\path (0.5,0.87) coordinate (A) -- (0,0) coordinate (B)
         -- (0,1) coordinate (C)  pic ["$\beta$", draw,red,thick,angle eccentricity=1.2,angle radius=1.2cm] {angle};
 \path (0,1) coordinate (A) -- (0,0) coordinate (B)
         -- (-0.5,0.87) coordinate (C)  pic ["$\beta$", draw,red,thick,angle eccentricity=1.2,angle radius=1.2cm] {angle};
  \end{tikzpicture}
\]

\begin{equation}
\label{eq:pobs}
\begin{aligned}
    A_0 &= Z, & B_0 &= \cos\beta\, Z + \sin\beta\, X, \\
    A_1 &= X, & B_1 &= \cos\beta\, Z - \sin\beta\, X,
\end{aligned}
\end{equation}
where
\begin{equation}
\label{eq:pbeta}
\cos\beta = \frac{1}{\sqrt{1+\sin^2 2\theta}}\quad\text{or}\quad \tan\beta=\sin 2\theta.
\end{equation}
\end{idea}

Before we move on, a few comments are in order. Notice that the maximal value $2\sqrt{1+\sin^2 2\theta}$ exceeds $2$ unless $\sin 2\theta=0$, that is, unless the state is a product state: every pure entangled state of two qubits violates the CHSH inequality for suitably chosen measurements. The largest value, $2\sqrt{2}$, known as the Tsirelson bound, is reached only at $\theta=\pi/4$: nothing short of maximal entanglement will do. 

\[
\begin{tikzpicture}[scale=0.4]
  \draw (0,0) circle (2.5);
  \draw[->, secondary] (0,0) -- (90:2.5) node[above] {$A_0$};
  \draw[->, secondary] (0,0) --  (0:2.5) node[right] {$A_1$};
  \begin{scope}[shift={(20,0)}]
    \draw (0,0) circle (2.5);
    \draw[->, primary] (0,0) -- (135:2.5) node[above left]  {$B_1$};
    \draw[->, primary] (0,0) -- (45:2.5) node[above right] {$B_0$};
  \end{scope}
  \draw[dotted, <->] (4.5,0) -- node[scale=1.3, fill=white] {$\tfrac{\ket{00}+\ket{11}}{\sqrt{2}}$} (15.5,0);
\end{tikzpicture}
\]

For the maximally entangled state, $\theta=\pi/4$, we have $\tan\beta=1$, and we recover the canonical strategy of \emph{Mostly about curiosity}, with $A_0=Z$, $A_1=X$, $B_0=\tfrac{1}{\sqrt{2}}(Z+X)$, and $B_1=\tfrac{1}{\sqrt{2}}(Z-X)$. Equivalently, the measurement angles are $\alpha_0=0$, $\alpha_1=\tfrac{\pi}{2}$, $\beta_0=\tfrac{\pi}{4}$, and $\beta_1=-\tfrac{\pi}{4}$, yielding the maximal violation $S=2\sqrt{2}$.

Last but certainly not least---and this will be very relevant to us later on---the bound can be read both ways. Read forwards, it tells us the most a given state can deliver: a state with parameter $\theta$ cannot push the CHSH quantity beyond $2\sqrt{1+\sin^2 2\theta}$. Read backwards, it turns an observed value of $S$ into a statement about the state. Suppose Alice and Bob estimate $S$ by collecting statistics over many runs, assuming that the boxes behave identically and independently in each run (the \emph{i.i.d.}\ assumption, of which much more later). An observed violation does not pin the state down: the qubits may be maximally entangled but interrogated with suboptimal observables, or partially entangled and interrogated perfectly. What it does exclude is too little entanglement, for the bound forces $\sin^2 2\theta \ge S^2/4-1$, which can also be written as 

\begin{idea}
\begin{equation}
\label{eq:pthetaS}
\cos^2\theta \;\leq\;\frac{1}{2}+\frac{1}{4}\sqrt{8-S^2}.
\end{equation}
\end{idea}

For a given observed $S$, then, the angle $\theta$ may lie anywhere between the critical value $\theta_c$, at which the inequality above becomes an equality, and $\pi/4$:

\[
\begin{tikzpicture}[scale=0.72]
  \begin{axis}[
    width=11cm,
    height=6.6cm,
    trig format plots=rad,
    xlabel={$S$},
    ylabel={$\theta$},
    domain=2:2.82842712,
    samples=200,
    xmin=1.97, xmax=2.9,
    ymin=-0.03, ymax=0.86,
    grid=both,
    grid style={line width=0.1pt, draw=gray!20},
    major grid style={line width=0.2pt, draw=gray!40},
    thick,
    tick label style={font=\footnotesize},
    label style={font=\normalsize},
    xtick={2, 2.2, 2.4, 2.6, 2.82842712},
    xticklabels={$2$, $2.2$, $2.4$, $2.6$, $2\sqrt{2}$},
    ytick={0, 0.19634954, 0.39269908, 0.58904862, 0.78539816},
    yticklabels={$0$, $\frac{\pi}{16}$, $\frac{\pi}{8}$, $\frac{3\pi}{16}$, $\frac{\pi}{4}$},
    axis line style={-latex},
  ]
    \addplot[fill=secondary!12, draw=none]
      {acos(sqrt(0.5+0.25*sqrt(8-x^2)))} -- (axis cs:2,0.78539816) -- cycle;
    \addplot[dashed, gray!60, line width=1pt] coordinates {(1.97,0.78539816) (2.9,0.78539816)};
    \addplot[no marks, secondary, line width=1.5pt, smooth]
      {acos(sqrt(0.5+0.25*sqrt(8-x^2)))};
    \addplot[primary, line width=1.2pt] coordinates {(2.5,0.42400) (2.5,0.78539816)};
    \addplot[only marks, mark=*, mark size=2pt, primary!80!black]
      coordinates {(2.5,0.42400) (2.5,0.78539816)};
    \node[secondary!70!black, font=\footnotesize, anchor=west] at (axis cs:2.03,0.68)
      {allowed values of $\theta$};
    \node[secondary!70!black, font=\footnotesize, anchor=north west] at (axis cs:2.56,0.42)
      {$\theta_c(S)$};
  \end{axis}
\end{tikzpicture}
\]

At $S=2$ the constraint is empty---any $\theta$ will do---but as $S$ grows the allowed window, marked for one particular value of $S$ in the plot above, shrinks, and at $S=2\sqrt{2}$ it closes down to the single point $\theta=\pi/4$: the Tsirelson bound certifies the maximally entangled state itself. A Bell test, in other words, does not merely detect entanglement; pushed to its limit, it begins to identify the state. This is the first hint of \emph{self-testing}, to which we shall return.

\com{Our discussion here is restricted to qubits. We shall see later, however, that this is less of a restriction than it seems: any quantum statistics of two boxes with binary inputs and outputs can be reproduced by two qubits and suitably chosen measurements, possibly mixed with shared classical randomness.}

\section*{Summary}
\begin{idea}
In the quantum world the whole is more than the collection of its parts: most
states of a composite system are entangled, i.e.\ they cannot be written as
products of states of the subsystems. Entanglement is the resource
behind the violation of the CHSH inequality. Separable states, however
cleverly measured, can never push $S$ beyond $2$, while every pure entangled
state of two qubits, written in its Schmidt form $\cos\theta\ket{0}\ket{0}+\sin\theta\ket{1}\ket{1}$,
can be measured so as to reach
\[
S_{\max} = 2\sqrt{1+\sin^2 2\theta}.
\]
A violated Bell inequality is a certificate of entanglement, one that can be issued without ever looking inside the devices.
\end{idea}

Before the Notes, let us pack a few tools that will be used time and again in later lectures.

\tol[Cauchy--Schwarz inequality]{
Let us start with a common little optimisation problem: given constants $x$ and $y$, what is the maximum of
\[
x\cos\varphi + y\sin\varphi\,?
\]
Interpret the expression above as the scalar product of $(x,y)$ with the unit vector $(\cos\varphi,\sin\varphi)$.

\[
\begin{tikzpicture}[scale=1.3, >=Latex]
  \draw[->] (0,0) -- (2.5,0);
  \draw[->] (0,0) -- (0,2.6);
  \draw[->, rotate=50] (0,0) -- (3,0);
  \draw[->, rotate=30] (0,0) -- (1.5,0);
  \path (1,0) coordinate (A) -- (0,0) coordinate (B) -- (30:1) coordinate (C)
    pic ["$\varphi$", draw, ->, red, thick, angle eccentricity=1.2,
         angle radius=1.2cm] {angle};
  \draw[dashed] (0,2.30) node[left]{$y$} -- (1.93,2.30) -- (1.93,0) node[below]{$x$};
  \draw[dashed] (0,0.75) node[left]{$\sin\varphi$} -- (1.3,0.75) -- (1.3,0) node[below]{$\cos\varphi$};
\end{tikzpicture}
\]
The maximum occurs when the two vectors are parallel, so it equals the length of the vector $(x,y)$,
\[
\sqrt{x^2 + y^2},
\]
and is attained at the angle $\varphi$ with $\tan\varphi=y/x$. This simple observation is a variant of what is probably the most useful inequality ever written down: the \href{https://en.wikipedia.org/wiki/Cauchy-Schwarz_inequality}{Cauchy--Schwarz} inequality. In its most familiar form it says that the scalar product of two vectors never exceeds the product of their lengths. The reason is simple: the scalar product equals the product of the two lengths times the cosine of the angle between them, and the cosine is never greater than one. Take two vectors $\vec a$ and $\vec b$ in $\mathbb{R}^n$, and let $\theta$ be the angle between them. Then
\[
a_1 b_1+\cdots + a_n b_n =\vec a\cdot\vec b = |\vec a||\vec b|\cos\theta \leq |\vec a||\vec b|=\sqrt{a_1^2+a_2^2+\cdots+a_n^2}\; \sqrt{b_1^2+b_2^2+\cdots+b_n^2}.
\]

The real power, though, comes from the fact that an inner product can be defined on many different vector spaces in many different ways, and the inequality holds for every one of them. For example, take the Hilbert--Schmidt inner product of two matrices $A$ and $B$,
\[
\langle A, B\rangle = \Tr(A^\dagger B).
\]
The Cauchy--Schwarz inequality then gives
\[
|\Tr(A^\dagger B)|^2 \leq \Tr(A^\dagger A)\, \Tr(B^\dagger B).
\]

Whole books have been written about the Cauchy--Schwarz inequality; if you would like one, I warmly recommend \emph{\href{https://www.cambridge.org/9780521837750}{The Cauchy--Schwarz Master Class}} by J.~Michael Steele. It reads like a series of coaching sessions in the art of discovering and proving inequalities, and is ideally suited to self-study.
}

\tol[von Neumann trace inequality]{
Here is another useful result, and my personal favourite: the von Neumann trace inequality. It bounds the trace of a product of two matrices in terms of their singular values. Let $A$ and $B$ be $d\times d$ matrices, with singular values arranged in non-increasing order,
\[
\sigma_1(A) \geq \sigma_2(A)\geq\cdots\geq\sigma_d(A),
\qquad
\sigma_1(B) \geq \sigma_2(B)\geq\cdots\geq\sigma_d(B).
\]
Then
\[
\left|\Tr(A^\dagger B)\right|
\leq
\sum_{i=1}^{d}\sigma_i(A)\,\sigma_i(B).
\]
Roughly speaking, the trace overlap between two matrices is largest when their singular-vector directions are aligned. We shall not prove it here; look it up or, better still, work it out yourself.
}

\tol[Ky Fan maximum principle]{
The Ky Fan maximum principle is an important special case of the von Neumann trace inequality. Let $H$ be Hermitian, with eigenvalues $\lambda_1(H)\geq\lambda_2(H)\geq\cdots\geq\lambda_d(H)$, and let $P$ be a rank-$k$ orthogonal projector. The singular values of $P$ are $k$ ones followed by zeros, so the von Neumann trace inequality gives $\Tr(PH)\leq\sum_{i=1}^{k}\sigma_i(H)$; if $H$ is in addition positive semidefinite, then $\sigma_i(H)=\lambda_i(H)$, and hence
\[
\max_{\substack{P=P^\dagger=P^2\\ \operatorname{rank}(P)=k}}
\Tr(PH)
=
\sum_{i=1}^{k}\lambda_i(H),
\]
the maximum being attained when $P$ projects onto the span of the eigenvectors corresponding to the $k$ largest eigenvalues of $H$. (For a general Hermitian $H$, apply this to $H+c\,\id$ with $c$ large enough; both sides shift by $kc$.) In words: the $k$-dimensional subspace that captures the largest possible weight of $H$ is spanned by its top $k$ eigenvectors.

\medskip
We have, in fact, already used this principle without naming it. In Step~4 of our optimisation, if $P$ projects onto the plane spanned by $\hat u$ and $\hat v$, then $|T\hat u|^2+|T\hat v|^2=\Tr(PM)$, and the Ky Fan principle with $k=2$ bounds it by $\lambda_1(M)+\lambda_2(M)$. Since Steps~1--4 never used the diagonal form of $T$, the argument carries over, word for word, to the most general state of two qubits, described by a density operator $\rho$ (of which much more in \emph{About density operators and quantum channels}). The correlators are still of the form $\vec a\cdot T\vec b$, now with the correlation matrix
\[
T_{ij}=\Tr\bigl(\rho \, \sigma_i\otimes\sigma_j\bigr),
\]
and the maximal CHSH value is
\[
\max_{\text{CHSH settings}}  S  = 2 \sqrt{\lambda_1 (M) + \lambda_2(M)},
\]
where $\lambda_1 (M)$ and $\lambda_2(M)$ are the two largest eigenvalues of the matrix $M = T^{\mathsf T}T$. It follows that a state violates the CHSH inequality if and only if $\lambda_1(M)+\lambda_2(M)>1$. You will find the full discussion and derivation in the \href{https://doi.org/10.1016/0375-9601(95)00214-N}{original paper} by the brilliant Horodecki family from Gda\'nsk---Ryszard, Pawe\l{} and Micha\l{} Horodecki authored this important work in 1995.
}

\section*{Notes}
\Q Let us derive Eq.~\eqref{eq:psame} once more---this time from scratch, in the bra-ket formalism. Consider a source that repeatedly prepares two qubits in the maximally entangled state
\[
\ket{\Phi} = \frac{1}{\sqrt{2}}\bigl(\ket{0}\ket{0} + \ket{1}\ket{1}\bigr) \;\in\; \mathbb{C}^2 \otimes \mathbb{C}^2.
\]
One qubit is sent to Alice and the other to Bob. Let $A$ and $B$ be observables measured by Alice and Bob, respectively,
\begin{equation}
\label{eq:obs}
A = \cos\alpha\, Z + \sin\alpha\, X,
\qquad
B = \cos\beta\, Z + \sin\beta\, X,
\end{equation}
where $X$ and $Z$ are \href{https://en.wikipedia.org/wiki/Pauli_matrices}{Pauli matrices}. Show that
\begin{align*}
\bra{\Phi} Z \otimes Z \ket{\Phi} &= 1,
&\qquad \bra{\Phi} X \otimes X \ket{\Phi} &= 1,\\
\bra{\Phi} Z \otimes X \ket{\Phi} &= 0,
&\qquad \bra{\Phi} X \otimes Z \ket{\Phi} &= 0,
\end{align*}
and hence deduce that
\[
\bra{\Phi} A \otimes B \ket{\Phi} = \cos(\alpha - \beta).
\]

The quantity $\bra{\Phi} A \otimes B \ket{\Phi}$ captures the correlation between Alice's and Bob's outcomes:
\[
\bra{\Phi} A \otimes B \ket{\Phi} = P(a = b) - P(a \neq b).
\]
Use this to show that
\[
P(a = b) = \cos^2\!\biggl(\frac{\alpha - \beta}{2}\biggr),
\qquad
P(a \neq b) = \sin^2\!\biggl(\frac{\alpha - \beta}{2}\biggr).
\]

\Q {\bf The Bell basis.}  Among the entangled states of two qubits, four deserve special mention, for they will keep reappearing throughout these lectures: the \emph{Bell states}
\[
  \ket{\Phi^\pm} = \frac{1}{\sqrt2}\big(\ket{00}\pm\ket{11}\big),
  \qquad
  \ket{\Psi^\pm} = \frac{1}{\sqrt2}\big(\ket{01}\pm\ket{10}\big).
\]
They are pairwise orthogonal and form an orthonormal basis, called the \emph{Bell basis}, in the Hilbert space of two qubits. The state $\ket{\Phi^+}$ is our old friend: it is the maximally entangled state $\ket{\Phi}$ that took the CHSH quantity all the way up to $S=2\sqrt2$. The Bell states $\ket{\Phi^+}$ and $\ket{\Psi^+}$ are already written in their Schmidt form, whereas $\ket{\Phi^-}$ and $\ket{\Psi^-}$ require only a minor touch-up: the signs must be absorbed into the basis vectors.
For example, for $\ket{\Psi^-}$ we have $d_1 = d_2 = \frac{1}{\sqrt 2}$, and the Schmidt bases are $\ket{u_1} =\ket{0}$, $\ket{u_2}=\ket{1}$ and $\ket{v_1} = \ket{1}$, $\ket{v_2}=-\ket{0}$.

\Q The Schmidt coefficients themselves are always unique: any decomposition of the
state into a sum of product terms with orthonormal vectors on both sides yields
the same set of coefficients. The Schmidt vectors are a different matter. When
the non-zero coefficients are all distinct, the two bases are determined up to
phases, and even these are not free: a phase chosen on one side must be
compensated by the opposite phase on the other. When some coefficients coincide,
the ambiguity is larger. Vectors sharing the same coefficient span a subspace
within which no particular basis is singled out, and any rotation performed
inside it on one side can be undone by the conjugate rotation on the other. What
the state fixes, then, is not the individual vectors but the pairing between
them: choose a basis on Alice's side and Bob's partners follow, with no further
freedom.

\Q Is there just one quantum realisation of the Bell experiment that gives the maximum values of $\omega$ and $S$, or are there many such realisations? There are many---infinitely many, in fact---but they are closely related. In order to see this, consider the following scenario. Alice and Bob each pick two anticommuting observables, $\{A_0, A_1\} = 0$, $\{B_0, B_1\} = 0$, and use the maximally entangled state
\[
\frac{1}{\sqrt{2}}(\ket{a}\ket{b} + \ket{\bar{a}}\ket{\bar{b}}),
\]
where $\ket{a}, \ket{\bar{a}}$ are the $\pm1$ eigenstates of $A_0$, and $\ket{b}, \ket{\bar{b}}$ are the $\pm1$ eigenstates of $\frac{1}{\sqrt{2}}(B_0 + B_1)$ (check that the latter is indeed a $\pm1$-valued observable), to violate the CHSH inequality. The phases of these eigenstates matter, so let us fix them: take all four Pauli vectors in the $x$--$z$ plane, as in the figure, and for a direction at angle $\gamma$ from the $z$-axis use the real eigenstates $\cos\frac{\gamma}{2}\ket{0}+\sin\frac{\gamma}{2}\ket{1}$ and $-\sin\frac{\gamma}{2}\ket{0}+\cos\frac{\gamma}{2}\ket{1}$.

\[
\begin{tikzpicture}[scale=0.4]
  \draw (0,0) circle (2.5);
  \draw[->, secondary] (0,0) -- (45:2.5) node[above right] {$A_0$};
  \draw[->, secondary] (0,0) --  (-45:2.5) node[below right] {$A_1$};
  \begin{scope}[shift={(20,0)}]
    \draw (0,0) circle (2.5);
    \draw[->, primary] (0,0) -- (110:2.5) node[above]  {$B_1$};
    \draw[->, primary] (0,0) -- (20:2.5) node[right] {$B_0$};
  \end{scope}
  \draw[dotted, <->] (4.5,0) -- node[scale=1.3, fill=white] {$\tfrac{\ket{ab}+\ket{\bar a\bar b}}{\sqrt{2}}$} (15.5,0);
\end{tikzpicture}
\]

What is the value of $S$ they obtain? And what would they obtain had they swapped the labels $B_0$ and $B_1$? (Do check---the answer is a useful warning about orientations.)

\Q The statistics observed by Alice and Bob are invariant under local unitaries: if a quantum realisation of the Bell experiment uses a bipartite state $\ket{\psi}$ together with observables $A_x$ and $B_y$, then exactly the same statistics arise from the state $(U_A\otimes U_B)\ket{\psi}$ together with the conjugated observables
\[
A_x \mapsto U_A A_x U_A^\dagger, \qquad B_y \mapsto U_B B_y U_B^\dagger,
\]
for any local unitaries $U_A$ and $U_B$. From the data alone, Alice and Bob have no way of telling the two realisations apart. Later on, we shall discuss self-testing and make statements such as
``there is only one physical realisation that achieves the CHSH value $S=2\sqrt{2}$''. By this we mean uniqueness up to local unitaries---or, more precisely, up to local isometries.

An isometry is a slightly more general transformation than a unitary one. It allows us to enlarge the Hilbert space: we take the system of interest, append an additional system in some fixed quantum state, and then apply a unitary operation to the combined system. An isometry $V$ preserves inner products, $V^\dagger V=\id$, and therefore preserves all observable probabilities and expectation values. The same line of argument as before then shows that the overall statistics of the experiment are unchanged.

\Q \textbf{Spooky action at a distance.}
Suppose Alice and Bob, separated by a great distance, share two qubits in the maximally entangled state
\[
\ket{\Phi}
=
\frac{1}{\sqrt2}\bigl(\ket{00}+\ket{11}\bigr),
\]
and both choose to measure their qubits in the standard basis. Each obtains $0$ or $1$ with equal probability, yet their outcomes always agree. If Alice measures and obtains $0$, the joint state after her measurement is $\ket{00}$. She can therefore predict with certainty that Bob will also obtain $0$ if he measures in the same basis. Her local measurement appears to determine, \emph{instantaneously}, Bob's outcome even if Bob is light-years away. This is what Einstein famously called ``spooky action at a distance'', a loose rendering of the German phrase \emph{spukhafte Fernwirkung} from his 1947 letter to Max Born.

Can Alice exploit this effect to send Bob a message? No. To communicate, she would have to produce some detectable change in Bob's local statistics. But Alice cannot choose the result of her measurement: quantum theory hands her $0$ or $1$, each with probability $\half$. Although Alice and Bob acquire a perfectly correlated bit, its value carries no message of Alice's choosing. Nothing in Bob's local data reveals that anything has happened at Alice's end. The correlation becomes visible only when Alice and Bob compare their records through an ordinary, slower-than-light channel.

There is a subtler difficulty with the language of instantaneous influence, for it is not clear who is ``influencing'' whom. ``Whoever measures first determines the outcome of whoever measures second,'' I hear you say. You might think so, but it does not work that way in a relativistic setting. The special theory of relativity declares that the measurements of spatially separated Alice and Bob have no absolute temporal order: what is ``first'' in one frame may be ``second'' in another. Thus nobody is influencing anybody in an absolute sense. Quantum theory respects this relativistic constraint with the help of randomised outcomes of measurements. 

\Q {\bf Boris Tsirelson and his bound.} We have seen that the success rate $\omega$ can climb to $\cos^2(\pi/8)\approx0.85$, and the CHSH quantity $S$ to $2\sqrt{2}$, but only within our two-qubit analysis. Could larger systems, or cleverer measurements, push them any further? As it turns out, they cannot: these are the largest values permitted by quantum theory, whatever the dimension. The corresponding upper bound is called the \emph{Tsirelson bound}, after Boris Tsirelson; we shall prove it in full generality in \emph{On the importance of being extreme}.

\com{\href{https://en.wikipedia.org/wiki/Boris_Tsirelson}{Boris Tsirelson}, a mathematician who emigrated from the Soviet Union and spent most of his career at Tel Aviv University, was never a household name. In 1980 he proved what is now called the \emph{Tsirelson bound}, which caps Alice and Bob's success probability in the CHSH game at $\cos^2(\pi/8)$. The paper went largely unnoticed, and resurfaced only decades later, once quantum information had turned correlations into objects of study in their own right. For a warm personal portrait of Tsirelson, see Gil Kalai's remembrance, \href{https://gilkalai.wordpress.com/2020/04/03/trees-not-cubes-memories-of-boris-tsirelson/}{\emph{Trees, not Cubes: Memories of Boris Tsirelson}}.}

\Q {\bf Tsirelson's problem.} So far we have taken it for granted that Alice's and Bob's observables live on
a tensor product, $A_x\otimes\id$ and $\id\otimes B_y$ on
$\mathcal H_A\otimes\mathcal H_B$.  Do we actually need the tensor product?  All
that the argument used was that Alice's operators commute with Bob's, and
commutation is the weaker demand: one may simply take a single Hilbert space
$\mathcal H$ and require $[A_x,B_y]=0$, with no decomposition into halves in
sight.  Every tensor-product model is of this kind, and in finite dimensions
the converse holds too---commuting algebras of matrices always split as a
tensor product, up to a direct sum---so for anything Alice and Bob can build
in a laboratory the two descriptions agree, and in particular the bound
$S\leq2\sqrt2$ is safe in both (Tsirelson's original proof never needed the
tensor product).  Whether the two agree in infinite dimensions was
\href{https://arxiv.org/abs/0812.4305}{Tsirelson's problem}, and the answer,
which took nearly three decades to arrive, is no. There are, then, correlations that are quantum in the commuting sense and unattainable in the tensor-product sense; a Bell test alone cannot tell you which of the two worlds you are in. Here we work with finite-dimensional Hilbert spaces, so the two descriptions agree. It is worth bearing in mind, however, that bounds proved for commuting operators hold \emph{a fortiori} for tensor products. You are encouraged to explore the current literature on Tsirelson's problem and the connections to operator algebras and quantum information theory, for example \href{https://arxiv.org/abs/0812.4305}{Scholz and Werner (2008)}, \href{https://arxiv.org/abs/1606.03140}{Slofstra (2016)}, and the \href{https://arxiv.org/abs/2001.04383}{$\mathrm{MIP}^*=\mathrm{RE}$} result of Ji, Natarajan, Vidick, Wright and Yuen (2020). 
\newpage


\part[{
  \vspace{2.2em}
  \begin{center}
    \includegraphics[width=0.6\textwidth]{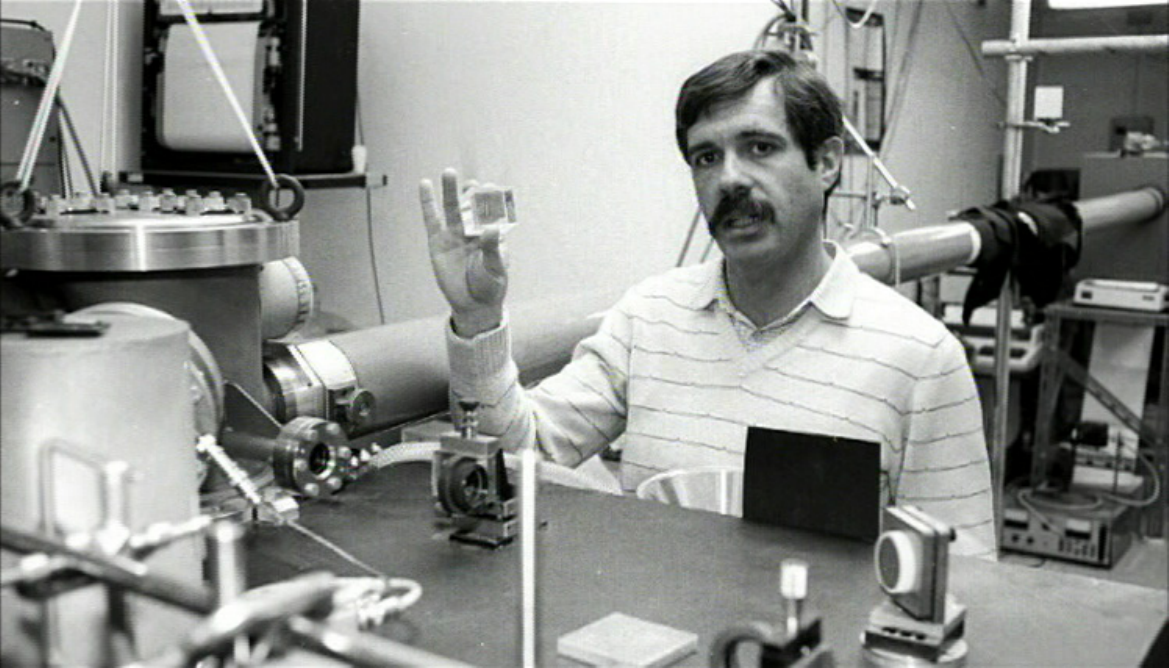}
  \end{center}
  \begin{center}
    \begin{minipage}{0.85\textwidth}
      \itshape\small
\noindent {\it \href{https://en.wikipedia.org/wiki/Alain_Aspect}{Alain Aspect} in the 1980s in his laboratory with the polarisation splitter custom-made for him by Philips Eindhoven (provided free of charge, as he had no funds to pay for it). \emph{Photo credit: Photothèque Institut d’Optique.}}
\medskip      
    \end{minipage}%
  \end{center}%
}]{Experimentalists have spoken}

\label{sec:experimentalists}

The abstract description of the Bell experiment in terms of two separated boxes, inputs $x,y$ and
outputs $a,b$ is deliberately minimal.  It hides the engineering, but keeps
the essential structure: two distant observers choose measurement settings
independently and record the corresponding outcomes.  In an actual
experiment these boxes must, of course, be realised by physical devices.

The early experiments had no means of storing entangled particles, so the
``boxes'' were realised simply as measurement stations receiving particles
from an external source.  In a typical set-up, a source of
polarisation-entangled photons sent one photon from each pair to each of two
distant stations.  At each station the input, $x$ or $y$, selected one of two
polarisation measurements, performed upon the photon's arrival, and the
outcome, $a$ or $b$, was recorded as the output (see the diagram on John
Bell's blackboard at the start of \emph{Mostly about curiosity}).  Repeating the procedure many times yields estimates of
the success rate $\omega$ or, equivalently, of the CHSH quantity $S$.

The development of Bell tests over the past five decades has been less straightforward than hindsight might suggest.  Some early experiments even appeared consistent with local hidden-variable (LHV) theories, the discrepancies later traced to experimental imperfections---chiefly limited detector efficiencies.  The first Bell test, performed in 1972 by \href{https://en.wikipedia.org/wiki/Stuart_Freedman}{Freedman} and \href{https://en.wikipedia.org/wiki/John_Clauser}{Clauser}, used polarisation-entangled photon pairs from an atomic calcium cascade, with analysers set at various angles.  Their results violated a Bell-type inequality in agreement with quantum mechanics, providing the first experimental evidence against local hidden variables.  The experiment, however, relied on fixed measurement settings and inefficient detectors, leaving two important loopholes open: locality and detection.

\section{Loopholes and how to close them}
\label{sec:loopholes}

\subsection{Locality loophole}
\label{sec:locality-loophole}
Choosing a measurement setting and registering an outcome both take a finite amount of time.  If, during this interval, information about a setting or outcome on one side could reach the other side, then a local hidden-variable model supplemented by subluminal communication could reproduce the observed correlations.  An apparent Bell violation would then no longer rule out locality---it would merely reflect hidden signalling between the devices.

\begin{center}
\begin{tikzpicture}[>=Stealth, scale=0.82, font=\small]
  \draw[->, gray!70] (-5.4,0) -- (5.4,0) node[right, black] {space};
  \draw[->, gray!70] (0,-0.1) -- (0,5.9) node[above, black] {time};

  \draw[dashed, gray!65] (-4,0) -- (-4,6.6);
  \draw[dashed, gray!65] ( 4,0) -- ( 4,6.6);
  \node[below=4pt] at (-4,0) {Alice};
  \node[below=4pt] at ( 4,0) {Bob};

  \draw[->, thick, cyan!55!blue] (-4,1.3) -- (4,6);
  \draw[->, thick, cyan!55!blue] ( 4,1.3) -- (-4,6);

  \draw[thick, ->, red!70!black] (0,0) -- (-4,2.6);
  \draw[thick, ->, red!70!black] (0,0) -- ( 4,2.6);
  \node[above left,  inner sep=2pt] at (-1.4,0.4) {photon};
  \node[above right, inner sep=2pt] at ( 1.4,0.4) {photon};

  \fill (0,0) circle (2pt);
  \node[below, inner sep=2pt] at (0,-0.1) {$S$};

  \fill (-4,1.3) circle (2pt);
  \fill (-4,2.6) circle (2pt);
  \fill (-4,3.9) circle (2pt);
  \node[anchor=east, align=right, inner sep=5pt] at (-4,1.3) {choice of input $x$};
  \node[anchor=east, align=right, inner sep=5pt] at (-4,2.6) {measurement $A_x$};
  \node[anchor=east, align=right, inner sep=5pt] at (-4,3.9) {result $a$};

  \draw[very thick] (-4,1.3) -- (-4,3.9);
  \draw[very thick] ( 4,1.3) -- ( 4,3.9);

  \fill (4,1.3) circle (2pt);
  \fill (4,2.6) circle (2pt);
  \fill (4,3.9) circle (2pt);
  \node[anchor=west, align=left, inner sep=5pt] at (4,1.3) {choice of input $y$};
  \node[anchor=west, align=left, inner sep=5pt] at (4,2.6) {measurement $B_y$};
  \node[anchor=west, align=left, inner sep=5pt] at (4,3.9) {result $b$};

  \node[align=left, text width=15cm] at (0,-3)
 {\small{The \emph{locality loophole} is the possibility that signals passing between Alice's and Bob's apparatuses influence their measurement outcomes.  The space--time diagram above depicts an entangled-photon experiment in which the loophole is closed.  The diagonal lines are light-like trajectories: the red arrows are the worldlines of the two entangled photons emitted by the source $S$, and the blue lines are the forward light cones of the two basis-choice events (inputs $x$ and $y$).  By construction, any information about Alice's choice of $x$ can reach Bob only after his measurement is complete, and symmetrically for Bob's choice of $y$ and Alice's measurement---the relevant events on the two sides are thereby space-like separated.}};
\end{tikzpicture}
\end{center}

To close this \emph{locality loophole}, one enforces \emph{space-like separation}: the basis choice on each side and the registration of the corresponding outcome must each be completed within a time window so short that not even a light-speed signal could reach the other laboratory.  Two ingredients are required: a sufficiently large spatial separation between the parties, and fast, genuinely random basis choices generated independently at each site.

In the early 1980s, \href{https://en.wikipedia.org/wiki/Alain_Aspect}{Alain Aspect}'s group in Orsay made a decisive advance.  In their landmark 1982 experiment, Aspect, Dalibard, and Roger varied the measurement settings \emph{while the photons were already in flight}, using acousto-optic modulators as fast optical switches that rapidly redirected each photon between two polarisation analysers.  The two stations were about $13\,\mathrm{m}$ apart---a light-travel time of $\sim\!43\,\mathrm{ns}$, against an analyser switching period of order $10\,\mathrm{ns}$---so the inputs $x$ and $y$ were chosen only \emph{after} the entangled pair had been emitted, and any subluminal influence attempting to coordinate the two sides would have arrived too late.  The relevant events were effectively space-like separated, and the apparatus violated a Bell inequality by five standard deviations.

Aspect's experiment was the first serious incorporation of relativistic causality into a Bell test, and it delivered strong evidence against local hidden-variable models that rely on subluminal communication.  It did not, however, close the locality loophole completely: the switching was periodic rather than genuinely random, leaving open the logical possibility that a sufficiently contrived hidden-variable model could exploit this predictability.  A definitive closure came decades later, in 2015, with the Delft experiment of \href{https://www.nature.com/articles/nature15759}{Hensen \emph{et al.}}, which used entangled electron spins in nitrogen-vacancy centres separated by $1.3\,\mathrm{km}$.  In modern Bell tests the measurement settings are generated randomly and independently in real time, the parties are separated by hundreds of metres or more, and a careful space--time analysis certifies strict causal independence of the measurement events.

\begin{idea}
In practice---especially in device-independent cryptographic protocols---one often adopts a weaker but still operationally meaningful assumption: the laboratories are well isolated, with no unwanted information leakage between them.  Under this assumption, even without strict space-like separation, the devices may be treated as effectively non-communicating.  Relativistic separation is then replaced by an engineering requirement of shielding and isolation.
\end{idea}

\subsection{Detection loophole and efficiency threshold}
\label{sec:detection-loophole}

Detectors are imperfect: they sometimes miss a photon, and they sometimes register a spurious ``dark count''.  When the detection efficiency is low, these imperfections open the \emph{detection loophole}, through which a purely classical LHV device can manufacture an apparent Bell violation.  The trick is post-selection.  A pre-programmed device can be instructed to deliver an outcome only in those rounds where its deterministic responses happen to satisfy the CHSH condition, and to feign a detector failure in all the others.  As long as the experimenters discard the failed rounds, the surviving statistics can be made to look arbitrarily quantum.

\com{This loophole matters in our setting because we have cryptographic applications of the CHSH game in mind.  Nature itself may not be malicious, but adversaries can be.  In what follows we therefore adopt the pessimistic view that the devices---the ``boxes''---are designed and pre-programmed by an adversary, and only then handed to Alice and Bob.  The adversary's goal is twofold: to know in advance the outcomes $a$ and $b$ that Alice and Bob will record, and at the same time to have them observe a CHSH success rate $\omega$ high enough to keep them convinced that their devices are genuinely quantum.}

\ex{
\label{ex:postselection}
Suppose Alice's and Bob's boxes occasionally fail to produce an output.  The parties agree to discard every round in which either box fails, and to estimate the CHSH winning frequency~$\omega$ from those rounds in which both boxes respond.  By exploiting this post-selection alone, an adversary can drive $\omega$ on the accepted rounds to any value she pleases, up to $\omega = 1$, even though, as we have seen, no classical strategy can win the CHSH game with probability greater than~$\tfrac{3}{4}$ when all rounds are included. The recipe is simple.  In each round the adversary picks a single input pair $(x,y)$ to target, together with deterministic outputs $(a,b)$ satisfying the CHSH condition $a \oplus b = x\cdot y$.  The boxes are pre-programmed to deliver those outputs whenever Alice and Bob happen to choose that very pair, and to simulate a detector failure on any other inputs.  For instance:
\begin{itemize}
\item Round 42 (target $(x,y) = (0,1)$):
  \textbf{Box~A}: \textbf{if} $x=0$ \textbf{then} output $a=0$, \textbf{otherwise} simulate failure;\quad
  \textbf{Box~B}: \textbf{if} $y=1$ \textbf{then} output $b=0$, \textbf{otherwise} simulate failure.
\item Round 43 (target $(x,y) = (1,1)$):
  \textbf{Box~A}: \textbf{if} $x=1$ \textbf{then} output $a=0$, \textbf{otherwise} simulate failure;\quad
  \textbf{Box~B}: \textbf{if} $y=1$ \textbf{then} output $b=1$, \textbf{otherwise} simulate failure.
\end{itemize}
With $x$ and $y$ drawn uniformly and independently, the targeted pair occurs with probability~$\tfrac{1}{4}$, so three quarters of all rounds are quietly discarded.  Every surviving round, however, satisfies the CHSH condition by construction, and the adversary's reported winning frequency is therefore $\omega = 1$.
}

The cure is to admit \emph{every} round into the analysis.  Whenever a detector fails to click, one assigns it a fixed, predetermined outcome---say $0$, the particular choice being immaterial---and treats the round on the same footing as any other.  This denies the adversary the option of hiding unfavourable rounds, but it comes at a price: each missing click dilutes the observed CHSH value.  How much dilution can a genuine quantum violation tolerate?

Assume both sides have the same detection efficiency $\eta$ and that, on the rounds where both photons are detected, the parties perform optimal CHSH measurements on a maximally entangled state---measurements that would yield $S = 2\sqrt{2}$ in the absence of losses (equivalently, a winning frequency $\omega = \cos^{2}(\pi/8)$).  We work with $S$ in what follows.  Each round then falls into one of three classes:
\begin{itemize}
  \item \textbf{Both detectors click} [probability $\eta^{2}$]: the genuine quantum correlations contribute $2\sqrt{2}\,\eta^{2}$ to the observed $S$.
  \item \textbf{Neither detector clicks} [probability $(1-\eta)^{2}$]: both parties report the same fixed outcome, contributing at most $2(1-\eta)^{2}$ to $S$.
  \item \textbf{Exactly one detector clicks} [probability $2\eta(1-\eta)$]: one outcome is the fixed value, the other is the genuine measurement result, which is $\pm 1$ with equal probability; the contribution to each correlator averages to zero.
\end{itemize}
Adding the three contributions,
\begin{equation}
  S(\eta) \;=\; 2\sqrt{2}\,\eta^{2} \;+\; 2(1-\eta)^{2}.
  \label{eq:S_eta}
\end{equation}
A loophole-free violation requires $S(\eta) > 2$, which rearranges to
\begin{equation}
  \eta \;>\; \frac{2}{1+\sqrt{2}} \;=\; 2(\sqrt{2}-1) \;\approx\; 82.8\%.
  \label{eq:eta_threshold}
\end{equation}
Below this threshold an LHV strategy can always reproduce the apparent correlations, and the Bell test is inconclusive.  High-efficiency detectors are therefore not merely desirable but mandatory.

\subsection{Event-ready detection or heralded entanglement}
\label{sec:heralded-entanglement}

An alternative approach to closing the detection loophole is to ensure that, in each round, Alice and Bob know whether they share an entangled pair \emph{before} performing their measurements.  Such a scheme is now commonly called \emph{heralded} entanglement, although the underlying idea is older: Bell himself proposed it in the early 1980s under the name ``event-ready'' detectors.  The essential ingredient is an auxiliary signal, the herald, that fires in a given round to certify that an entangled pair has been successfully prepared---and that the boxes are ready to receive their inputs $x$ and $y$.  Alice and Bob then restrict their analysis to the rounds in which the herald has fired, removing any ambiguity about whether a pair was available for measurement in the first place.

\begin{center}
\begin{tikzpicture}[>=Stealth, font=\small,
  photon/.style={red!75!black, thick, ->, decorate,
    decoration={snake, amplitude=0.6mm, segment length=2.2mm, post length=1.2mm}},
  atom/.style={thick, draw=cyan!60!blue, fill=cyan!8},
  level/.style={thick, black!75},
  detector/.style={thick, draw=black!70, top color=gray!10, bottom color=gray!40},
  lab/.style={dashed, gray!60}
]

  \foreach \x/\name/\who/\dot in {-3.75/M_A/Alice/0.35, 3.75/M_B/Bob/0.35}{
    \draw[atom] (\x,0) ellipse (6mm and 9mm);
    \draw[level] (\x-0.35,-0.35) -- (\x+0.35,-0.35);
    \draw[level] (\x-0.35, 0.35) -- (\x+0.35, 0.35);
    \fill[red!75!black] (\x,\dot) circle (1.7pt);
    \node[anchor=south] at (\x, 1.05) {$\name$};
    \node[font=\bfseries, anchor=north] at (\x,-1.05) {\who};
  }
  \node[font=\scriptsize, left]  at (-4.3, 0.35) {$\ket{0}$};
  \node[font=\scriptsize, left]  at (-4.3,-0.35) {$\ket{1}$};
  \node[font=\scriptsize, right] at ( 4.3, 0.35) {$\ket{0}$};
  \node[font=\scriptsize, right] at ( 4.3,-0.35) {$\ket{1}$};

  \draw[lab] (-5,-1.6) rectangle (-2.5,1.6);
  \draw[lab] ( 2.5,-1.6) rectangle ( 5  ,1.6);

  \draw[lab] (-1.8, 1.95) rectangle ( 1.8, 5.2);
  \node[font=\bfseries] at (0, 4.8) {Heralding Station};

  \draw[ultra thick, black!85] (0, 2.15) -- (0, 2.85);
  \node[font=\bfseries, anchor=south] at (0, 2.88) {BS};

  \draw[photon] (-2.5, 0) -- (-0.1, 2.4)
    node[midway, sloped, below=1pt, font=\scriptsize] {photon};
  \draw[photon] ( 2.5, 0) -- ( 0.1, 2.4)
    node[midway, sloped, below=1pt, font=\scriptsize] {photon};
  \draw[photon] (-0.1, 2.6) -- (-0.9, 3.4);
  \draw[photon] ( 0.1, 2.6) -- ( 0.9, 3.4);

  \foreach \x/\rot/\anchor/\name in {-1.0/45/south east/D_1, 1.0/-45/south west/D_2}{
    \begin{scope}[shift={(\x, 3.5)}, rotate=\rot]
      \draw[detector] (-0.32,0) -- (0.32,0) arc (0:180:3.2mm) -- cycle;
    \end{scope}
    \node[font=\bfseries, anchor=\anchor] at (\x, 3.7) {$\name$};
  }
\end{tikzpicture}
\end{center}

A simple realisation is sketched above.  Each box contains a memory qubit---say a two-level atom---labelled $M_A$ on Alice's side and $M_B$ on Bob's, both initially excited to the state $\ket{0}$.  Either atom may decay to its ground state $\ket{1}$, emitting a photon that travels to the central beam-splitter \textbf{BS} and is either transmitted or reflected to one of the two detectors $D_1$, $D_2$.

Suppose detector $D_1$ fires.  Two indistinguishable histories could have produced this click: $M_A$ decayed and its photon was reflected at the BS, or $M_B$ decayed and its photon was transmitted.  If the two photons are otherwise identical---same frequency, same polarisation, and so on---then all the click reveals is that one atom is now in $\ket{0}$ and the other in $\ket{1}$, with no way to tell which is which.  The two atoms are therefore left in the entangled state
\[
  \tfrac{1}{\sqrt{2}}\bigl(\ket{0}\ket{1} + e^{i\phi}\ket{1}\ket{0}\bigr),
\]
with a relative phase $\phi$ fixed by the geometry of the apparatus. The same conclusion holds for a click in $D_2$, up to a (possibly different) phase. A click in either detector therefore heralds the presence of an entangled pair. We have, of course, tacitly assumed that within the designated time window at most one photon is emitted and detected. This is just one of many heralding schemes in use today.

The decisive feature is that the herald fixes which rounds count for the Bell test \emph{before} any measurement outcome is known: the post-selection is conditional on a physical preparation event, not on the outcomes themselves.  The detection loophole, which thrived on outcome-dependent post-selection, is therefore closed at the source.  A missing herald merely tells the experimenters that no pair was prepared in that round, costing experimental efficiency but not statistical legitimacy.  In particular, the adversarial recipe of the post-selection example in Section~\ref{sec:detection-loophole}---which relied on hiding precisely those rounds in which the prescribed outputs would have failed CHSH---is no longer available: the boxes must commit to producing outputs on every heralded round, whether or not those outputs satisfy the CHSH condition.

\section{But wait, could it be a statistical fluke?}
\label{sec:fluke}
There is one more thing to check. In practice, no experiment runs forever. We have access to a finite number of rounds, say~$n$, from which we estimate quantities such as~$\omega$ or~$S$ using empirical averages. Simply observing $S > 2$ or $\omega > \tfrac{3}{4}$ is not enough to claim a Nobel Prize; one must also rule out the possibility of a statistical fluke. What is the probability that, assuming the world is governed by an LHV model, sheer bad luck could produce a violation at least as large as the one we observe? This can be either computed numerically or bounded using one of the concentration inequalities for the binomial distribution. In what follows we will repeatedly need to bound tail probabilities, and our tool of choice will be \href{https://en.wikipedia.org/wiki/Hoeffding\%27s_inequality}{Hoeffding's inequality}. If you are to remember only one concentration inequality, choose this one: it is simple, widely applicable, and, more often than not, entirely sufficient. 

\tol[Hoeffding's inequality]{
Let $X_1, \ldots, X_n$ be independent random
variables, each taking values in the interval $[0,1]$, with common mean $\mu$.
Then for every $\delta > 0$,
\begin{equation}
\label{id:hoeff}
\Pr\!\left[
  \left| \frac{1}{n}\sum_{i=1}^n X_i - \mu \right| \geq \delta
\right]
\;\leq\; 2 \exp \bigl(-2n\delta^2\bigr).
\end{equation}
}

It is convenient because it is entirely \textit{distribution-free}: it requires no knowledge of the distributional form, only that each variable is bounded in $[0,1]$. The variables need not be identically distributed, but they must be independent. The cost we pay is a looser exponent; Hoeffding's bound is more conservative than what one obtains from the exact binomial tail.

\begin{mybox}
\[
\begin{tikzpicture}[scale=0.8, declare function={
    gauss(\x) = 4.5*exp(-((\x-7.5)^2)/(2*0.6^2));
}]

\draw[->, thick] (-0.3,0) -- (11,0) node[right] {$\bar{X}_n$};
\draw[->, thick] (0,-0.3) -- (0,5.3) node[above] {density};

\foreach \x/\label in {0/0, 2.5/{\tfrac{1}{4}}, 5/{\tfrac{1}{2}}, 7.5/{\tfrac{3}{4}}, 10/1} {
    \draw (\x,0.1) -- (\x,-0.1) node[below] {$\label$};
}

\begin{scope}
    \clip (8.5,0) rectangle (11,5.5);
    \fill[secondary!50, draw=secondary, thick] 
        plot[domain=5.0:10.0, samples=100] (\x, {gauss(\x)}) 
        -- (10.0,0) -- (5.0,0) -- cycle;
\end{scope}

\draw[thick, primary!80!black, smooth, samples=150, domain=5.0:10.0] 
    plot (\x, {gauss(\x)});

\draw[thick, primary!80!black, dashed] (7.5,0) -- (7.5,4.5);
\node[above] at (7.5,4.5) {mean $=\tfrac{3}{4}$};

\draw[dashed, gray] (8.5,0) -- (8.5,2.2);
\node[below] at (8.5,-0.3) {$\tfrac{3}{4}+\delta$};

\node[secondary!80!black, align=center] at (10.3,2.3) 
    {tail\\$\leq e^{-2n\delta^2}$};
\draw[->, secondary!80!black, thick] (10.0,1.8) to[bend left=20] (9.0,0.6);

\end{tikzpicture}
\]

\small{Gaussian envelope of $\bar{X}_n$ concentrated around its mean $3/4$ (the natural large-$n$ limit shape of the binomial). The shaded right tail illustrates the Hoeffding bound $\Pr[\bar{X}_n \geq 3/4 + \delta] \leq e^{-2n\delta^2}$, which holds for any bounded sum regardless of the underlying distribution.}
\label{fig:hoeffding-gaussian}

\end{mybox}

\com{
For dependent variables one must appeal to extensions such as \href{https://en.wikipedia.org/wiki/Azuma\%27s_inequality}{Azuma's inequality} (martingale differences). This is beyond the scope of these notes, but one can go well beyond the i.i.d.\ assumption using \emph{martingale}-based concentration inequalities. A martingale is a sequence of random variables $M_1, M_2, \ldots$ satisfying
$\mathbb{E}[M_k \mid M_1, \ldots, M_{k-1}] = M_{k-1}$: each new term is, on average,
exactly where the previous term was. In the CHSH setting, one constructs a martingale
from the running score of the game so that a genuine quantum advantage causes the score
to drift systematically above the classical threshold of~$\tfrac{3}{4}$, while a purely
classical device---however adaptive---cannot sustain such a drift over many rounds.
}

In our case the random variable is the round-by-round score in the CHSH game: each trial produces a~$1$ if the winning condition $a \oplus b = x \cdot y$ is satisfied and a~$0$ otherwise. The classical bound on the mean is $\omega_{\mathrm{c}} = \tfrac{3}{4}$. Suppose we observe an empirical winning frequency $\hat{\omega}$ over $n$ rounds. Hoeffding's inequality gives
\[
  \Pr\!\left[\hat{\omega} \;\geq\; \tfrac{3}{4} + \delta\right]
  \;\leq\; e^{-2n\delta^{2}},
\]
where $\delta = \hat{\omega} - \tfrac{3}{4}$ is the observed excess above the classical threshold. \href{https://en.wikipedia.org/wiki/Alain_Aspect}{Alain Aspect}, \href{https://en.wikipedia.org/wiki/Philippe_Grangier}{Philippe Grangier} and Gérard Roger, in their \href{https://doi.org/10.1103/PhysRevLett.49.91}{1982 experiment}, reported $S\approx 2.70$, corresponding to $\hat{\omega} \approx 0.84$, with roughly $n \approx 10^{4}$ detected coincidence pairs, giving $\delta = 0.84 - 0.75 = 0.09$ and
\[
  \Pr\!\left[\hat{\omega} \geq 0.84\right]
  \;\leq\; e^{-2 \times 10^{4} \times (0.09)^{2}}
  \;=\; e^{-162}
  \;\approx\; 10^{-70}.
\]
The probability of obtaining a result at least as extreme as the one observed, assuming the LHV hypothesis is true, is known as the $p$-value. It measures how likely the observed outcome would be as a statistical fluke under the LHV hypothesis. As we can see, this probability is vanishingly small---many orders of magnitude below any conceivable significance threshold, and smaller than the reciprocal of the number of atoms in the Earth. Modern loophole-free CHSH experiments achieve extraordinarily small $p$-values (down to $\sim 10^{-100}$) while remaining fully robust against non-i.i.d.\ effects, enabling device-independent cryptography and randomness certification. The observed violations of the CHSH inequality are therefore far beyond any conceivable statistical fluke. 

\section{The final verdict}
\label{sec:final-verdict}

In the decades that followed, increasingly refined experiments pushed
local hidden-variable theories into an ever-narrower corner. The decisive
moment came in 2015 when, within the space of a few months, three groups---in Delft, Vienna, and
Boulder---reported Bell tests that simultaneously addressed both the locality
loophole and the detection loophole.

The first of these experiments, by Hensen \emph{et al.}, used a photonic link to entangle the electron spins of two nitrogen-vacancy centres in diamond, separated by $1.3$ kilometres. They observed a violation of the CHSH inequality, $S = 2.42 \pm 0.20$, allowing the local-realist hypothesis to be rejected with a $p$-value of $0.039$. In other words, in any local-realist world satisfying the stated experimental assumptions, the probability of obtaining a result at least this extreme would be at most $3.9\%$. The two other experiments, by Giustina \emph{et al.} and Shalm \emph{et al.}, used entangled photons and obtained Bell inequality violations with much
higher statistical significance, with $p$-values far below $10^{-6}$.

\com{A readable account of these beautiful experiments can be found in
\href{https://physicstoday.aip.org/news/three-groups-close-the-loopholes-in-tests-of-bells-theorem}
{this Physics Today article}.}

With the main experimental refuges exhausted, local hidden variables are no
longer tenable as a world view. We are left with quantum theory. The snag is that physicists agree entirely on how to \emph{use} quantum theory, but disagree on what it is telling us about the world. The sticking point is the privileged status of measurement. Three broad schools have grown up around this question.

The \emph{Copenhagen interpretation}, due largely to Bohr, is the pragmatic
orthodoxy. It draws a line between the microscopic quantum world and the
macroscopic classical one and gives measurement a starring role: observation
is the process by which quantum possibilities are amplified into definite,
macroscopic facts---``no phenomenon is a phenomenon until it is an observed
phenomenon.'' This works beautifully at the laboratory bench, but it stays
studiously vague about where the line should be drawn, and grows visibly
uncomfortable when the measuring apparatus is itself a quantum system that can evolve into a superposition of different states. 

The \emph{hidden-variables interpretation}, developed by David Bohm in 1952
from an earlier idea of de Broglie, restores definite values: each particle
always has a definite position, carried along by a ``pilot'' wave, and
everything evolves deterministically. The catch is the one we have spent several
lectures establishing. Bell's theorem forces any such theory to be
\emph{nonlocal}---distant parts of the universe must nudge one another
instantaneously. Bohm regarded this not as a flaw but as a hint of deep cosmic
order; most physicists have found the price too high, and the theory survives
as a respected minority view.

The \emph{many-worlds interpretation}, proposed by Hugh Everett in 1957, takes
the boldest route and abolishes the special measurement rule altogether. The
entire universe---apparatus, observers and all---evolves smoothly and
deterministically by the ordinary quantum rule. Measuring a spin collapses
nothing; you simply become entangled with it, and the state branches, one copy
of you reading ``up'' and another ``down'', each branch oblivious to the other.
The apparent randomness is merely the view from inside a single branch. The
interpretation is famously economical in its postulates and famously
extravagant in its worlds.

\com{Full disclosure---I am an Everettian, and to me ``many worlds'' are not an add-on but simply what the theory already says if you take its formalism seriously as a realist. In this sense the Everett \emph{interpretation} is not an interpretation among others, but just bare-bones quantum theory that describes the world out there without any additional assumptions. That, however, is another story, and we will not go down that rabbit hole here.}

No experiment has yet told these three apart, and perhaps none can: they agree
on every prediction and differ only on what lies behind it. 

For now it is enough that all three
must bow to the same stubborn fact---the correlations are real, and no local
story will ever explain them.

\section*{Summary}
\begin{idea}
The experiments have shown, beyond any reasonable statistical doubt, that the
CHSH inequalities can be violated while closing both the locality and detection
loopholes. The very unpredictability certified by a Bell violation can then be
turned to our advantage, providing a source of genuine randomness and,
ultimately, secure communication.
\end{idea}

\section*{Notes}

\Q Which one shall we abandon, locality or realism?

\begin{center}
\setlength{\fboxsep}{8pt}
\setlength{\fboxrule}{0.6pt}

\fbox{\begin{minipage}[t][3.2cm][t]{0.42\textwidth}
  \centering
  {\bfseries\large Locality}\\[20pt]
  What happens \emph{here} has no instantaneous effect on what happens \emph{there}.
\end{minipage}}%
\hspace{4mm}%
\fbox{\begin{minipage}[t][3.2cm][t]{0.42\textwidth}
  \centering
  {\bfseries\large Realism}\\[20pt]
  The probabilities of quantum mechanics merely reflect our ignorance of hidden factors.
\end{minipage}}
\end{center}
I am afraid I cannot help you here. At least one of these must be wrong. Take your pick.

\Q What if not only the two boxes but also Alice and Bob and all their choices are pre-programmed?  

Throughout these discussions, we have tacitly endowed Alice and Bob with ``free will''---the ability to choose their measurement settings independently and at random.  If this assumption is abandoned, we face the rather unsettling possibility that all events in the universe, including the choices of measurements, are part of a single, superdeterministic process.  This is like living in a simulation, where even our sense of making a free choice is pre-programmed.  While logically possible and championed by a few distinguished proponents, such as \href{https://en.wikipedia.org/wiki/Gerard_\%27t_Hooft}{Gerard 't~Hooft}, superdeterminism has no distinct experimental signature and offers little new insight into quantum theory.


\part[{%
  \vspace{2.2em}%
  \begin{center}%
    \begin{tikzpicture}[
      >=Latex,
      state/.style={draw=secondary, fill=secondary!10, rounded corners=3pt,
        minimum size=0.95cm, line width=0.8pt},
      branch/.style={->, draw=primary!85!black, line width=0.9pt},
      tag/.style={midway, fill=white, inner sep=2pt, font=\small}
    ]
      \node[state] (rho)  at (0,0) {$\rho$};
      \node[state] (rhop) at (8.4,0) {$\rho'$};
      \foreach \a/\lab in {%
          50/{K_1\rho K_1^\dagger},
          22/{K_2\rho K_2^\dagger},
          -8/{K_i\rho K_i^\dagger},
         -50/{K_n\rho K_n^\dagger}}
        \draw[branch] (rho) to[out=\a, in=180-\a]
          node[tag] {$\lab$} (rhop);
      \node[font=\small] at (4.2, 0.28) {$\vdots$};
      \node[font=\small] at (4.2,-1.10) {$\vdots$};
    \end{tikzpicture}%
  \end{center}%
  \begin{center}%
    \begin{minipage}{0.82\textwidth}%
      \centering\itshape\small
      \begin{center}
\begin{tabular}{rcl}
  state vectors & $\mapsto$ & density operators
\\unitary evolutions & $\mapsto$ & completely positive trace-preserving maps
\\orthogonal projectors & $\mapsto$ & positive operator-valued measures.
\end{tabular}
\end{center}
    \end{minipage}%
  \end{center}%
}]{About density operators and quantum channels}

\label{sec:density-operators}

Entanglement raises an obvious question: if an individual qubit cannot be
assigned a state vector of its own, because it is entangled with something else, how do we describe its state? In the state vector formalism we have to work with the joint state of the composite system. Given two quantum systems, A and B, that are in an entangled state 
\[
\ket{\psi}=\sum_{ij} c_{ij} \ket{a_i}\otimes\ket{b_j},
\]
where $\ket{a_i}\in\mathcal{H}_A$ and $\ket{b_j}\in\mathcal{H}_B$ form orthonormal bases of systems A and B, respectively, we can obtain all the statistics associated with an arbitrary observable $A$, acting only on system A, by extending it to $A\otimes \id_B$, and then taking the expectation value in the state $\ket{\psi}$,
\begin{eqnarray*}
\av{A} =\bra{\psi} A\otimes\id_B \ket{\psi} & =& \sum_{ij,k\ell} c_{ij}^* c_{k\ell} \bra{a_i} A \ket{a_{k}} \braket{b_j|b_{\ell}}\\
       & =& \sum_{ij,k} c_{ij}^* c_{kj} \bra{a_i} A \ket{a_{k}}\\
       & =& \sum_{ik} {\rho}_{ki} \bra{a_i} A \ket{a_{k}}\\
       & =& \Tr(A \rho),
\end{eqnarray*}
where  
\[
\rho=\sum_{ik} \rho_{ik} \ket{a_i}\bra{a_k}
\quad \text{with}\quad 
{\rho}_{ik} = \sum_j c_{ij}\, c_{kj}^*.
\]

Likewise for an observable $B$ acting only on system B; we first extend it to $ \id_A \otimes B$ and then take the expectation value in the state $\ket{\psi}$ to obtain $\varrho_{jl} = \sum_i c_{ij}\, c_{il}^*$, and the expectation value can be written as $\av{B} = \Tr(B \varrho)$. Thus in order to calculate the expectation value of any local observable we do not have to work with the full state vector; there is an operator acting on the same Hilbert space as the observable that contains all the necessary information.

This prompts us to think about $\rho$ and $\varrho$ as mathematical entities that describe the states of the subsystems A and B, respectively. We switch from state vectors to operators called density operators. These operators capture all the information about the subsystems that is accessible through local measurements and provide a consistent way of attributing states to systems and to their subsystems. 

Density operators will keep resurfacing throughout these lectures---most prominently when we discuss entropy and the secrecy of keys. It is worth making friends with this formalism now.

\section{Density operators}
Mathematically, a density operator $\rho$ is a positive semidefinite operator of unit trace. Given a physical system we associate a Hilbert space $\mathcal{H}$ to it, like in the state vector formalism, but now the states of the system are described by density operators acting on $\mathcal{H}$. How about statistical predictions? Given any observable $A$ on $\mathcal{H}$, the expectation value of $A$ in the state $\rho$ is
\begin{idea}
\[
\av{A} = \Tr(A\rho),
\qquad
\rho\geq 0,
\qquad
\Tr\rho=1.
\]
\end{idea}
This trace formula is forced upon us by the mathematical formalism. You can think about the expectation value of an observable $A$ as a linear functional on the space of Hermitian operators;  $A\mapsto \av{A}$. It is well known---the Riesz theorem---that any such functional can be written as an inner product of $A$ with some operator $\rho$. The convenient choice is the Hilbert--Schmidt inner product restricted to Hermitian operators, which takes the form $\Tr (A \rho)$ for some operator $\rho$ that defines the functional. This operator $\rho$ is precisely the density operator. If $A$ has non-negative eigenvalues only, then $\rho$ must be positive semidefinite to ensure that $\av{A}\geq 0$. Additionally if $A=\id$ then $\av{A}=1$ hence $\Tr \rho = 1$. In other words, the expectation value $\av{A}$ is obtained by multiplying $A$ with nothing else but the density operator $\rho$ and taking the trace.

If we can attribute a state vector $\ket{\psi}$ to the system, then the corresponding density operator is the rank-one projector $\rho=\proj{\psi}$. Nothing is lost in replacing $\ket{\psi}$ by $\proj{\psi}$---except the unobservable global phase, which quietly disappears: $e^{i\varphi}\ket{\psi}$ and $\ket{\psi}$ give the same $\rho$. States of the form $\rho=\proj{\psi}$ are called \emph{pure}, all other states are \emph{mixed}. There is a quick way of telling the two apart---square the density operator. For pure states, and for no others, $\rho^2=\rho$, or equivalently $\Tr\rho^2=1$. For a pure state $\rho = \proj{\psi}$, we have $\av{A}=\bra{\psi}A\ket{\psi}=\Tr\bigl(A\proj{\psi}\bigr)=\Tr A\,\rho$. If $A$ is a rank-one projector $\proj{k}$, the probability of the system prepared in state $\ket{\psi}$ to be found in state $\ket{k}$ is $\Pr(k)=\bra{\psi}\proj{k}\ket{\psi} = \Tr\bigl(\proj{k}\proj{\psi}\bigr) = \Tr\bigl(\proj{k}\rho\bigr)$. As we can see, the density operator formalism reproduces all the results of the state vector formalism but also allows us to deal with subsystems and statistical mixtures of pure states.

\tol{
Here we have used a simple but very useful identity, $\Tr \ket{a}\!\bra{b} = \braket{b|a}$. The trace turns outer products $\ket{a}\!\bra{b}$ to inner products $\braket{b|a}$. In particular, for an operator $A$, $\Tr A\ket{a}\!\bra{b} = \bra{b}A\ket{a}$.
}

\com{For a single qubit, the density operator has a particularly convenient
parametrisation.  Expanding $\rho$ in the basis
$\{\id,\sigma_x,\sigma_y,\sigma_z\}$, unit trace fixes the identity component
and Hermiticity makes the remaining coefficients real:
\[
\rho=\half\Big(\id+s_x\sigma_x+ s_y\sigma_y+s_z\sigma_z\Big) = \half\bigl(\id+\vec s\cdot\vec\sigma\bigr),
\qquad
\vec\sigma=(\sigma_x,\sigma_y,\sigma_z),
\qquad
\vec s\in\mathbb{R}^3,
\]
where $\vec s$ is the \emph{Bloch vector}; its components are the
expectation values of the Pauli operators, $s_i=\Tr(\rho\,\sigma_i)$.  The
eigenvalues of $\rho$ are $\half(1\pm\|\vec s\|)$, so positivity is
equivalent to $\|\vec s\|\leq1$.  Qubit states therefore fill the unit
\emph{Bloch ball}: pure states lie on its surface, mixed states in its
interior, and the maximally mixed state $\half\id$ sits at the centre. Unfortunately, no equally simple geometric picture exists in higher dimensions.
}

How do we attribute a state to a subsystem of a composite system? 
In general, if $\rho_{AB}$ is a density operator on the composite system, the reduced states are obtained by taking the partial trace over the unwanted subsystem. This operation is also forced upon us by the formalism but we will not dwell upon it here. The \emph{partial trace} is defined first on product operators,
\begin{align*}
\Tr_A\bigl(M\otimes N\bigr)
    &\equiv \bigl(\Tr\otimes\id\bigr)\bigl(M\otimes N\bigr)
     =(\Tr M)\,N,\\
\Tr_B\bigl(M\otimes N\bigr)
    &\equiv \bigl(\id\otimes\Tr\bigr)\bigl(M\otimes N\bigr)
     =M\,(\Tr N),
\end{align*}
where $M$ acts on $\mathcal H_A$ and $N$ on $\mathcal H_B$, and is then extended to all operators by linearity.  In this notation,
\[
\rho_A=\Tr_B\rho_{AB},
\qquad
\rho_B=\Tr_A\rho_{AB}.
\]
For any observables $A$ on $\mathcal H_A$ and $B$ on $\mathcal H_B$,
\[
\av{A}=\Tr\bigl[(A\otimes\id)\,\rho_{AB}\bigr]=\Tr\bigl(A\rho_A\bigr),
\qquad
\av{B}=\Tr\bigl[(\id\otimes B)\,\rho_{AB}\bigr]=\Tr\bigl(B\rho_B\bigr),
\]
so the reduced states carry the complete local statistics---they answer
every question Alice or Bob may ask without talking to the other.

\ex{When a bipartite system is in a pure state it can always be written in the Schmidt basis,
\[
\ket{\psi}=\sum_k d_k \ket{u_k}\otimes\ket{v_k},
\]
with $\{\ket{u_k}\}$ and $\{\ket{v_k}\}$ orthonormal, $d_k\geq0$ and
$\sum_kd_k^2=1$. The density operator of the composite system is the rank-one projector 
\[
\rho_{AB}=\proj{\psi}=\sum_{i,j} d_i d_j \ket{u_i}\!\bra{u_j}\otimes\ket{v_i}\!\bra{v_j}.
\] 
When we trace over the unwanted subsystem, the density operators of the subsystems are then
\[
\rho_A = \sum_k d_k^2 \proj{u_k},\qquad \rho_B = \sum_k d_k^2 \proj{v_k}.
\]  

In particular, the two-qubit state $\ket{\psi}=\cos\theta\ket{0}\otimes\ket{0}+\sin\theta\ket{1}\otimes\ket{1}$ gives reduced density operators of individual qubits which are identical in their respective Schmidt bases, 
\[
\cos^2\!\theta\,\proj{0}+\sin^2\!\theta\,\proj{1} = \begin{bmatrix}
 \cos^2\!\theta &0\\
 0&\sin^2\!\theta
 \end{bmatrix}.
\]
As $\theta$ runs from $0$ to $\pi/4$, the reduced state runs from pure, $\proj{0}$, to maximally mixed, $\half(\proj{0}+\proj{1}) = \half\id$. What is the Bloch vector of the reduced density matrix as a function of $\theta$?  What is its length?
}

Let us also mention a common class of bipartite states which are called \emph{classical--quantum} states. They are of the form
\[
\rho_{KE} = \sum_k p_k \,\proj{k}  \otimes \rho_k,
\]
where $\{\ket{k}\}$ is an orthonormal basis for the subsystem $K$, $p_k$ are probabilities, and $\rho_k$ are density operators on the quantum subsystem $E$. We use $K$ and $E$ instead of $A$ and $B$ to indicate a typical scenario in quantum cryptography, where the first subsystem holds a classical record, such as a secret key $K$, and the second subsystem holds the corresponding quantum state accessible to an eavesdropper $E$. From the eavesdropper's perspective, the subsystem $E$ is described by the density operator 
\[
\rho_E = \Tr_K \rho_{KE} = \sum_k p_k \rho_k.
\]
The eavesdropper Eve sees a statistical mixture of the states $\rho_k$ with probabilities $p_k$, which is often written as $\{p_k, \rho_k\}$. She is really after the value of $k$ itself, which is encoded in the classical subsystem $K$, and she may know the probabilities $p_k$ and the corresponding states $\rho_k$, but does not have direct access to the classical subsystem $K$. In order to learn $k$ she would need to perform a measurement on the quantum subsystem $E$ that could reveal information about the classical label $k$. This amounts to the optimal state discrimination problem for the ensemble $\{p_k, \rho_k\}$. Volumes have been written about the optimal state discrimination problem; suffice it to say that analytical solutions are known only in special cases and we mention two of them in the notes. 

The classical--quantum states tell us that any statistical mixture of states can be described by a density operator. Consider a source that prepares states $\rho_k$ randomly with probability $p_k$. The resulting statistical mixture $\{p_k,\rho_k\}$ is described by the density operator $\rho = \sum_k p_k \rho_k$. You can check that $\rho$ is Hermitian, has unit trace and is positive semidefinite. A convex combination of density operators is again a density operator. Conversely, given a density operator $\rho$, one can always find infinitely many corresponding statistical ensembles $\{p_k, \rho_k\}$. The most common choice is the spectral decomposition of $\rho$, where $\rho = \sum_k p_k \proj{\psi_k}$ with $p_k$ being the eigenvalues and $\ket{\psi_k}$ the corresponding eigenvectors.

\section{Quantum channels}
We turn next to evolutions and measurements, which the same formalism handles in one stroke. A quantum system that is initially uncorrelated with its environment evolves as 

\[
\rho\mapsto \rho'=K_1\rho K_1^\dagger + K_2\rho K_2^\dagger+\ldots +K_n\rho K_n^\dagger
\]
where the $K_i$ are Kraus operators satisfying $\sum_{i=1}^n K_i^\dagger K_i = \id$. We call such evolutions quantum channels. You can check that they preserve both the positivity and the trace of the density matrix. Such linear transformations of matrices are also called \emph{completely positive trace-preserving}
(CPTP) maps. The adjective ``completely positive'' refers to the preservation of positivity even when the map acts on one part only of a system that is entangled with another.

\begin{center}
\begin{tikzpicture}[
  >=Latex,
  state/.style={draw=secondary, fill=secondary!10, rounded corners=3pt,
    minimum size=0.95cm, line width=0.8pt},
  branch/.style={->, draw=primary!85!black, line width=0.9pt},
  tag/.style={midway, fill=white, inner sep=2pt, font=\small}
]
  \node[state] (rho)  at (0,0) {$\rho$};
  \node[state] (rhop) at (8.4,0) {$\rho'$};
  \foreach \a/\lab in {%
      50/{K_1\rho K_1^\dagger},
      22/{K_2\rho K_2^\dagger},
      -8/{K_i\rho K_i^\dagger},
     -50/{K_n\rho K_n^\dagger}}
    \draw[branch] (rho) to[out=\a, in=180-\a]
      node[tag] {$\lab$} (rhop);
  \node[font=\small] at (4.2, 0.28) {$\vdots$};
  \node[font=\small] at (4.2,-1.10) {$\vdots$};
\end{tikzpicture}
\end{center}

The special case with a single Kraus operator corresponds to unitary evolution,
\[
\rho\longmapsto U\rho U^\dagger,\qquad U^\dagger U=UU^\dagger=\id.
\]
Another important class of quantum channels are the isometric channels, which generalise unitary evolution to the case where the output dimension may be larger than the input dimension,
\[
\rho\longmapsto V\rho V^\dagger,\qquad V^\dagger V = \id.
\]
Here $V$ is a rectangular matrix with $d$ columns and $D$ rows ($d\leq D$) and the identity $V^\dagger V = \id$ is the $d\times d$ identity matrix. Any isometry can be implemented by adding an ancillary system in a fixed quantum state and performing a unitary operation on the combined system. If the ancillary system has dimension $d'$, then $D=d\times d'$. Quantum channels take care of adding and discarding ancillary systems. For example, adding an auxiliary system in a state $\kappa$ with the spectral decomposition $\kappa=\sum_i p_i\proj{v_i}$, that is, turning $\rho$ into $\rho\otimes \kappa$, is 

\[
\rho\longmapsto \rho\otimes \kappa = \sum_i p_i\, \rho\otimes \proj{v_i} = \sum_i \bigl(\sqrt{p_i}\,\id\otimes\ket{v_i}\bigr)\,\rho\, \bigl(\sqrt{p_i}\,\id\otimes\bra{v_i}\bigr).
\]  
Here the Kraus operators are $K_i=\sqrt{p_i}\,(\id\otimes\ket{v_i})$, and indeed $\sum_i K_i^\dagger K_i=\sum_i p_i\,\id=\id$. Discarding the ancillary system, that is, taking the partial trace over it, is a quantum channel too, with the Kraus operators $K_i=\id\otimes\bra{v_i}$, where $\{\ket{v_i}\}$ is now any orthonormal basis of the system being discarded; completeness, $\sum_i \id\otimes\proj{v_i}=\id$, comes for free. If you want to obtain their matrix representation just express $\ket{v_i}$ and $\bra{v_i}$ as the column and row vectors, respectively, and take the tensor products with the proper identity matrices.

\ex{What are the Kraus operators of the depolarising channel, 
\[
\rho\longmapsto (1-3 p)\rho + p(X\rho X + Y\rho Y + Z\rho Z), 
\]
where $0\leq p\leq 1/3$, and how does this channel transform the Bloch ball?
}

The beauty of the new approach is that quantum channels treat measurements on the same footing as other physical evolutions. A measurement can be defined by the set of Kraus operators $\{K_i\}$, and the label of the Kraus operator is the outcome that occurs with the probability 
\[
p_i = \Tr\bigl(K_i\rho K_i^\dagger\bigr) = \Tr\bigl(K_i^\dagger K_i\,\rho\bigr) = \Tr\bigl(E_i\rho\bigr),
\]
where the operator $E_i = K_i^\dagger K_i$ is known as the \emph{effect} or the POVM element associated with the outcome $i$. 

\begin{center}
\begin{tikzpicture}[
  >=Latex,
  state/.style={draw=secondary, fill=secondary!10, rounded corners=3pt,
    minimum size=0.95cm, line width=0.8pt},
  branch/.style={->, draw=primary!85!black, line width=0.9pt,
    shorten >=2pt},
  term/.style={anchor=west, inner sep=3pt, font=\small}
]
  \node[state] (rho) at (0,0) {$\rho$};
  \node[term] (t1) at (4, 1.80) {$K_1\rho K_1^\dagger$};
  \node[term] (t2) at (4, 0.85) {$K_2\rho K_2^\dagger$};
  \node[term] (ti) at (4,-0.30) {$K_i\rho K_i^\dagger$};
  \node[term] (tn) at (4,-1.80) {$K_n\rho K_n^\dagger$};
  \foreach \n/\a in {t1/55, t2/25, ti/-9, tn/-55}
    \draw[branch] (rho) to[out=\a, in=180] (\n.west);
  \node[font=\small] at (5.0, 0.28) {$\vdots$};
  \node[font=\small] at (5.0,-1.05) {$\vdots$};
\end{tikzpicture}
\end{center}

The properly normalised (trace one) state after the measurement that yielded outcome $i$ is 
\[
\rho'_i=\frac{K_i\rho K_i^\dagger}{\Tr(K_i\rho K_i^\dagger)}.
\]
In practice we often consider the unnormalised post-measurement state $K_i\rho K_i^\dagger$, for it contains all the information about the outcome $i$ and its probability. Notice that, if you have not recorded or have forgotten the outcome, the post-measurement state is obtained by summing over all possible outcomes weighted by their probabilities of occurrence,
\[
\rho'=\sum_i p_i\rho'_i = \sum_i K_i\rho K_i^\dagger,
\]
which is our quantum channel. 

\com{A word of caution: if all we are given are effects $E_i$ we can calculate probabilities of outcomes but not the corresponding post-measurement states. This is because $E_i$ does not determine the underlying Kraus operators uniquely. Given an effect $E_i$ we can always find some $K_i$ such that $E_i = K_i^\dagger K_i$, but $K_i$ is not unique: for any unitary $U_i$ the operator $U_i K_i$ works equally well and different choices leave the system in different states. So if we want to be able to refer to the quantum state after the measurement, we must specify the Kraus operators and not merely the POVM elements $E_i$.
}

The particular case of projective measurements is recovered by taking the Kraus operators to be orthogonal projectors, $K_i=P_i$ with $P_iP_j=\delta_{ij}P_i$ and $\sum_i P_i=\id$. Such measurements are repeatable: the state after outcome $i$ is $P_i\rho P_i/\Tr(P_i\rho)$, which sits entirely inside the support of $P_i$, so an immediate repetition returns the same outcome with certainty. This is a rather special property and it fails for measurements in general. Sharpest of all is a \emph{maximal} measurement, in which every projector has rank one, $P_i=\proj{e_i}$ for some orthonormal basis $\{\ket{e_i}\}$. Here the outcome wipes the slate clean: whatever $\rho$ may have been, the state afterwards is $\ket{e_i}$, and all that survives of $\rho$ are the probabilities $\Pr(i)=\bra{e_i}\rho\ket{e_i}$. 

Last but not least, any POVM can be realised by a projective measurement on a larger Hilbert space. All you have to do is append an
ancilla in a fixed state, apply a suitable unitary to the enlarged system and then measure it projectively. This is known as 
\href{https://en.wikipedia.org/wiki/Mark_Naimark}{Naimark}'s dilation theorem. The construction is particularly simple for POVMs with two outcomes; we spell it out in Note~\ref{q:povm-dilation}.

\section{Functions of density operators---entropy}
\label{sec:entropy}

Density operators, viewed as the statistical mixtures of quantum states, provide a complete description of the statistical properties of a quantum system, encompassing both classical uncertainty about which state the system is in and quantum uncertainty inherent in the states themselves. One of many measures of this uncertainty is the \emph{entropy}. In fact there are many different kinds of entropy quantifying uncertainty in different contexts. We will use some of them later on, in particular when discussing an eavesdropper's uncertainty about secret keys. Right now we use entropy as an example of a function of the density operator. Sooner or later when a calculation presents us with an expression such as $\sqrt{\rho}$ or $\log_2\rho$ I do not want you to stare at them with horror in your eyes. These are functions of operators and for any normal operator, that is, an operator that has a spectral decomposition, the function is well-defined via the spectral decomposition. If $A=\sum_k \lambda_k P_k$ with orthogonal projectors $P_k$ onto the
eigenspaces of $A$, define
\begin{equation}
  f(A) \;=\; \sum_k f(\lambda_k)\, P_k .
\end{equation}
For example, the logarithm to base $2$ of a density operator $\rho=\sum_k p_k \proj{e_k}$ is defined as  $\log_2 \rho \;=\; \sum_k \log_2(p_k)\, \proj{e_k}$, where the convention $0\log_20=0$ is used. The von Neumann entropy of $\rho$ is then defined as

\begin{idea}
\[
H(\rho)=-\Tr\bigl(\rho\log_2\rho\bigr)=-\sum_k p_k\log_2 p_k ,
\]
\end{idea}
The eigenvalues of a density operator are non-negative and sum to one---they form a probability distribution---and therefore $H(\rho)$ is the Shannon entropy $H(p_k)=-\sum_k p_k\log_2 p_k$ of that distribution.  

Notice that a pure state has one eigenvalue equal to $1$ and the rest equal to $0$, so $H(\rho)=0$; the maximally mixed state
in $d$ dimensions has spectrum $\{1/d,\ldots,1/d\}$, so $H(\rho)=\log_2d$; and since a unitary transformation leaves the spectrum alone, $H(U\rho U^\dagger)=H(\rho)$.

\com{For a single qubit the Bloch parametrisation
does all the work: the eigenvalues are $\half(1\pm s)$, where
$s=\|\vec s\,\|$ is the length of the Bloch vector, so
\[
H(\rho)=h\bigl(\thalf(1+s)\bigr),
\qquad
h(x)=-x\log_2x-(1-x)\log_2(1-x),
\]
where $h$ is the binary entropy, a function we shall meet again. 
}

It is instructive to see how this works out for a classical--quantum state. 

\begin{equation}
\label{eq:cqstate}
\rho_{KE} \;=\; \sum_k p_k \,\proj{k}\otimes\rho_k \;=\;
\begin{tikzpicture}[baseline=(current bounding box.center), line width=0.5pt, font=\footnotesize]
  \def\s{0.8}\def\m{0.004}
  \foreach \i/\lab in {1/{p_1\rho_1}, 2/{p_2\rho_2}, 4/{p_n\rho_n}} {
    \pgfmathsetmacro{\x}{(\i-1)*\s}
    \pgfmathsetmacro{\y}{-(\i-1)*\s}
    \draw[fill=gray!12, draw=gray!55, rounded corners=1.5pt]
      (\x+\m,\y-\m) rectangle (\x+\s-\m,\y-\s+\m);
    \node at (\x+0.5*\s,\y-0.5*\s) {$\lab$};
  }
  \node at (2.5*\s,-2.5*\s) {$\ddots$};
  \pgfmathsetmacro{\W}{4*\s}
  \node[gray!75] at (0.72*\W,-0.28*\W) {$0$};
  \node[gray!75] at (0.28*\W,-0.72*\W) {$0$};
  \def\pad{0.18}
  \draw[gray!70] (-\pad,\pad) -- (-2.6*\pad,\pad) -- (-2.6*\pad,-\W-\pad) -- (-\pad,-\W-\pad);
  \draw[gray!70] (\W+\pad,\pad) -- (\W+2.6*\pad,\pad) -- (\W+2.6*\pad,-\W-\pad) -- (\W+\pad,-\W-\pad);
\end{tikzpicture}
\end{equation}
Here $p_k$ are not the eigenvalues of $\rho_{KE}$; they are the probabilities associated with the classical label $k$. The eigenvalues of $\rho_{KE}$ are actually the products $p_k\lambda_{ki}$, where $\lambda_{ki}$ are the eigenvalues of the corresponding $\rho_k$. The entropy is then obtained by summing $-p_k\lambda_{ki}\log_2(p_k\lambda_{ki})$ over all $k$ and $i$, which gives 
\begin{equation}
\label{eq:cqentropy}
\begin{split}
H(\rho_{KE}) &= -\sum_{k,i} p_k \lambda_{ki} \log_2(p_k \lambda_{ki}) = -\sum_k p_k \log_2 p_k - \sum_k p_k \sum_i \lambda_{ki} \log_2 \lambda_{ki}\\
&= H(p_k) + \sum_k p_k H(\rho_k).
\end{split}
\end{equation}
Intuitively, this makes sense: the total uncertainty of the classical--quantum state is the uncertainty of the classical label plus the average uncertainty of the quantum state conditioned on the label. We will revisit this formula and discuss entropies in detail in \emph{Mostly about security}. Here we treat it as more of a mathematical exercise than a physical insight.

\section{Entanglement revisited} 
A bipartite state $\rho_{AB}$ is \emph{separable} if it admits
a convex decomposition into product states,
\[
 \rho_{AB}=\sum_i p_i\,\rho_i^A\otimes\rho_i^B,
 \qquad p_i\geq0,\qquad \sum_i p_i=1.
\]
If no such decomposition exists, $\rho_{AB}$ is \emph{entangled}. It is important to distinguish here between entanglement and correlations.  A separable state may contain classical correlations.  For
example, the classical--quantum states that we have just discussed show correlations but these correlations can be produced by shared classical
randomness.

\ex{Two qubits are prepared in one of the following states:
\[
\rho_{AB} = \frac{1}{2}(\ket{00}\bra{00} + \ket{11}\bra{11}) \quad,\quad 
\rho_{AB} = \frac{1}{2}(\ket{00}\bra{00} + \ket{11}\bra{11} +\ket{00}\bra{11}+\ket{11}\bra{00}).
\]
 The outcomes of $Z$ measurements on both qubits are perfectly correlated in both cases. How about $X$ measurements? Which of the two states is entangled and why?
 }

 Mixtures of entangled states can sometimes result in a separable state. 

 \ex{Consider an equally weighted mixture of the four Bell states,
$\proj{\Phi^\pm}$ and $\proj{\Psi^\pm}$.  Show that the resulting state is
$\id/4$ and hence is separable.}

In general, deciding whether a given bipartite state $\rho_{AB}$ is separable or entangled is difficult, but in the special case of two qubits we have a simple ``if and only if'' criterion based on the partial transposition of the state. The partial transposition is exactly what it says: you transpose only one of the subsystems. Given a tensor product of two matrices $A \otimes B$, the partial transposition with respect to the first subsystem is $(A \otimes B)^{T_A} = A^T \otimes B$, and with respect to the second subsystem it is $(A \otimes B)^{T_B} = A \otimes B^T$. We extend this definition to arbitrary operators on a tensor product space by linearity.

The Peres--Horodecki criterion states that a two-qubit state is separable if and only if its partial transpose is positive semidefinite. It does not matter which subsystem we choose to transpose.

\com{There is one subtlety: the matrix transpose itself depends on the choice of basis. But changing the local basis changes the partially transposed matrix only by unitary conjugation of the appropriate kind, so whether it is positive or has negative eigenvalues is basis-independent.}

In order to see this criterion in action, consider a statistical mixture of the maximally entangled state $\proj{\Phi}$ and the maximally mixed state of two qubits,
\begin{equation}
\label{eq:werner-state}
 \rho_p=p\proj{\Phi}+(1-p)\frac{\id}{4},
 \qquad 0\leq p\leq1,
 \qquad \ket{\Phi}=\frac{\ket{00}+\ket{11}}{\sqrt2}.
\end{equation}
These states, parametrised by $p$, are sometimes referred to as the two-qubit Werner states. It is not obvious for which values of $p$ the state $\rho_p$ can be written as a convex sum of tensor products of local states. But we can sort it out with the help of the Peres--Horodecki criterion. Let us write $\rho_p$ explicitly in the standard product basis and transpose it with respect to the second of the subsystems. 

\[
\renewcommand{\arraystretch}{1.25}\setlength{\arraycolsep}{4pt}
\frac14
 \left[\hspace{5pt}\begin{array}{cc@{\hspace{7pt}\vrule width0.4pt\hspace{7pt}}cc}
 1+p&0&\cellcolor{cGreen!18}0&\cellcolor{cGreen!18}2p\\
 0&1-p&\cellcolor{cGreen!18}0&\cellcolor{cGreen!18}0\\ \noalign{\vskip1.5pt\hrule height0.4pt\vskip1.5pt}
 \cellcolor{cGreen!18}0&\cellcolor{cGreen!18}0&1-p&0\\
 \cellcolor{cGreen!18}2p&\cellcolor{cGreen!18}0&0&1+p
 \end{array}\hspace{5pt}\right]
 \;\xrightarrow{\;T_B\;}\;
 \frac14
 \left[\hspace{5pt}\begin{array}{cc@{\hspace{7pt}\vrule width0.4pt\hspace{7pt}}cc}
 1+p&0&\cellcolor{cGreen!18}0&\cellcolor{cGreen!18}0\\
 0&1-p&\cellcolor{cGreen!18}2p&\cellcolor{cGreen!18}0\\ \noalign{\vskip1.5pt\hrule height0.4pt\vskip1.5pt}
 \cellcolor{cGreen!18}0&\cellcolor{cGreen!18}2p&1-p&0\\
 \cellcolor{cGreen!18}0&\cellcolor{cGreen!18}0&0&1+p
 \end{array}\hspace{5pt}\right].
\]
The partial transposition with respect to the second subsystem is obtained by transposing each of the four $2\times2$ blocks of the matrix $\rho_p$. The resulting partially transposed matrix has eigenvalues $\frac{1}{4}(1+p)$ (threefold degenerate) and $\frac{1}{4}(1-3p)$. According to the Peres--Horodecki criterion, $\rho_p$ is separable if and only if all eigenvalues of its partial transpose are non-negative, which happens for $0 \leq p \leq \frac{1}{3}$.  

\ex{What is the maximal CHSH value $S$ the Werner state $\rho_p=p\proj{\Phi}+(1-p)\frac{\id}{4}$ can deliver? This is easy to figure out if you think
about it this way: the correlators are linear in the state, so the two
ingredients of the mixture contribute to $S$ separately. In a fraction $p$ of the rounds the boxes receive the maximally entangled pair, which can deliver
$S=2\sqrt{2}$; in the remaining fraction $1-p$ they receive the maximally
mixed state $\tfrac14\,\id\otimes\id$---pure noise, with vanishing
correlators for any choice of observables---which contributes nothing. The
best the boxes can achieve is therefore $S=2\sqrt{2}\,p$, attained with the
settings optimal for $\ket{\Phi}$, and this exceeds the classical bound $2$
only when $p>\tfrac{1}{\sqrt{2}}$. This shows that there are entangled Werner states that do not violate the CHSH inequality. In the window
\[
\tfrac{1}{3}\approx 0.33 \;<\; p \;<\; \tfrac{1}{\sqrt{2}}\approx 0.71,
\]
the Werner state is genuinely entangled, yet no choice of the two binary observables can violate the classical bound $S=2$. For {\emph{pure}} two-qubit states the situation is cleaner: every entangled state
violates the CHSH inequality for a suitable choice of local observables. In general, entanglement is necessary but not sufficient for Bell nonlocality.
}

\section*{Notes}

\com{The density operator entered physics twice in 1927, for the two reasons rehearsed here: \href{https://en.wikipedia.org/wiki/Lev_Landau}{Lev Landau}, all of nineteen, introduced it for subsystems of entangled systems, and \href{https://en.wikipedia.org/wiki/John_von_Neumann}{John von Neumann} for statistical ensembles. These are distinct physical situations that share the same mathematics. A reduced state produced by entanglement is mixed, but not because the subsystem secretly occupies one of the pure states in a preferred ensemble; indeed, the same density operator has many ensemble decompositions.}

\Q Do not confuse a mixture with a superposition: the state $\tfrac{1}{\sqrt{2}}(\ket{0}+\ket{1})$ is not ``half $\ket{0}$, half $\ket{1}$'', even though a $Z$ measurement does return the two outcomes with equal probabilities. What happens if you choose to measure $X$ instead? Write down the density operators describing the two preparations, ``half $\ket{0}$, half $\ket{1}$'' and $\tfrac{1}{\sqrt{2}}(\ket{0}+\ket{1})$. Suppose one of the two preparations is chosen and you are given $n$ qubits to experiment with. You measure $X$ and obtain the same outcome $n$ times. What can you conclude? 

\Q One qubit source flips a fair coin and emits either $\ket{0}$ or $\ket{1}$; another flips a fair coin and emits either $(\ket{0}+\ket{1})/\sqrt2$ or $(\ket{0}-\ket{1})/\sqrt2$. These are two very different preparations, and yet they share the same $\rho$, so no measurement will ever tell them apart. What is $\rho$ for these sources? 

\Q A qubit is prepared in the state
\[
\rho=\half\bigl(\id+\vec s\cdot\vec\sigma\bigr),
\]
where $\vec s$ is the Bloch vector, $\|\vec s\|\le 1$, and we measure the
observable $A=\vec a\cdot\vec\sigma$, where $\vec a$ is a \emph{unit}
vector.
\begin{enumerate}
\item Show that $A^2=\id$, and hence that $A$ has eigenvalues $\pm 1$
with the corresponding projectors
\[
P_\pm=\half\bigl(\id\pm\vec a\cdot\vec\sigma\bigr).
\]
\item Show that the probabilities of the two outcomes are
\[
\Pr(\pm 1)=\Tr \rho P_\pm = \half\bigl(1\pm\av{A}\bigr),
\]
where the bias is
\[
\av{A}=\Tr(\rho A)=\vec a\cdot\vec s .
\]
\item Interpret this geometrically: if $\theta$ is the angle between
$\vec a$ and $\vec s$, then $\av{A}=\|\vec s\|\cos\theta$. In
particular, for a pure state ($\|\vec s\|=1$) show that
$\Pr(+1)=\cos^2(\theta/2)$, and that the outcome is deterministic only
when the measurement direction is aligned or anti-aligned with the
Bloch vector.
\end{enumerate}
Hint: recall that $\Tr\sigma_k=0$ and
$\Tr(\sigma_j\sigma_k)=2\delta_{jk}$, or, equivalently, use
$(\vec a\cdot\vec\sigma)(\vec b\cdot\vec\sigma)
=(\vec a\cdot\vec b)\,\id+i(\vec a\times\vec b)\cdot\vec\sigma$.

\Q 
In the standard basis $\{\ket{00},\ket{01},\ket{10},\ket{11}\}$, where the first index pertains to subsystem $A$ and the second to subsystem $B$, a
two-qubit density matrix is a $4\times4$ matrix, which may be viewed as a
$2\times2$ array of $2\times2$ blocks.  Show that the two partial traces act
on the blocks as follows.

\[
\begin{tikzpicture}[>=Latex, thick, ampersand replacement=\&,
  blk/.style={minimum size=0.82cm, inner sep=2pt, anchor=center,
              font=\small},
  lbl/.style={font=\footnotesize\itshape, text=black!60},
  every left delimiter/.style={xshift=2pt},
  every right delimiter/.style={xshift=-2pt}]

\matrix (M1) [matrix of math nodes, nodes=blk, column sep=3pt, row sep=3pt,
             left delimiter={[}, right delimiter={]}]
{
|[fill=secondary!18]| A \& |[fill=cPlum!14]| B \\
|[fill=cGreen!16]| C \& |[fill=primary!25]| D \\
};
\node [left=10pt of M1] {$\rho\;=$};
\matrix (P1) [matrix of math nodes, nodes=blk, column sep=3pt, row sep=3pt,
             left delimiter={[}, right delimiter={]}, right=2.2cm of M1]
{
|[fill=secondary!18]| \Tr A \& |[fill=cPlum!14]| \Tr B \\
|[fill=cGreen!16]| \Tr C \& |[fill=primary!25]| \Tr D \\
};
\node [right=10pt of P1] {$=\;\rho_A$};
\node [below=4pt of P1, lbl] {trace within each block};
\draw[->] ([xshift=10pt]M1.east) --
   node[above=3pt, font=\small] {$\Tr_B$} ([xshift=-10pt]P1.west);

\matrix (M2) [matrix of math nodes, nodes=blk, column sep=3pt, row sep=3pt,
             left delimiter={[}, right delimiter={]}, below=1.8cm of M1]
{
|[fill=secondary!18]| A \& |[fill=cPlum!14]| B \\
|[fill=cGreen!16]| C \& |[fill=primary!25]| D \\
};
\node [left=10pt of M2] {$\rho\;=$};
\node [blk, fill=secondary!18, draw=none, right=2.2cm of M2] (SA) {$A$};
\node [right=5pt of SA] (plus) {$+$};
\node [blk, fill=primary!25, right=5pt of plus] (SD) {$D$};
\node [right=10pt of SD] {$=\;\rho_B$};
\node [lbl, anchor=north, yshift=-4pt] at (plus.center |- SA.south)
   {add the diagonal blocks};
\draw[->] ([xshift=10pt]M2.east) --
   node[above=3pt, font=\small] {$\Tr_A$} ([xshift=-10pt]SA.west);
\end{tikzpicture}
\]
Can you see how to generalise this to a $d_A\times d_A$ array of $d_B\times d_B$ blocks, for arbitrary dimensions $d_A$ and $d_B$? In terms of operations on a block matrix how can you illustrate other partial operations, such as partial transposition or partial conjugation?

\Q\label{q:helstrom}
Take a qubit and an ancilla, prepared in the pure state
\[
\ket{\psi}=\frac{1}{\sqrt2}\bigl(\ket{0}\ket{e_0}+\ket{1}\ket{e_1}\bigr).
\]
If the qubit is measured in the computational basis one obtains either outcome $0$ or $1$ with equal probability. The post-measurement state of the qubit-ancilla system is then either $\ket{0}\ket{e_0}$ or $\ket{1}\ket{e_1}$, corresponding to the measurement outcome. For someone who does not know the outcome, the post-measurement state appears as a mixture,
\[
\rho_{KE}=\half\,\proj{0}\otimes\proj{e_0}+\half\,\proj{1}\otimes\proj{e_1}.
\]
This is a classical--quantum state. An eavesdropper, Eve, who has access to the ancilla $E$ alone, sees the reduced state 
\[
\rho_E=\half\proj{e_0}+\half\proj{e_1}.
\]
She must tell $\ket{e_0}$ from $\ket{e_1}$, each occurring with probability $\half$. What is the best she can do?

The best she can
manage is the \href{https://en.wikipedia.org/wiki/Quantum_state_discrimination}{Helstrom measurement}, the one that maximises her chance of guessing right. For two equally likely pure states this optimal measurement turns out to be pleasingly simple and easy to guess: project onto the orthonormal basis $\{\ket{0},\ket{1}\}$ sitting symmetrically between $\ket{e_0}$ and $\ket{e_1}$, as shown below.

\[
\begin{tikzpicture}[scale=1.2]
  \coordinate (O) at (0,0);
  \coordinate (H) at (2.5,0);
  \coordinate (V) at (0,2.5);
  \coordinate (E0) at (30:2.5);
  \coordinate (E1) at (60:2.5);
  \draw [->,secondary] (O) -- (V) node [left,rotate=90,yshift=15,xshift=10] {{\small $\ket{1}$ guess $\ket{e_1}$}};
  \draw [->,secondary] (O) -- (H) node [below] {{\small $\ket{0}$ guess $\ket{e_0}$}};
  \draw [->,primary] (O) -- (E0) node [below right] {$\ket{e_0}$};
  \draw [->,primary] (O) -- (E1) node [above left] {$\ket{e_1}$};
  \draw [-,dashed,secondary] (O) -- (45:3);
  \pic[draw,secondary,"\scriptsize$\theta$",angle eccentricity=1.5,angle radius=0.9cm] {angle=H--O--E0};
  \pic[draw,secondary,"\scriptsize$\theta$",angle eccentricity=1.5,angle radius=0.9cm] {angle=E1--O--V};
\end{tikzpicture}
\]
The two states can then be written,
\[
\ket{e_0}=\cos\theta\,\ket{0}+\sin\theta\,\ket{1},
\qquad
\ket{e_1}=\sin\theta\,\ket{0}+\cos\theta\,\ket{1},
\]
 with $0\leq\theta\leq\pi/4$, and the procedure reads: guess $\ket{e_0}$ on outcome $0$ and $\ket{e_1}$ on outcome $1$. One can read the guessing probability straight off the diagram. The state is identified correctly with probability $|\braket{0\,|e_0}|^2=|\braket{1\,|e_1}|^2=\cos^2\theta$. In general, for two equally likely pure states $\ket{e_0}$ and $\ket{e_1}$, the optimal success probability is given by the Helstrom formula:

\[
P_{\mathrm{succ}}= \tfrac{1}{2}\Bigl(1+\sqrt{1-|\braket{e_0|e_1}|^2}\,\Bigr).
\]

Even though here I would advocate using the symmetry argument and guessing the correct measurement, it is instructive to derive this result for a more general case when the two states are not equally likely. Give it a go.

\Q\label{q:pgm} {\bf The pretty good measurement.} We have already mentioned that the optimal state discrimination problem for the ensemble $\rho=\{p_k, \rho_k\}$ is generally hard. For two states the answer is the Helstrom measurement, and it is explicit. Beyond two, the maximisation is a semidefinite program---easy enough to hand to a computer, but with no closed formula in general, so the optimal measurement has to be hunted down numerically.  What saves the day is that there is a measurement one can simply write down which is never far from the best: the \emph{pretty good measurement} (PGM), also known as the square-root measurement.

Consider a source that emits $\rho_k$ with probability $p_k$ and we are asked to identify which state was emitted. We are looking for the measurement, i.e.\ effects $\{E_k =K^\dagger_k K_k\}$, that maximises the average probability of the successful guess,
\[
  p_{\rm succ}=\sum_k p_k\,\Tr\bigl(E_k\,\rho_k\bigr).
\]
Let us make our life easier by absorbing the prior probabilities into the states themselves. From here on $\varrho_k$ stands for the \emph{sub-normalised} state, $p_k\rho_k$, so that $\Tr\varrho_k=p_k$ rather than $1$.  The average state is then simply the sum of the parts, $\rho=\sum_k\varrho_k$. Using this notation, the probability of success can be rewritten as
\[
  p_{\rm succ}=\sum_k \Tr\bigl(E_k\,\varrho_k\bigr).
\]

The idea behind the pretty good measurement is to take the sub-normalised states $\varrho_k$, which are positive but do not sum to the identity, and by normalising them turn them into the effects $E_k$. Thus the PGM mirrors the structure of the statistical ensemble of the states it is trying to distinguish. This makes perfect sense. Take for example an ensemble of pure mutually orthogonal states $\{\ket{e_k}\}$. In this case, the PGM effects $E_k$ are simply the projectors onto the states themselves, $E_k=\proj{e_k}$, which distinguish the states perfectly. Thus we define 
\begin{idea}
\[
  E_k=\rho^{-1/2}\,\varrho_k\,\rho^{-1/2},
\]
\end{idea}
Each $E_k$ is positive and the completeness relation is satisfied,
\[
  \sum_k E_k
  =\rho^{-1/2}\Bigl(\sum_k \varrho_k\Bigr)\rho^{-1/2}
  =\id ,
\]
the inverse square root being taken on the support of $\rho$.  The
orthogonal complement of that support is never populated by the source, so we
may add one more effect operator there to mop it up, with an outcome that never
occurs.  Outcome $k$ is our guess that the state was $\rho_k$.

\Q {\bf Why pretty good?} Write $\{M_k\}$ for an optimal single-shot measurement and $\{E_k\}$ for the pretty good measurement, 
\[
  P_{\rm opt}=\sum_k\Tr\bigl(M_k\varrho_k\bigr),
  \qquad
  P_{\rm PGM}=\sum_k\Tr\bigl(E_k\varrho_k\bigr)
  =\sum_k\Tr\bigl(\rho^{-1/2}\varrho_k\,\rho^{-1/2}\varrho_k\bigr).
\]

The pretty good measurement is, in general, not optimal, but it is never far
off:
\begin{idea}
\[
  P_{\rm opt}^2\leq P_{\rm PGM}\leq P_{\rm opt},
\]
\end{idea}
so if the optimal measurement errs with probability $\varepsilon$, the pretty
good one errs with probability at most $2\varepsilon-\varepsilon^2\leq
2\varepsilon$.  Whenever the states can be told apart almost perfectly, this
explicit formula does almost as well.

In order to see this let us start by writing,
\[
  \Tr\bigl(M_k\varrho_k\bigr)
  =\Tr\Bigl[\bigl(\rho^{1/4}M_k\rho^{1/4}\bigr)
            \bigl(\rho^{-1/4}\varrho_k\,\rho^{-1/4}\bigr)\Bigr].
\]
Cyclic permutations under the trace are allowed: we have used the fact that $\Tr(AB)=\Tr(BA)$.
Now, apply the Cauchy--Schwarz inequality twice: first in the matrix form
\[
|\Tr(A^\dagger B)|\leq(\Tr A^\dagger A)^{1/2}(\Tr B^\dagger B)^{1/2},
\]
and then to the sum over $k$ that is left, in the familiar form
$\sum_ka_kb_k\leq\bigl(\sum_ka_k^2\bigr)^{1/2}\bigl(\sum_kb_k^2\bigr)^{1/2}$.
The result is
\[
  P_{\rm opt}\;\leq\;
  \Bigl(\sum_k\Tr\bigl(\rho^{1/2}M_k\,\rho^{1/2}M_k\bigr)\Bigr)^{1/2}
  \Bigl(\sum_k\Tr\bigl(\rho^{-1/2}\varrho_k\,\rho^{-1/2}\varrho_k\bigr)\Bigr)^{1/2}.
\]
Both factors are now easy.  In the first, $\rho^{1/2}M_k\rho^{1/2}$ is
positive and $M_k\leq\id$, so each term is at most $\Tr\bigl(\rho M_k\bigr)$,
and $\sum_kM_k=\id$ sums these to $\Tr\rho=1$.  The second factor is precisely
$P_{\rm PGM}$.  We are left with $P_{\rm opt}\leq P_{\rm PGM}^{1/2}$, which is
the lower bound above; the upper one is obvious, for nothing beats the optimum.

\Q Show that the Helstrom measurement for distinguishing two pure non-orthogonal states $\ket{e_0}$ and $\ket{e_1}$, which we have just seen, is the pretty good measurement.

\Q {\bf The trine states.} A worked example of the two preceding notes, with
the sub-normalised convention still in force.  Take the three qubit states
\[
  \ket{\psi_0}=\ket{0},
  \qquad
  \ket{\psi_{1,2}}=-\tfrac12\ket{0}\pm\tfrac{\sqrt3}{2}\ket{1},
\]
and let the source emit one of them at random, so that $\varrho_k=\tfrac13\proj{\psi_k}$.

\begin{center}
\begin{tikzpicture}[>=Latex, line width=0.5pt, font=\small]
  \def\R{1.35}
  \draw[gray!30, dashed] (0,0) circle (\R);
  \draw[gray!45, ->] (-\R-0.3,0) -- (\R+0.45,0) node[right=1pt, black!65] {$\ket0$};
  \draw[gray!45, ->] (0,-\R-0.3) -- (0,\R+0.35) node[above=1pt, black!65] {$\ket1$};
  \draw[gray!55] (0:0.48*\R) arc (0:120:0.48*\R);
  \node[gray!80, font=\footnotesize] at (60:0.66*\R) {$120^\circ$};
  \foreach \a/\lab/\pos in {0/0/{below}, 120/1/{above left}, 240/2/{below left}}
    \draw[->, line width=0.9pt, secondary] (0,0) -- (\a:\R)
      node[\pos, black, inner sep=2.5pt, pos=0.78] {$\ket{\psi_\lab}$};
\end{tikzpicture}
\end{center}

Symmetry singles out no direction, and
indeed the average state is maximally mixed
\[
  \rho=\sum_{k=0}^{2}\varrho_k
      =\tfrac13\sum_{k=0}^{2}\proj{\psi_k}
      =\half\id .
\]
Hence $\rho^{-1/2}=\sqrt2\,\id$, and the pretty good measurement is nothing
but the ensemble rescaled,
\[
  E_k=\rho^{-1/2}\varrho_k\,\rho^{-1/2}=\tfrac23\proj{\psi_k},
  \qquad
  K_k=\sqrt{\tfrac23}\,\proj{\psi_k},
\]
with $E_k=K_k^\dagger K_k$ and $\sum_kE_k=\tfrac23\cdot\tfrac32\,\id=\id$. The choice of the Kraus operators is not unique: $K_k\mapsto U_k K_k$ with arbitrary unitaries $U_k$ is equally valid, but let us put this unitary freedom aside and take $U_k=\id$. The probability of success is
\[
  P_{\rm PGM}=\sum_{k=0}^{2}\Tr\bigl(E_k\varrho_k\bigr)
             =3\times\tfrac23\times\tfrac13=\tfrac23 .
\]
Here, for once, pretty good is as good as it gets.  For any three-outcome
measurement $\{M_k\}$ on a qubit, $\varrho_k=\tfrac13\proj{\psi_k}\leq\tfrac13\id$
gives
\[
  \sum_{k}\Tr\bigl(M_k\varrho_k\bigr)
  \leq\tfrac13\sum_{k}\Tr M_k=\tfrac13\Tr\id=\tfrac23 ,
\]
so $P_{\rm opt}=P_{\rm PGM}=\tfrac23$.

\Q\label{q:povm-dilation}{\bf A two-outcome POVM and its Naimark dilation.}
A two-outcome measurement is specified by two effects,
\[
E_0,\,E_1\geq 0,\qquad E_0+E_1=\id,
\]
which commute, since $E_1=\id-E_0$; hence so do their square roots. Take the Kraus operators $K_i=\sqrt{E_i}$ (any $U_iK_i$ would give the same statistics, but different post-measurement states), bring in a single ancilla qubit prepared in $\ket 0$, and let the two interact via
\[
U=\begin{pmatrix}\sqrt{E_0} & \sqrt{E_1}\\[2pt] \sqrt{E_1} & -\sqrt{E_0}\end{pmatrix},
\qquad
U\bigl(\ket\psi\ket 0\bigr)=\sqrt{E_0}\ket\psi\ket 0+\sqrt{E_1}\ket\psi\ket 1 ,
\]
where the blocks refer to the ancilla basis $\{\ket0,\ket1\}$. Because the two blocks commute and $E_0+E_1=\id$, $U$ is Hermitian and squares to the identity, hence unitary. A projective measurement of the ancilla in $\{\ket 0,\ket 1\}$ now yields outcome $i$ with probability $\bra\psi E_i\ket\psi$ and leaves the system in $K_i\ket\psi$, suitably normalised---exactly the original POVM, whatever the dimension of the system. Only the first block column of $U$, fixed by the $K_i$, is ever probed, so any other completion to a unitary would do just as well.

The moral matters in device-independent reasoning: outcome statistics alone can never tell a POVM from a projective measurement on a larger Hilbert space. This is why the measurements in a Bell scenario may be assumed projective without loss of generality---whenever they are not, Naimark enlarges the Hilbert space until they are.

\newpage


\part[{%
  \vspace{2.2em}%
  \begin{center}%
    \includegraphics[width=0.6\textwidth]{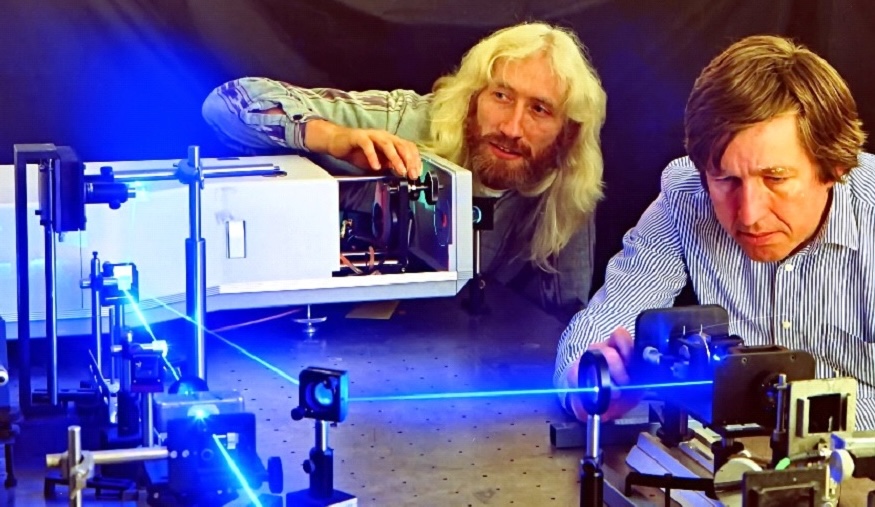}%
  \end{center}%
  \begin{center}%
    \begin{minipage}{0.85\textwidth}%
      \itshape\small
      \href{https://en.wikipedia.org/wiki/John_Rarity}{John Rarity} (left) and Paul Tapster (right) in early 1992, my colleagues at what was then the \href{https://en.wikipedia.org/wiki/Defence_Evaluation_and_Research_Agency}{Defence Research Agency} in Malvern, UK, aligning a spontaneous parametric down-conversion source of entangled photon pairs for an early experiment on quantum key distribution. It was a defence establishment, and the prevailing opinion was, as it was put to me, ``if you were not pointing your laser at a tank, you were not doing proper research''; yet the management was in fact quite supportive of basic science.  
      \emph{Photo credit: John Rarity.}%
    \end{minipage}%
  \end{center}%
}]{Mostly about security}

\section{But what has all this to do with security?}
\label{sec:secrecy}

One might have expected that experiments showing violations of Bell inequalities---and forcing a redefinition of our worldview---would have made headlines and been duly celebrated.  Nothing of the sort happened; in fact, they were barely noticed.  Quantum theory was strange but it worked, and the scientific community continued to use it as a tool, making successful statistical predictions while steering clear of deeper questions.  Bell inequalities, therefore, were largely regarded as a philosophical curiosity without practical value, unworthy of serious scientific attention.

This changed dramatically in the early 1990s, and I suppose I can claim some
credit for that. In 1991 I showed that Bell inequalities could be reinterpreted
as \href{https://doi.org/10.1103/PhysRevLett.67.661}{a test for eavesdropping
in cryptography}. This shift of emphasis opened the door to some of the most
secure communication schemes we know today---device-independent quantum key
distribution---and to new ways of certifying randomness.

It also fed back into foundational physics. The emerging cryptographic narrative
gave fresh urgency to closing every conceivable loophole in Bell experiments.
What had once been, to some extent, a philosophical luxury became a practical
necessity. After all, nature would have to be extraordinarily devious to conspire
differently in each experiment, exploiting the locality loophole here and
detection inefficiencies there. An eavesdropper, however, is expected to be
devious. In that light, loopholes are no longer curiosities; they are
vulnerabilities.

The introduction of hidden variables was, at heart, an attempt to restore the local causality of classical physics---or, in Einstein's memorable phrase, to persuade God to stop playing dice. The attempt failed: the dice are still rolling, and the Almighty shows no inclination to leave the casino. Just as well, perhaps, for what Einstein took to be a defect of quantum theory is precisely what now gives us certified randomness and, with it, the most secure form of communication ever devised. Which brings us, conveniently, to the next part, to cryptography.

\section{Frontiers of secrecy}

Let us now shift from a curiosity-driven to a security-driven perspective on the CHSH inequality: Alice and Bob will use devices that violate it to communicate securely. As we have already mentioned, the most secure method of communication---the one-time pad---relies on pre-distributed, random, and secret sequences of bits, known as cryptographic keys. It suffers from a fundamental problem: distributing these keys securely over long distances is extremely challenging. Challenging but not impossible, especially if one leverages the principles of quantum mechanics.

In the most dramatic version, known as the device-independent scenario, a powerful adversary, Eve, is in charge of the key distribution. She prepares two sealed and impregnable devices and gives one to Alice and one to Bob. The inner workings of the devices are unknown to Alice and Bob, but they can take them to their respective locations and probe them with randomly and independently chosen binary inputs, to which the devices respond with binary outputs. For inputs $x$ and $y$, Alice's and Bob's devices generate outputs $a$ and $b$, respectively. If, over many rounds, the responses of the two devices exhibit a certain pattern, the output bits can be turned into a secret key.

\begin{tcolorbox}[
  enhanced,
  colback=white,
  colframe=black,
  boxrule=0.5pt,
  arc=3pt,
  left=6pt, right=6pt, top=6pt, bottom=6pt]
\[
\includegraphics[scale=0.7]{alicebob.jpg}
\]
Alice and Bob do not know the inner workings of the boxes, but if they are used many times and in more than $75\%$ of rounds their inputs and outputs satisfy
\[
a\oplus b = xy
\]
then they generate genuinely unpredictable outcomes which can be turned into a secret key.
\end{tcolorbox}

At first sight this narrative seems to make no sense. Surely, if Eve
manufactured the two devices, she must also have preprogrammed them, and
would therefore know how they respond to every possible
input---rendering the resulting key insecure. But you have probably
already guessed what comes next. If Alice and Bob choose their inputs $x$
and $y$ freely, so that Eve cannot know in advance which inputs will be
selected in any given run, and if the devices are kept separated and
incommunicado, then certain patterns of outputs simply cannot be
preprogrammed. For example, requiring that in each run the CHSH condition $a\oplus b = xy$ is satisfied defeats the coding prowess of any Eve, no matter how powerful. As we have seen, the best a classical strategy can achieve is to satisfy this condition in $75\%$ of the runs. Anything above that indicates outputs that no third party---Eve included---could have predetermined. No classical devices can deliver such correlated performance, but quantum devices can, pushing the success rate to $\cos^2\!\tfrac{\pi}{8}\approx 85\%$. Thus, if Eve offers Alice and Bob quantum devices that beat the $75\%$ classical limit, she must concede that at least some of the output bits will be unknown to her and Alice and Bob can turn these bits into a secret key. But how many bits and how? To be specific, suppose Alice and Bob estimate the success rate $\omega$ somewhere between $0.75$ and $0.85$, then what? 

\com{We will answer this question---how many secret bits, and how---but with a deliberately light mathematical touch. The rigorous, composable security definition for quantum key distribution is due to \href{https://qit.ethz.ch/}{Renato Renner} at ETH Zurich, and is clearly laid out in his very readable \href{https://arxiv.org/abs/quant-ph/0512258}{PhD thesis}, \emph{Security of Quantum Key Distribution}. Renato pioneered many of the techniques we only sketch here---the smooth entropies and the Entropy Accumulation Theorem among them---so that is where to turn for the full story.
}

\section{Privacy amplification}
We will describe the full quantum key distribution protocol later, but let us first say a few words about the magic of turning partial secrets into almost perfect ones. It rests on evaluating parities of selected bits and on one very simple observation:
\[
\text{known}\oplus \text{unknown} = \text{unknown}.
\]
Suppose I hold two key bits $k_1$ and $k_2$, and I know that you know at most one of them---though not which one. I simply add the two bits modulo two,
\[
k = k_1 \oplus k_2,
\]
and the parity bit $k$ is guaranteed to be unknown to you. Whichever bit you happen to know, the other remains secret, and so does their sum. Two partially compromised bits have become one perfectly secret bit. This is only a toy example, but it contains the basic idea behind more elaborate techniques. The point is that the parity of a block of bits is secret as soon as just one bit in the block is secret. Provided we have an upper bound on how many bits the adversary knows, a parity taken over a large enough block must include at least one bit she does not know; if that bit is genuinely random and independent of everything she holds, the parity is unknown to her as well. This is why bounding the number of compromised bits is essential.

In the general cryptographic setting the adversary need not know the literal positions of the compromised bits in the raw key; her information may be partial, probabilistic, or even, as we shall see later, quantum. Model the raw key as a random variable $K$ taking values $k\in\{0,1\}^n$, and let $p(k)$ be the distribution describing Eve's knowledge of it. Ideally Alice and Bob would like the key to be completely unpredictable to her, that is, $p(k)$ uniform. When it is not, can they still distil a shorter string that does look uniformly random to Eve, and if so, how many such bits can they extract? The answer is yes: they can extract up to
\[
-\log_2 \max_k p(k)
\]
bits that look completely random to Eve. To see why this is the natural quantity, suppose Eve gets a single guess at the whole key. Her best strategy is to bet on the most likely value, which succeeds with probability $P_{\mathrm{guess}}=\max_k p(k)$. A peaked distribution rewards such a bet; a uniform one does not, since then every value is equally good (or equally hopeless). Extraction trades the first situation for the second: it does not lower Eve's guessing probability, but it spreads it out, so that afterwards all values of the shorter string look equally likely to her. A string of length $m=-\log_2 \max_k p(k)$ is exactly the longest one whose $2^{-m}$ uniform guessing probability matches the $\max_k p(k)$ she already had. The bar charts below illustrate this for a particular source: a biased distribution on three-bit strings (left), whose most likely outcome has probability $0.25$, is turned into the uniform distribution on two-bit strings (right), with the same guessing probability now spread evenly over all four values.

\pgfplotsset{
    probbar/.style={
        ybar, bar width=0.4cm, x=0.75cm, height=5cm,
        ylabel={Probability}, xlabel={3-bit string},
        ymin=0, ymax=0.3, xtick=data,
        symbolic x coords={000,001,010,011,100,101,110,111},
        enlarge x limits=0.08,
        x tick label style={font=\scriptsize}
    }
}
\[
\begin{tikzpicture}[scale=1,baseline=(current bounding box.center)]
\begin{axis}[probbar, title={Non-uniform, not i.i.d.}]
\addplot coordinates {
    (000,0.07) (001,0.14) (010,0.05) (011,0.25)
    (100,0.11) (101,0.16) (110,0.09) (111,0.13)};
\end{axis}
\end{tikzpicture}
\quad\longrightarrow\quad
\begin{tikzpicture}[scale=1,baseline=(current bounding box.center)]
\begin{axis}[probbar,
    symbolic x coords={00,01,10,11},
    xlabel={2-bit string},
    enlarge x limits=0.19,
    title={Uniform}]
\addplot coordinates {(00,0.25) (01,0.25) (10,0.25) (11,0.25)};
\end{axis}
\end{tikzpicture}
\]

The negative logarithm of the guessing probability is called the \emph{min-entropy}; it is the natural measure of uncertainty in the cryptographic setting,
\[
H_{\min}(K) = -\log_2 P_{\mathrm{guess}} = -\log_2 \max_k p(k) \qquad \text{(sometimes also written } H_{\infty}(K)\text{)}.
\]
We use the convention $0\log 0 = 0$ (entropy is forgiving about events that never happen) and, unless stated otherwise, logarithms are in base $2$ and entropy is measured in \emph{bits}. If Eve's uncertainty about the $n$-bit key $K$ amounts to $H_{\min}(K)=m$ bits, then Alice and Bob can extract roughly $m$ bits that are unknown to Eve.

\begin{center}
\begin{tikzpicture}
\draw[thick, fill=green!30] (0,0) rectangle (9,1);
\draw[thick, fill=red!20]   (9,0) rectangle (12,1);
\node at (4.5,0.5) {\small $H_{\min}(K)$};
\node at (10.5,0.5) {\small leaked};
\draw[decorate, decoration={brace, amplitude=5pt}, thick]
    (0,1.15) -- (12,1.15);
\node at (6,1.8) {\small $n$ raw key bits};
\draw[decorate, decoration={brace, amplitude=5pt, mirror}, thick]
    (0,-0.15) -- (9,-0.15);
\node at (4.5,-0.65) {\small $m$ bits};
\draw[decorate, decoration={brace, amplitude=5pt, mirror}, thick]
    (9,-0.15) -- (12,-0.15);
\node at (10.5,-0.65) {\small $n-m$ bits};
\end{tikzpicture}
\end{center}
Thus, once we know that $H_{\min}(K)=m$ bits, we know that the raw key retains about $m$ bits of uncertainty. We can then choose a suitable hash function---for instance, a randomly chosen $m\times n$ Toeplitz matrix, which we discuss later---and apply it to the $n$ raw bits to produce a shorter string of roughly $m$ almost secret bits.

This procedure is a special case of \emph{randomness extraction}, the general task of squeezing nearly perfect, uniform random bits out of a source that is only partly random: its bits biased or correlated, but not wholly predictable. When the imperfection is an eavesdropper's partial knowledge of a shared string, we call it \emph{privacy amplification}, to stress the cryptographic context. Using a publicly announced hash function, Alice and Bob then shorten their string into a key that is both nearly uniform and almost completely unknown to Eve.

\section*{Mathematical interlude: entropies galore}
If you have already heard of entropy, it was most likely not min-entropy but the Shannon entropy, defined as
\begin{equation}
\label{eq:shannon-def}
H(K) \;=\; -\sum_{k} p(k)\,\log p(k).
\end{equation}
Think of $-\log_2 p(k)$ as the amount of surprise associated with seeing $k$. The min-entropy captures the least-surprise case, $H_{\min}(K)=-\log_2 \max_{k} p(k)$, whereas Shannon's entropy is the average surprise---the number of bits, on average, needed to describe the random variable. Loosely speaking, Shannon entropy measures the cost of communication, min-entropy the level of security. We will mostly use min-entropy and its variants, but Shannon entropy will feature as well, when we turn to the asymptotic case of many independent rounds of the CHSH game.

\ex{Take a look again at the two probability distributions plotted at the end of the previous section. For the non-uniform source on the left, we have
\[
H(K) \approx 2.85 \ \text{bits},
\qquad
H_{\min}(K)=2 \ \text{bits}.
\]
The Shannon entropy tells us that, on average, the distribution contains
about $2.85$ bits of uncertainty. Operationally, this is the relevant quantity
for compression. If you repeatedly send one of the three-bit strings, chosen
according to this probability distribution, and you are charged per bit sent,
then it pays, in the long run, to recode the messages: assign shorter labels
to the more frequent strings, such as $011$, and longer labels to the less
frequent strings, such as $010$. With an optimal code, the average cost per
message approaches $2.85$ bits rather than $3$ bits. Shannon showed that, in
the asymptotic limit, one cannot do better than this. The min-entropy has a different operational meaning, being governed only by the most likely string. Here the best single-shot guess succeeds with probability $\max_k p(k)=0.25$, which corresponds to two bits of worst-case uncertainty. Using a suitable randomness extractor, we can turn these three-bit strings into two-bit strings that are equally likely.
}

In general $H_{\min}(K)\leq H(K)$, with equality if and only if the distribution is uniform on its support (deterministic distributions included).  In the binary case $k\in\{0,1\}$ with $p(0)=p$ and $p(1)=1-p$, the two entropies can be compared at a glance: 
\[
h(p) = -p\log_2 p - (1-p)\log_2(1-p),\qquad h_{\min}(p) = -\log_2 \max(p,\, 1-p),
\]
the \emph{binary Shannon entropy} and the \emph{binary min-entropy}, plotted below.
\[
\begin{tikzpicture}
\begin{axis}[
    width=8.5cm, height=5cm,
    xlabel={probability $p$}, ylabel={entropy (bits)},
    xmin=0, xmax=1, ymin=0, ymax=1.12,
    grid=major, samples=120, domain=0.001:0.999,
    every axis plot/.append style={line width=1pt},
]
\addplot[secondary] {-x*ln(x)/ln(2) - (1-x)*ln(1-x)/ln(2)};
\addplot[cPlum, dashed] {-ln(max(x, 1-x))/ln(2)};
\node[secondary, anchor=south east] at (axis cs:0.30,0.85) {\small $h(p)$};
\node[cPlum, anchor=north west] at (axis cs:0.55,0.40) {\small $h_{\min}(p)$};
\end{axis}
\end{tikzpicture}
\]
Both vanish at the endpoints and reach a maximum of $1$ bit at $p=\half$; otherwise $h_{\min}(p) < h(p)$.

\com{In 1948, while working at Bell Labs, Shannon sought a quantitative measure
of the uncertainty associated with a source of messages. The measure had to
capture two basic intuitions: a perfectly predictable source should have no
uncertainty, while a source whose possible messages are all equally likely
should have maximal uncertainty. The expression he arrived at had the same
form as Boltzmann's entropy in statistical mechanics. According to the
famous anecdote, John von Neumann encouraged Shannon to use the name
\emph{entropy} for two reasons: first, because the formula was essentially
the same as the one used in thermodynamics; and second, because ``nobody
really knows what entropy is, so in any argument you will always have the
advantage.'' Whether the exchange took place in exactly those words is
disputed. It is, however, much too good to discard.}

To see how dramatically the two entropies can diverge, consider the
distribution on binary strings of length $n$ in which the all-zero string
carries probability $\half$ and the remaining $2^n-1$ strings share the
other half equally, each with probability $\tfrac{1}{2(2^n-1)}$.  A short
calculation gives, for large $n$,
\[
  H_{\min}(K) = 1, \qquad H(K) \;\approx\; 1 + \frac{n}{2},
\]
so the average surprise grows without bound while the guessing problem remains trivial: a single bet on the all-zero string wins half the time, irrespective of $n$.  This is why, when privacy matters, uncertainty is measured in min-entropy rather than Shannon entropy.

Here we have tacitly assumed that $p(k)$ is the probability distribution as seen by Eve. In order to be more precise and allow for a subjective perspective by other parties, we model Eve's side information about the key by a random variable $E$ taking values $e$, with the joint probability distribution $p(k,e)$. Eve guesses outcome $k$ only after seeing $e$, in which case it is the conditional probability that matters, $p(k\mid e) = p(k,e)/p(e)$. The optimal strategy is to observe $e$ and guess the most likely value of~$k$ given $e$, which gives the overall guessing probability 
\[
P_{\mathrm{guess}}(K\mid E):= \sum_{e} p(e)\,\max_{k}\, p(k\mid e),
\]
and leads to the \emph{conditional min-entropy},

\[
H_{\min}(K\mid E)= -\log_2 P_{\mathrm{guess}}(K\mid E).
\]

It measures, in bits, the unpredictability of the source from Eve's perspective, that is, given the side information quantified by the correlated variable $E$. It tells us how many bits Alice and Bob can extract from the raw key that, to Eve, look (almost) uniformly distributed. Shannon's entropy also comes in conditional form. If $K$ and $E$ are random variables, the \emph{conditional entropy} of $K$ given $E$ is

\[
H(K\mid E) = -\sum_{k,e} p(k,e)\log p(k\mid e).
\]
It is the average uncertainty remaining about $K$ once $E$ is known.  The joint entropy of two random variables is
\[
H(K,E) \;=\; -\sum_{k,e} p(k,e)\log p(k,e),
\]
and the chain rule reads
\begin{equation}
\label{eq:chainrule}
H(K,E) \;=\; H(E) + H(K\mid E) \;=\; H(K) + H(E\mid K).
\end{equation}
The uncertainty in a pair therefore admits a two-stage accounting: learn one variable, then ask how much uncertainty remains in the other. Two limiting cases bracket the picture: if $K$ and $E$ are independent, $H(K\mid E) = H(K)$---knowing $E$ tells us nothing about $K$; and if $K$ is a function of $E$, $H(K\mid E) = 0$. The min-entropy, conditional or not, is always bounded above by the Shannon entropy. 

Last but not least, there is the quantum counterpart of the Shannon
entropy: the von Neumann entropy of Section~\ref{sec:entropy},
\[
H(\rho)=-\Tr(\rho\log_2\rho),
\]
the Shannon entropy of the spectrum of $\rho$. Recall that it vanishes for
pure states, reaches $\log_2 d$ for the maximally mixed state in $d$
dimensions, and is invariant under unitary transformations,
$H(U\rho U^\dagger)=H(\rho)$. Two further properties will matter here. It is
concave in $\rho$: $H(p_1\rho_1+p_2\rho_2)\geq p_1H(\rho_1)+p_2H(\rho_2)$
for probabilities $p_1+p_2=1$. And its operational meaning comes from
Schumacher coding, the
quantum counterpart of Shannon's source coding theorem: an i.i.d.\ source that
emits the signal state $\rho_k$ with probability $p_k$---an ensemble
$\{p_k,\rho_k\}$ with average state $\rho=\sum_k p_k\rho_k$---can be faithfully
compressed to about $H(\rho)$ qubits per signal, just as a classical source
compresses to its Shannon entropy in bits per symbol.

\ex{
Show that for a product state $\rho\otimes\sigma$, the von Neumann entropy is additive:
\[
H(\rho\otimes\sigma)=H(\rho)+H(\sigma).
\]
}

There is no standard notation for the von Neumann entropy in the literature.
It is sometimes denoted $S(\rho)$, and often, when the density operator $\rho$
pertains to a quantum system labelled $K$, we write $H(K)_\rho$ or simply
$H(K)$, with the context making clear that this is the von Neumann rather than
the Shannon entropy. In this notation the conditional von Neumann entropy
$H(K\mid E)$, in analogy with the chain rule~\eqref{eq:chainrule}, reads
\begin{equation}
\label{eq:vnchain}
H(K\mid E) = H(KE)-H(E),
\end{equation}
where $H(KE)$ is the entropy of the combined system and $H(E)$ that of its
subsystem, computed from the density operators of $KE$ and of $E$,
respectively. We will need this expression later, when a classical random variable is correlated with quantum states and we try to learn its value by performing a measurement that distinguishes between those states. The following exercise should make the idea concrete.

\ex{
Let $K$ be a classical register and let $E$ be a quantum system, jointly in the
classical--quantum state~\eqref{eq:cqstate} of Section~\ref{sec:entropy},
\[
\rho_{KE}=\sum_k p_k \,\proj{k} \otimes \rho_k .
\]
We computed the entropy of such a state in
Section~\ref{sec:entropy}: by~\eqref{eq:cqentropy},
\[
H(\rho_{KE}) = H(K) + \sum_k p_k\, H(\rho_k),
\]
where $H(K) = - \sum_k p_k\log_2 p_k$. Use this together
with~\eqref{eq:vnchain} to show that the conditional von Neumann entropy
satisfies
\begin{equation}
\label{eq:convonneu}
H(K\mid E) = H(K)-H(\rho_E)+\sum_k p_k\, H(\rho_k),
\end{equation}
where
\[
\rho_E =\sum_k p_k\,\rho_k .
\]
Now assume that a source emits qubits, each equally likely to be prepared in state $\ket{e_0}$ or $\ket{e_1}$, with $|\braket{e_0|e_1}|= c>0$, so that the two signal states are not orthogonal. Show that, by Schumacher's compression theorem, a long sequence of $n$ such qubits can be faithfully represented by only
\[
n\,h\!\left(\thalf(1+c)\right)
\]
qubits, where $h(\cdot)$ is the binary Shannon entropy. To check that this makes sense, examine the two extreme cases $c=0$ and $c=1$.
}
\com{The von Neumann entropy and its many variants fill whole textbooks, and
I shall not try to compete with them here---they are easy to find, now that
looking things up counts as a research method. If you are new to quantum
theory and start to itch at the sight of density operators, my recommendation
is \href{https://www.cambridge.org/9780521875349}{\emph{Quantum Processes,
Systems, and Information}} by Benjamin~Schumacher and
Michael~D.~Westmoreland. You may even come out of it preferring density
operators. }

\section{Secret key rate}
\label{sec:secret-key-rate}
Let us introduce a slight refinement of the min-entropy.  For a device-independent protocol, the central technical quantity that Alice and Bob must estimate is the \emph{conditional smooth min-entropy}, $H_{\min}^\epsilon(K\mid E)$. This is a softened version of the conditional min-entropy in which one is allowed to ignore very unlikely exceptional events, of total probability at most $\epsilon$. The standard min-entropy $H_{\min}$ asks:
\begin{center}
How much randomness is guaranteed in the absolute worst case? 
\end{center}
This leaves no room for error. This is operationally correct, but for long keys it is often mathematically too pessimistic. The smooth min-entropy $H^\epsilon_{\min}$ asks instead:
\begin{center}
How much randomness is guaranteed, except with failure probability $\epsilon$?
\end{center}
This is the form that matches real-world cryptographic security requirements: the protocol is allowed to fail only with some prescribed, negligibly small probability $\epsilon$. The best way to get acquainted with smooth entropies is, as always, to work through a simple example.

\subsection{Truth by example}
Consider a source that emits $1$ with probability $p>\tfrac12$ and $0$ with
probability $1-p$, and let $w$ be the Hamming weight (the number of $1$s) of a
generated $n$-bit string. A string $K\in \{0,1\}^n$ of weight $w$ has
probability $p^{w}(1-p)^{n-w}$, which grows with $w$ because $p>\tfrac12$, so
the most likely string is the all-ones string, appearing with probability
$p^n$. The bare min-entropy is therefore $H_{\min}(K)=n\log_2\tfrac1p$. For
large $n$, however, even this most likely string is wildly unlikely to occur,
because the weight $w$ is binomially distributed and concentrates around its
mean $pn$. With $p=0.9$ and $n=1000$, for instance, the all-ones string turns
up with probability $0.9^{1000}\approx 1.75\times 10^{-46}$---far smaller than
the chance that a civilisation-ending asteroid wipes us all out by tomorrow
afternoon. By Hoeffding's inequality, the probability of producing a string of
weight greater than $pn+\delta$ is
\begin{equation}
  \Pr\!\big(w-pn\ge\delta\big)\le e^{-2\delta^2/n}.
\end{equation}
Let us call this probability $\epsilon$, so that $\delta=\sqrt{\tfrac{n}{2}\ln\tfrac1\epsilon}$. Discarding the high-weight tail $\{w>pn+\delta\}$, the most probable \emph{surviving} string has weight $pn+\delta$, which gives
\begin{equation}
  H_{\min}^{\epsilon}(K)
  \ge (pn+\delta)\log_2\tfrac1p+\big((1-p)n-\delta\big)\log_2\tfrac1{1-p}
  = n\,h(p)-\delta\,\log_2\frac{p}{1-p}.
\end{equation}
Substituting $\delta$,
\begin{equation}
 H_{\min}^{\epsilon}(K)\;\ge\;
  n\,h(p)\;-\;\log_2\frac{p}{1-p}\,\sqrt{\tfrac{n}{2}\,\ln\tfrac1\epsilon}\,.
\end{equation}
The leading term is the Shannon entropy $n\,h(p)$; the correction is an
$O(\sqrt n)$ finite-size penalty, with $\epsilon$ entering only through
$\sqrt{\ln(1/\epsilon)}$. The Hoeffding estimate is loose for a binomial
source---it bounds the variance by its worst case $n/4$ rather than the
true $np(1-p)$---but the slack sits in the constant, not in the scaling,
which is all that matters here. Dividing by $n$,
\begin{equation}
\label{eq:smoothrate}
  \frac{1}{n}\,H_{\min}^{\epsilon}(K)
  \;\ge\; h(p)-\log_2\frac{p}{1-p}\,\sqrt{\tfrac{1}{2n}\,\ln\tfrac1\epsilon}
  \;\xrightarrow[\;n\to\infty\;]{}\; h(p).
\end{equation}
So, for \emph{any} fixed $\epsilon>0$, the smooth min-entropy rate climbs to
the Shannon entropy: it lifts the worst-case rate $\log_2\tfrac{1}{p}$---the
bare min-entropy, held hostage by a single all-ones spike---all the way up to
$h(p)$.

The figure below makes this visible for $p=0.9$ and $\epsilon=10^{-6}$: the
bound~\eqref{eq:smoothrate} starts at the bare min-entropy floor and climbs
steadily toward the Shannon ceiling as the block length $n$ grows.
\[
\begin{tikzpicture}
\begin{axis}[
  width=12cm, height=6.4cm,
  xlabel={block length $n$}, ylabel={entropy per bit},
  xmode=log, log basis x=10,
  ymin=0, ymax=0.55, grid=major,
  every axis plot/.append style={line width=1pt},
]
\addplot[dashed, cTeal, samples=2, domain=700:200000]{0.4690};
\node[cTeal, anchor=south] at (axis cs:5000,0.4690) {\small Shannon entropy $h(p)$};
\addplot[primary, samples=100, domain=700:200000]
        {0.4690 - 3.1699*sqrt(13.8155/(2*x))};
\node[primary, anchor=west] at (axis cs:3500,0.29)
        {\small $\tfrac1n H_{\min}^{\epsilon}(K)$, smooth};
\addplot[dotted, cPlum, samples=2, domain=700:200000]{0.1520};
\node[cPlum, anchor=north] at (axis cs:5000,0.1520)
        {\small bare $h_{\min}=\log_2(1/p)$};
\end{axis}
\end{tikzpicture}
\]
This is our first glimpse of the
\href{https://en.wikipedia.org/wiki/Asymptotic_equipartition_property}{asymptotic
equipartition property} (AEP): for many independent and identically distributed
(i.i.d.) systems the smooth min-entropy rate converges to the Shannon
entropy, or, in the quantum case, to the von Neumann entropy. The plain AEP
assumes exact i.i.d.\ behaviour, but extensions such as the Entropy
Accumulation Theorem dispense with that assumption---which is precisely what
device-independent proofs will need.

A small caveat: deleting the tail leaves a \emph{sub-normalised}
distribution, which is in fact the form in which the smooth min-entropy is
usually defined. To keep a genuine probability distribution one instead
\emph{moves} the tail mass to the low-weight end, spreading it thinly over the
exponentially many low-weight strings. Either way, the conclusion is the same.

\subsection{Asymptotic secrecy quantified}
It is the conditional smooth min-entropy that fixes, up to some correction
terms which we will discuss later, the length of the final secret key:
\begin{idea}
\begin{equation}
\label{eq:key-bits}
\text{number of secret key bits} \;\approx\; H_{\min}^\epsilon(K\mid E).
\end{equation}
\end{idea}
Here $K$ is the raw key of length $n$, $E$ represents Eve's side information about $K$, and $\epsilon$ contributes to the security parameter---roughly, the probability that the protocol fails to deliver a secure key.

The snag is that, in general, evaluating $H_{\min}^\epsilon(K\mid E)$ is a daunting task.  By definition, one has
to consider all probability distributions that are $\epsilon$-close to
the actual joint distribution of $K$ and $E$, and find the one that
maximises $H_{\min}(K\mid E)$.  This involves considerable mathematical
gymnastics. As we have just seen in the worked example, matters simplify greatly under an i.i.d.\ assumption.  Suppose the
raw key
\[
  K^n = K_1,\ldots,K_n,
\]
extracted from the key-generation rounds of the Bell experiment, can be
treated as a sequence of independent and identically distributed random
variables.  Then, for large $n$, the smooth min-entropy accumulates
approximately linearly in $n$:
\begin{equation}
\label{eq:aep}
  H_{\min}^{\epsilon}(K^n \mid E^n)
  \;\approx\; n\, H(K_i \mid E_i) \;-\; C(\epsilon)\sqrt{n},
\end{equation}
where $H(K_i\mid E_i)$ is the single-round conditional Shannon entropy. In fact, Eve's side information will be carried by quantum states, so this is really a quantum version of the conditional entropy, built from the von Neumann entropy of the mathematical interlude above. Since all rounds are identical, we write $H(K_i\mid E_i)=H(K\mid E)$. There are (at least) two nice things about this expression. First, $H(K\mid E)$ is relatively easy to evaluate; and second, in the limit of large $n$ the correction term $C(\epsilon)\sqrt{n}$ becomes negligible compared with the linear term, leaving us with the clean asymptotic secret-key rate,
\begin{equation}
\label{eq:askR}
 R \;:=\; \lim_{n\to\infty}\frac{1}{n}\,H_{\min}^{\epsilon}(K^n \mid E^n) = H(K \mid E).
\end{equation}
We derive its explicit form later; for the impatient reader, the result is
\begin{align*}
  R &\;=\; 1 - h\!\left(\tfrac{1}{2} + \tfrac{1}{2}\sqrt{16\,\omega(\omega-1)+3}\,\right) \\
    &\;=\; 1 - h\!\left(\tfrac{1}{2} + \tfrac{1}{4}\sqrt{S^{2} - 4}\,\right),
\end{align*}
where $h(\cdot)$ denotes the binary entropy function; the resulting key rate is plotted below.

\begin{center}
\begin{tikzpicture}
\begin{axis}[
  width=8.8cm, height=5.5cm,
  xlabel={success rate $\omega$},
  ylabel={key rate (bits)},
  xmin=0.745, xmax=0.860,
  ymin=0, ymax=1.06,
  xtick={0.75, 0.78, 0.81, 0.84, 0.8536},
  xticklabels={$\tfrac{3}{4}$, 0.78, 0.81, 0.84, $\cos^2\!\tfrac{\pi}{8}$},
  ytick={0, 0.25, 0.5, 0.75, 1},
  grid=both,
  minor x tick num=1,
  minor y tick num=1,
  major grid style={gray!28, thin},
  minor grid style={gray!14, very thin},
  every tick label/.append style={font=\scriptsize},
  samples=300, domain=0.75:0.8535,
]
\draw[gray!55, dashed, thin] (axis cs:0.75, 0)   -- (axis cs:0.75, 1);
\draw[gray!55, dashed, thin] (axis cs:0.8535, 0) -- (axis cs:0.8535, 1);
\addplot[secondary, very thick] {
    1 - (
        -(0.5 + 0.5*sqrt(16*x^2 - 16*x + 3))*ln(0.5 + 0.5*sqrt(16*x^2 - 16*x + 3))/ln(2)
        -(0.5 - 0.5*sqrt(16*x^2 - 16*x + 3))*ln(0.5 - 0.5*sqrt(16*x^2 - 16*x + 3))/ln(2)
    )
};
\addplot[only marks, mark=*, mark size=2.2pt, secondary!80!black]
  coordinates {(0.75, 0) (0.8535, 1)};
\end{axis}
\end{tikzpicture}
\end{center}
Thus once Alice and Bob estimate the success rate $\omega$ they can calculate the guaranteed secret key rate. As we can see the key rate climbs from zero at the classical bound $\omega=\tfrac34$ to one secret bit per round at the quantum bound $\omega=\cos^2\!\tfrac{\pi}{8}\approx 0.8536$. This compact result, due to \href{https://iopscience.iop.org/article/10.1088/1367-2630/11/4/045021}{Stefano Pironio, Antonio Ac\'in, Nicolas Brunner, Nicolas Gisin, Serge Massar, and Valerio Scarani}, came with an important caveat: the analysis assumed that the devices behave identically and independently in every run. At the time, even the most fervent advocates of device-independent cryptography had to admit that the result, neat as it was, had no direct bearing on the genuinely device-independent scenario, in which Eve can manufacture the devices as she sees fit---equipping them with quantum or classical memories that let successive outputs depend on everything that happened before.

The way out came from the work of
\href{https://www.nature.com/articles/s41467-017-02307-4}%
{Rotem Arnon-Friedman, Fr\'ed\'eric Dupuis, Omar Fawzi, Renato Renner, and Thomas Vidick}, who showed that, under suitable
assumptions, a realistic non-i.i.d.\ scenario can essentially be reduced to
the i.i.d.\ one: Eve gains nothing by correlating her strategy across rounds,
and her information can be bounded as if the rounds were i.i.d.
At the heart of their analysis lies the \emph{Entropy Accumulation Theorem}
(EAT), introduced in separate work by
\href{https://arxiv.org/abs/1607.01796}{Fr\'ed\'eric Dupuis, Omar Fawzi, and Renato Renner},
a powerful and very general tool that quantifies how entropy builds up over a
sequence of rounds. In essence, the EAT extends the AEP to processes in which
each round's output $K_i$ may depend on the entire history of earlier rounds
(though not on future ones), and shows that the conditional smooth min-entropy
still grows linearly in the number of rounds.

\com{A more detailed analysis is beyond the scope of these lectures; the
interested reader is referred to the very pedagogical book by
\href{https://doi.org/10.1007/978-3-031-03936-3}{Rotem Arnon-Friedman}, an adapted version of her
\href{https://doi.org/10.3929/ethz-b-000298420}{ETH PhD thesis}. Roughly
speaking, in the non-i.i.d.\ case the key rate $R$ is the conditional von
Neumann entropy $H(K\mid E)$ \emph{minimised} over all quantum states
compatible with the statistics Alice and Bob observe during the protocol. It is
a technical business, but Rotem explains it well---look in particular for the
discussion of \emph{min-tradeoff functions}.}

The upshot is that DIQKD security in the fully general case follows from security under the i.i.d.\ assumption, which resurrects the 2009 Pironio et al.\ rate as the genuine asymptotic key rate. This is great comfort to experimentalists: reasonable key rates can be achieved even in noisy implementations, and indeed since 2022 a number of proof-of-principle experiments have raised hopes that the most mind-boggling cryptographic scheme ever proposed may see the light of day sooner than many of us expected.

\com{We have, of course, swept a few subtleties under the carpet.  For
example, before Alice and Bob can extract a secret key, they must be
sure that they share identical binary strings.  In all practical
implementations this requires some form of error correction over a
public channel, a step we shall describe later.  We will discuss the
key distribution protocol in detail and fill in the gaps.  }

\section*{Summary}

\begin{idea}
A violation of the CHSH inequality tells Alice and Bob that
at least some of the outputs of their Bell experiment (or CHSH game)
are unknown to Eve, even if she built the devices herself. From the
observed success rate $\omega$---equivalently the CHSH value $S$---they
can lower-bound Eve's uncertainty about their outcomes. Expressed as a
min-entropy, this uncertainty is then converted, by a randomness
extractor, into a key $K$ that looks completely random to Eve, and indeed to
anyone else:
\[
\text{number of secret key bits} \;\approx\; H^\epsilon_{\min}(K\mid E),
\]
where $E$ stands for Eve's side information about $K$. The smoothing parameter
$\epsilon$ sets how cautious we are being: it lets us evaluate the min-entropy
while discarding rare events of total probability at most $\epsilon$. This
smooth min-entropy accumulates essentially linearly in the number of rounds,
\[
  H_{\min}^{\epsilon}(K\mid E)
  \;\approx\; n\, H(K\mid E) \;-\; C(\epsilon)\sqrt{n},
\]
where, in the i.i.d.\ case, $H(K\mid E)$ is the conditional Shannon or von Neumann entropy per round and $C(\epsilon)$ a fixed function of $\epsilon$. In the non-i.i.d.\ case the
same $n$-scaling holds, but the leading coefficient $H(K\mid E)$ may have to be
adjusted and need not equal any per-round entropy, since the behaviour of a
single round may not even be well defined.

\end{idea}

\section*{Notes}

\Q
Since privacy amplification and randomness extraction play such an important role in our story, let us explore them a little further. 

Recall that the parity of a subset of bits is completely unpredictable as long as at least one bit in the subset is unpredictable. Consider a randomly generated binary string, which we will call the \emph{seed}, $s_1, s_2,\ldots, s_8$, and a shorter binary string $x_1, x_2,\ldots, x_6$ representing a raw and partially compromised key. Compute three parities: start with $x_1 s_1 \oplus x_2 s_2 \oplus \cdots \oplus x_6 s_6$, then shift $x$ by one bit and compute $x_1 s_2 \oplus x_2 s_3 \oplus \cdots \oplus x_6 s_7$, then shift again and repeat. The procedure is illustrated in the diagram,
 \[
\begin{tikzpicture}[box/.style={draw, minimum size=5mm, inner sep=0pt, font=\scriptsize}]
  \foreach \shift [count=\c from 0] in {0,1,2} {
    \begin{scope}[xshift=\c*5.5cm]
      \foreach \i in {1,...,8} {
        \node[box] at (\i*0.5,0) {$s_{\i}$};
      }
      \foreach \i in {1,...,6} {
        \node[box] at ({(\i+\shift)*0.5},0.5) {$x_{\i}$};
      }
    \end{scope}
  }
\end{tikzpicture} 
\]
Let us label the resulting parity bits in the reversed order $y_3, y_2, y_1$. This allows us to express succinctly the procedure as the product of the Toeplitz matrix with the binary column vector $x = (x_1, x_2, \ldots, x_6)^{\mathsf T}$,
\[
\begin{pmatrix} y_1 \\ y_2 \\ y_3 \end{pmatrix} =
\begin{tikzpicture}[baseline=(M-2-3.base)]
  \matrix (M) [
    matrix of math nodes,
    left delimiter={(}, right delimiter={)},
    column sep=12pt, row sep=8pt,
    nodes={inner sep=2pt},
  ]
  {
    s_3 & s_4 & s_5 & s_6 & s_7 & s_8 \\
    s_2 & s_3 & s_4 & s_5 & s_6 & s_7 \\
    s_1 & s_2 & s_3 & s_4 & s_5 & s_6 \\
  };

  \begin{scope}[black!70, dotted, thick, shorten <=4pt, shorten >=4pt]
    \draw (M-1-1) -- (M-2-2);  \draw (M-2-2) -- (M-3-3);  
    \draw (M-1-2) -- (M-2-3);  \draw (M-2-3) -- (M-3-4);  
    \draw (M-1-3) -- (M-2-4);  \draw (M-2-4) -- (M-3-5);  
    \draw (M-1-4) -- (M-2-5);  \draw (M-2-5) -- (M-3-6);  
    \draw (M-2-1) -- (M-3-2);                              
    \draw (M-1-5) -- (M-2-6);                              
  \end{scope}

  \begin{scope}[on background layer]
    \draw[rounded corners=3pt, line width=0.6pt, blue!60!black, fill=lightgray!20]
      ([xshift=-3pt, yshift= 3pt] M-1-1.north west)
      -- ([xshift= 3pt, yshift= 3pt] M-1-6.north east)
      -- ([xshift= 3pt, yshift=-3pt] M-1-6.south east)
      -- ([xshift= 3pt, yshift=-3pt] M-1-1.south east)
      -- ([xshift= 3pt, yshift=-3pt] M-3-1.south east)
      -- ([xshift=-3pt, yshift=-3pt] M-3-1.south west)
      -- cycle;
  \end{scope}
\end{tikzpicture}
\; 
\begin{pmatrix} x_1 \\ x_2 \\ \vdots\\ x_6 \end{pmatrix} 
\] 
A Toeplitz matrix is a matrix that is constant along each diagonal, so an $m\times n$ Toeplitz matrix is specified by only $m+n-1$ seed bits, rather than the $mn$ bits needed for a general $m\times n$ matrix. For example, the seed $01101101$ gives the Toeplitz matrix
\[
T =
\begin{pmatrix}
1 & 0 & 1 & 1 & 0 & 1\\
1 & 1 & 0 & 1 & 1 & 0\\
0 & 1 & 1 & 0 & 1 & 1
\end{pmatrix},
\]
which (working modulo $2$) takes the raw string $x = (1,1,0,0,1,1)^{\mathsf T}$ to $y = (0,1,1)^{\mathsf T}$.

With the usual binary addition and multiplication such a matrix defines a linear hash function
\[
h_s:\{0,1\}^n \longrightarrow \{0,1\}^m,
\qquad
h_s(x)=Tx \pmod 2 .
\]

\ex{
Choosing the Toeplitz matrix at random---that is, choosing the seed $s\in\{0,1\}^{m+n-1}$ uniformly at random---yields a two-universal family of hash functions, precisely what is needed for randomness extraction and privacy amplification. The defining (universal) property is that for any two distinct inputs $x \neq x'$, with $T$ drawn uniformly at random,
\[
\Pr\bigl[\,Tx = Tx'\,\bigr] = 2^{-m};
\]
that is, two different raw strings collide under the randomly chosen hash function with no greater probability than they would under an ideal random map to $m$ bits. Show this.
}

Privacy amplification compresses a partially secret string into a shorter one that is essentially uniform and essentially independent of the eavesdropper's side information. The mathematical statement behind it is the \emph{Leftover Hash Lemma}---great name, right? Look it up. Suppose your estimate shows that the adversary, Eve, knows at most $n-k$ bits of the key, that is, $H_{\min}(X\mid E) = k$. Choose a target length $m < k$, pick a random binary seed of length $n+m-1$, turn it into an $m\times n$ Toeplitz matrix, and apply that matrix to your raw key to hash it down to $m$ bits. The Leftover Hash Lemma assures you that the resulting $m$-bit key is $\varepsilon$-close to uniform, with
\[
\varepsilon \;\approx\; 2^{\,-\frac{1}{2}(k - m)}.
\]
Equivalently, the number of nearly uniform bits you can safely extract is
\[
m \;\approx\; k \;-\; 2\log\!\bigl(1/\varepsilon\bigr),
\]
as illustrated in the diagram below.

\begin{center}
\begin{tikzpicture}[scale=0.8]
\draw[thick, fill=green!30] (0,-2) rectangle (9,-1);
\draw[thick, fill=red!20] (9,-2) rectangle (12,-1);
\node at (4.5, -1.5) {\small min-entropy $k$};
\node at (10.5, -1.5) {\small Eve's info};
\node at (6, -0.2) {$n$ bits of raw key};
\draw[decorate, decoration={brace, amplitude=5pt, mirror}, thick]
    (0,-2.2) -- (9,-2.2);
\node at (4.5, -2.8) {$k$ bits};
\draw[decorate, decoration={brace, amplitude=5pt, mirror}, thick]
    (9,-2.2) -- (12,-2.2);
\node at (10.5, -2.8) {\small $n-k$};
\draw[thick, fill=green!60] (0,-4.4) rectangle (7,-3.4);
\draw[thick, fill=gray!30, pattern=north east lines] (7,-4.4) rectangle (9,-3.4);

\node at (3.5, -3.9) {\small secret bits};
\node at (8, -3.9) {\small cost};

\draw[decorate, decoration={brace, amplitude=5pt, mirror}, thick]
    (0,-4.6) -- (7,-4.6);
\node at (3.5, -5.2) {$m \approx k - 2\log(1/\varepsilon)$ bits};

\draw[decorate, decoration={brace, amplitude=5pt, mirror}, thick]
    (7,-4.6) -- (9,-4.6);
\node at (8, -5.2) {\small $2\log(1/\varepsilon)$};
\end{tikzpicture}
\end{center}

\Q Is the epsilon in the smooth min-entropy $H_{\min}^\epsilon(K\mid E)$ and the epsilon used for hashing in the Leftover Hash Lemma the same quantity?

No. They are not the same epsilon. These are two different parameters that should not be confused.  A clean way to write the leftover-hash statement is
\[
m
\lesssim
H_{\min}^{\epsilon_{\rm s}}(K\mid E)
-
2\log\frac{1}{\epsilon_{\rm pa}}
\]
where $\epsilon_{\rm s}$ controls how much smoothing is allowed in estimating the entropy of the raw key, while $\epsilon_{\rm pa}$ controls how close the hashed key is to uniform and independent of Eve. The final secrecy error is then, up to convention-dependent constants,
\[
\epsilon_{\rm sec}
\lesssim
\epsilon_{\rm s}+\epsilon_{\rm pa}.
\]

\Q What does it mean to be $\epsilon$-secure?

The security parameter $\epsilon$ is the price we pay for being honest about uncertainty. It quantifies how often the protocol may fail---through statistical fluctuations, imperfect error correction, or residual information leaking to Eve. One does not eliminate the risk; one simply pushes it down to, say, $10^{-12}$, which is small enough for most practical purposes. In words: ``there is a one-in-a-trillion chance that the key we just generated is already known to Eve.'' Should we really hyperventilate about such a glitch? It corresponds to a device that produces a fresh perfect key once a second and fails only once in about $30{,}000$ years. To put that on the human timescale: $30{,}000$ years ago, our ancestors were still painting mammoths on cave walls. Even if your key turns out to be compromised for one second in that entire span of human history, I would, for all practical purposes, call it secure---but you are free to make your own judgement.

Each step in the protocol introduces its own small failure probability---statistical fluctuations in parameter estimation, errors in reconciliation, imperfect hashing during key extraction---and these contributions add up (via a union bound) to the overall $\epsilon$. One can make the protocol arbitrarily secure, but only at a price: a smaller $\epsilon$ means either a shorter final key, or more raw bits to draw it from.

\Q Any other randomness extractors apart from Toeplitz matrices?

Of course, there are many of them and there is a vast literature on the subject. In general, a (seeded) randomness extractor is a function
\[
\mathrm{Ext} : \{0,1\}^n \times \{0,1\}^d \to \{0,1\}^m
\]
that takes output from a weak random source $a \in \{0,1\}^n$  and a short uniform seed $S \in \{0,1\}^d$, and produces an $m$-bit output that is $\epsilon$-close to uniform in statistical distance. Recall that two distributions $p(a)$ and $q(a)$ are \emph{$\epsilon$-close} if $
  \tfrac{1}{2}\sum_{a\in\{0,1\}^n} |p(a)-q(a)|\leq\epsilon$. No test can distinguish between the two with probability of success greater than $\tfrac{1}{2}(1 + \epsilon)$.

Random Toeplitz matrices form a two-universal family of hash functions and
therefore give strong seeded extractors by the Leftover Hash Lemma.  They are
not seed-optimal: specifying an $m\times n$ Toeplitz matrix requires $n+m-1$
random bits.  Their advantage is instead practical simplicity, fast
implementation, and quantum-proof security for privacy amplification.

Trevisan-type and Guruswami--Umans--Vadhan extractors are more sophisticated explicit extractors with much shorter seeds, typically polylogarithmic in the input length. They are therefore more natural in randomness-expansion settings, where the seed is a scarce resource.

\Q \href{https://en.wikipedia.org/wiki/John_von_Neumann}{John von Neumann}, one of the pioneers of quantum theory and computer science and many other things, devised an elegant ``trick'' to extract pure randomness from a flawed source. Suppose we have a source of i.i.d.\ bits, but the probabilities of~$0$ and~$1$, denoted $p$ and $q=1-p$ respectively, are not equal. The extractor processes the bits in pairs:
\[
\underbrace{(01)}_{pq}\underbrace{(00)}_{p^2}\underbrace{(10)}_{pq}\underbrace{(01)}_{pq}\underbrace{(00)}_{p^2}\underbrace{(10)}_{pq}\underbrace{(10)}_{pq}\underbrace{(11)}_{q^2} \longrightarrow 01011
\]
if a pair is $01$ it outputs $0$, if it is $10$ it outputs $1$, and if it is $00$ or $11$ it discards the pair and produces no output. Since $\Pr(01)=\Pr(10)=pq$, the two output values occur with equal probability. Conditioned on producing an output, the resulting bit is therefore
\emph{perfectly uniform}, independently of the bias $p$. The price to pay is efficiency: many input bits are discarded, especially
when the bias is strong. Any ideas on how to improve the efficiency of
this extraction?

\Q
Show that if you have two independent bits, $X_1$ and $X_2$, the output $Y = X_1 \oplus X_2$ is never more biased than either input. Show that when we take a parity of bits from an independent-bit source, $Y=X_1 \oplus X_2 \oplus\cdots\oplus X_n$, the result approaches an unbiased coin flip exponentially fast. 

\newpage


\part[{
  \vspace{2.2em}
  \begin{center}
   \includegraphics[width=0.6\textwidth]{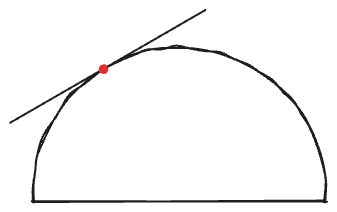}
  \end{center}
  \begin{center}
 \begin{minipage}{0.85\textwidth}
  \itshape\small
\end{minipage}
\end{center}
}]{On the importance of being extreme}

\section{Boris Tsirelson and his behaviour(s)}
\label{sec:tsirelson}

We will return to device-independent key distribution and randomness
certification shortly, but first let us make a detour that will help us
understand the essence of device independence---the unusual property by
which the statistics of inputs and outputs tell us what is going on inside
the boxes.

Assuming that the devices behave in the same manner in each round, the
so-called i.i.d.\ assumption, Alice and Bob can estimate the conditional
probability distribution
\[
P(a,b \mid x,y).
\]
Following terminology introduced by
\href{https://en.wikipedia.org/wiki/Boris_Tsirelson}{Boris Tsirelson}, we
will often refer to $P(a,b\mid x,y)$ simply as a \emph{behaviour}, although
we may also use related terms such as correlations, strategy, or scenario.
Here we focus on the minimal Bell scenario, denoted $(2,2,2)$: two parties,
two possible inputs for each party, and two possible outputs for each
input. It is the most extensively studied Bell scenario, and it is fully
sufficient for our purposes.

\begin{idea}
In physics the i.i.d.\ assumption is a natural idealisation: we prepare what we take to be the same system, perform the same measurement, and read off probabilities, expectation values, and error bars from many repetitions, treated as independent samples of one and the same process. In cryptography, however, we are \emph{not} entitled to it. The devices may have been built by the adversary; they may carry memory and adapt from one use to the next, so the output in round $i$ can depend on the entire earlier transcript---and on quantum information hidden inside the boxes. The honest object is then a conditional behaviour,
\[
P_i(a,b\mid x,y,\mathrm{past}).
\]
For now we will work under the i.i.d.\ assumption, but keep this caveat in mind: the adversarial setting will eventually force us into the non-i.i.d.\ case. The good news, to which we return later, is that under mild assumptions the general sequential analysis can be reduced to something essentially as simple as the i.i.d.\ one.
\end{idea}

Our aim is to identify behaviours that have self-testing properties, i.e.\
behaviours for which the conditional probabilities---or some linear
combination of them---tell us how the statistics are generated, what is
going on inside the boxes. We will take a geometric approach. First we
will represent behaviours as real vectors and define three important
classes of them: no-signalling behaviours, quantum behaviours, and local
behaviours, the last meaning those admitting a local hidden-variable
description. Each of these classes forms a convex set in the vector space.

The no-signalling and local sets are comparatively easy to characterise:
both are polytopes, with the local polytope sitting as a proper subset of
the no-signalling polytope. We will focus on the quantum set, which is
also convex, but whose boundary is anything but simple. As in any convex
set, all the interesting stuff is on the boundary.

An interior behaviour can be written, usually in many different ways, as a
convex combination of behaviours on the boundary. The boundary, and in
particular its extreme points, therefore carries the essential information
about the set. By an extreme point we mean a point that cannot be written as
a non-trivial convex combination of other behaviours in the set.

For example, in the diagram below, the points $A,B,C,D$ and $E$ are extreme,
whereas $F$ and $G$ are not. Both can be written as convex combinations of
other points in the set; for $G$ this can be done in many different ways.
Point $F$ is more subtle: it lies on the boundary, but on a flat segment of
it, so it can be expressed as a convex combination of $A$ and $B$. Lying on
the boundary is therefore not enough to be extreme. Operationally, any such
non-extreme behaviour can be realised by choosing, with prescribed
probabilities, one of the behaviours appearing in its convex decomposition.

\[
\begin{tikzpicture}[
  scale=1.1,
  pt/.style    = {circle, fill=black,         inner sep=1.6pt},
  ept/.style   = {circle, fill=red!85!black,  inner sep=1.8pt},
  chord/.style = {densely dashed, gray!60},
  every label/.style = {font=\small}
]
  \draw[thick] (-2,0) arc[start angle=180, end angle=0, radius=2] -- cycle;

  \coordinate (A) at (-2,0);
  \coordinate (B) at ( 2,0);
  \coordinate (C) at (65:2);
  \coordinate (E) at (130:2);
  \coordinate (F) at (0.5,0);
  \coordinate (G) at (-0.309, 1.077);
  \coordinate (L) at (-1.685, 1.077);
  \coordinate (R) at ( 1.685, 1.077);
  \coordinate (D) at (-0.858, 1.807);

  \draw[chord] (A) -- (C);
  \draw[chord] (B) -- (E);
  \draw[chord] (L) -- (R);
  \draw[chord] (F) -- (D);

  \node[pt, label={below:$A$}]       at (A) {};
  \node[pt, label={below:$B$}]       at (B) {};
  \node[pt, label={above right:$C$}] at (C) {};
  \node[pt, label={above left :$E$}] at (E) {};
  \node[pt, label={below:$F$}]       at (F) {};
  \node[pt, label={above left:$D$}]  at (D) {};
  \node[pt, label={above:$G$}] at (G) {};
  \node[pt] at (L) {};
  \node[pt] at (R) {};
\end{tikzpicture}
\]

Extreme quantum behaviours are special because they are rigid. Under
suitable conditions, their quantum realisations are unique up to local isometries and relabellings, which we mentioned earlier. Thus, once the observed statistics tell us that the boxes realise an extreme behaviour,
we have essentially identified the quantum mechanism inside them. We do
not open the boxes; we infer their relevant internal structure from the
statistics alone. This is the idea of self-testing. The boxes, by
producing sufficiently sharp statistics, certify themselves. Let us now
add some mathematics to this intuitive narrative.

\subsection{Input-output probabilities}

It is often convenient to arrange all $16$ conditional probabilities $P(a,b\mid x,y)$ into a $4 \times 4$ matrix so that the structure of the behaviour is visible at a glance. For example, here are three matrices which represent three very different behaviours,
 \begin{equation}
 \label{eq:dqnbehaviours}
 \setlength{\arraycolsep}{4pt}
D= \left[
 \begin{array}{cc|cc}
 0 & 0 & 0 & 0  \\
 1 & 0 & 0 & 1 \\
\hline
 1 & 0 & 0 & 1  \\
 0 & 0 & 0 & 0 \\
 \end{array}
 \right],
  \quad
 Q= \half \left[
 \begin{array}{cc|cc}
 c & s & c & s  \\
 s & c & s & c \\
\hline
 c & s & s & c  \\
 s & c & c & s \\
 \end{array}
 \right],
 \quad
 S= \half \left[
 \begin{array}{cc|cc}
 1 & 0 & 1 & 0  \\
 0 & 1 & 0 & 1 \\
\hline
 1 & 0 & 0 & 1  \\
 0 & 1 & 1 & 0 \\
 \end{array}
 \right],
\end{equation}
where in the \(Q\) matrix we put \(c=\cos^{2}\!\bigl(\tfrac{\pi}{8}\bigr)\) and
\(s=\sin^{2}\!\bigl(\tfrac{\pi}{8}\bigr)\). The matrix \(D\) describes a deterministic strategy in which each box produces a fixed output for every possible input. The four sub-matrices correspond to the four input combinations: the top-left shows that inputs $x=0,\, y=0$ always yield outputs $a=1,\, b=0$; the top-right, that $x=0,\, y=1$ yields $a=1,\, b=1$; the bottom-left, that $x=1,\, y=0$ yields $a=0,\, b=0$; and the bottom-right, that $x=1,\, y=1$ yields $a=0,\, b=1$. Each box responds only to its local input: Alice's box evaluates the Boolean function $a(0)=1,\, a(1)=0$ and Bob's box $b(0)=0,\, b(1)=1$. The matrix \(Q\) denotes the canonical quantum behaviour, in which the outputs are the results of measurements on maximally entangled qubits; we will study it in detail later on. While $D$ and $Q$ can both be implemented in a lab, the third behaviour, $S$, cannot---but it serves as a very useful mathematical reference. For one thing, as you can easily verify, its inputs and outputs satisfy the CHSH condition $a\oplus b = xy$. These three behaviours will reappear many times; for now we present them only as mathematical examples.

Given conditional probabilities $P(a,b\mid x,y)$, we can calculate all kinds of other probabilities, including the success rate in the CHSH game,
\newcommand{\hc}{orange!40} 
\begin{align*}
\omega = \frac{1}{4}\sum_{\substack{a,b,x,y \\ a \oplus b = xy}} P(a,b\mid x,y)
= \setlength{\arraycolsep}{5pt}
\frac{1}{4}\sum_{\colorbox{\hc}{$\bullet$}}\; \left[
\begin{array}{cc|cc}
\cellcolor{\hc} \bullet &           \bullet & \cellcolor{\hc} \bullet &           \bullet \\
           \bullet & \cellcolor{\hc} \bullet &            \bullet & \cellcolor{\hc} \bullet \\
\hline
\cellcolor{\hc} \bullet &            \bullet &            \bullet & \cellcolor{\hc} \bullet \\
           \bullet & \cellcolor{\hc} \bullet & \cellcolor{\hc} \bullet &            \bullet \\
\end{array}
\right].
\end{align*}
Here the prefactor $\tfrac{1}{4}$ indicates that each input pair $(x,y)$ is chosen with equal probability and the last expression is the sum of the highlighted entries in the $P(a,b\mid x,y)$ matrix. As you can easily check, they give the following success rates:
\[
\omega_D=\frac{3}{4}, \qquad \omega_Q=\cos^{2}\!\bigl(\tfrac{\pi}{8}\bigr), \qquad \omega_S=1.
\]
The success rate $\omega$ for any behaviour $P$ can be written as
\begin{equation}
\label{eq:prodSP}
\omega = \tfrac{1}{2}\sum_{ij} S_{ij}P_{ij}  = \tfrac{1}{2}\Tr(S P)=  \tfrac{1}{2} (S |P),
\end{equation}
where matrix $S$ represents the CHSH behaviour. This expression tells us that the success rate $\omega$ of behaviour $P$ depends on its overlap with the CHSH behaviour $S$, quantified by the (Hilbert--Schmidt) inner product, $(S |P)=\Tr(S^T P)$.

Needless to say, not just any $16$ numbers form a valid behaviour. To begin with, a legitimate behaviour must satisfy the basic mathematical constraints of \emph{positivity} and \emph{normalisation}:
\begin{equation}
\label{eq:posnorm}
  P(a,b \mid x,y) \ge 0,
  \qquad
  \sum_{a,b} P(a,b \mid x,y) = 1 \quad \text{for all } x,y.
\end{equation}
But there are other constraints imposed by physics rather than mathematics. What are they?  

\subsection{No-signalling behaviours} 
Throughout these lectures we restrict attention to behaviours satisfying the \emph{no-signalling} constraints. No matter which inputs they choose, Alice and Bob should not be able to use their boxes to transmit information to each other. Operationally, this means that Alice's marginal statistics must not depend on Bob's input, and vice versa:
\begin{align*}
\sum_b P(a,b\mid x,y) \;&=\; \sum_b P(a,b\mid x,y') = P(a\mid x) \qquad \text{for all } a,x,y,y',\\
\sum_a P(a,b\mid x,y) \;&=\; \sum_a P(a,b\mid x',y) = P(b\mid y)\qquad \text{for all } b,y,x,x'.
\end{align*}
When these equalities hold, the common value on each line defines an unambiguous marginal, which we denote by $P(a\mid x)$ and $P(b\mid y)$ respectively. If either equality were to fail, one party could read off the other's input from the statistics of their own outcomes, and in a relativistic setting this would amount to faster-than-light signalling.

Together with normalisation, the no-signalling constraints reduce the
sixteen conditional probabilities $P(a,b\mid x,y)$ to eight independent
parameters. The standard choice is to use the four local
\emph{marginals} $\av{A_x}$ and $\av{B_y}$, together with the four
\emph{correlators} $\av{A_x B_y}$, defined by
\begin{idea}
\begin{align}
\label{eq:marginal_A}
\av{A_x}     &\mathrel{:=} P(a{=}0 \mid x) - P(a{=}1 \mid x), \\
\label{eq:marginal_B}
\av{B_y}     &\mathrel{:=} P(b{=}0 \mid y) - P(b{=}1 \mid y), \\
\label{eq:correlator-def}
\av{A_x B_y} &\mathrel{:=} P(a{=}b \mid x,y) - P(a{\ne}b \mid x,y).
\end{align}
\end{idea}
Each of these eight quantities is a difference of two probabilities and
therefore lies in $[-1,1]$.

The marginals describe the local response of each box: $\av{A_x}=0$
means that Alice's box outputs $0$ and $1$ with equal probability on
input $x$, while $\av{A_x}=\pm 1$ means the output is deterministic
($0$ or $1$, respectively). The same applies to $\av{B_y}$ for Bob.
The correlators measure how the two outputs are related for a given
pair of inputs: $\av{A_xB_y}=0$ corresponds to uncorrelated outputs,
$\av{A_xB_y}=+1$ to outputs that always agree, and $\av{A_xB_y}=-1$
to outputs that always disagree. Together, marginals and correlators
give a complete description of any no-signalling behaviour.
We collect them into a vector in $\mathbb{R}^8$,
\[
\vec P = \bigl(\av{A_0},\av{A_1},\av{B_0},\av{B_1},\;
\av{A_0B_0},\av{A_0B_1},\av{A_1B_0},\av{A_1B_1}
\bigr),
\]
and will often drop the arrow, writing simply $P$ when no confusion
can arise.

We shall leave it as a simple exercise to show that, in terms of the marginals and correlators, the conditional probabilities of a no-signalling behaviour can be written as

\begin{idea}
\begin{equation}
\label{eq:behavpar}
P(a,b\mid x,y) = \tfrac{1}{4}\bigl[\,1 + (-1)^a\,\av{A_x} + (-1)^b\,\av{B_y} + (-1)^{a+b}\,\av{A_x B_y}\,\bigr],
\end{equation}
\end{idea}
with $a,b,x,y\in\{0,1\}$.

\com{The map from the $16$-dimensional space of conditional probabilities $P(a,b\mid x,y)$ to the $8$-dimensional space of marginals and correlators is linear but not isometric, so lengths and angles are not preserved. For instance, the CHSH winning probability obeys
\[
\omega \;=\; \tfrac{1}{2}(S\,|\,P) \;=\; \tfrac{1}{2} + \tfrac{1}{8}\, \vec S\cdot \vec P,
\]
where $(S\,|\,P)$ denotes the Hilbert--Schmidt product (Eq.~\eqref{eq:prodSP}) and $\vec S\cdot \vec P$ the ordinary inner product in $\mathbb{R}^{8}$, with $\vec S = (0,0,0,0,\,1,1,1,-1)$.}

\begin{example}
The three behaviours $D$, $Q$, and $S$ from
Eq.~\eqref{eq:dqnbehaviours} can be displayed in two equivalent forms:
as the $4\times 4$ tables of conditional probabilities
$P(a,b\mid x,y)$ used previously, or as the corresponding
$\mathbb{R}^{8}$ vectors of marginals and correlators introduced above.
\begin{equation*}
 \setlength{\arraycolsep}{4pt}
 \renewcommand{\arraystretch}{1.1}
 \begin{array}{c@{\hspace{2em}}c@{\hspace{2em}}c}
   D & Q & S \\[0.4em]
   \left[\begin{array}{cc|cc}
     0 & 0 & 0 & 0 \\
     1 & 0 & 0 & 1 \\ \hline
     1 & 0 & 0 & 1 \\
     0 & 0 & 0 & 0
   \end{array}\right]
 &
   \tfrac{1}{2}\!\left[\begin{array}{cc|cc}
     c & s & c & s \\
     s & c & s & c \\ \hline
     c & s & s & c \\
     s & c & c & s
   \end{array}\right]
 &
   \tfrac{1}{2}\!\left[\begin{array}{cc|cc}
     1 & 0 & 1 & 0 \\
     0 & 1 & 0 & 1 \\ \hline
     1 & 0 & 0 & 1 \\
     0 & 1 & 1 & 0
   \end{array}\right]
 \\[2.5em]
   \bigl(-1,\,1,\,1,\,-1,\,-1,\,1,\,1,\,-1\bigr)
 &
   \tfrac{1}{\sqrt{2}}\bigl(0,\,0,\,0,\,0,\,1,\,1,\,1,\,-1\bigr)
 &
   \bigl(0,\,0,\,0,\,0,\,1,\,1,\,1,\,-1\bigr)
 \end{array}
\end{equation*}
In each table the rows are indexed by $(x,a)$ and the columns by
$(y,b)$, with both pairs running through $00,01,10,11$; the dividing
lines separate the four input combinations $(x,y)$. The vectors below
list the eight components in the order
$\bigl(\av{A_0},\av{A_1},\av{B_0},\av{B_1},\av{A_0B_0},\av{A_0B_1},\av{A_1B_0},\av{A_1B_1}\bigr)$.
In what follows we will work mostly with marginals and correlators,
returning to the conditional probabilities only when it is more
convenient.
\end{example}

\subsection{Quantum behaviours} Alice and Bob may design their boxes as they see fit. If they master
quantum technology, the two boxes may produce outputs by performing
measurements on quantum systems stored inside them. According to quantum
theory, if the boxes contain some ``stuff'' in a joint quantum state
described by a density operator $\rho$ on
$\mathcal{H}_A\otimes\mathcal{H}_B$, and if the boxes are probed by
local measurements with POVM elements $M_a^x$ on Alice's side and
$M_b^y$ on Bob's, then the resulting behaviour is
\begin{equation}
\label{eq:qb}
P(a,b\mid x,y)
=
\Tr\!\bigl(\rho\, M_a^x \otimes M_b^y\bigr).
\end{equation}
Here $\mathcal{H}_A$ and $\mathcal{H}_B$ are the Hilbert spaces
associated with Alice's and Bob's boxes, respectively. The measurement
operators satisfy
\[
  M_a^x \ge 0,\qquad \sum_a M_a^x=\id_A,
  \qquad
  M_b^y \ge 0,\qquad \sum_b M_b^y=\id_B,
\]
for every choice of inputs $x$ and $y$. We make no assumption about the
Hilbert-space dimensions, nor about the internal structure of the boxes.
This allows us to invoke
\href{https://en.wikipedia.org/wiki/Naimark\%27s_dilation_theorem}
{Naimark's dilation theorem}: any POVM can be realised as a projective
measurement on a larger Hilbert space. Thus, when convenient, we may take
the measurement operators $M_a^x$ and $M_b^y$ to be projectors without
loss of generality. For a binary POVM the dilation is especially simple,
requiring only a single ancillary qubit; see Note~\ref{q:povm-dilation} in \emph{About density operators and quantum channels}.

\[
\begin{tikzpicture}[scale=0.5]
  \tikzset{
    round/.style={circle, draw=black, thick, minimum size=1cm, text centered},
    block/.style={draw=black, thick, minimum size=1.5cm, text centered}}
  \node (A)  [round] {$A_x$};
  \node (AB) [block] {};
  \node (B)  [round, right=of A, xshift=3.5cm] {$B_y$};
  \node (BB) at (B) [block] {};
  \node (X)  [above=of A] {};
  \node (Y)  [above=of B] {};
  \node (AX) [below=of A] {};
  \node (BY) [below=of B] {};
  \path[->] (A) edge[dotted, <->] node[scale=1.3, pos=0.5, fill=white] {$\rho$} (B);
  \path[->]
    (AB) edge[<-] node[scale=1.3, pos=0.9, fill=white] {$x$} (X)
    (AB) edge node[scale=1.3, pos=1.45, fill=white] {$A=(-1)^a$} (AX)
    (BB) edge[<-] node[scale=1.3, pos=0.9, fill=white] {$y$} (Y)
    (BB) edge node[scale=1.3, pos=1.45, fill=white] {$B=(-1)^b$} (BY);
\end{tikzpicture}
\]

It is convenient to introduce the observables
\begin{equation}
\label{eq:abobs}
A_x = M_0^x - M_1^x, \qquad B_y = M_0^y - M_1^y,
\end{equation}
which fully characterise the measurements on each side. They are Hermitian involutions ($A_x^2 = B_y^2 = \id$), hence unitary, with eigenvalues $\pm 1$ labelling the two outcomes. We call the triple $(\rho, A_x, B_y)$ a \emph{quantum realisation} of the behaviour $P(a,b\mid x,y)$. The marginals and correlators then read
\begin{align*}
\av{A_x}     &= \Tr\!\bigl(\rho\, A_x \otimes \id\bigr) = \bra{\psi} A_x \otimes \id \ket{\psi},\\
\av{B_y}     &= \Tr\!\bigl(\rho\, \id \otimes B_y\bigr) = \bra{\psi} \id \otimes B_y \ket{\psi},\\
\av{A_x B_y} &= \Tr\!\bigl(\rho\, A_x \otimes B_y\bigr) = \bra{\psi} A_x \otimes B_y \ket{\psi},
\end{align*}
the right-hand side specialising to the pure-state case $\rho = \proj{\psi}$. Quantum behaviours are automatically no-signalling: summing the trace formula~\eqref{eq:qb} over $b$ replaces $\sum_b M_b^y$ by the identity, leaving $P(a\mid x)$ independent of $y$, and similarly for Bob. They thus live inside the eight-dimensional set of no-signalling vectors introduced above.

\subsection{Local behaviours} If the world were to behave according to a local hidden-variable (LHV) model, as Einstein would have loved, then the behaviour of the two boxes would have to be of the form
\begin{equation}
\label{eq:lhvb}
P(a,b \mid x,y) = \sum_\lambda p(\lambda)\, P_\lambda(a \mid x)\, P_\lambda(b \mid y),
\end{equation}
where $\lambda$ is a random variable with $\sum_\lambda p(\lambda) = 1$, and $P_\lambda(a \mid x)$ and $P_\lambda(b \mid y)$ are the local response functions of Alice's and Bob's boxes, respectively. Probability distributions of this form are called \emph{local}. In the LHV world the only way Alice's and Bob's boxes can exhibit correlations without communication is through shared randomness established beforehand. This shared randomness is captured by the hidden variable $\lambda$, which is drawn from the distribution $p(\lambda)$ before the experiment. 

\[
\begin{tikzpicture}[scale=0.5]
  \tikzset{
    round/.style={circle, draw=black, thick, minimum size=1cm, text centered},
    block/.style={draw=black, thick, minimum size=1.5cm, text centered}}
  \node (A)  [round] {$A$};
  \node (AB) [block] {};
  \node (B)  [round, right=of A, xshift=3.5cm] {$B$};
  \node (BB) at (B) [block] {};
  \node (X)  [above=of A] {};
  \node (Y)  [above=of B] {};
  \node (AX) [below=of A] {};
  \node (BY) [below=of B] {};
  \path[->] (A) edge[dotted, <->] node[scale=1.3, pos=0.5, fill=white] {$\lambda$} (B);
  \path[->]
    (AB) edge[<-] node[scale=1.3, pos=0.9, fill=white] {$x$} (X)
    (AB) edge node[scale=1.3, pos=1.45, fill=white] {$a_\lambda (x)$} (AX)
    (BB) edge[<-] node[scale=1.3, pos=0.9, fill=white] {$y$} (Y)
    (BB) edge node[scale=1.3, pos=1.45, fill=white] {$b_\lambda (y)$} (BY);
\end{tikzpicture}
\]

Moreover, it was shown by \href{https://en.wikipedia.org/wiki/Arthur_Fine}{Arthur Fine} that the randomness in local responses $P_\lambda(a \mid x)$ and $P_\lambda(b \mid y)$ can always be absorbed into $p(\lambda)$, which then simply selects which deterministic behaviour is ``active'' in a given round of the experiment,
\begin{equation}
\label{eq:lhvd}
P(a,b \mid x,y) = \sum_\lambda p(\lambda)\, D_\lambda(a \mid x)\, D_\lambda(b \mid y),
\end{equation}
where both  $D_\lambda(a \mid x)$ and  $D_\lambda(b \mid y)$ take the value $1$ when $a=a(x)$ and $b=b(y)$, respectively, and are zero otherwise. We provide a brief explanation of Fine's theorem in Section~\ref{sec:finethm}. 

In the $(2,2,2)$ scenario each deterministic behaviour corresponds to a pair of Boolean functions $a(x)$ and $b(y)$ evaluated by Alice's and Bob's boxes. There are exactly $2^4 = 16$ of them, and we label the corresponding behaviours $D_1,\dots,D_{16}$. Switching to the marginals and correlators, we see that they all take values $\pm 1$, 
\[
A_x=(-1)^{a(x)}\quad \text{and}\quad  B_y= (-1)^{b(y)}
\]
 with the correlators being products of the corresponding marginals. 
\[
D_i = (A_0, A_1, B_0, B_1, A_0 B_0, A_0 B_1, A_1 B_0, A_1 B_1),
\]

All other local behaviours are convex combinations of these $16$ deterministic behaviours,
\begin{equation}
\label{eq:lconvex}
P \;=\; \sum_{k=1}^{16} p_k\, D_k, \qquad p_k\ge 0,\quad \sum_{k=1}^{16} p_k = 1.
\end{equation}

Last but not least, all local behaviours are no-signalling and may be viewed as special cases of quantum behaviours with the density operator $\rho = \sum_\lambda p(\lambda)\, \rho^{(\lambda)}_A \otimes \rho^{(\lambda)}_B$.

In summary, we have no-signalling behaviours $\mathcal{N}$, quantum behaviours $\mathcal{Q}$, and local behaviours $\mathcal{L}$ with obvious inclusions
\[
\mathcal{L} \subseteq \mathcal{Q} \subseteq \mathcal{N}.
\]
In fact, these inclusions are strict.

\section{Bell functionals}
\label{sec:bell-functionals}
A real linear functional acting on a behaviour~$\vec P$ assigns to it a real
number: a linear combination of the eight components of~$\vec P$. We may
therefore write it as a scalar product $\vec F\cdot \vec P$. Such a
functional is called a \emph{Bell functional}. Geometrically, the vector~$\vec F$ defines a family of parallel hyperplanes, all perpendicular to~$\vec F$. Each hyperplane consists of those
behaviours~$\vec P$ for which the Bell expression has a fixed value,
$\vec F\cdot \vec P = c$. Thus an inequality such as
$\vec F\cdot \vec P \leq c$, or $\vec F\cdot \vec P \geq c$, simply selects
one of the two half-spaces bounded by the corresponding hyperplane.

\[
\begin{tikzpicture}[scale=1]
\begin{scope}[rotate=-30]
\filldraw[blue!20, opacity=0.5] (-2,-2) rectangle (2,0.5);
\draw [thick, ->] (0,-2)--(1.7,0.4);
\foreach \y in {-1.5, -1, -0.5, 0, 0.5, 1, 1.5} {\draw[thin] (-2,\y) -- (2,\y);}
\draw [thick, ->, red] (0,-2)--(0,1.4) node [above,yshift=5] {$\vec F$};
\draw[thick,black] (-2,0.5) -- (2,0.5) node[right,xshift=5] {$\vec F \cdot \vec P = c$};
\fill[black] (1.8,0.5) circle (2.5pt) node [above,xshift=1,yshift=2] {$\vec P$};
\node at (2,-0.5) [right,xshift=5] {$\vec F \cdot \vec P < c$};
\node at (2, 1.5) [right,xshift=5] {$\vec F \cdot \vec P > c$};
\node[dot, minimum size=1.5mm, label=below:{}]  (O) at (0,-2) {};
\end{scope}
\begin{scope}[xshift=8cm,yshift=-0.3cm]
\filldraw[blue!20, opacity=0.5] (-2,-1.5) rectangle (2,0.5);
\foreach \y in {-2, -1, -0.5, 0, 0.5, 1, 1.5} {\draw[thin] (-2,\y) -- (2,\y);}
\draw [thick, ->, red] (0,-0.5)--(0,1.4) node [above,yshift=5] {$\vec S$};
\draw[thick,black] (-2,0.5) -- (2,0.5) node[right,xshift=5] {$\vec S \cdot \vec P = + 2$};
\draw[thick,black] (-2,-1.5) -- (2,-1.5) node[right,xshift=5] {$\vec S \cdot \vec P = -2$};
\node at (2, 1.5) [right,xshift=5] {};
\node[dot, minimum size=1.5mm, label=below:{}]  (O) at (0,-0.5) {};
\end{scope}
\end{tikzpicture}
\]

The most important Bell functional in these lectures is the \emph{CHSH functional}, defined by the vector
\[
\vec S = (0,0,0,0,\,1,1,1,-1).
\]
Its value on a behaviour $\vec P$ is the scalar product
\[
\vec S \cdot \vec P
= \av{A_0 B_0} + \av{A_0 B_1} + \av{A_1 B_0} - \av{A_1 B_1}
= \sum_{x,y} (-1)^{xy} \av{A_x B_y},
\]
which is another way of expressing $S$, the CHSH quantity (see Eq.~\eqref{eq:Sprob} in \emph{Mostly about curiosity}). Notice that the CHSH inequalities, such as
\[
-2 \leq \vec S\cdot \vec P \leq 2,
\]
have a simple geometric interpretation. They say that all local hidden-variable behaviours are confined to the slab between the two parallel hyperplanes, $\vec S\cdot \vec P = \pm 2$.

Geometrically, $\vec S \cdot \vec P$ measures the projection of $\vec P$ onto $\vec S$: the larger it is, the more $\vec P$ resembles $\vec S$. For the three reference behaviours $D$, $Q$, $S$ from Eq.~\eqref{eq:dqnbehaviours} we find
\[
\vec S\cdot \vec D = 2, \qquad
\vec S\cdot \vec Q = 2\sqrt{2}, \qquad
\vec S\cdot \vec S = 4.
\]

\com{Since $\vec S$ plays the role of a reference point, it would have been natural to normalise it so that $\vec S\cdot\vec S = 1$. Tempting as it is, the standard presentation of the CHSH inequality---and the entire body of work surrounding it---uses the unnormalised convention. Somewhat grudgingly, we follow established practice. In any case, normalised or not, the CHSH inequality $\vec S\cdot \vec P \leq 2$ gives the limit for any LHV behaviour $\vec P$ to resemble behaviour $\vec S$. }

In the quantum case, where each $\av{A_x B_y} = \bra{\psi} A_x\otimes B_y \ket{\psi}$ for a pure state $\ket{\psi}$, the CHSH value is the expectation value,
\[
\vec S\cdot \vec P \;=\; \bra{\psi}\,\hat S\,\ket{\psi},
\]
where $\hat S$ is the \emph{CHSH operator}
\[
\hat S \;=\; A_0\otimes B_0 + A_0\otimes B_1 + A_1\otimes B_0 - A_1\otimes B_1.
\]
In general, for a (mixed) state $\rho$,
\[
\vec S \cdot \vec P \;=\; \Tr(\hat S\,\rho).
\]

This construction, of course, is not special to CHSH. It works for any
Bell functional. Given
\[
   \vec F=(f_1,f_2,\ldots,f_8)
\]
and a behaviour $\vec P$ with a quantum realisation $(\rho,A_x,B_y)$, we may
associate to $\vec F$ the Bell operator
\[
   \hat F
   =
   f_1 A_0+f_2 A_1+f_3 B_0+f_4 B_1
   +f_5 A_0B_0+f_6 A_0B_1+f_7 A_1B_0+f_8 A_1B_1 ,
\]
so that
\begin{equation}
\label{eq:Fobs}
   \vec F\cdot \vec P = \Tr(\hat F\,\rho).
\end{equation}
In this way a linear functional on the space of behaviours becomes an
observable on the underlying quantum system.  One way to study the quantum set  is to slice it with hyperplanes corresponding to Bell functionals and identify the supporting hyperplanes, that is, hyperplanes which touch the set but do not cut through it. They are defined by the maxima and minima of Bell functionals on the quantum set. If the set is \emph{compact} (closed, containing all its limit points, and bounded, lying within some ball of finite radius), then the maximum and minimum of any functional are always attained on the boundary. If the optimum of a functional $\vec F$ is attained at a unique point, we say that point is \emph{exposed} by $\vec F$. For example, in the diagram below the CHSH functional $\vec S$ exposes the behaviour $\vec Q$, while another functional $\vec F$ exposes a different behaviour $\vec P$.

\[
\begin{tikzpicture}[
  thick, scale=0.8,
  dot/.style={circle, fill=black, inner sep=1.5pt},
  lbl/.style={fill=white, inner sep=1pt}
]
  \begin{scope}
    \draw (-2,0) -- (2,0);
    \draw (-2,0) arc[start angle=180, end angle=0, radius=2];

    \foreach \y in {0.5, 1, 1.5, 2}
      \draw[thin] (-2.2,\y) -- (2.2,\y);

    \node[dot, label={[lbl]above:$\vec Q$}] at (0,2) {};

    \draw[->, red] (2.6,0) -- node[midway, right] {$\vec S$} (2.6,2.4);

    \node at (0,-1) {$\vec S = (0,0,0,0,\,1,1,1,-1)$};
  \end{scope}

  \begin{scope}[xshift=8.5cm]
    \draw (-2,0) -- (2,0);
    \draw (-2,0) arc[start angle=180, end angle=0, radius=2];

    \begin{scope}[rotate=30]
      \foreach \y in {0, 0.5, 1, 1.5, 2}
        \draw[thin] (-2.5,\y) -- (2.5,\y);
      \draw[->, red] (2.6,-0.5) -- node[midway, right] {$\vec F$} (2.6,2);
    \end{scope}

    \node[dot, label={[lbl]above left:$\vec P$}] at (120:2) {};

    \node at (0,-1) {$\vec F = (f_1,f_2,f_3,f_4,f_5,f_6,f_7,f_8)$};
  \end{scope}
\end{tikzpicture}
\]
Every exposed point is extreme, but the converse need not hold: there exist extreme points that are not exposed by any functional. Can you visualise an extreme point that is not exposed? Take a look at Section~\ref{sec:notes-hardy} in \emph{Technical debris}, where we discuss Hardy's paradox and the associated Hardy point, which is extreme but not exposed by any functional. 

We usually identify extreme behaviours by exposing them with Bell functionals. If we pick a Bell functional $\vec F$ and find a \emph{unique} quantum behaviour $P$ that maximises it over the quantum set,
\[
 \max_{P \in \mathcal{Q}} \; \vec F \cdot \vec P = \max_{A_x,B_y,\;\rho} \Tr (\hat F \rho) =  \max_{A_x,B_y} \lambda_{\max} (\hat F),
\]
then $P$ is an \emph{exposed} point of $\mathcal{Q}$ and it must be extreme. We see that maximising $\vec F$ over quantum realisations $(\rho, A_x, B_y)$ is equivalent to maximising the largest eigenvalue of the associated Bell operator $\hat F$ over all admissible observables $A_x$ and $B_y$. The optimal quantum state is then given by the eigenstate corresponding to this maximal eigenvalue.

Different Bell functionals reveal different aspects of the geometry of the sets of behaviours. For every Bell functional $\vec F$ we may therefore define its \emph{local}, \emph{quantum}, and \emph{no-signalling} values as the largest values attained by $\vec F\cdot \vec P$ over behaviours $\vec P$ belonging, respectively, to the sets $\mathcal L$, $\mathcal Q$, and $\mathcal N$. In what follows we usually take the CHSH functional $\vec S$ as our guiding example. Its three relevant values are
\[
 \max_{\vec P \in \mathcal{L}} \, \vec S\cdot \vec P = 2, \qquad
 \max_{\vec P \in \mathcal{Q}} \, \vec S\cdot \vec P = 2\sqrt{2}, \qquad
 \max_{\vec P \in \mathcal{N}} \, \vec S\cdot \vec P = 4.
\]
These are called, respectively, the CHSH bound, the Tsirelson bound, and the
no-signalling bound. The first is just the CHSH inequality. We have already
seen examples of behaviours, denoted $D$, $Q$, and $S$, which attain these
three values. 

\begin{center}
\begin{tikzpicture}[scale=0.8, transform shape]
  \node (NS) [draw, rotate=45, minimum size=4.24cm] {};
  \node (Q) [circle, fill=lightgray, opacity=0.5, draw, thick, minimum size=4.24cm] {};
  \node (C) [draw, fill=blue!20, opacity=0.5, minimum size=3cm] {};
  \node at (0, 0.5) {$\mathcal{L}$};

  \draw[thin] (-3.5, -3) -- (3.5, -3) node[right] {$-4$};
  \draw[thin] (-3.5, -2.12) -- (3.5, -2.12) node[right] {$-2\sqrt{2}$};
  \draw[thin] (-3.5, -1.5) -- (3.5, -1.5) node[right] {$-2$};
  \draw[thin] (-3.5, 0) -- (3.5, 0) node[right] {$0$};
  \draw[thin] (-3.5, 1.5) node[left] {CHSH bound} -- (3.5, 1.5) node[right] {$2$};
  \draw[thin] (-3.5, 2.12) node[left] {Tsirelson bound} -- (3.5, 2.12) node[right] {$2\sqrt{2}$};
  \draw[thin] (-3.5, 3) node[left] {no-signalling bound} -- (3.5, 3) node[right] {$4$};

  \draw[thick, ->, red] (5.5, -3) -- (5.5, 3);
  \node[red, right] at (5.7, 0) {$S$};

  \node at (0, 1.8) {$\mathcal{Q}$};
  \node at (0, 2.5) {$\mathcal{N}$};
\end{tikzpicture}
\end{center}

There is no known two-dimensional slice of the sets of behaviours that captures all the features of the quantum set~$\mathcal Q$. Here we show one of the most popular projections, where the local polytope~$\mathcal{L}$ is shown as a square and~$\mathcal Q$ appears as a circle---but do not be deceived: behind this circle hides an eight-dimensional convex monster with a shape that is anything but spherical. 

\section{Tsirelson bound exposed}
\label{sec:tsirelson-bound}

Let us then find the largest eigenvalue of the CHSH operator
\[
\hat S = A_0\otimes B_0 + A_0\otimes B_1 + A_1\otimes B_0 - A_1\otimes B_1,
\]
where we assume projective measurements, $A_x^2 = B_y^2 = \id$. The largest eigenvalue (in magnitude) of a Hermitian operator equals its operator norm, so we are after $\|\hat S\|$. The trick is to compute $\hat S^2$ first,
\begin{equation}
\label{eq:S2}
\hat S^2 \;=\; 4\,(\id\otimes\id) \;-\; [A_0,A_1]\otimes[B_0,B_1].
\end{equation}
Since $\|A_x\| = \|B_y\| = 1$, the general bound $\|[X,Y]\| \le 2\|X\|\,\|Y\|$ gives
\[
\|[A_0,A_1]\| \le 2 \qquad\text{and}\qquad \|[B_0,B_1]\| \le 2.
\]
Combining these with the triangle inequality applied to~\eqref{eq:S2},
\begin{equation}
\label{eq:tsirbound}
\|\hat S^2\| \;=\; \|\hat S\|^2 \;\le\; 4 + \|[A_0,A_1]\|\,\|[B_0,B_1]\| \;\le\; 8,
\end{equation}
so $\|\hat S\| \le 2\sqrt{2}$. We conclude that the maximum of the CHSH functional over the quantum set is
\[
\max_{\vec P \in \mathcal{Q}} \, \vec S\cdot \vec P \;=\; 2\sqrt{2}.
\]

\com{
Recall that the operator (matrix) norm $\|M\|$ is the largest singular value of $M$; for Hermitian (or, more generally, normal) $M$ it coincides with the largest eigenvalue in absolute value, and admits the variational characterisation $\|M\| = \max_{\ket\psi} |\bra\psi M\ket\psi|$. It satisfies
\[
  \|M\otimes N\| = \|M\|\,\|N\|, \qquad
  \|MN\| \le \|M\|\,\|N\|, \qquad
  \|M+N\| \le \|M\| + \|N\|.
\]
Geometrically, $M$ maps the unit sphere to an ellipsoid; the singular values are the lengths of the semi-axes, and the singular vectors give their directions.
}

\paragraph{Tsirelson bound is tight.} Indeed, we have already seen this. The quantum realisation involving two qubits in the maximally entangled state
\begin{equation}
\label{eq:maxentstate}
\frac{1}{\sqrt 2} (\ket{0}\ket{0}+\ket{1}\ket{1})
\end{equation}
and observables 
\begin{equation}
\label{eq:canobservables}
\begin{array}{lcl}
A_0=Z, &\qquad& B_0=\frac{1}{\sqrt 2} (Z+X),\\
A_1=X, &\qquad& B_1=\frac{1}{\sqrt 2} (Z-X).
\end{array}
\end{equation}
\[
\begin{tikzpicture}[scale=0.4]
  \draw [->,secondary,rotate=90] (0,0) -- (2.5,0) node [above] {$A_0$};
  \draw [->,secondary,rotate=00] (0,0) -- (2.5,0) node [right] {$A_1$};
  \draw[thick] (0,0) circle (2.5);
  \begin{scope}[shift={(20,0)}]
    \draw [->,primary,rotate=135] (0,0) -- (2.5,0) node [above left] {$B_1$};
    \draw [->,primary,rotate=45] (0,0) -- (2.5,0) node [above right] {$B_0$};
    \draw[thick] (0,0) circle (2.5);
  \end{scope}
  \path[->] (4.5,0) edge [dotted, <->] node[scale=1.3,pos=0.5,fill=white] {$\tfrac{\ket{00}+\ket{11}}{\sqrt 2}$} (16,0);
\end{tikzpicture}
\]
gives the marginals that are all zero and the correlators that can be expressed as
\[
\av{A_xB_y}\equiv \av{A_x\otimes  B_y} = (-1)^{xy}\; \frac{1}{\sqrt{2}}.
\]

The resulting behaviour, which we recognise as the previously encountered behaviour $Q$, is represented by the vector
\[
\vec Q = \frac{1}{\sqrt{2}}(0,0,0,0,1,1,1,-1).
\]
Notice that $\vec Q$ is proportional to $\vec S$ and gives $\vec S\cdot \vec Q=2\sqrt{2}$. Thus the CHSH functional $\vec S$ exposes behaviour $Q$.

\begin{mybox}
\[
\begin{tikzpicture}[thick]
\draw (-2,0) -- (2,0);
\draw (-2,0) .. controls (-1,2) and (1,2) .. (2,0);
\node (T) at (0,1.5) [dot] {};
\draw [thin] (-2,0) -- (2,0);
\draw [thin] (-2,0.5) -- (2,0.5);
\draw [thin] (-2,1) -- (2,1);
\draw [thin] (-2,1.5) -- (2,1.5) node[right=2pt] {$2\sqrt{2}$};
\draw [thin] (-2,2.1) -- (2,2.1);
\node (A) [above=0.1pt of T,fill=white] {$Q$};
\draw [thick, ->, red] (3.4,-.5)--node[right] {$S$} (3.4,2.4);
\node (C) at (0,-0.8) {$S=(0,0,0,0,1,1,1,-1)$};
\end{tikzpicture}
\]
\end{mybox}

\paragraph{Tsirelson bound is unique.}  

Since the behaviour $Q$ is extreme, it cannot be written as a non-trivial convex combination of other behaviours. Any realisation of $Q$ is then equivalent to the reference one up to local isometries, irrelevant ancillas, and relabellings of inputs and outputs.  We identify realisations related in this way and treat them as one behaviour. 

Notice that we have not assumed much in the derivation of the Tsirelson bound, just projective measurements, which we justified earlier. However, if you would like to derive it in an even more general setting, check \emph{Technical debris} at the end. In Section~\ref{sec:notes-sos}, we present the most general derivation of the Tsirelson bound using a sum-of-squares (SOS) decomposition, and discuss the uniqueness of its quantum realisation.

\subsection{Thou shalt not commute}
\label{sec:thou-shalt-not-commute}

The derivation of Tsirelson's bound reveals an interesting trade-off between
local complementarity and the degree of violation of the CHSH inequality.  This
is already visible from the commutators $[A_0,A_1]$ and $[B_0,B_1]$ in the bound
\[
\|S\|
\leq
\sqrt{4+\|[A_0,A_1]\|\,\|[B_0,B_1]\|}.
\]
Thus, a violation larger than the classical value $2$ requires non-commuting
observables on both sides.  The larger the norm of the two commutators, i.e., the more complementary the two observables are, the larger the potential violation of the CHSH inequality. The maximal value $2\sqrt2$ is obtained only when both pairs of local observables are maximally incompatible, i.e., when they anti-commute, $\{A_0,A_1\}=0$ and $\{B_0,B_1\}=0$.  Conversely, if either of the two commutators is zero---that is, when $A_0$ and $A_1$, or $B_0$ and $B_1$, have simultaneous definite values---then $\|S\| \leq 2$ and the CHSH inequality is satisfied (classical case). In particular, for qubits we may write
\[
\|[A_0,A_1]\|=2|\sin\alpha|,
\qquad
\|[B_0,B_1]\|=2|\sin\beta|,
\]
where $\alpha$ and $\beta$ are the angles between the Pauli vectors of Alice's and Bob's observables, respectively. Hence
\[
\|S\|
\leq
2\sqrt{1+|\sin\alpha\,\sin\beta|}.
\]
The maximal value is obtained when the Pauli vectors on both sides are perpendicular, that is, when $\alpha=\beta=\frac{\pi}{2}$. We show in Section~\ref{sec:notes-tsirelson-qubits} of \emph{Technical debris} that this bound is tight. 

\section{Actually, it is all about extreme qubits}

The fact that we deal only with binary measurements (just two outcomes per side) leads to many simplifications. Even if the Hilbert space inside each box is huge, the binary observables $A_x$ on Alice's side and $B_y$ on Bob's side do not take full advantage of it. They slice it into mutually orthogonal subspaces of dimension at most two, each invariant under their action. Concretely, the Hilbert space on each side decomposes as a direct sum
\[
\mathcal{H} = \bigoplus_k \mathcal{H}_{k}, \qquad
\mathcal{K} = \bigoplus_l \mathcal{K}_{l}, \qquad
\]
of two-dimensional (or one-dimensional) blocks, with $A_0, A_1$ leaving each $\mathcal{H}_{k}$ invariant, and likewise for Bob (see  \emph{Jordan's lemma} in Section~\ref{sec:jordan}). We can choose the bases in $\mathcal{H}_A$ and $\mathcal{H}_B$ so that the matrices $A_x$ and $B_y$ take the block diagonal form

\[
\begin{tikzpicture}[font=\small]
  \tikzset{
    diagmat/.pic={
      \draw[thick] (-0.12,-0.20) -- (-0.30,-0.20) -- (-0.30,1.80) -- (-0.12,1.80);
      \draw[thick] ( 1.72,-0.20) -- ( 1.90,-0.20) -- ( 1.90,1.80) -- ( 1.72,1.80);
      \foreach \i in {0,1,2}
        \fill[gray!50] (0.4*\i, 1.2-0.4*\i) rectangle (0.4*\i+0.4, 1.6-0.4*\i);
      \node at (1.4,0.2) {$\ddots$};
    }
  }
  \path (0,0)   pic {diagmat};  \node[below] at (0.8,-0.25) {$A_0$};
  \path (2.6,0) pic {diagmat};  \node[below] at (3.4,-0.25) {$A_1$};
  \path (9.4,0)  pic {diagmat};  \node[below] at (10.2,-0.25) {$B_0$};
  \path (12.0,0) pic {diagmat};  \node[below] at (12.8,-0.25) {$B_1$};
  \draw[dotted, <->, thick] (4.8,0.8) -- (8.8,0.8);
  \node[fill=white, inner sep=2pt] at (6.8,0.8) {$\rho$};
\end{tikzpicture}
\]

We may view the measurement of $A_x$ as a two-stage procedure. First,
one performs the projection $P_k$ onto one of the subspaces
$\mathcal H_{k}$; this part is common to both $A_0$ and $A_1$.
Then, within the selected two-dimensional subspace $\mathcal H_{k}$,
one performs the corresponding qubit measurement. The same decomposition
applies, of course, to Bob's measurements $B_y$.

Equivalently, the original experiment may be regarded as follows. With
probability
\[
p_{kl}
=
\Tr\!\left[(P_k\otimes P_l)\rho\right],
\]
Alice and Bob select a pair of two-dimensional subspaces
\[
\mathcal H_{k}\otimes \mathcal K_{l},
\]
and within this pair of subspaces they share the normalised projected state
\[
\rho_{kl}
=
\frac{(P_k\otimes P_l)\rho(P_k\otimes P_l)}
{\Tr\!\left[(P_k\otimes P_l)\rho\right]}.
\]
Thus the observed behaviour is a convex combination of behaviours generated
by two-qubit systems. Finally, if $\rho_{kl}$ is mixed, it may itself be decomposed into a
convex combination of pure states, which brings us to the final conclusion:

\begin{idea}
In the $(2,2,2)$ scenario any behaviour $P$ arising from measurements on a state $\rho \in B(\mathcal H \otimes \mathcal K)$, where the dimensions of the two Hilbert spaces are finite but otherwise arbitrary, can always be expressed as a convex combination:
\begin{equation}
\label{eq:bdecompose}
P = \sum_k w_k P_k,
\end{equation}
where each extreme behaviour $P_k$ arises from projective measurements on pairs of qubits in pure bipartite states.
\end{idea}

What could be the most general realisation of the extreme two-qubit behaviour? We can use the fact that behaviours are invariant under local unitaries to rotate and confine the Pauli vectors of $A_x$ and $B_y$ into specific planes, but this also ``rotates'' the quantum state of the two qubits. Ideally we would like to have the state of two qubits expressed in the Schmidt basis which we can then take as the computational basis and use it to express the observables. This can be done even though showing it is a bit more nuanced than one may think (see for example \href{https://arxiv.org/abs/2302.10658}{this paper by Antoni Mikos-Nuszkiewicz and Jędrzej Kaniewski}). Any extreme quantum behaviour in the $(2,2,2)$ scenario admits a realisation of the form,
\[
\ket{\psi}=\cos\theta\,\ket{0}\ket{0}+\sin\theta\,\ket{1}\ket{1},\qquad \theta\in\left[0,\frac{\pi}{4}\right]
\]
 and 
\[
A_x=\cos\alpha_x\, Z+\sin\alpha_x\, X,
\quad
B_y=\cos\beta_y\, Z+\sin\beta_y\, X,\qquad \alpha_x,\beta_y\in [0,2\pi).
\] 

Note that the corresponding Pauli vectors $\vec A_x = (\sin\alpha_x, 0, \cos\alpha_x)$ and $\vec B_y=(\sin\beta_y, 0, \cos\beta_y)$ are confined to the same plane. Using this parametrisation, any two-qubit extreme behaviour $\vec P = \bigl( \av{A_x},\; \av{B_y},\; \av{A_x B_y} \bigr)$, has components, 
\begin{equation}
\label{eq:canonical}
\begin{aligned}
\av{A_x} &= \cos 2\theta\,\cos\alpha_x, \qquad \av{B_y} = \cos 2\theta\,\cos\beta_y, \\
\av{A_x B_y} &= \cos\alpha_x\cos\beta_y + \sin 2\theta\,\sin\alpha_x\sin\beta_y.
\end{aligned}
\end{equation}
This parametrisation captures all extreme behaviours, but it also includes some non-extreme ones. Counting parameters shows that the extreme behaviours of the $(2,2,2)$ scenario depend on five independent real parameters and so form a five-dimensional manifold inside the eight-dimensional space of behaviours.

\section{Self-testing}
\label{sec:self-testing}
Suppose now that Alice and Bob perform a Bell test and observe the maximal
violation of the CHSH inequality, $S = 2\sqrt{2}$. What can they infer from this single number? Surprisingly, quite a lot. The boxes may contain Hilbert spaces of arbitrary dimension, and their internal
workings may be as mysterious as the manufacturer wishes. Nevertheless, maximal
CHSH violation is extremely rigid.

As we have seen, Tsirelson's bound can be saturated only if the relevant
observables anti-commute on the part of the Hilbert space that is actually used.
Jordan's lemma then allows us to decompose Alice's space into two-dimensional
blocks invariant under $A_0$ and $A_1$. Inside each such block, maximal violation
forces the two single-qubit observables to anti-commute. Hence, after choosing a
suitable basis in each block, we may write, up to a local isometry,
\[
  \mathcal{H}  \simeq \mathbb{C}^2 \otimes \mathcal{H}',
  \qquad
  A_0 = Z\otimes \id,
  \qquad
  A_1 = X\otimes \id .
\]
The same reasoning applies on Bob's side. For the CHSH expression it is
convenient to choose Bob's local basis so that
\[
  \mathcal{K} \simeq \mathbb{C}^2 \otimes \mathcal{K}',
\qquad
  B_0 = \frac{Z+X}{\sqrt{2}}\otimes \id,
  \qquad
  B_1 = \frac{Z-X}{\sqrt{2}}\otimes \id .
\]
Thus, on the relevant subspace, the CHSH operator becomes
\begin{align*}
S &= A_0\otimes (B_0+B_1)
     + A_1\otimes (B_0-B_1) \\
  &= \sqrt{2}\,(Z\otimes Z + X\otimes X)
     \otimes \id_{\mathcal{H}'}\otimes \id_{\mathcal{K}'}.
\end{align*}
Here we have merely rearranged the tensor factors so that the last two identity
operators act on the auxiliary spaces $\mathcal{H}'$ and $\mathcal{K}'$,
which are invisible to the observed CHSH statistics. The largest eigenvalue of
\[
  \sqrt{2}\,(Z\otimes Z + X\otimes X)
\]
is $2\sqrt{2}$, and the corresponding eigenvector is
\[
\ket{\Phi} = \frac{1}{\sqrt{2}}(\ket{00}+\ket{11}).
\]
Therefore, any pure state achieving the maximal CHSH value must have the form
\[
 \ket{\psi} = \ket{\Phi}\otimes \ket{\mathrm{whatever}},
\]
where $\ket{\mathrm{whatever}}\in \mathcal{H}'\otimes\mathcal{K}'$ is, well, whatever.
The auxiliary system may be large and complicated, but it plays no role in the
Bell test. The CHSH statistics certify, up to local isometries, a maximally
entangled two-qubit state and the corresponding Pauli measurements. In other
words, the boxes may contain a great deal of additional ``stuff'', but maximal
CHSH violation forces a Bell pair to be present inside them.

\[
\begin{tikzpicture}[scale=0.9, transform shape]
  \tikzset{
    round/.style={circle, draw=black, thick, minimum size=1.3cm, text centered},
    block/.style={draw=black, thick, minimum size=1.7cm, text centered}}
  \node (A)  [round, fill=primary] {A};
  \node (AB) [round, below=of A] {};
  \node (B)  [round, fill=primary, right=of A, xshift=4cm] {B};
  \node (BB) [round, below=of B] {};
  \path[->]
    (A)  edge[primary, decorate, decoration=snake, -]
         node[black, scale=1.3, pos=0.5, fill=white]
           {$\frac{\ket{00}+\ket{11}}{\sqrt 2}$} (B)
    (AB) edge[secondary, decorate, decoration=snake, -]
         node[black, scale=1.3, pos=0.5, fill=white]
           {$\ket{\text{\small whatever}}$} (BB);
  \draw (-1,-3.5) rectangle (1,1);
  \draw (5.3,-3.5) rectangle (7.3,1);
  \node (AL) [above=of A] {ALICE};
  \node (BO) [above=of B] {BOB};
\end{tikzpicture}
\]

Thus, up to local isometries, there is only one two-qubit realisation that can saturate the Tsirelson bound. 

It is striking how much mileage one can get from a single number, $\av{S} = 2\sqrt{2}$. Without inspecting the devices, we can nevertheless determine what is happening inside the boxes---up to local isometries, of course. The maximal violation of the CHSH inequality essentially certifies that the systems are qubits prepared in a maximally entangled state and measured with anti-commuting observables in each box, unitarily equivalent to the canonical scenario. This line of reasoning provides the first glimpse of a device-independent self-testing method. In this approach, we observe only the statistics of inputs and outputs and infer the internal workings of the boxes. This is quite the opposite of the usual approach in physics, where we start with knowledge of the internal structure and derive the resulting statistical behaviour. This reversed implication has remarkable applications, including device-independent certification of randomness and the security of certain cryptographic protocols, which we will discuss shortly.

\begin{idea}
A behaviour (i.e.\ a set of observed correlations) is said to \emph{self-test}
a quantum realisation $(\rho, A_x, B_y)$ if every quantum realisation
$(\rho', A'_x, B'_y)$ reproducing the same statistics is related to $(\rho, A_x, B_y)$ by local isometries. In other words, a behaviour is self-testing if the observed correlations uniquely determine (up to local isometries) the quantum state and measurements that produced them.
\end{idea}

In the $(2,2,2)$ scenario---and do remember that this is a rather special scenario---the extreme points of the quantum set are precisely those behaviours that admit a unique quantum realisation, up to local isometries. The geometric intuition is suggestive: non-extreme points admit many convex decompositions and can therefore be generated in multiple ways. Nevertheless, establishing this equivalence rigorously is non-trivial, as shown by Barizien and Bancal in \href{https://arxiv.org/abs/2406.09350}{\emph{Quantum statistics in the minimal scenario}}. Thus, in the $(2,2,2)$ scenario,
\[
\textsc{exposed} \implies \textsc{extreme} \iff\textsc{self-testing}
\]
We usually identify extreme behaviours by exposing them with Bell functionals $\vec F$, which amounts to finding the largest eigenvalue of the associated Bell operator $\hat F$ and the corresponding eigenstate. 

Needless to say, the extremal values can never be achieved in a real experiment. Therefore, for self-testing to have any practical value, it must be robust. It is. If the observed values are sufficiently close to the maximal values, one can show, with a bit of mathematical gymnastics involving deltas and epsilons, that the corresponding realisation---both the state and the measurements---is also close, in some appropriate metric. One can derive various robustness bounds for self-testing, but we will not discuss them here.

\section*{Summary}
\begin{idea}
Whereas local-hidden-variable and no-signalling behaviours form polytopes,
described by Bell inequalities, quantum behaviours form a more intricate convex
set, with both flat and curved parts of its boundary. We probe this set by
slicing it with the hyperplanes defined by Bell functionals. Since a linear
functional attains its extrema on the boundary of a compact convex set, Bell
functionals allow us to explore the quantum boundary. If such an extremum is
attained at a unique point---that is, if the corresponding supporting hyperplane
touches the set only there---that point is called \emph{exposed}. Every exposed
point is extreme. In the $(2,2,2)$ scenario, the extreme quantum behaviours can be realised by an
entangled pair of qubits with projective measurements. Moreover, up to local
isometries and the trivial relabellings of inputs and outputs, the observed
statistics determine the underlying quantum realisation.
\[
\begin{tikzpicture}[thick]
  \draw (-2,0) -- (2,0);
  \draw (-2,0) .. controls (-1,2) and (1,2) .. (2,0);

  \draw [thin] (-2,0.5) -- (2,0.5);
  \draw [thin] (-2,1.0) -- (2,1.0);
  \draw [thin] (-2,1.5) -- (2,1.5);   
  \draw [thin] (-2,2.0) -- (2,2.0);   

  \node (T) at (0,1.5) [circle,fill,inner sep=1.5pt] {};
  \node [above=2pt of T, fill=white, inner sep=1pt] {$Q$};

  \node [right=4pt] at (2,0) {$2$};
  \node [right=2pt] at (2,1.5) {$2\sqrt{2}$};
  \draw [->, red] (3.4,-0.1) -- node[right] {$S$} (3.4,2.1);
\end{tikzpicture}
\]
For example, suppose a Bell experiment yields $S=2\sqrt{2}$, so that the CHSH
functional attains its maximal quantum value, the Tsirelson bound. Then, up to
the equivalences above, the behaviour is realised by a maximally entangled pair
of qubits, with Alice and Bob measuring along the appropriate mutually unbiased
directions. Any other realisation reproducing the same statistics is equivalent
to this one. This is the essence of \emph{self-testing}: the state and the
measurements are certified by the observed statistics alone, with no prior
knowledge of the inner workings of the devices.
\end{idea}

\section*{Notes}

\Q Can you give an example of an extreme point that is not exposed? 

Take a look at point $P$ in the diagram below, 
\[
\begin{tikzpicture}[scale=1.25,thick]
  \fill[blue!12] (2,0) -- (0.5,0.866) arc (60:300:1) -- cycle;
  \draw (0.5,0.866) arc (60:300:1);
  \draw (0.5,0.866) -- (2,0);
  \draw (0.5,-0.866) -- (2,0);
  \filldraw[red] (0.5,0.866) circle (1.3pt) node[above right=-2pt] {$P$};
  \filldraw (2,0) circle (1.3pt) node[right] {$Q$};
  \node at (-0.2,0) {\small $C$};
\end{tikzpicture}
\]
The set $C$ is the convex hull of a disc and an external point $Q$. At the tangent point $P$, any supporting line of $C$ is forced to contain the whole segment from $P$ to $Q$, so no supporting line touches $P$ alone---$P$ is not exposed. Nevertheless, $P$ cannot be written as a non-trivial convex combination of other points of $C$, so it is extreme. 

In the set of quantum behaviours, the standard example is the so-called Hardy point, named after Lucien Hardy's paradox, in which certain joint probabilities are required to vanish while one particular outcome occurs with nonzero probability. The resulting behaviour is both quantum and nonlocal, and it is an extreme point of the quantum set. It is \emph{not}, however, exposed: no single Bell functional attains its quantum maximum uniquely at the Hardy point. Geometrically, the Hardy point lies on a flat face of the boundary rather than being singled out by a supporting hyperplane. For details about Hardy's paradox, consult Section~\ref{sec:notes-hardy} in \emph{Technical debris}.

\Q What else do we know about the shape of quantum behaviours? 

In the special case of the maximally entangled state, when the marginals vanish and the correlators simplify, 
\[
\av{A_x} = \av{B_y} = 0, \qquad \av{A_x B_y} = \vec A_x \cdot \vec B_y = \cos(\alpha_x - \beta_y).
\]
The geometric statement that the four Pauli vectors of $A_x$, $B_y$ lie in a common plane is then equivalent to the algebraic condition
\begin{equation}
\label{eq:TLM}
s_1 \arcsin\av{A_0 B_0} + s_2 \arcsin\av{A_0 B_1} + s_3 \arcsin\av{A_1 B_0} + s_4 \arcsin\av{A_1 B_1} \;=\; \pi,
\end{equation}
with $s_i \in \{-1,+1\}$ and $s_1 s_2 s_3 s_4 = -1$. This is the \emph{Tsirelson--Landau--Masanes} (TLM) criterion; whenever it is satisfied, the resulting behaviour is extreme and lies on a curved portion of the quantum boundary directly above the facet of the local polytope cut out by the hyperplane $\vec S_j \cdot \vec P = 2$, with $\vec S_j = (0,0,0,0,\,s_1,s_2,s_3,s_4)$. The case of non-zero marginals is nicely covered by Barizien and Bancal in \href{https://arxiv.org/abs/2406.09350}{\emph{Quantum statistics in the minimal scenario}}. 

\newpage


\part[{
  \vspace{2.2em}
  \begin{center}
   \includegraphics[width=0.8\textwidth]{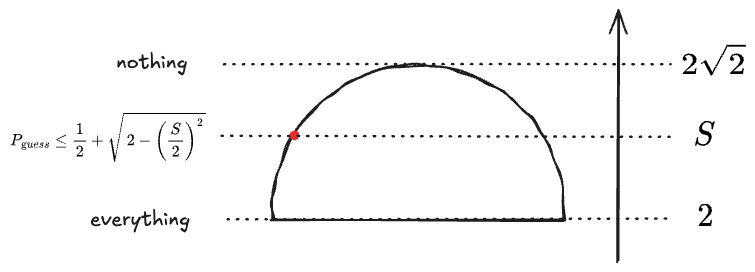}
  \end{center}
  \begin{center}
 \begin{minipage}{0.85\textwidth}
  \itshape\small
\end{minipage}
\end{center}
}]{How much does Eve know? }

\section{Nature is not malicious but an adversary might be}
\label{sec:ABE}
We now move from foundations to applications and accordingly modify the Bell scenario
to suit our new purpose. The two boxes are constructed by a third party---the ingenious
Eve---and then handed over to Alice and Bob, who may wish to use them for practical tasks
such as randomness certification or the distribution of secret keys for secure
communication. Alice and Bob do not fully trust Eve; nevertheless, since she is
technologically more advanced, they must rely on the quantum devices she provides. Still, they would like to know how much Eve can possibly know about the outputs $a$ and $b$ when the boxes are queried with their randomly chosen inputs $x$ and $y$. We know that if Eve is willing to supply devices that surpass the classical CHSH bound $\av{S} = 2$, she must concede that at least some of the output bits are unknown to her. At $\av{S} = 2\sqrt{2}$ ($\omega\approx 0.85$)---the self-testing case---Eve knows nothing about the outcomes, and at $\av{S} = 2$ ($\omega=0.75$) Eve may know just about everything. But what can be said if the observed value is, for instance, $\av{S}=2.4$ ($\omega=0.8$)?

\[
\begin{tikzpicture}[thick,scale=1.3]
  \draw (-2,0) -- (2,0);
  \draw (-2,0) .. controls (-1,2) and (1,2) .. (2,0);
  \draw[thin, dotted] (-3.2,0) -- (2.6,0);
  \draw[thin, dotted] (-3.2,0.75) -- (2.6,0.75);
  \draw[thin, dotted] (-3.2,1.5) -- (2.6,1.5);
  \draw[thick, ->] (2.8,-0.2) -- (2.8,2.0);
  \draw[thin] (2.6,0) -- (3.0,0);
  \draw[thin] (2.6,0.75) -- (3.0,0.75);
  \draw[thin] (2.6,1.5) -- (3.0,1.5);
  \node at (3.5,0) {\small $2$};
  \node at (3.5,0.75) {\small $S$};
  \node at (3.5,1.5) {\small $2 \sqrt{2}$};
  \node at ( 0,   1.5)  [dot, fill=black, minimum size=1.5mm] {};
  \node at (-1.50,0.75) [dot, fill=black, minimum size=1.5mm] {};
  \node at ( 1.50,0.75) [dot, fill=black, minimum size=1.5mm] {};
  \node at ( 0,   0.75) [dot, fill=black, minimum size=1.5mm] {};
  \node at ( 0,   0)    [dot, fill=black, minimum size=1.5mm] {};
  \node[anchor=east] at (-3.3,0) {\small Eve may know everything};
  \node[anchor=east] at (-3.3,0.75) {\small How much does Eve know?};
  \node[anchor=east] at (-3.3,1.5) {\small Eve knows nothing};
\end{tikzpicture}
\]
Our goal is to upper-bound the probability that Eve correctly guesses the outputs obtained by Alice and Bob, as a function of the observed CHSH value $\av{S}$. We denote this optimal guessing probability by $P_g(S)$. Recall that it is Eve who designs the boxes by choosing a quantum realisation: she fixes the quantum state shared by the two boxes and the measurements to be performed. She therefore knows in advance all probabilities associated with every possible outcome, and she controls the value of $\av{S}$ that Alice and Bob will observe. There is, however, an inherent trade-off: pushing $\av{S}$ towards the Tsirelson bound $2\sqrt{2}$ forces $P_g(S)$ down to $\thalf$---maximal unpredictability---while increasing her guessing probability requires Eve to lower $\av{S}$. Let us quantify this trade-off. 

In the $(2,2,2)$ scenario every behaviour is a convex combination of extreme behaviours, each arising from projective measurements on a pure two-qubit state. Larger quantum systems offer Eve no advantage, so these extreme two-qubit behaviours are her optimal building blocks. Each one is realised by a partially entangled state, which in the Schmidt basis takes the form
\begin{equation}
\label{eq:parstate}
\ket{\psi} = \cos\theta\,\ket{00} + \sin\theta\,\ket{11},
\end{equation}
with $0 \leq \theta \leq \tfrac{\pi}{4}$, together with unitary binary observables $A_x$, $B_y$. Eve prepares two qubits in state $\ket{\psi}$ and places one in each box. This choice already constrains her. The reduced state of each qubit is diagonal in the Schmidt basis, so a $Z$ measurement yields outcomes $0$ and $1$ with probabilities $\cos^2\theta$ and $\sin^2\theta$, respectively. Moreover, $Z$ is the most predictable measurement: any other basis produces outcomes that are harder to guess (show this). Eve can therefore predict the outcome of any single-qubit measurement with probability at most $\cos^2\theta$, giving the bound

\begin{equation}
\label{eq:pbound}
P_{\mathrm{guess}}\leq \cos^2\theta = \tfrac12\bigl(1+\cos 2\theta\bigr).
\end{equation}
Since the state~\eqref{eq:parstate} fixes the guessing probability, Eve is free to choose $A_x$ and $B_y$ so as to maximise the CHSH value $\av{S}$. The optimal choice is known, and we derived it in \emph{Mostly about entanglement} (Section~\ref{sec:max-pure}).

\begin{mybox}
\begin{equation}
\label{eq:cleverst}
\ket{\psi}=\cos\theta\,\ket{0}\ket{0}+\sin\theta\,\ket{1}\ket{1},
\end{equation}
 where $\theta\in\left[0,\frac{\pi}{4}\right]$, and
\begin{equation}
\label{eq:cleverob}
\begin{aligned}
A_0 &= Z, \qquad  B_0 = \cos\beta\, Z + \sin\beta\, X, \\
A_1 &= X, \qquad  B_1 = \cos\beta\, Z - \sin\beta\, X ,
\end{aligned}
\end{equation}
with $\beta \in [0,\frac{\pi}{4}]$ such that
\[
\sin 2\theta= \tan\beta.
\]
\[
\begin{tikzpicture}[scale=0.5]
  \draw [->,secondary,rotate=90] (0,0) -- (2.5,0) node [above]       {$A_0$};
  \draw [->,secondary,rotate=00] (0,0) -- (2.5,0) node [right] {$A_1$};
  \draw[thick] (0,0) circle (2.5);
  \begin{scope}[shift={(23,0)}]
    \draw [->,primary,rotate=120] (0,0) -- (2.5,0) node [above left]  {$B_1$};
    \draw [->,primary,rotate=60] (0,0) -- (2.5,0) node [above right] {$B_0$};
    \draw[thick] (0,0) circle (2.5);
        \draw[primary] (60:1.3) arc[start angle=60, end angle=120, radius=1.3];
    \node at (90:1.9) {$2\beta$};
  \end{scope}
  \path[->] (4.5,0) edge [dotted, <->] node[scale=1.3,pos=0.5,fill=white] {\small $\cos\theta\,\ket{00}+\sin\theta\,\ket{11}$} (19.5,0);
\end{tikzpicture}
\]
\end{mybox}
It gives the maximum value of $S$ for the partially entangled state~\eqref{eq:parstate},

\begin{mybox}
\begin{equation}
\label{eq:sbound}
S_{\max} = 2\sqrt{\,1+\sin^2 2\theta}.
\end{equation}
\end{mybox}
Combining \eqref{eq:pbound} and \eqref{eq:sbound}, we obtain

\begin{idea}
\begin{equation}
\label{eq:gbound}
P_{\mathrm{guess}} \le P_g (S)= \thalf \left(1+\thalf\sqrt{8-S^2}\right)
\end{equation}
\end{idea}

This is the upper bound on Eve's guessing probability as a function of the CHSH quantity $S$. We can, of course, also express it as a function of the success rate, $P_g(\omega)$, by substituting $S=8\omega-4$.

\[
\begin{tikzpicture}[scale=0.8]
  \begin{axis}[
    width=11cm,
    height=7cm,
    xlabel={$S$},
    ylabel={$P_g(S)$},
    domain=2:2*sqrt(2),
    samples=400,
    ymin=0.48,
    ymax=1.02,
    xmin=1.95,
    xmax=2.87,
    grid=both,
    grid style={line width=0.1pt, draw=gray!20},
    major grid style={line width=0.2pt, draw=gray!40},
    thick,
    tick label style={font=\small},
    label style={font=\large},
    xtick={2, 2.2, 2.4, 2.6, 2.8},
    xticklabels={$2$, $2.2$, $2.4$, $2.6$, $2\sqrt{2}$},
    ytick={0.5, 0.6, 0.7, 0.8, 0.9, 1.0},
    axis line style={-latex},
  ]
    \addplot[dashed, gray!60, line width=1pt] coordinates {(2,0.48) (2,1.02)};
    \addplot[dashed, gray!60, line width=1pt] coordinates {(2*sqrt(2),0.48) (2*sqrt(2),1.02)};
    \addplot[no marks, blue!80!black, line width=1.5pt, smooth]
      {0.5 + 0.25*sqrt(8 - x^2)};
    \addplot[no marks, red!70!black, line width=1.2pt, dashed]
      coordinates {(2,1.0) (2*sqrt(2),0.5)};
    \node[blue!80!black, font=\large] at (axis cs:2.5,0.88) {$P_g(S)$};
  \end{axis}
\end{tikzpicture}
\]
Now, $P_g(S)$ is a concave function of $S$, meaning $P_g\bigl(\sum_k w_k S_k\bigr) \geq \sum_{k} w_{k} P_{g}(S_{k})$, 
and this has consequences. Eve can, of course, prepare a statistical mixture of extreme behaviours, with weights $w_k$ and corresponding values $S_k$, such that the {\bf observed} CHSH value is
\[
S=\sum_{k} w_{k} S_{k}
\]
but does mixing help her? It does not, precisely because of concavity. The average guessing probability is bounded by $\sum_k w_k P_g (S_k)$, and we have
\[
P_{\mathrm{guess}}\leq \sum_k w_k P_g (S_k)\leq P_g\Bigl(\sum_k w_k S_k\Bigr) = P_g (S)= \thalf\left[1+ \thalf\sqrt{\,8-S^2\,}\right].
\]
The second inequality is the definition of concavity. So if Alice and Bob observe a CHSH value $S$, they can bound Eve's predictive power: even though she designed the boxes, she can guess any single measurement outcome with probability at most $\thalf\left[1 + \thalf\sqrt{\,8 - S^2\,}\right]$.

\subsection{Eve's favourite behaviour exposed}
By choosing the partially entangled state~\eqref{eq:cleverst} and the measurements~\eqref{eq:cleverob}, Eve constructed an extreme behaviour that attains the maximal CHSH value possible with that state (see the derivation in Section~\ref{sec:max-pure}). For a given value of $S$, this behaviour also hands her the highest probability of guessing the outputs---the very ones that Alice and Bob will go on to treat as their key bits. More on that later. We can represent this optimal behaviour by its vector of marginals and correlators,
\begin{equation}
\label{eq:behC}
C= \bigl(\cos 2\theta,\; 0,\;
\cos 2\theta\cos\beta,\; \cos 2\theta\cos\beta,\;
\cos\beta,\; \cos\beta,\;
\sin 2\theta\sin\beta,\; -\sin 2\theta\sin\beta
\bigr),
\end{equation}
where $\tan\beta = \sin 2\theta$. We know that it is extreme because it is \emph{exposed} by a Bell functional known as the tilted-CHSH functional, a one-parameter generalisation of CHSH defined by
\begin{equation}
\label{eq:tilted-chsh}
\vec S_\alpha \cdot \vec P
\;=\; \alpha\,\av{A_0} + \av{A_0 B_0} + \av{A_0 B_1} + \av{A_1 B_0} - \av{A_1 B_1},
\end{equation}
where $\alpha \in [-2,2]$ (the case $\alpha = 0$ recovers the standard CHSH functional). This functional attains the maxima 

\[
 \max_{\vec P \in \mathcal{L}} \, \vec S_\alpha \cdot \vec P = 2+ |\alpha|, \qquad
 \max_{\vec P \in \mathcal{Q}} \, \vec S_\alpha \cdot \vec P = \sqrt{8 + 2\alpha^2}, \qquad
 \max_{\vec P \in \mathcal{N}} \, \vec S_\alpha\cdot \vec P = 4.
\]

The local and no-signalling maxima are easy to see; the quantum one takes a little more mathematical gymnastics. The exercise is not especially illuminating in itself, but it is good practice---whether you grind through it by hand, coax the right answer out of your favourite AI app, or simply look it up in the literature. Either way, for the value of $\alpha$ satisfying
\[
  \sin 2\theta \;=\; \sqrt{\frac{4-\alpha^{2}}{4+\alpha^{2}}} \;=\; \tan \beta,
\]
the functional $\vec S_\alpha$ exposes our behaviour.

\begin{mybox}
\medskip
\[
\begin{tikzpicture}[thick]
  \draw (-2,0) -- (2,0);
  \draw (-2,0) .. controls (-1,2) and (1,2) .. (2,0);
  \draw[thin] (-2.3,0.8) -- (2,0.8)
      node[right] {$S_{\max} = 2\sqrt{\,1 + \sin^2 2\theta}$};
  \node (C) at (-1.45,0.8) [dot, fill=black, minimum size=1.5mm] {};
  \node[below right] at (C) {$C$};
  \draw[secondary] (C.center) -- ++(45:2)
      node[right] {$S_\alpha = \sqrt{8 + 2\alpha^2}$};
  \draw[secondary] (C.center) -- ++(225:0.8);
\end{tikzpicture}
\]
\medskip
\end{mybox}
Looking at the marginals, we can see that the behaviour $C$ favours $A_0$ as the predictable setting: its marginal $\av{A_0}$ is the most biased, while the outcomes of $A_1$ are completely random and unpredictable to Eve, since $\av{A_1}=0$. Eve can, however, make all \emph{observed} marginals vanish by mixing $C$ with a relabelled copy, $C^{\rm flip}$, obtained by flipping the outputs so that, in the $\pm 1$ labelling,
\[
A_x\mapsto -A_x,\qquad B_y\mapsto -B_y.
\]
This leaves every correlator $\av{A_x B_y}$---and hence the CHSH value $S$---unchanged, while reversing the sign of every marginal. Now suppose that Eve instructs the boxes to switch between the two behaviours with equal probability. This can be preprogrammed in advance, with $C$ and $C^{\rm flip}$ rounds chosen uniformly at random. The resulting behaviour $K$ is the equally weighted mixture of $C$ and $C^{\rm flip}$,
\begin{equation}
\label{eq:opteve}
K = \bigl(0,0,0,0,\; \cos\beta,\; \cos\beta,\; \sin 2\theta\sin\beta,\; -\sin 2\theta\sin\beta\bigr),
\end{equation}
with $\tan\beta = \sin 2\theta$.
\[
\begin{tikzpicture}[thick]
  \draw (-2,0) -- (2,0);
  \draw (-2,0) .. controls (-1,2) and (1,2) .. (2,0);
  \draw[thin] (-2.4,0.8) -- (3,0.8) node[right] {$S$};
  \node (C)    at (-1.45,0.8) [dot, fill=black, minimum size=1.5mm] {};
  \node (K)    at ( 0,   0.8) [dot, fill=black, minimum size=1.5mm] {};
  \node (Cbar) at ( 1.45,0.8) [dot, fill=black, minimum size=1.5mm] {};
  \draw[secondary] (C.center)    -- ++( 45:1.2);
  \draw[secondary] (C.center)    -- ++(225:0.8);
  \draw[secondary] (Cbar.center) -- ++(135:1.2);
  \draw[secondary] (Cbar.center) -- ++(-45:0.8);
  \node[above left] at (C)    {$C$};
  \node[above]       at (K)    {$K$};
  \node[above right]  at (Cbar) {$C^{\rm flip}$};
\end{tikzpicture}
\]

Eve, of course, knows which of $C$ and $C^{\rm flip}$ was selected in each round, so her guessing probability for $K$ is the same as for $C$ itself: $\cos^2\theta$ in every round, and therefore $\cos^2\theta$ on average. The bound~\eqref{eq:gbound} is thus saturated. Notice that the bound is determined by the correlators alone. For $K$ the observed marginals all vanish, $\av{A_x} = \av{B_y} = 0$, so the outputs look perfectly random to Alice and Bob---and yet Eve still guesses them with probability $\cos^2\theta$. Is there any reason for Eve to generate behaviour $K$? For one thing, it makes the data look more symmetric to Alice and Bob without changing the observed CHSH value. The symmetrisation removes the marginals but not the asymmetry of the correlators; in the end, though, Eve's guessing probability depends only on the observed $S$, so the residual bias in the correlators is of secondary importance here.

\subsection{One behaviour, many realisations}

Eve can implement the behaviour $K$ in several different ways. The most obvious one is to instruct the two boxes to flip their outcomes in a pre-selected set of rounds. This is equivalent to preparing the two qubits in the mixed state 
\[
\rho
=
\frac{1}{2}\bigl(\proj{\psi_0}+\proj{\psi_1}\bigr),
\]
where
\[
\ket{\psi_0}
=
\cos\theta\ket{00}+\sin\theta\ket{11},
\qquad
\ket{\psi_1}
=
\cos\theta\ket{11}+\sin\theta\ket{00}.
\]
We can switch between $\ket{\psi_0}$ and $\ket{\psi_1}$ by flipping the outputs. The mixture can be prepared by tossing a fair coin and preparing the two qubits either in the state $\ket{\psi_0}$ or in the state $\ket{\psi_1}$. It is sometimes convenient to view this preparation differently: Eve prepares a pure state of the two boxed qubits together with an additional qubit---an ancilla---which she keeps and measures later. For example, she can prepare the state
\[
\ket{\psi}  = \frac{1}{\sqrt{2}}\Big(\ket{\psi_{0}}\ket{0}+\ket{\psi_{1}}\ket{1}\Big),
\]
and then measure her ancilla qubit in the computational basis to learn which of the two states, $\ket{\psi_{0}}$ or $\ket{\psi_{1}}$, has been prepared. This is just like tossing a fair coin to decide between $\ket{\psi_0}$ and $\ket{\psi_1}$, except that the ancilla plays the role of the coin. Eve can also choose to measure her ancilla in the conjugate basis
\[
\ket{\pm}=\tfrac{1}{\sqrt{2}}(\ket{0}\pm\ket{1}).
\]
If we switch to that basis for the ancilla, the same joint state reads
\[
\ket{\psi}=c_{+}\ket{\Phi^{+}}\ket{+}+c_{-}\ket{\Phi^{-}}\ket{-},
\]
where
\[
\ket{\Phi^{\pm}}=\frac{1}{\sqrt{2}}\bigl( \ket{0}\ket{0}\pm \ket{1}\ket{1}\bigr)
\qquad\text{and}\qquad
c_{\pm}=\sqrt{\half\,(1\pm \sin 2\theta)}.
\]
Expressing $\rho$ as a mixture of Bell states can have its merits---calculations are often easier in the Bell basis---but not here. When the objective is to guess the outcomes of $Z$ measurements on the boxed qubits, measuring the ancilla in the $\ket{\pm}$ basis, the eigenbasis of $X$, is not a clever move. Can you see why?

Last but not least, here is one more---and perhaps the most telling---way of writing the same joint state:
\begin{equation}
\label{eq:sourceancilla}
\ket{\psi}= \frac{1}{\sqrt{2}}\big(\ket{00}\ket{e_{0}}+\ket{11}\ket{e_{1}}\big),
\end{equation}
where Eve's ancilla states are
\[
\ket{e_{0}}= \cos\theta\,\ket{0}+\sin\theta\,\ket{1},
\qquad
\ket{e_{1}}= \sin\theta\,\ket{0}+\cos\theta\,\ket{1}.
\]
This time the two ancilla states are normalised but \emph{not} orthogonal: their
overlap is
\[
\langle e_0|e_1\rangle = \sin 2\theta .
\]
They are Eve's record of Alice's result: $\ket{e_0}$ tags the outcome $0$ and
$\ket{e_1}$ tags the outcome $1$ of the $A_0=Z$ measurement. Once Alice has measured, the joint state of the boxes and the ancilla is, from Eve's perspective, no longer the pure state~\eqref{eq:sourceancilla} but the equally weighted mixture
\begin{equation}
\label{eq:cqmix}
\frac{1}{2}\proj{00}\otimes \proj{e_0}
+
\frac{1}{2}\proj{11}\otimes \proj{e_1}.
\end{equation}
Instead of two correlated random variables, here we have a
classical variable correlated with quantum states---a \emph{classical--quantum
state}, or \emph{cq-state}, of the form~\eqref{eq:cqstate} introduced in
Section~\ref{sec:entropy}: Alice's outcome plays the role of the classical
register, and Eve holds the correlated quantum state $\rho_k$. To learn $k$,
Eve must distinguish the states $\rho_k$.

In our case $k\in\{0,1\}$ with $\rho_0=\proj{e_0}$ and $\rho_1=\proj{e_1}$, so reading Alice's result means telling $\ket{e_0}$ and $\ket{e_1}$ apart. Here, though, quantum mechanics is distinctly unhelpful to Eve: non-orthogonal states cannot be distinguished with certainty by any measurement whatsoever. The best she can
manage is the \href{https://en.wikipedia.org/wiki/Quantum_state_discrimination}{Helstrom measurement}, the one that maximises her chance of guessing right. For two equally likely pure states this optimal measurement turns out to be pleasingly simple: project onto the orthonormal basis sitting symmetrically between
$\ket{e_0}$ and $\ket{e_1}$---which here is none other than the computational
basis $\{\ket{0}, \ket{1}\}$ of the ancilla, as shown below.

\[
\begin{tikzpicture}[scale=1.2]
  \coordinate (O) at (0,0);
  \coordinate (H) at (2.5,0);
  \coordinate (V) at (0,2.5);
  \coordinate (E0) at (30:2.5);
  \coordinate (E1) at (60:2.5);
  \draw [->,secondary] (O) -- (V) node [left,rotate=90,yshift=15,xshift=10] {{\small $\ket{1}$ guess $\ket{e_1}$}};
  \draw [->,secondary] (O) -- (H) node [below] {{\small $\ket{0}$ guess $\ket{e_0}$}};
  \draw [->,primary] (O) -- (E0) node [below right] {$\ket{e_0}$};
  \draw [->,primary] (O) -- (E1) node [above left] {$\ket{e_1}$};
  \draw [-,dashed,secondary] (O) -- (45:3);
  \pic[draw,secondary,"\scriptsize$\theta$",angle eccentricity=1.5,angle radius=0.9cm] {angle=H--O--E0};
  \pic[draw,secondary,"\scriptsize$\theta$",angle eccentricity=1.5,angle radius=0.9cm] {angle=E1--O--V};
\end{tikzpicture}
\]

One can read the guessing probability straight off the diagram: in the
computational basis Eve identifies the state correctly with probability
$|\braket{0\,|e_0}|^2=|\braket{1\,|e_1}|^2=\cos^2\theta$. The same value follows from the general two-state formula (Note~\ref{q:helstrom} in \emph{About density operators and quantum channels}), which gives the optimal success probability
\[
P_{\mathrm{succ}}= \tfrac{1}{2}\Bigl(1+\sqrt{1-|\braket{e_0|e_1}|^2}\,\Bigr).
\]
With $|\braket{e_0|e_1}|=\sin 2\theta$ this is
\[
P_{\mathrm{succ}}=\tfrac{1}{2}\bigl(1+\cos 2\theta\bigr)=\cos^2\theta,
\]
exactly the guessing probability we found earlier. Re-expressing the joint
state through Eve's ancilla offers a fresh perspective on her side information,
but it does not improve her chances.

In summary, a Bell test makes it possible to place a tight upper bound on the predictability
of the outcomes $a$ and $b$. Nobody, not even the designer of the boxes, can surpass the
bound~\eqref{eq:gbound}.

\[
\begin{tikzpicture}[thick,scale=1.3]
  \draw (-2,0) -- (2,0);
  \draw (-2,0) .. controls (-1,2) and (1,2) .. (2,0);
  \draw[thin, dotted] (-3.2,0) -- (2.6,0);
  \draw[thin, dotted] (-3.2,0.75) -- (2.6,0.75);
  \draw[thin, dotted] (-3.2,1.5) -- (2.6,1.5);
  \draw[thick, ->] (2.8,-0.2) -- (2.8,2.0);
  \draw[thin] (2.6,0) -- (3.0,0);
  \draw[thin] (2.6,0.75) -- (3.0,0.75);
  \draw[thin] (2.6,1.5) -- (3.0,1.5);
  \node at (3.5,0) {\small $2$};
  \node at (3.5,0.75) {\small $S$};
  \node at (3.5,1.5) {\small $2 \sqrt{2}$};
  \node at ( 0,   1.5)  [dot, fill=black, minimum size=1.5mm] {};
  \node at (-1.50,0.75) [dot, fill=black, minimum size=1.5mm] {};
  \node at ( 1.50,0.75) [dot, fill=black, minimum size=1.5mm] {};
  \node at ( 0,   0.75) [dot, fill=black, minimum size=1.5mm] {};
  \node at ( 0,   0)    [dot, fill=black, minimum size=1.5mm] {};
  \node[anchor=east] at (-3.3,0) {\small Eve may know everything};
  \node[anchor=east] at (-3.3,0.75) {\small $P_{\mathrm{guess}}\leq \thalf\left[1 + \thalf\sqrt{\,8 - S^2\,}\right]$};
  \node[anchor=east] at (-3.3,1.5) {\small Eve knows nothing};
\end{tikzpicture}
\]
We can now lower-bound the min-entropy, which quantifies Eve's uncertainty
about the outcome in a single round of the Bell experiment:

\begin{mybox}
\begin{equation}
\label{eq:RMIN}
\begin{aligned}
 H_{\min}(K\mid E)
 \ge -\log_2 P_g(S)
 =&  1-\log_{2}\!\left(
 1+\tfrac12\sqrt{\,8- S^2\,}
 \right)\\
  -\log_2 P_g(\omega)=&
1-\log_{2}\!\left(
1+\sqrt{\,2-4(2\omega-1)^2\,}
\right).
\end{aligned}
\end{equation}
\end{mybox}

This is the best Eve can do in her attempt to reduce the uncertainty per round. The bound tells Alice and Bob how much unpredictability is guaranteed, and hence how many secret bits can, in principle, be extracted so as to look uniformly random to Eve.

\section{On the importance of being typical}
\label{sec:typical}

The Bell experiment consists of many independent rounds, and Eve need not
measure her ancillas round by round. She may instead store them all in a
quantum memory, wait until the experiment is over, and only then perform a
single joint measurement on the lot. Such collective measurements can extract
more information than measuring the ancillas one at a time, so they are worth a
closer look.

The key to understanding them is the notion of a \emph{typical set} or, in the
quantum case, a \emph{typical subspace}. We already met this idea in
Section~\ref{sec:secret-key-rate}, in connection with the asymptotic behaviour
of the smooth min-entropy, but it does no harm to recall the basics. Let us
begin with the classical case.

\subsection{Typical sequences}

The asymptotic equipartition property (AEP), sometimes called the
typical-sequences theorem, states that for a long sequence of independent and
identically distributed random variables, almost all realisations lie in a
comparatively small typical set. The sequences in this set are nearly
equiprobable, and the total probability of the typical set approaches $1$ as
the length of the sequence tends to infinity.

\com{As usual, once words such as ``almost'', ``nearly'', and ``approaches''
are made precise, one is quickly surrounded by epsilons and deltas.  They
are needed, but they often obscure the main idea.  Here I will use them
sparingly, for my aim is only to convey the basic intuition and draw the
picture, leaving the formal details to the many excellent textbooks on
the subject, such as
\href{https://onlinelibrary.wiley.com/doi/book/10.1002/047174882X}{Cover
and Thomas, \emph{Elements of Information Theory}}.}

As an illustrative example, consider an i.i.d.\ source that generates $n$-bit blocks, where each bit is produced independently with $p(1)=p>\half$ and $p(0)=1-p$. As $n$ grows, the probability of seeing the most likely sequence, $111\ldots 1$, decreases exponentially as $p^n$. The output becomes dominated by typical binary strings which have roughly $np$ ones and $n(1-p)$ zeros, i.e.\ Hamming weight approximately~$np$. By \href{https://en.wikipedia.org/wiki/Hoeffding\%27s_inequality}{Hoeffding's inequality}, the probability $\epsilon$ that the Hamming weight differs from~$np$ by more than~$n\delta$ decreases as $2\exp\!\bigl(-2n\delta^2\bigr)$, so in the asymptotic limit the outputs consist almost entirely of typical strings. Notice that the most likely string, $111\ldots 1$, is \emph{not} typical. The probability of a specific typical output $\bar a\in\{0,1\}^n$ with $np$ ones and $n(1-p)$ zeros can be written as

\[
p(\bar a) \;\approx\; p^{np}(1-p)^{n(1-p)} = 2^{n(p\log_2 p + (1-p)\log_2(1-p))} = 2^{-nh(p)},
\]
where $h(p)$ is the binary Shannon entropy.

\ex{Using Stirling's approximation $n! \simeq \sqrt{2\pi n}\left(\frac{n}{e}\right)^n$, or otherwise, show that the number of binary strings of length $n$ with exactly $pn$ zeros is
\[
\binom{n}{pn}\approx 2^{n h(p)}.
\]
}

What makes the typical set remarkable is that each of its members has
vanishingly small probability $\approx 2^{-nh(p)}$, yet the exponentially
large number of such sequences---approximately $2^{nh(p)}$---ensures
that together they carry nearly all the probability mass.  Thus,
although there are $2^n$ possible binary strings, only about
$2^{nh(p)}$ occur with non-negligible probability, each with
probability roughly $2^{-nh(p)}$.

This is the classical asymptotic equipartition property. For large $n$, the source therefore produces approximately $nh(p)$ nearly uniformly distributed bits per block, and the binary Shannon entropy $h(p)$ measures the randomness per bit. If we are prepared to ignore the rare atypical outcomes, whose total probability is at most $\epsilon$, then the min-entropy of the remaining distribution approaches the Shannon entropy. The reason is simple: the probability is spread almost uniformly over the typical set. The main message is that, in the case of many independent repetitions, it is the typical set that matters. In the quantum case, it is the typical subspace.

\subsection{Typical subspaces}

Let us return to the quantum scenario. Eve, who can store her ancillas in a quantum memory, may perform a collective measurement on all of them. After completing $n$ rounds Eve's knowledge of the binary sequence  $k = (k_1 \cdots k_n) \in \{0,1\}^n$  registered by Alice depends on her ability to differentiate between the correlated quantum states,
\begin{equation}
    \ket{\mathbf{e}_k} = \ket{e_{k_1}} \otimes \cdots \otimes \ket{e_{k_n}}.
\end{equation}
Now the cq-state reads,
\[
\rho_{KE}= \frac{1}{2^n} \sum_{k\in\{0,1\}^n} \proj{k} \otimes \proj{\mathbf{e}_k}
\]
Eve knows that her ancilla qubits are in one of the states $ \ket{\mathbf{e}_k}$ and that all such states are equally likely to appear. If we ignore (trace over) the classical part of the cq-state above we can say that Eve's ancillas are described by the density operator 
\[
\frac{1}{2^n} \sum_{k\in{\{0,1\}^n}}  \proj{\mathbf{e}_k} = \rho^{\otimes n},
\]
where 

\begin{equation}
\label{eq:densig}
\rho = \frac{1}{2}\left(\proj{e_0}+\proj{e_1}\right).
\end{equation}

The state vectors $\ket{\mathbf{e}_k}$ all live in the $2^n$-dimensional Hilbert space of Eve's $n$ ancilla qubits but, as they are not mutually orthogonal, they are not spread uniformly over the entire Hilbert space. Indeed, although $\rho^{\otimes n}$ has full support on a $2^n$-dimensional Hilbert space, almost all of its weight is concentrated on a \emph{typical subspace} of dimension $\approx 2^{n H(\rho)}$, where
\[
H(\rho) = -\Tr(\rho \log_2 \rho)
\]
is the \emph{von Neumann entropy} of $\rho$. Recall that it equals the Shannon entropy of the eigenvalues of~$\rho$. To see why, work in the eigenbasis: $\rho = p_1 \proj{u_1} + p_2 \proj{u_2}$ is simply a classical mixture of the orthogonal eigenstates $\ket{u_1}$ and $\ket{u_2}$, with the eigenvalues $p_1$ and $p_2$ playing the role of probabilities. Consequently $\rho^{\otimes n}$ is a mixture of the tensor products
\[
\ket{u_{k_1}} \otimes \cdots \otimes \ket{u_{k_n}},
\]
each weighted by how many $\ket{u_1}$'s and $\ket{u_2}$'s it contains. For large $n$ almost all of the weight sits on the \emph{typical} products---those with roughly $p_1 n$ factors $\ket{u_1}$ and $p_2 n$ factors $\ket{u_2}$. By the same counting argument as in the classical case, there are about $2^{n H(\rho)}$ such typical tensor product states. They are mutually orthogonal and span the \emph{typical subspace} $\mathcal{T}$, of dimension $\approx 2^{n H(\rho)}$, inside the full $2^n$-dimensional Hilbert space of the $n$ ancilla qubits. Restricted to $\mathcal{T}$, the eigenvalues of $\rho^{\otimes n}$ are all close to $2^{-nH(\rho)}$ and $\rho^{\otimes n}$ behaves, for most purposes, like the maximally mixed state $\id_{\mathcal{T}}/\dim\mathcal{T}$ on $\mathcal{T}$.

Therefore, any measurement attempting to distinguish the $2^n$ possible binary strings produces, with very high probability, only $2^{n H(\rho)}$ distinguishable outcomes and provides Eve with $nH(\rho)$ bits of information. Given that 
\[
\rho = \frac{1}{2}\left(\proj{e_0}+\proj{e_1}\right)=
 \thalf  \left[
 \begin{array}{cc}
1 & \sin{2\theta}  \\
 \sin{2\theta} & 1 \\
 \end{array}
 \right]
\]
has eigenvalues $\thalf(1\pm \sin 2\theta)$, the von Neumann entropy reads $H(\rho)=h\bigl(\thalf(1+ \sin 2\theta)\bigr)$. 

Before Eve measures her ancillas she has no clue about the $n$-bit string $k$. Her uncertainty is $H(K)=n$ bits. Her attempt to distinguish the states $\ket{\mathbf{e}_k}$ hands her at most $n H(\rho)$ bits of information, leaving the conditional entropy (recall our discussion of the conditional von Neumann entropy and formula \eqref{eq:convonneu}),
\[
  H(K\mid E)=H(K)-n H(\rho)=n\bigl(1-h(\thalf(1+\sin 2\theta))\bigr)\ \text{bits}.
\]
Dividing by $n$ and expressing $\sin 2\theta$ in terms of $\omega$ or $S$ gives the residual uncertainty per round,

\begin{mybox}
\begin{equation}
\label{eq:R}
\begin{aligned}
H(K\mid E) &\;=\; 1 - h\!\left(\tfrac{1}{2} + \tfrac{1}{2}\sqrt{16\,\omega(\omega-1)+3}\,\right) \\
    &\;=\; 1 - h\!\left(\tfrac{1}{2} + \tfrac{1}{4}\sqrt{S^{2} - 4}\,\right).
\end{aligned}
\end{equation}
\end{mybox}

In the asymptotic limit of many rounds this is the lowest conditional von Neumann entropy consistent with the observed value $S$ or $\omega$.

\section{In the end Eve cannot outsmart Alice and Bob}

As we have seen, if Eve offers boxes that win the CHSH game with success rate above $75\%$---equivalently, with CHSH value $S>2$---she must give up some knowledge of the outcomes those boxes produce in Alice and Bob's hands. In any single run her probability of guessing a given output is bounded by $P_g(S)$, given in~\eqref{eq:gbound}. To turn this into a statement about uncertainty we use the min-entropy, which has the clean operational meaning we discussed earlier: it counts how many near-uniform bits can be extracted so that, in the end, Eve's knowledge of them is no better than a coin toss. We first placed a lower bound on the single-round conditional min-entropy $H_{\min}(K\mid E)$ (see~\eqref{eq:RMIN}), and then turned to many uses of the boxes under the i.i.d.\ assumption. Over many rounds one may keep only the typical sequences and throw the atypical ones away---even though the atypical set contains the single most likely sequence---because the typical set carries almost all of the probability. This is what the smooth min-entropy does, and it reveals that the asymptotic rate, the uncertainty per round, is the conditional von Neumann entropy

\[
  H(K\mid E)=\lim_{n\to\infty}\frac{1}{n}\,H^{\epsilon}_{\min}(K^n\mid E^n).
\]

It is instructive to compare it with $H_{\min}(K\mid E)$ from~\eqref{eq:RMIN}. Plotting the two against the CHSH value $S$:

\[
\begin{tikzpicture}
\begin{axis}[
  width=11.5cm, height=6.4cm,
  xlabel={CHSH value $S$}, ylabel={bits per round},
  xmin=2, xmax=2.84, ymin=0, ymax=1.05,
  xtick={2,2.2,2.4,2.6,2.8284}, xticklabels={$2$,$2.2$,$2.4$,$2.6$,$2\sqrt2$},
  grid=major, every axis plot/.append style={line width=1pt},
  domain=2.0:2.826, samples=220,
]
\addplot[secondary] {1 - ( -(0.5+0.25*sqrt(x^2-4))*ln(0.5+0.25*sqrt(x^2-4))/ln(2) - (1-(0.5+0.25*sqrt(x^2-4)))*ln(1-(0.5+0.25*sqrt(x^2-4)))/ln(2) )};
\addplot[cPlum, dashed] {1 - ln(1+0.5*sqrt(8-x^2))/ln(2)};
\node[secondary,anchor=south east] at (axis cs:2.64,0.62) {\small $H(K\mid E)$, von Neumann};
\node[cPlum,anchor=north west] at (axis cs:2.46,0.20) {\small $H_{\min}(K\mid E)$};
\end{axis}
\end{tikzpicture}
\]

Both vanish at the classical bound $S=2$ and reach one
full bit at the Tsirelson bound $S=2\sqrt2$, but in between the von Neumann
entropy $H(K\mid E)$ per round sits comfortably above the min-entropy
$H_{\min}(K\mid E)$ per round---the extra margin is precisely what smoothing buys us in the asymptotic, many-round regime.

So which one should Alice and Bob use? It depends on how much data they have. For a single round, or a short run where finite-size effects still bite, the conservative min-entropy bound $H_{\min}(K\mid E)$ is the honest figure. For long runs, where the rounds pile up, typicality matters, and the smooth min-entropy approaches its asymptotic rate, it is the larger von Neumann entropy $H(K\mid E)$ that sets the uncertainty per round. The gap between the two curves is the reward for patience: collect enough rounds and the guaranteed uncertainty rate climbs from the dashed curve up to the solid one. One way or another, the moral is the same---if Eve is willing to hand over devices that violate the CHSH inequality, Alice and Bob can turn that violation against her and distil bits that, to Eve, look perfectly random.

\section*{Summary}
\begin{idea}
Whatever quantum realisation Eve chooses for the boxes, the observed CHSH
value $S$---equivalently the success rate $\omega$---fixes how much she can know
about the outputs that Alice and Bob will use as key bits. Her optimal strategy
is an extreme behaviour built from a partially entangled two-qubit state
(see~\eqref{eq:cleverst} and~\eqref{eq:cleverob}), and it caps her probability
of guessing any single key bit at
\[
P_{\mathrm{guess}}\le \tfrac{1}{2}\bigl(1+\tfrac{1}{2}\sqrt{8-S^{2}}\bigr)
= \tfrac{1}{2}\Bigl(1+\sqrt{16\,\omega(1-\omega)-2}\,\Bigr).
\]
This fixes the single-round min-entropy
$H_{\min}(K\mid E)=-\log_2 P_{\mathrm{guess}}$. Over many rounds, however, the
bound is far too conservative: in the i.i.d.\ scenario the outputs are
overwhelmingly \emph{typical} sequences, whereas the single most likely
sequence---the one the worst case fixates on---is itself atypical and almost
never occurs. We therefore \emph{smooth} the min-entropy, discarding rare events
of total probability at most~$\epsilon$. The smooth min-entropy then accumulates
essentially linearly in the number of rounds (see~\eqref{eq:askR}), and in the
asymptotic limit defines a secret key rate governed not by the worst-case
guessing probability but by the conditional von Neumann entropy per round,
$R=H(K\mid E)$, given in~\eqref{eq:R}.
\end{idea}

\section*{Notes}

\Q Two independently chosen typical strings, each a long $n$-fold tensor product of randomly selected $\ket{e_0}$ and $\ket{e_1}$, with $\braket{e_0|e_1}=c$, will almost surely differ in about $n/2$ positions, and their product vectors are then exponentially close to orthogonal.

\ex{Consider two product states, each a long tensor product of $\ket{e_0}$ and $\ket{e_1}$, with $\braket{e_0|e_1}=c$,
\[
\ket{\mathbf{e}_k}
=
\ket{e_{k_1}}\otimes\cdots\otimes\ket{e_{k_n}},
\qquad
\ket{\mathbf{e}_\ell}
=
\ket{e_{\ell_1}}\otimes\cdots\otimes\ket{e_{\ell_n}}.
\]
Show that if the two strings differ in $d$ positions, i.e.\ their Hamming distance is $d$, then
\[
|\braket{\mathbf{e}_k|\mathbf{e}_\ell}|
= |c|^{\,d} .
\]
For typical distinct strings the Hamming distance $d$ is proportional to $n$, so long product states corresponding to different typical sequences become almost orthogonal---even when the constituent vectors $\ket{e_0}$ and $\ket{e_1}$ are not.
}
\Q 
 Let $\rho$ be a qubit density operator arising as a mixture of signal states $\rho_k$ occurring with probability $p_k$, that is 
\[
\rho =\sum_k p_k \rho_k.
\]
Consider $n$ independent uses of this source, described by the tensor-product state $\rho^{\otimes n}$ on a Hilbert space of dimension $2^n$. Ben Schumacher showed that, for large $n$, this state is---with high probability---supported on a much smaller subspace, the \emph{typical subspace}, of dimension approximately $2^{\,n H(\rho)}$, where
\[
H(\rho) = -\Tr(\rho \log_2 \rho)
\]
is the von Neumann entropy of $\rho$. In other words, although $\rho^{\otimes n}$ formally inhabits a $2^n$-dimensional space, only about $n H(\rho)$ qubits' worth of it carries any appreciable weight---the quantum counterpart of Shannon's typical sequences.

\Q Closely related to Schumacher's quantum data compression is the \emph{Holevo information} of the ensemble $\mathcal E=\{p_k,\rho_k\}$,
\[
\chi(\mathcal E)= H(\rho)-\sum_k p_k\, H(\rho_k).
\]
It is the asymptotic number of classical bits per signal that can be recovered from the ensemble, in the limit of many uses and optimal collective measurements. These quantum analogues of Shannon's random-coding argument were developed primarily by \href{https://en.wikipedia.org/wiki/Alexander_Holevo}{Alexander Holevo},
\href{https://en.wikipedia.org/wiki/Benjamin_Schumacher}{Ben Schumacher}, and
\href{https://denison.edu/people/michael-westmoreland}{Mike Westmoreland}.
The precise mathematical formulation is beyond the scope of these lectures, but the gist should be clear. For more, see for instance the textbook \emph{\href{https://www.cambridge.org/9780521875349}{Quantum Processes, Systems, and Information}} by Schumacher and Westmoreland. If you are just getting started with the foundational concepts, Mark~M.~Wilde's freely available lecture notes \emph{\href{https://arxiv.org/abs/1106.1445}{From Classical to Quantum Shannon Theory}} are an excellent place to begin---and there is no shortage of further material on the subject online.

\Q How can we see that collective measurements may reveal more information than measuring each system separately?

Let us apply the same yardstick---the number of bits gained, as measured by the Shannon entropy of the outcomes---to our particular case, comparing what Eve learns by measuring her ancillas one at a time with what she learns from an optimal collective measurement on all of them.

For pure signal states $H(\rho_k)=0$, so the Holevo information is
\[
\chi(\mathcal E)= h\bigl(\tfrac{1}{2}(1 + \sin 2\theta)\bigr)
\]
per qubit; this is the asymptotic information per signal accessible to an optimal collective measurement. It exceeds the information obtained from the best single-qubit (Helstrom) measurement, namely $1 - h\bigl(\tfrac{1}{2}(1 + \cos 2\theta)\bigr)$. The gap between the two is exactly the advantage of measuring the ancillas together rather than one by one.

The two quantities are compared below, as functions of $\theta$. The collective curve lies above the single-qubit one everywhere except at the two extremes: a product state ($\theta=0$), where both measurements already extract the full bit, and a maximally entangled state ($\theta=\pi/4$), where Eve's two signal states coincide and neither learns anything. In between, the gap is the bonus Eve reaps by waiting and measuring her ancillas together.
\[
\begin{tikzpicture}
\begin{axis}[
  trig format plots=rad,
  width=11.5cm, height=6.6cm,
  xlabel={$\theta$}, ylabel={accessible information in bits},
  domain=0.03:0.755, samples=150,
  xmin=0, xmax=0.7854, ymin=0, ymax=1.06,
  xtick={0, 0.19635, 0.3927, 0.58905, 0.7854},
  xticklabels={$0$, $\frac{\pi}{16}$, $\frac{\pi}{8}$, $\frac{3\pi}{16}$, $\frac{\pi}{4}$},
  grid=major, every axis plot/.append style={line width=1pt},
]
\addplot[secondary]
  {-(0.5*(1+sin(2*x)))*ln(0.5*(1+sin(2*x)))/ln(2)
   -(1-0.5*(1+sin(2*x)))*ln(1-0.5*(1+sin(2*x)))/ln(2)};
\node[secondary, anchor=south west] at (axis cs:0.30,0.78)
   {\small $\chi(\mathcal E)$, collective};
\addplot[cPlum, dashed]
  {1-(-(0.5*(1+cos(2*x)))*ln(0.5*(1+cos(2*x)))/ln(2)
      -(1-0.5*(1+cos(2*x)))*ln(1-0.5*(1+cos(2*x)))/ln(2))};
\node[cPlum, anchor=north west] at (axis cs:0.2,0.2)
   {\small Helstrom, single-qubit};
\draw[<->, gray, thin] (axis cs:0.45,0.300) -- (axis cs:0.45,0.495);
\node[gray, anchor=west, font=\scriptsize] at (axis cs:0.60,0.40) {};
\end{axis}
\end{tikzpicture}
\]
We shall use the Holevo quantity in \emph{Randomness you can trust, devices you cannot}, when we discuss the key rate in DIQKD.

\Q What is the optimal measurement, the one that extracts the most information about $k$ (the so-called accessible information)? 

In general there is no simple closed form for the optimal measurement. Apart
from a few special cases---the Helstrom measurement for two states being the
most important one---the optimum has to be found numerically. There is,
however, a canonical and often near-optimal choice with a clean formula: the
\emph{pretty good measurement} (PGM), also called the \emph{square-root
measurement}. We describe it in Note~\ref{q:pgm} of \emph{About density operators and quantum channels}. Given an ensemble of
states, the PGM is constructed directly from the signal states and their average
state, avoiding the usually difficult optimisation over all POVMs. Despite its
modest name, it is optimal in many symmetric examples and provably close to
optimal in broad settings. It is therefore a useful benchmark: explicit,
simple to analyse, and often within a small factor of the best possible success
probability. Conceptually, it also makes clear that distinguishability depends
not only on the pairwise overlaps of the signal states, but also on how they sit
inside the support of their average state.

\com{The playful name ``pretty good measurement'' comes from Paul Hausladen and
\href{https://en.wikipedia.org/wiki/William_Wootters}{Bill Wootters}, who used
it in their 1994 paper
\href{https://www.tandfonline.com/doi/abs/10.1080/09500349414552221}{A Pretty
Good Measurement for Distinguishing Quantum States}. Bill Wootters is one of
the quiet pioneers of quantum information science. Many of his papers touch on
deep foundational questions while offering simple and elegant explanations.
Highly recommended.}

\newpage


\part[{
  \vspace{2.2em}
  \begin{center}
    \includegraphics[width=0.6\textwidth]{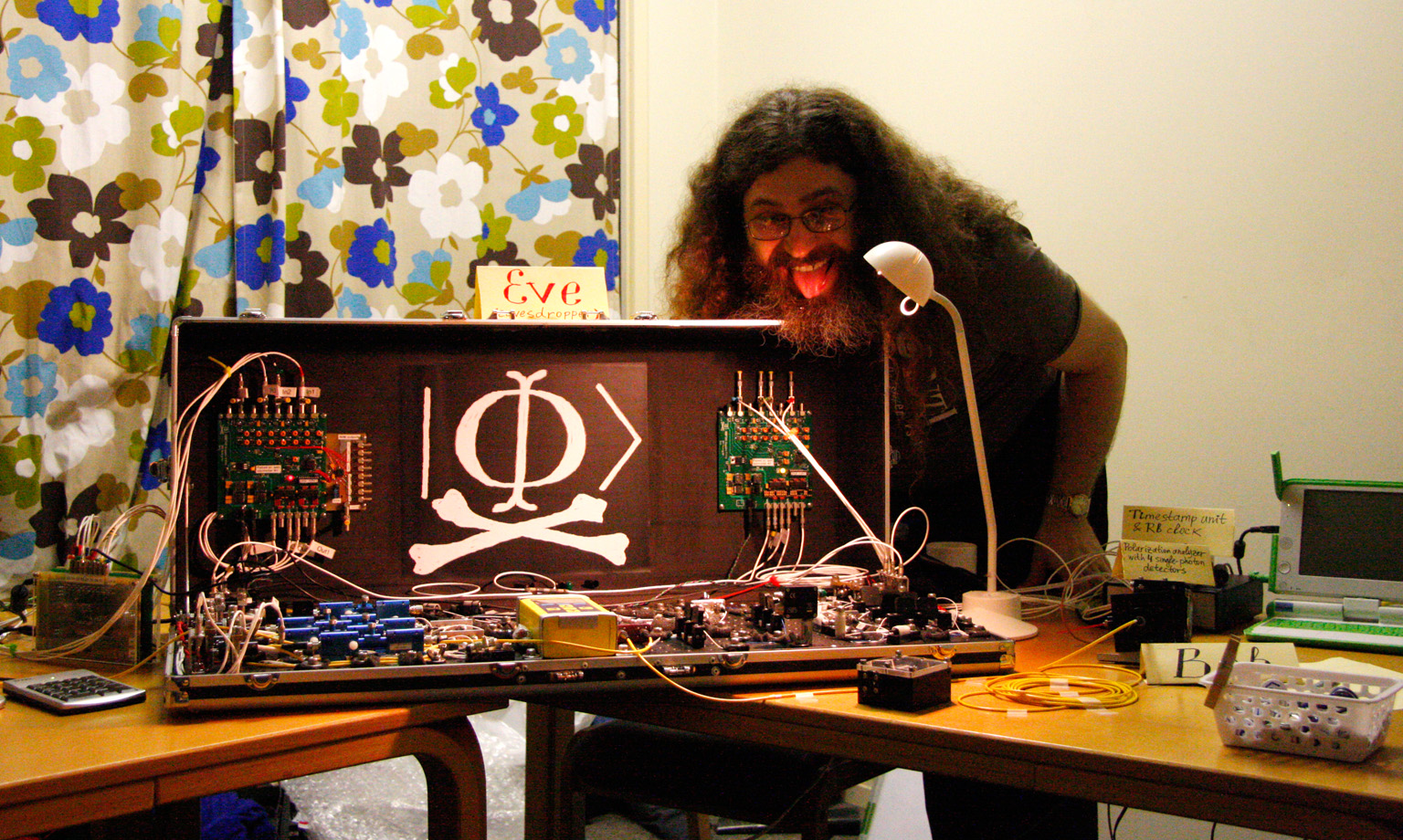}
  \end{center}
  \begin{center}
    \begin{minipage}{0.85\textwidth}
      \itshape\small
\href{http://www.vad1.com/lab/}{Vadim Makarov}, quantum hacker extraordinaire, proudly presenting the tools of his trade: a quantum-hacking kit. Although Vadim now works on developing QKD certification tests for the European Union, his broader expertise lies in probing the vulnerabilities of imperfect implementations of QKD. His best-known attacks showed that the single-photon detectors in commercial prepare-and-measure QKD systems can be \href{https://www.nature.com/articles/nphoton.2010.214}{blinded with bright light} and then coaxed into clicking exactly when the eavesdropper wants them to. Such experiments are not an argument against QKD, but a pointed reminder that a security proof protects a protocol only under its stated assumptions---and that the hardware must honour those assumptions too. More than anything, they make the case for the device-independent approach, where security rests on the observed correlations rather than on trust in the box. \emph{Photo credit: Vadim Makarov.}
    \end{minipage}
  \end{center}
}]{Randomness you can trust, \\ devices you cannot}

\section{Randomness}
\label{sec:randomness}
Long before probability became a mathematical discipline, philosophers were already
debating what we would now call the status of randomness: is ``chance'' something
in the world, or merely in our description of it? In the early atomist tradition,
Leucippus articulated the stark deterministic view that ``nothing happens at random,
but everything by necessity.'' On this account, chance is subjective---a convenient
label for events whose causes are hidden or too complex to track, rather than a genuine
feature of nature itself.

A contrasting position was advanced by Epicurus and later Lucretius, who argued that not everything unfolds by necessity alone. Atoms, they suggested, may sometimes deviate ``at no fixed time or place'', thereby breaking the perfect chain of causes. Despite this early challenge, the idea that chance merely reflects ignorance of underlying causes remained dominant until the early twentieth century. We naturally think in terms of causes and reasons, and recoil at the idea that something might happen for no reason at all. But then quantum theory came along and, as we have seen in these lectures, challenged our intuitive worldview. Today we tend to believe that randomness can be both objective and subjective. The subjective part is familiar and easy to digest. The objective part is more challenging to accept, but if we exclude instantaneous signalling and accept the refutation of local hidden variables, then we have to accept objective randomness. This opens the possibility of designing sources of randomness that are verifiably random for everyone.

\begin{mybox}
A photon and a symmetric beam-splitter make a perfect random number generator, right? \[
\begin{tikzpicture}
\path (0,0) pic {beamsplitter};
\draw [thick,middlearrow={Latex}{0.6}] (0,0) to (0,2) pic {measure top={$1$}};
\draw [thick,middlearrow={Latex}{0.8}] (-1.1,0) to (2,0) pic {measure left={$0$}};
\node at (-1.5,0) [dot, fill=black, minimum size=2.5mm] {};
\end{tikzpicture}
\]
Quantum theory tells us that nobody---absolutely nobody---can predict whether the incoming photon will be transmitted or reflected. But how can we be sure that the experimental set-up is really the one shown in the diagram, rather than merely a schematic representation of a more complicated apparatus? Without inspecting the set-up in detail, we can never be certain; and even a thorough inspection cannot exclude the possibility that we have missed something. Can a device certify itself? This one cannot. But some can!
\end{mybox}

\subsection{Would you buy such a device?}
\label{sec:buy-device}

Here is the problem we are about to solve. Suppose Alice has bought a device that purportedly generates random bits---or so claims Eve, who designed, manufactured, and sold it. The bits are supposed to be truly unpredictable for \emph{anyone}, including Eve. Can Alice verify this claim?

\[
\begin{tikzpicture}
  \tikzset{block/.style={draw=black, fill=lightgray, thick, minimum size=1cm, text centered}}
  \node (AB) [block] {};
  \node (AX) [right=of AB] {};
  \path[->] (AB) edge (AX);
  \node (R) [right=of AB]
    {$0\; 1\; 0\; 1\;1\; 1\;1\; 1\;0\; 1\;1\; 1\;0\; 1\;0\; 0\; 0\; 1 \ldots$};
\end{tikzpicture}
\]

Alice could, in principle, open the device and check whether its internal workings look
legitimate, but any truly thorough inspection is likely to be beyond her expertise, and
she can never completely exclude the possibility that a technologically superior Eve is
deceiving her. For instance, Eve might have pre-generated a long sequence of random bits
at the factory, stored them in two memory chips, and then cleverly hidden one inside the
device while keeping the other. The device would then simply read out pre-programmed bits
from its memory. The output would still appear random to Alice, but Eve would know exactly
what comes next. Surprisingly, there is a way for Alice to request a device from Eve that will test itself---and you may already know how to do it!

Philosophical debate aside, for our purposes randomness simply means \emph{unpredictability}. We view the output as a random variable $A$, possibly correlated with another random variable $E$ that represents Eve's information about $A$. We already know that if Alice can estimate the conditional min-entropy,
\[
H_{\min}(A\mid E)= -\log_2 P_{\mathrm{guess}}(A\mid E),
\]
she can apply a randomness extractor to her data and produce approximately $H_{\min}(A\mid E)$ bits that are almost uniformly random from Eve's perspective. But how can Alice estimate $H_{\min}(A\mid E)$?

\subsection{CHSH-certified randomness}

With classical physics there is no way to resolve this problem---even in principle. If one does not trust the manufacturer, one cannot be certain that the device is genuinely generating random bits rather than replaying values the manufacturer already knows. In practice, one must therefore rely on a certificate issued by a trusted third party that has inspected the device. Quantum theory, by contrast, offers a radically different possibility: it allows us to certify an untrusted random number generator \emph{without ever looking inside the device}, as long as the device is designed in a certain way.

Suppose Eve, eager to sell her random number generator, offers Alice a set-up consisting of two boxes with binary inputs and outputs, identical to those in the CHSH experiment.

\[
\begin{tikzpicture}[
    block/.style={draw=black, fill=lightgray, thick,
                  minimum size=1cm, text centered},
    node distance=0.8cm
]
    \node (BoxA) [block] {A};
    \node (InA)  [left=of BoxA] {$x$};
    \node (OutA) [right=of BoxA]
        {$1\; 1\; 0\; 0\; 1\; 0\; 1\; 1\; 0\; 0\; 0\; 1\; 1\; 1\; 0\; 0\; 1\; 1 \;\ldots$};
    \draw[->] (InA)  -- (BoxA);
    \draw[->] (BoxA) -- (OutA);
    \begin{scope}[yshift=1.5cm]
        \node (BoxB) [block] {B};
        \node (InB)  [left=of BoxB] {$y$};
        \node (OutB) [right=of BoxB]
            {$0\; 1\; 0\; 1\; 1\; 1\; 1\; 1\; 0\; 1\; 1\; 1\; 0\; 1\; 0\; 0\; 0\; 1 \;\ldots$};
        \draw[->] (InB)  -- (BoxB);
        \draw[->] (BoxB) -- (OutB);
    \end{scope}
\end{tikzpicture}
\]
Our discussion here is closely related to self-testing. Eve offers Alice CHSH certification: Alice collects her random bits from one box (say~$A$), while the other box ($B$) serves only to run the CHSH test together with~$A$.

\begin{idea}
A violation of the CHSH inequality rules out predetermined outcomes and thereby certifies randomness. Any design in which the boxes produce outputs according to predetermined instructions $\lambda$ generates LHV behaviour, which cannot violate the CHSH inequality.
\end{idea}
Alice runs the CHSH test on the two boxes: she inputs $x$ and $y$, registers outputs $a$ and $b$, and checks whether $a\oplus b=xy$. If the fraction of wins reaches $\cos^2\!\tfrac{\pi}{8}\approx 0.85$---equivalently, if she observes the maximal CHSH violation $S = 2\sqrt{2}$---she knows, without any further inspection, that the boxes contain (up to local isometries) maximally entangled qubits and that the outcomes are the results of the canonical measurements. Only one behaviour achieves the maximal violation: the exposed point of the quantum set that we called $Q$ when discussing extreme points. Maximally entangled qubits cannot be entangled with anything else, so the outcomes of either box are uniformly distributed, $\av{A_x}=\av{B_y}=0$, and no entity in the world, Eve included, can predict any outcome with probability greater than~$\half$. Each outcome yields one bit of certified randomness. Alice has purchased a genuine random number generator.

In general, if Alice's CHSH tests yield a value $S$ between $2$ ($\omega=\tfrac{3}{4}$) and $2\sqrt{2}$ ($\omega\approx 0.85$), the CHSH inequality is violated, so some randomness must be present---but how much? We already know that Eve's guessing probability is bounded by $P_g(S)$ (see Eq.~\eqref{eq:gbound}), hence
\[
 H_{\min}(A\mid E) = -\log_2 P_{\mathrm{guess}}(A\mid E) \geq 1-\log_{2}\!\left(1+\thalf\sqrt{\,8-S^2\,} \right).
\]
But $P_g(S)$ does not merely bound Eve's guessing probability---it bounds \emph{anyone's}. Our discussion of Bell inequalities tells us that if we observe a CHSH value $S$, nobody in the universe can predict the individual outcomes with probability greater than $P_g(S)$. This is genuine, objective unpredictability. The certified randomness per output bit is therefore:

\begin{idea}
\begin{equation}
\label{eq:rS}
r(S)=\frac{\text{random bits}}{\text{output bits}}\geq 1-\log_{2}\left(1+\thalf\sqrt{\,8-S^2\,} \right).
\end{equation}
\end{idea}

Here is a plot of this lower bound on the randomness per output bit as a function of the CHSH value $S$.

\begin{center}
\begin{tikzpicture}
\begin{axis}[
  frontplot,
  width=0.72\linewidth, height=5.4cm,
  ymax=1.05,
  xlabel={CHSH value $S$}, ylabel={$r(S)$},
  xmin=1.95, xmax=2.88,
  xtick={2, 2.2, 2.4, 2.6, 2.8284},
  xticklabels={$2$, $2.2$, $2.4$, $2.6$, $2\sqrt{2}$},
]
\draw[gray!55, dashed, thin] (axis cs:2, 0)      -- (axis cs:2, 1);
\draw[gray!55, dashed, thin] (axis cs:2.8284, 0) -- (axis cs:2.8284, 1);
\addplot[secondary, very thick, samples=300, domain=2:2.8284]
  {1 - ln(1 + 0.5*sqrt(max(0, 8 - x^2)))/ln(2)};
\addplot[fpdot, secondary!80!black] coordinates {(2, 0) (2.8284, 1)};
\end{axis}
\end{tikzpicture}
\end{center}

Alice can then apply a randomness extractor to distil, from $n$ output bits, a string of about $r(S)\,n$ bits that is nearly uniformly distributed. The resulting string is essentially private: any other entity, whatever its prior knowledge about the source, can do no better than assign it a uniform distribution. From the adversary's perspective, the output is indistinguishable from a perfectly random string.

\subsection{Randomness in, randomness out?}
\label{sec:rand-in-rand-out}

Careful readers may be puzzled: the CHSH test itself requires \emph{some} initial randomness to estimate $S$ and certify randomness. If Alice were to choose both inputs $x$ and $y$ uniformly at random in \emph{every} round, she would spend two fresh random bits per round, while getting back at most one, merely to test whether the devices contain any quantum randomness at all. This is unnecessary. In an adversarial scenario, Alice needs only enough randomness to keep Eve honest \emph{with a prescribed confidence}. This is achieved by \emph{spot-checking}: most of the time Alice uses fixed inputs, say $(x,y)=(0,0)$, and only occasionally---in a small, randomly selected fraction of rounds called \emph{test rounds}---does she choose $x$ and $y$ uniformly at random and perform the CHSH test. Each round is thus designated as either a \emph{generation round} or a \emph{test round}.

Eve cannot exploit the rarity of tests because she does not know in advance which rounds will be tested. Any strategy that cheats on many rounds risks being caught when some of those rounds happen to be selected for testing. On the other hand, the test sample must be large enough to detect cheating and estimate the success rate $\omega$ (equivalently $S$) to the desired precision. This leads to a trade-off: more test rounds improve statistical confidence but also increase the randomness Alice must invest to select test locations and inputs.

Let us make some rough estimates. In a generation round the measurement settings are fixed (say $(x,y)=(0,0)$) and the outcomes are collected as random bits.

\[
\begin{tikzpicture}[
    block/.style={draw=black, fill=lightgray, thick, minimum size=1cm, text centered},
    bit/.style={minimum width=0.45cm, minimum height=0.5cm, text centered},
    highlight/.style={thick, fill=lightgray, draw=black},
    >={Stealth[length=3mm]}
]
    \def\xstart{4.0}     
    \def\colsep{0.45}    
    \def\rowA{0.0}
    \def\rowB{1.85}
    \def\topy{2.35}
    \def\boty{-0.5}

    \def\bitsA{1,0,1,1,0,0,1,0,0,1,1}
    \def\bitsB{0,1,1,1,1,0,1,1,1,0,1}

    \foreach \col in {2, 5, 9} {
        \pgfmathsetmacro\xpos{\xstart + \col*\colsep}
        \draw[highlight] ({\xpos-\colsep/2}, \boty) rectangle ({\xpos+\colsep/2}, \topy);
    }

    \node (AB) [block] at (1.8, \rowA) {A};
    \node (BB) [block] at (1.8, \rowB) {B};
    \node (AI) [left=0.4cm of AB] {$x=0$};
    \node (BI) [left=0.4cm of BB] {$y=0$};
    \draw[->] (AI) -- (AB);
    \draw[->] (BI) -- (BB);
    \draw[->] (AB.east) -- ({\xstart - \colsep/2}, \rowA);
    \draw[->] (BB.east) -- ({\xstart - \colsep/2}, \rowB);

    \foreach [count=\i from 0] \b in \bitsA {
        \pgfmathsetmacro\xpos{\xstart + \i*\colsep}
        \node[bit] at (\xpos, \rowA) {\b};
    }
    \foreach [count=\i from 0] \b in \bitsB {
        \pgfmathsetmacro\xpos{\xstart + \i*\colsep}
        \node[bit] at (\xpos, \rowB) {\b};
    }

    \pgfmathsetmacro\xellip{\xstart + 11*\colsep}
    \node[bit] at (\xellip, \rowA) {$\ldots$};
    \node[bit] at (\xellip, \rowB) {$\ldots$};

    \node[right, font=\small] at ({\xellip + 0.2}, {(\rowA}) {random output};
\end{tikzpicture}
\]

In test rounds (indicated by grey rectangles in the diagram) the settings are chosen uniformly at random to evaluate the CHSH criterion, thereby certifying the presence of randomness. Suppose a fraction $q$ of the $n$ total rounds are designated as test rounds. There are $\binom{n}{qn}$ possible ways to distribute these rounds within the sequence. Selecting one configuration uniformly at random requires
\[
    \log_2 \binom{n}{qn} \approx n h(q) \quad \text{bits},
\]
where $h(q)$ is the binary entropy function. Although the approximation follows formally from Stirling's formula ($\ln n! \approx n \ln n - n$ for large $n$), it has a simple intuitive reading: for each of the $n$ rounds, Alice tosses a biased coin (probabilities $q$ and $1-q$) to decide whether it is a test or generation round, consuming $h(q)$ bits of randomness per round. Additionally, each test round requires two fresh random bits for the input choices (totalling $2qn$ bits). The total seed cost is therefore
\[
\text{Randomness IN} \approx n h(q) + 2qn.
\]
Since each generation round yields at least $r(S)$ certified random bits, the total output randomness is approximately
\[
\text{Randomness OUT} \approx n (1-q) r(S).
\]

What choice of $q$ balances estimation accuracy with economy of seed randomness? By Hoeffding's inequality, for i.i.d.\ test outcomes (see~\eqref{id:hoeff}), the probability that the observed CHSH success rate deviates from the true one by more than $\delta$ is at most $\epsilon = 2\exp\!\bigl(-2 N_{\text{test}} \delta^2\bigr)$, where $N_{\text{test}} = qn$. Choosing $q=1/\sqrt{n}$ gives $N_{\text{test}}=\sqrt{n}$, and the estimation error scales as
\[
\delta = O\Big(n^{-1/4}\sqrt{\log(1/\epsilon)}\;\Big),
\]
so for fixed confidence the accuracy improves as $n$ grows. The Bell violation can thus be certified to any prescribed precision in the large-$n$ limit, while the number of test rounds remains sublinear. For $q=1/\sqrt{n}$ the seed cost becomes approximately
\[
  n h(q) + 2qn\approx \tfrac{1}{2}\sqrt{n}\,\log_2 n + O(\sqrt{n})
= O(\sqrt{n}\log n).
\]
\com{We have used a handy asymptotic estimate: for large $n$,
\[
h\left(\tfrac{1}{n}\right)\;\sim\tfrac{\log n}{n},
\]
and in our case,
\[
h\!\left(\tfrac{1}{\sqrt{n}}\right)
\;\sim\; \tfrac{1}{2}\,\frac{\log_2 n}{\sqrt{n}}
+ O\!\left(\tfrac{1}{\sqrt{n}}\right).
\]
}
\noindent The overall balance is therefore
\[
\text{Randomness IN} = O(\sqrt{n}\log n),
\qquad
\text{Randomness OUT} = \Theta(n).
\]
The seed grows only as $\sqrt{n}\log n$, while the output grows linearly in $n$: the number of certified output bits is roughly the square of the number of seed bits (up to logarithmic factors). This is known as \emph{quadratic randomness expansion}. Can we do better? Yes. Keeping Eve honest turns out to require far less randomness than one might expect. There exist protocols that achieve exponential randomness expansion, and protocols that, using more devices, can generate unbounded randomness from a finite seed. Randomness expansion remains a thriving area of research.

\begin{mybox}
We use the standard Big-O notation. The expression
$O\!\left(\sqrt{n}\,\log n\right)$ means that, for sufficiently large $n$,
the seed cost is bounded above by a constant multiple of $\sqrt{n}\,\log n$.
More generally,
\[
  \begin{aligned}
    O(g)      &:\quad \text{grows no faster than } g, \\
    \Omega(g) &:\quad \text{grows no slower than } g, \\
    \Theta(g) &:\quad \text{grows at the same rate as } g,
  \end{aligned}
\]
in each case up to a constant factor.
\end{mybox}

\ex{
Why not start with a small, fixed amount of trusted randomness to seed the process, then repeatedly feed the output of Eve's devices back into themselves, generating randomness indefinitely? In an adversarial setting this idea immediately raises a concern: what happens if the ``new'' random bits supplied to Eve's devices are bits those same devices produced earlier? Can Eve exploit this feedback loop to fool Alice? Consider different scenarios, different assumptions, different possibilities. Check the literature. There is no single answer here---you are not ticking off an exercise; you are doing research.
}

Our discussion of randomness certification is closely related to a slightly different but more familiar scenario in which the secret randomness is shared between Alice and her trusted companion Bob. The two parties then possess a common random string unknown to anyone else, which they can use for secure communication. We are thus led back to the problem of secret key distribution.

\section{DIQKD}
\label{sec:diqkd}
We conclude our discussion of Bell inequalities and their applications with a
remarkable scheme known as \emph{device-independent quantum key distribution}
(DIQKD). Key distribution is a procedure that allows two distant users, Alice
and Bob, to establish identical random sequences of bits that are secret, that
is, known only to them and to nobody else. In standard quantum key distribution
(QKD) protocols, Alice and Bob must assume that their quantum devices operate
exactly as specified. In the device-independent scenario, this assumption is
removed: Alice and Bob treat their measurement devices as ``black boxes'', and
security is certified solely from the observed input--output correlations. A
violation of the CHSH inequality guarantees that the outputs are both
unpredictable and private, even if the devices were constructed by an adversary.

In this scenario we consider a technologically superior but potentially devious
Eve, who prepares two sealed and impregnable boxes and gives one to Alice and
one to Bob. The inner workings of the devices are unknown to Alice and Bob, but
they can take them to their respective locations and probe them with randomly
and independently chosen binary inputs $x$ and $y$, to which the devices respond
with binary outputs $a$ and $b$, respectively. For the purposes of key
distribution, Eve has slightly modified the boxes by allowing one of them to
accept an additional input. Suppose Bob receives the box that can accept
$y=0,1$, and also $y=2$. Whenever $x=0$ and $y=2$ are chosen, the two boxes,
modulo some noise and imperfections, should yield the same binary outcomes $a=b$, with
the two possibilities $00$ and $11$ occurring with equal probability.

To construct such boxes, Eve may, for example, choose qubits in the maximally entangled state and the canonical observables supplemented by $B_{2}=Z$, as shown in the diagram below.

\[
\begin{tikzpicture}[scale=0.4]
  \draw [->,secondary,rotate=90] (0,0) -- (2.5,0) node [above] {$A_0$};
  \draw [->,secondary,rotate=00] (0,0) -- (2.5,0) node [right] {$A_1$};
  \draw[thick] (0,0) circle (2.5);
  \begin{scope}[shift={(20,0)}]
    \draw [->,primary,rotate=135] (0,0) -- (2.5,0) node [above left] {$B_1$};
    \draw [->,primary,rotate=45] (0,0) -- (2.5,0) node [above right] {$B_0$};
  \draw [->,primary,rotate=90] (0,0) -- (2.5,0) node [above] {$B_2$};
    \draw[thick] (0,0) circle (2.5);
  \end{scope}
  \path[->] (4.5,0) edge [dotted, <->] node[scale=1.3,pos=0.5,fill=white] {\tiny $\frac{1}{\sqrt 2}(\ket{00}+ \ket{11})$} (16,0);
\end{tikzpicture}
\]
\en{A few assumptions have been smuggled in along the way. Alice and Bob share an \emph{authenticated} classical channel, so that when they talk in public they know they are talking to each other and not to an impostor. They choose their inputs $x$ and $y$ \emph{freely}, beyond Eve's foreknowledge---which may call for trusted local randomness. Their devices sit in \emph{well-isolated} laboratories, leaking nothing except what the protocol allows. And once the key is made, the devices are safely \emph{discarded}, lest they ever fall into Eve's hands.}

The key distribution protocol consists of many rounds, followed by a post-processing stage. At the beginning of each round, Alice and Bob randomly decide whether it will be a \emph{test round} or a \emph{key generation round}. In test rounds, they choose their inputs $x$ and $y$ uniformly at random from $\{0,1\}$, whereas in key generation rounds Alice fixes her input to $x=0$ and Bob to a third setting $y=2$. The data from the test rounds---both inputs and outputs---are
announced publicly, and Alice and Bob count the fraction of rounds in which the CHSH condition is satisfied. This provides an estimate of the success rate $\omega$, or equivalently of the CHSH value $S$. They also publicly reveal outcomes from a randomly selected subset of the key generation rounds and estimate the quantum bit error rate~$Q$, the fraction of those rounds in which $a\neq b$. If both estimates lie in the acceptable range, the remaining undisclosed data from the key rounds is taken as the raw key.

For example, if the observed values are
\[
S=2\sqrt{2},\qquad Q=0,
\]
Alice and Bob infer that the boxes contain (up to local isometries) qubits in the maximally entangled state and implement the canonical measurements as in the diagram. In this case each key round generates one secret bit. This is, of course, the ideal case: saturating the Tsirelson bound self-tests the devices, certifying both the state and the measurements.

Suppose Alice and Bob, after running the CHSH test, obtain an estimate of $2<S <2\sqrt{2}$ and a non-zero quantum bit error rate~$Q$. Environmental noise and imperfections may have reduced the expected value from $S = 2\sqrt{2}$ and introduced a mismatch quantified by $Q>0$, but to remain on the safe side, Alice and Bob conservatively assume that all such deviations are due to Eve. They must now deduce the security solely from two observable quantities: $S$ and~$Q$.

Cunning Eve wants two things at once: to make her guessing probability in the key rounds as high as possible, while still producing the CHSH value $S$ that Alice and Bob observe in the test rounds. Because she cannot tell in advance which rounds will be used for testing and which for key generation, she must treat them all alike and prepare every round in the same way. We have discussed her optimal strategy---it is behaviour $K$ (see~\eqref{eq:opteve}).

If she also wants the key bits to come out uniformly distributed, her best move is to prepare, independently in each round and with equal probability, one of the two two-qubit states
\[
\ket{\psi_{0}} = \cos\theta\,\ket{00}+\sin\theta\,\ket{11},
\qquad
\ket{\psi_{1}} = \cos\theta\,\ket{11}+\sin\theta\,\ket{00},
\]
and let the boxes carry out the measurements of~\eqref{eq:cleverob}, with Bob's extra key-generating setting $B_{2}=Z$, as shown below.

\[
\begin{tikzpicture}[scale=0.4]
  \draw[->,secondary,rotate=90] (0,0) -- (2.5,0) node[above] {$A_0$};
  \draw[->,secondary,rotate=00] (0,0) -- (2.5,0) node[right] {$A_1$};
  \draw[thick] (0,0) circle (2.5);
  \begin{scope}[shift={(20,0)}]
    \draw[->,primary,rotate=125] (0,0) -- (2.5,0) node[above left]  {$B_1$};
    \draw[->,primary,rotate=55]  (0,0) -- (2.5,0) node[above right] {$B_0$};
    \draw[->,primary,rotate=90]  (0,0) -- (2.5,0) node[above]       {$B_2$};
    \draw[thick] (0,0) circle (2.5);
  \end{scope}
  \path[->] (4.5,0) edge[dotted,<->]
    node[scale=1.3, pos=0.5, fill=white]
      {\small $\genfrac{}{}{0pt}{}{\cos\theta\ket{00}+\sin\theta\ket{11}}{\cos\theta\ket{11}+\sin\theta\ket{00}}$}
    (16,0);
\end{tikzpicture}
\]

To keep Eve's information in plain sight, however, it pays to introduce and track her ancilla explicitly---the source-and-ancilla picture we set up in Section~\ref{sec:ABE}. Recall that the joint state of Alice's and Bob's qubits with Eve's ancilla is (Eq.~\eqref{eq:sourceancilla})
\[
\ket{\psi}
= \frac{1}{\sqrt{2}}\bigl(\ket{00}\ket{e_{0}}+\ket{11}\ket{e_{1}}\bigr),
\qquad
\begin{aligned}
\ket{e_{0}}&= \cos\theta\,\ket{0}+\sin\theta\,\ket{1},\\
\ket{e_{1}}&= \sin\theta\,\ket{0}+\cos\theta\,\ket{1},
\end{aligned}
\]
with the two ancilla states normalised but not orthogonal, $\langle e_0|e_1\rangle = \sin 2\theta$.

In each key round Alice's and Bob's $Z$ measurements leave the matching ancilla in $\ket{e_0}$ or $\ket{e_1}$, the two equally likely. As we saw in Section~\ref{sec:typical}, Eve's best move is not to read these one at a time but to bank them in a quantum memory and attack $n$ of them together---discriminating among the $2^n$ product states $\ket{\mathbf{e}_k} = \ket{e_{k_1}} \otimes \cdots \otimes \ket{e_{k_n}}$ labelled by the raw key $k = k_1 \cdots k_n \in \{0,1\}^n$. That typical-subspace analysis (Eq.~\eqref{eq:R}) handed us the i.i.d.\ \emph{asymptotic secret key rate}, the secret bits per key round,
\[
\frac{1}{n}\,H_{\min}^\epsilon(K^n\mid E^n) \;\geq\; H(K\mid E) - \frac{C(\epsilon)}{\sqrt{n}}.
\]
As $n\to\infty$ the finite-size correction $C(\epsilon)/\sqrt n$ vanishes, and we obtain the key rate

\begin{align*}
R := H(K\mid E) &\;=\; 1 - h\!\left(\tfrac{1}{2} + \tfrac{1}{2}\sqrt{16\,\omega(\omega-1)+3}\,\right) \\
    &\;=\; 1 - h\!\left(\tfrac{1}{2} + \tfrac{1}{4}\sqrt{S^{2} - 4}\,\right).
\end{align*}

\paragraph{Reconcile, then secure.} We are almost done, but not quite. Eve also controls the quantum bit error rate~$Q$; she may, for instance, instruct one box to flip its key output with probability~$Q$. To Alice and Bob this is indistinguishable from honest noise or imperfect hardware. To end up with an identical shared key they must therefore \emph{reconcile} their partially mismatched raw keys, which they do by publicly comparing the parities of carefully chosen subsets of bits and correcting the discrepancies one by one. But this public discussion is visible to Eve, and every revealed parity leaks information about the key, so the secrecy distilled from the quantum correlations is partly spent paying for error correction, and the achievable key length shrinks accordingly.

How large is this cost, in leaked bits? The exact figure depends on the reconciliation procedure---in particular on the choice of error-correcting code---but in the asymptotic limit there is a clean bound. The \href{https://en.wikipedia.org/wiki/Slepian-Wolf_coding}{Slepian--Wolf theorem} states that, over many key rounds, the minimum information Alice must reveal for Bob to recover her string $K$ is, per key bit, the conditional entropy $H(K\mid B)$, where $B$ denotes Bob's (erroneous) copy. In our setting each of Bob's key bits differs from Alice's independently with probability~$Q$, so this conditional entropy is simply the binary entropy,
\[
  H(K\mid B) = h(Q).
\]

\com{The Slepian--Wolf bound is attainable only asymptotically; with finite keys and realistic decoders one settles for a slightly larger leakage of the form
\[
  \xi\, n\, H(K\mid B),
\]
where $\xi>1$ is the \emph{reconciliation efficiency}. A typical value is $\xi\simeq 1.2$, which already allows very efficient implementations; see \href{https://arxiv.org/abs/1401.5194}{Tomamichel, Mart\'inez-Mateo, Pacher and Elkouss (2014)} for a careful finite-key analysis. One more point: this is \emph{one-way} reconciliation. Since the keys are just random strings, Alice and Bob may agree in advance to treat one of them as authoritative---here Alice's---and correct the other, so that the one-way protocol simply fixes Bob's copy to match. Would \emph{two-way} communication help? Not with the leak itself: however much Alice and Bob talk back and forth, for Bob to recover Alice's string they must still reveal at least $H(K\mid B)$ bits per key bit, so the Slepian--Wolf bound stands. Where interaction does help is earlier, in deciding which bits to keep. In \emph{advantage distillation}, Alice and Bob compare parities of small blocks of their raw key and discard the blocks in which they disagree. This leaves them with fewer bits that are more strongly correlated with each other than with Eve. As a result, the noise threshold for a positive key rate can be pushed beyond the one-way value, also in the device-independent setting; see \href{https://doi.org/10.1103/PhysRevLett.124.020502}{Tan, Lim and Renner (2020)}. How far two-way post-processing can push it in general remains an open problem.}

\com{Reconciling Alice's and Bob's slightly mismatched strings can draw on the whole machinery of error-correcting codes. If that corner of information theory is unfamiliar to you, take a look at a simple and intuitive alternative---the \emph{Cascade} protocol of \href{https://doi.org/10.1007/3-540-48285-7_35}{Brassard and Salvail}, an interactive scheme that works well as long as the error rate is not too high. }

One can picture the per-round bookkeeping like this: Eve's initial uncertainty is $1$ bit, reduced both by what she learns from measuring her ancillas (the Holevo information) and by the parities revealed during error correction,
\[
1\; \text{bit} \;-\; \text{error-correction leak} \;-\; \text{Holevo information},
\]
that is

\begin{equation}
\label{eq:keyrate2}
R(Q,S)\;=\; 1 - h(Q) - h\!\left( \tfrac{1}{2} + \tfrac{1}{4}\sqrt{S^2 - 4} \right).
\end{equation}
Written in terms of the success rate $\omega$ rather than $S$, this is the formula we started with in the introduction.
If, for a given $Q$, the estimated CHSH value exceeds the threshold that gives a positive key rate, Alice and Bob proceed with classical post-processing---error correction and privacy amplification---to extract a perfectly secure key from the publicly undisclosed data.

\begin{center}
\begin{tikzpicture}
\begin{axis}[
  frontplot,
  width=0.75\linewidth, height=5.6cm,
  ymax=1.05,
  xlabel={CHSH value $S$}, ylabel={$R(Q,S)$},
  xmin=2, xmax=2.88,
  xtick={2, 2.2, 2.4, 2.6, 2.8284},
  xticklabels={$2$, $2.2$, $2.4$, $2.6$, $2\sqrt{2}$},
  legend pos=north west,
  legend style={inner sep=1pt, row sep=-1pt},
  legend image post style={xscale=0.6},
  reverse legend,
  declare function={evs(\v) = hs(0.5 + 0.25*sqrt(max(0, (\v)^2 - 4)));},
]
\draw[gray!55, dashed, thin] (axis cs:2.8284, 0) -- (axis cs:2.8284, 1);
\addplot[cPlum, very thick, samples=300, domain=2:2.8284]
  {max(0, 1 - hb(0.2) - evs(x))};
\addlegendentry{$Q=0.2$}
\addplot[cGreen, very thick, samples=300, domain=2:2.8284]
  {max(0, 1 - hb(0.1) - evs(x))};
\addlegendentry{$Q=0.1$}
\addplot[secondary, very thick, samples=300, domain=2:2.8284] {1 - evs(x)};
\addlegendentry{$Q=0$}
\addplot[fpdot, secondary!80!black] coordinates {(2, 0) (2.8284, 1)};
\addplot[fpdot, cGreen!80!black] coordinates {(2.5107, 0) (2.8284, 0.531)};
\addplot[fpdot, cPlum!80!black]  coordinates {(2.6959, 0) (2.8284, 0.2781)};
\end{axis}
\end{tikzpicture}
\end{center}
If, however, the boxes fail to reach the required threshold, Alice and Bob abort the key distribution, return the boxes to Eve, and ask for their money back!

\section{Honest implementation}
In the device-independent scenario Eve can choose any values of $S$ and $Q$, but it is convenient to take as a benchmark an honest implementation in which Eve indeed prepared the boxes with qubits in the maximally entangled state and the canonical observables. Suppose, however, that decoherence degrades the shared state to a mixture of the maximally entangled state and the completely mixed state,
\[
(1 - p)\ket{\Phi}\!\bra{\Phi} + p \frac{1}{4}\id\otimes\id,\qquad 0\le p\le 1.
\]
In this case $S= (1-p)2\sqrt{2}$ and $Q = p/2$, that is $S= 2\sqrt{2}\,(1 - 2Q)$. Substituting into the key-rate formula~\eqref{eq:keyrate2}, we find that the key rate is positive for $Q < 7.1\%$. Compare this with device-dependent protocols such as BB84, for which the achievable key rate is $1-2\,h(Q)$ and remains positive for $Q < 11\%$. The plot below shows both rates; the shaded gap between them is the price of not having to trust the devices.

\begin{center}
\begin{tikzpicture}
\begin{axis}[
  frontplot,
  width=0.82\linewidth, height=6.2cm,
  xmin=0, xmax=0.12, ymax=1.05,
  xlabel={error rate $Q$}, ylabel={key rate $R$},
  xtick={0, 0.02, 0.04, 0.06, 0.08, 0.10, 0.12},
  xticklabel style={/pgf/number format/fixed, /pgf/number format/precision=2},
  scaled x ticks=false,
  axis on top,
  legend pos=north east,
  legend style={inner sep=2pt},
  declare function={
    rbb(\q) = 1 - 2*hs(\q);
    rdi(\q) = 1 - hs(\q) - hs(0.5 + 0.5*sqrt(max(0, 2*(1 - 2*(\q))^2 - 1)));
  },
]
\addplot[draw=none, fill=primary!20, domain=0:0.1100, samples=200, forget plot]
  {max(0, rbb(x))} \closedcycle;
\addplot[draw=none, fill=secondary!12, domain=0:0.0715, samples=200, forget plot]
  {max(0, rdi(x))} \closedcycle;
\addplot[primary, very thick, domain=0:0.1100, samples=300] {max(0, rbb(x))};
\addlegendentry{BB84, trusted devices}
\addplot[secondary, very thick, domain=0:0.0715, samples=300] {max(0, rdi(x))};
\addlegendentry{E91, device-independent}
\addplot[secondary, very thick, domain=0.0715:0.12, forget plot] {0};
\addplot[fpdot, black!70] coordinates {(0, 1) (0.0715, 0) (0.1100, 0)};
\node[font=\scriptsize, anchor=south, secondary!80!black]
  at (axis cs:0.0715, 0.02) {$7.1\%$};
\node[font=\scriptsize, anchor=south, primary!70!black]
  at (axis cs:0.1100, 0.02) {$11\%$};
\draw[-{Stealth[length=4pt]}, gray!70!black, thin]
  (axis cs:0.085, 0.50) node[anchor=west, font=\scriptsize, text=black!75,
    align=left] {price of device\\independence}
  -- (axis cs:0.052, 0.33);
\end{axis}
\end{tikzpicture}
\end{center}

\begin{mybox}
I have deliberately presented the easy side of device-independent quantum key distribution---one has to start somewhere. The elephant in the room is the i.i.d.\ assumption. It is dealt with by the \emph{Entropy Accumulation Theorem} (EAT), which essentially reduces the harder non-i.i.d.\ analysis of the key rate to the i.i.d.\ one; the key-rate formula~\eqref{eq:keyrate2} can therefore serve as a sound baseline for estimating the performance requirements of DIQKD. As we noted, in the general case the key rate is given by the conditional von Neumann entropy $H(K\mid E)$ minimised over all quantum states compatible with the statistics Alice and Bob observe during the protocol. However it is computed, the scaling stays the same as in the i.i.d.\ case, so the key rate remains well defined,
\[
\frac{1}{n}\,H_{\min}^\epsilon(K^n\mid E^n) \;\geq\; (\text{key rate}) - \frac{C(\epsilon)}{\sqrt{n}}.
\]
\end{mybox}

\section{Trust me, I'm a quantum device...}

It is instructive to compare device-independent key distribution, such as \href{https://doi.org/10.1103/PhysRevLett.67.661}{E91} and its variants, with its device-dependent counterpart, such as \href{https://www.cs.miami.edu/home/burt/learning/csc595.251/BB84.pdf}{BB84} and its variants. This helps to clarify which assumptions each one rests on. The original prepare-and-measure BB84 is structurally different from E91, so to compare them on an equal footing we first recast BB84 in its equivalent entanglement-based form. In a nutshell, it works like this.

A source distributes a pair of maximally entangled qubits (in practice, photons) to Alice and Bob, who each choose at random to measure either $X$ or $Z$. Let $A_0$ and $B_1$ correspond to $Z$, and $A_1$ and $B_0$ to $X$, as shown in the diagram below.
\[
\begin{tikzpicture}[>=Latex, scale=0.4, thick,
  dir/.style={->, line width=1pt}]
  \draw (0,0) circle (2.5);
  \draw[dir, secondary] (0,0) -- (0,2.2) node[above,yshift=3pt] {$A_0$};
  \draw[dir, secondary] (0,0) -- (2.2,0) node[right,xshift=3pt] {$A_1$};
  \begin{scope}[shift={(22,0)}]
    \draw (0,0) circle (2.5);
    \draw[dir, primary] (0,0) -- (0,2.2) node[above,yshift=3pt] {$B_1$};
    \draw[dir, primary] (0,0) -- (2.2,0) node[right,xshift=3pt] {$B_0$};
  \end{scope}
  \draw[<->, line width=1pt, decorate,
        decoration={snake, amplitude=2pt, segment length=7pt,
                    pre length=7pt, post length=7pt}]
    (4.5,0) -- (19,0);
  \node[fill=white, inner sep=2pt] at (12,0) {$\dfrac{\ket{00}+\ket{11}}{\sqrt{2}}$};
\end{tikzpicture}
\]
They then announce, over a public channel, which observable they used in each round, but not the results of their measurements. Whenever they happened to choose the same one their outcomes should agree; they sacrifice a random subset of these matched rounds and reveal the corresponding outcomes to estimate the error rate $Q$. If it is low enough they keep the remaining matched outcomes as the raw key, to be
refined by error correction and privacy amplification. 

The raw key is generated from the BB84 correlations, 
\[
  \av{A_0\otimes B_1} = \av{A_1\otimes B_0} = 1, \qquad  \av{A_0\otimes B_0} = \av{A_1\otimes B_1} = 0,
\]
which give $S=2$. These correlations saturate the CHSH (local) bound, so the resulting behaviour sits on the local (LHV) boundary, and Eve needs no quantum realisation to reproduce it. She may simply pre-programme both boxes with a shared instruction $\lambda=(c_x, c_z)$: a box returns $c_z$ when asked to measure $Z$ and $c_x$ when asked to measure $X$. With two bits there are four such instructions, and choosing one uniformly at random in each round reproduces the BB84 correlations exactly---perfect agreement when the bases match, no correlation when they differ, and uniform marginals throughout. But Eve knows which $\lambda$ she issued, so the moment Alice and Bob announce their bases she knows every outcome, including those in the matched rounds that form the key. The error rate she induces is zero---indistinguishable from an honest run---so nothing Alice and Bob can check will expose her, and the key is completely compromised.

Here is a more physical version of the same attack. Instead of a classical instruction, Eve sends each party a \emph{pair} of qubits: the first qubit in each pair is prepared in an eigenstate $\ket{x}$ of $X$ and the second qubit in an eigenstate $\ket{z}$ of $Z$,
\[
(\ket{x}\ket{z})_{\text{Alice}} \otimes (\ket{x}\ket{z})_{\text{Bob}}.
\]
 In each round Eve chooses the eigenstates $\ket{x}$ and $\ket{z}$ uniformly at random. Alice's and Bob's devices are engineered so that when instructed to measure $X$ each of them measures the first qubit of the pair and when instructed to measure $Z$ each of them measures the second qubit. Since each qubit is already an eigenstate of the observable in question, the outcome is deterministic---and equal to the eigenvalue Eve chose, the analogue of $c_x$ or $c_z$ above. Eve, of course, knows the eigenstates she prepared, so the instant Alice and Bob announce what they measured she knows their outcomes, including those of the matched rounds. As before, the BB84 correlations come out exactly, the induced error is zero, and the key is totally compromised. 

 \com{This example may feel a little artificial, but attacks in which an adversary seizes real control of Alice's or Bob's measurement devices have actually been demonstrated. The best known is the \href{https://www.nature.com/articles/nphoton.2010.214}{\emph{detector-blinding} attack}, in which bright laser light forces the single-photon detectors into a classical regime where the eavesdropper effectively dictates their outcomes. Many such ingenious side-channel attacks on quantum-cryptography hardware were devised by \href{http://www.vad1.com/bio.html}{Vadim Makarov}, often called the first ``quantum hacker''.}

This is precisely why BB84 cannot be made device-independent. Its security rests on a full characterisation of the devices: Alice and Bob must be sure that the boxes really perform the prescribed $X$ and $Z$ measurements on a genuine maximally entangled two-qubit state; in other words, they must trust both the source and the measurements. If the source emits extra systems, if the states are misprepared, if the measurement basis is not the one the protocol assumes, or if side information leaks from the devices, the standard BB84 security proof no longer holds. A device-independent protocol grants no such trust: it assumes the manufacturer of the boxes may be thoroughly malicious, and relies only on the classical inputs we feed in and the classical outputs we read out.

A device-independent protocol like E91 is harder to implement than a prepare-and-measure scheme like BB84---it demands a genuine, loophole-free Bell violation, with all the experimental difficulty that entails. But what it buys is qualitatively stronger security. BB84 is secure only as long as Alice and Bob can vouch for what their devices actually do; E91 asks for none of that trust.

\com{The BB84 correlations are a good example of correlations 
that can be produced by quantum means yet also admit a local hidden-variable
model. In the $(2,2,2)$ scenario every extreme behaviour of the quantum set does
admit a realisation by projective measurements on a pure two-qubit state; the
converse, however, fails. Not every pure state measured projectively yields an
extreme behaviour---or even a nonlocal one. The maximally entangled state read
out in the $Z/X$ bases is the standard example: a perfectly entangled state and
ideal projective measurements, and yet an entirely local behaviour. It is the
choice of measurement directions, not any deficit of entanglement, that is
responsible.}

\com{The original BB84 paper appeared in conference proceedings and, for some years, remained largely unknown to physicists and to the broader scientific community. It was only around the early 1990s that quantum cryptography began to attract wider attention, not least through the entanglement-based formulation of quantum key distribution. My own route to this formulation, however, was not through BB84. The idea of using a Bell inequality, and in particular the CHSH inequality, as a test for eavesdropping came instead from rereading the EPR paper. I was struck by their famous criterion for an ``element of reality'': if, without in any way disturbing a system, one can predict with certainty the value of a physical quantity, then there exists an element of reality corresponding to that quantity. Read in a cryptographic light, this sounded to me very much like a definition of perfect eavesdropping: learning the value of a physical quantity without leaving any trace of the intervention. The violation of a Bell inequality then offered a way of ruling out precisely this possibility.}

\section{Practicalia}
\label{sec:practicalia}
Turning the mathematics into a working prototype brings many technical challenges---far too many to cover here. But finding a way around what at first looks like a fatal limitation is often where the fun lies. As one example, let us look at detection efficiency: how it limits the range of device-independent key distribution, and what can be done about it.

DIQKD is especially unforgiving about detection efficiency: Alice and Bob cannot simply say ``let us keep only the rounds in which both detectors clicked''. As we saw when discussing the detection loophole in Section~\ref{sec:detection-loophole}, the Bell test must include the no-click events, so the overall detection efficiency has to stay above the Bell-test threshold. Consider a simplified scenario with a perfect source of maximally entangled photons. A finite detection efficiency $\eta$ degrades both the CHSH value and the error rate,
\begin{equation}
    S(\eta) = 2\sqrt{2}\,\eta^2 + 2(1-\eta)^2, \qquad
    Q(\eta) = \eta(1-\eta).
    \label{eq:S_Q_eta}
\end{equation}
As $\eta$ drops, $S(\eta)$ falls and $Q(\eta)$ rises, and the key rate~\eqref{eq:keyrate2} shrinks with them. Setting $R(Q,S)=0$ and substituting~\eqref{eq:S_Q_eta} gives the efficiency threshold
\begin{equation}
    \eta \;\gtrsim\; 92.4\%,
    \label{eq:eta_keyrate}
\end{equation}
noticeably stricter than the $82.8\%$ needed merely to close the detection loophole (cf.~Eq.~\eqref{eq:eta_threshold}). The extra margin is the price of privacy amplification: certifying genuine nonlocality is not enough; sufficient min-entropy must survive above the error-correction floor for the key rate to stay positive. This threshold has a stark practical consequence---it caps the distance over which CHSH-based DIQKD can run on optical fibre.

To see why, recall that telecom wavelengths---the near-infrared band used for optical communication in fibres, roughly $1260$ to $1650\,\text{nm}$ and centred near $1550\,\text{nm}$---are the least lossy. Charging all losses to the fibre at the standard telecom attenuation of $\alpha = 0.2\,\text{dB/km}$, a photon emitted from a central source and reaching one party over a fibre of length $L/2$ survives with probability
\begin{equation}
    \eta \;=\; 10^{-\alpha L / 20},
    \label{eq:eta_fibre}
\end{equation}
where $L$ is the total Alice--Bob separation. Setting $\eta \approx 0.924$ and solving,
\begin{equation}
    L_{\max} \;=\; \frac{-20\log_{10}(\eta)}{\alpha}
    \;=\; \frac{-20\log_{10}(0.924)}{0.2} \;\approx\; 3.4\;\text{km}.
    \label{eq:Lmax}
\end{equation}
This is a severe limitation: even with perfect detectors and an ideal
entangled-photon source, plain CHSH-based DIQKD cannot deliver a positive key
rate over optical fibres longer than a few kilometres. So is DIQKD dead for all
practical purposes? Before we rush to bury it, take a look at this recent experimental paper:
\href{https://doi.org/10.1126/science.aec6243}
{\emph{Device-independent quantum key distribution over 100\,km with single
atoms}}. How did they do it? 

We have already met the heralded-entanglement approach to the detection loophole. Delivering entanglement by entanglement swapping turns channel loss into \emph{heralding failure} rather than detector inefficiency: a lost photon simply means no heralding event, not a no-click that must be counted in the Bell test. Fibre attenuation then lowers the key rate without breaching the efficiency threshold, so the range is no longer capped at a few kilometres. This idea underlies recent memory-based DIQKD experiments, in which the heralded entanglement is established between long-lived matter qubits.

\ex{
Perhaps the best way to appreciate the progress in experimental DIQKD is to
read the original papers. By now you should know enough to follow the main
ideas and not be put off by the technical jargon. You may not understand every
detail on the first reading---or even on the second or third. Nor do I pretend
to understand all the experimental intricacies myself. These experiments draw
on a remarkable range of techniques developed over the past two decades in
atomic physics and quantum optics; putting them together takes a genuine team
effort, with people of complementary expertise. To see how interdisciplinary
the field has become, look at how David Nadlinger and his colleagues in the
\href{https://www.physics.ox.ac.uk/research/group/ion-trap-quantum-computing}{Oxford
ion-trap group} implemented DIQKD,
\href{https://doi.org/10.1038/s41586-022-04941-5}{\emph{Experimental quantum
key distribution certified by Bell's theorem}}. The paper combines theoretical
developments in finite-statistics analysis, error correction, and privacy
amplification with an event-ready, or heralded, scheme for rapidly generating
high-fidelity entanglement between two trapped-ion qubits connected by an
optical-fibre link. The experiment was carried out in David Lucas's lab in
Oxford, but such a comprehensive analysis would hardly have been possible
without contributors from Switzerland and France who brought complementary
expertise to the project.

The same can be said of another impressive example, the Hefei experiment of
Jian-Wei Pan and his colleagues, whose title speaks for itself:
\href{https://doi.org/10.1126/science.aec6243}
{\emph{Device-independent quantum key distribution over 100\,km with single
atoms}}. The paper reports a positive key rate over $100$\,km of optical fibre.
In it, two single-atom nodes---which you may think of as Alice and
Bob---emit photons that are converted to telecom frequencies and sent to a
central heralding station, where single-photon interference heralds the
creation of entanglement between the two nodes.

As you read the paper, try to identify the experimental ingredients that make
distribution over such a long distance possible. I have been reading it myself 
recently, trying to get my head around the time scales involved, as well as the rate
at which heralded entanglement is generated. It is all very well explained in
the paper, but it always helps me to go through the numbers myself. For what it
is worth, here is my own summary; it may become less cryptic once you have read
the paper.
\begin{center}
    \includegraphics[scale=0.2]{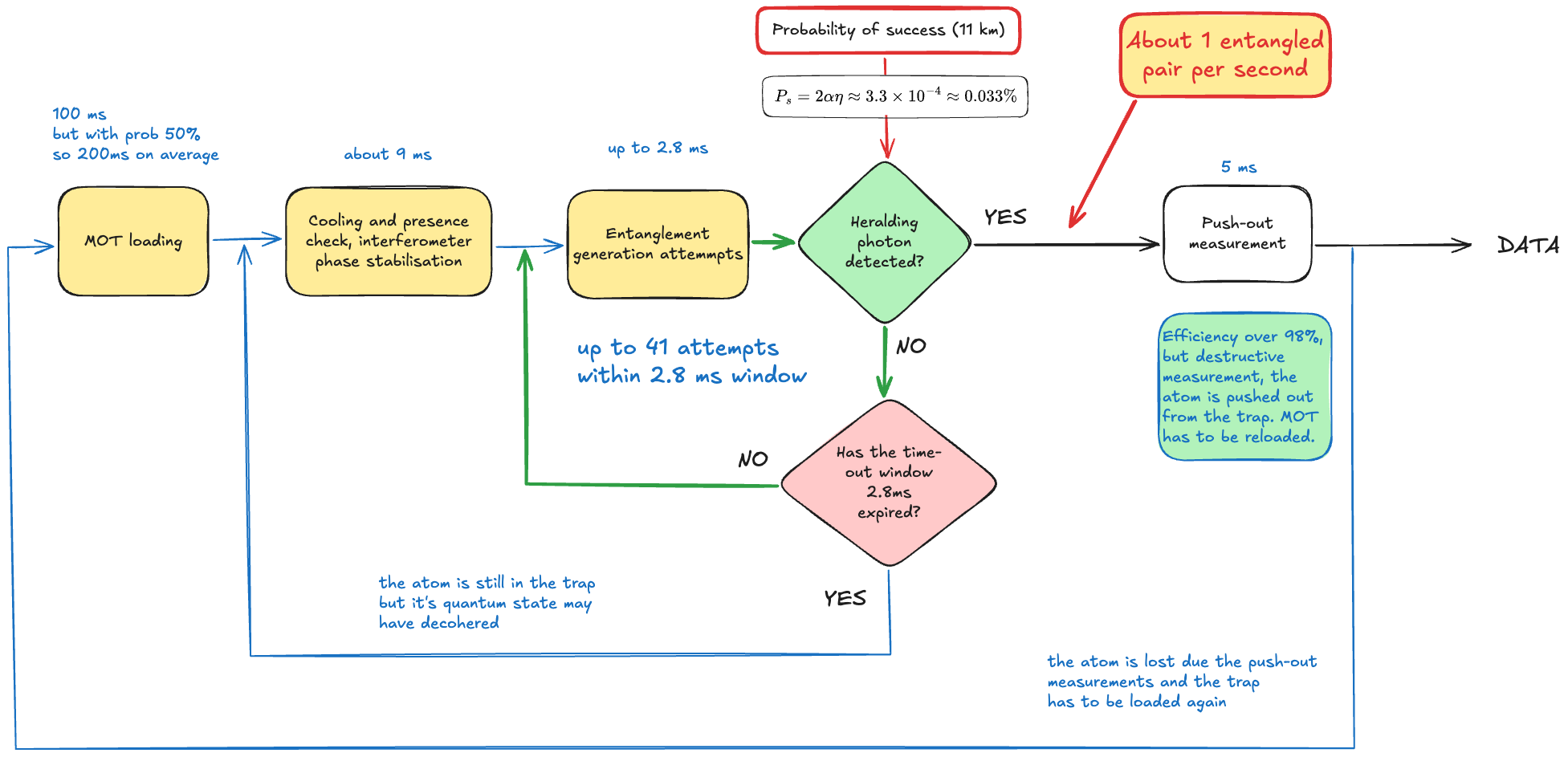}
  \end{center}
So the final exercise for you in this course is to look up one of the latest
experimental implementations of DIQKD and summarise it in a compact diagram, like the one above.
}

We could now open a whole new chapter on the technicalities of device-independent cryptography and its experimental realisations, but that would take us well beyond this introduction. Suffice it to say that implementing DIQKD is hard, yet well within the reach of present-day quantum technology, and rapid progress in the field---ever better detectors and heralded-entanglement sources---will make it considerably easier in the years to come. And it is worth keeping in mind that the difficulty of DIQKD is tiny next to the challenge of building a full-blown quantum computer. There are already several beautiful experimental demonstrations, but a proper account of the progress now bringing DIQKD within reach is best left to your own explorations.

And so we come full circle. The very features Einstein once held against quantum theory---its irreducible randomness and its ``spooky'' nonlocal correlations---are exactly the resources that now let us certify randomness no one can predict and distribute keys no one can break, trusting neither the devices nor the adversary who built them. What began as a philosophical objection to the completeness of quantum mechanics has become the foundation of the most secure communication we know how to build.

\section*{Summary}
\begin{mybox}
Bell inequalities are not just a foundational curiosity but a working
cryptographic resource. A device that violates CHSH certifies fresh
randomness for whoever holds it, even when the device itself is treated as a
black box of unknown provenance; and two such devices, shared between Alice
and Bob, certify a secret key that no eavesdropper can hold---not even the
manufacturer. The asymptotic key rate $R = H(K\mid E)$ derived under the
i.i.d.\ assumption survives the move to the fully adversarial setting, by
courtesy of the Entropy Accumulation Theorem. What began as a thought
experiment about the nature of reality has, some ninety years after Einstein,
Podolsky and Rosen, become the most paranoid form of cryptography ever proposed---and one that experiment is
now beginning to realise.
\end{mybox}

\section*{Notes}
\Q How did it all start? 

The idea of basing the security of a cryptographic protocol on the violation of a Bell inequality goes back to my \href{https://doi.org/10.1103/PhysRevLett.67.661}{1991 paper}. At the time I knew that the source of entangled particles need not be trusted---it \emph{self-tests} as the protocol runs---but I did not grasp the full scale of the device-independence hidden in my own scheme; that was pointed out to me only a few years later. A useful reminder that one's ideas can sometimes be cleverer than oneself. Seven years later, in 1998, \href{https://doi.org/10.1109/SFCS.1998.743501}{Dominic Mayers and Andrew Yao} showed that devices maximally violating a Bell inequality are pinned down by their observed input--output statistics, up to local degrees of freedom, and so need not be trusted a priori---the idea now known as \emph{self-testing}. The paper drew notice but little immediate follow-up; it took another seven years before the device-independent programme really took shape. The credit goes to a number of people, including Antonio Acín, Rotem Arnon-Friedman, Jonathan Barrett, Nicolas Brunner, Frédéric Dupuis, Omar Fawzi, Nicolas Gisin, Lucien Hardy, Adrian Kent, Lluís Masanes, Serge Massar, Stefano Pironio, Valerio Scarani, Umesh Vazirani, and Thomas Vidick. In parallel, Renato Renner's seminal \href{https://arxiv.org/abs/quant-ph/0512258}{2005 PhD thesis} put the whole security analysis on a solid mathematical footing. The security proofs then grew steadily more rigorous. For a careful historical account of how it all began and who did what, see, for example, Appendix~F of Scarani's \href{https://global.oup.com/academic/product/bell-nonlocality-9780198788416}{\emph{Bell Nonlocality}}.

The first proof-of-principle implementations followed in 2022---\href{https://doi.org/10.1038/s41586-022-04941-5}{David Nadlinger \emph{et al.}} with trapped ions in Oxford, \href{https://doi.org/10.1038/s41586-022-04891-y}{Wei Zhang \emph{et al.}} with single atoms in Harald Weinfurter's group in Munich, and a photonic demonstration by \href{https://doi.org/10.1103/PhysRevLett.129.050502}{Wen-Zhao Liu \emph{et al.}} in Jian-Wei Pan's group in Hefei---and the field has been gathering pace ever since.


\clearpage
\backpart[
\begin{center}
 \begin{minipage}{0.85\textwidth}
 \small
There is, of course, a natural temptation to keep adding to these lecture notes---after all, the field keeps evolving, and there is always one more elegant argument, one more curious example, one more ``essential'' digression that simply must be included. But at some point one has to exercise a modicum of discipline and stop, fully aware that a few loose ends remain untied, some topics deserve a deeper dive, and certain arguments could be polished further. Such is life.

These notes are not meant to be a comprehensive survey of the field. Their purpose is more modest: to get you started. I have tried to cover the essentials---enough intuition and enough mathematical structure to give you something solid to build on.

I am also well aware that education works best on those who do not strictly need it. Perhaps now more than ever, when one can simply consult one's favourite AI oracle and, provided one asks reasonably sensible questions, one might even receive reasonably sensible answers. Still, a bit of old-fashioned wisdom has not entirely gone out of fashion, and can occasionally be found in well-written books. Here are a few that I would recommend.

For comprehensive introductions to Bell nonlocality, quantum cryptography, and device-independent approaches, see (in no particular order):

\begin{itemize}
  \item T. Vidick and S. Wehner, \emph{Introduction to Quantum Cryptography}
        (Cambridge University Press, 2023).
        A modern textbook that takes quantum cryptography from its foundations
        to device independence.
        \href{https://doi.org/10.1017/9781009026208}{[CUP link]}
 \item V. Scarani, \emph{Bell Nonlocality} (Oxford University Press, 2019).
        A concise introduction to Bell's theorem and its implications for
        quantum information.
        \href{https://global.oup.com/academic/product/bell-nonlocality-9780198788416?cc=hr&lang=en&q=scarani}{[OUP link]}
  \item R. Arnon-Friedman, \emph{Device-Independent Quantum Information Processing: A Simplified Analysis}
        (Springer, 2020).
        A dedicated monograph focusing on DIQKD, including finite-size security
        proofs and entropy-based methods.
        \href{https://doi.org/10.1007/978-3-030-60231-4}{[Springer link]}
  \item B. Schumacher and M. D. Westmoreland, \emph{Quantum Processes,
        Systems, and Information} (Cambridge University Press, 2010).
        A gentle, conceptually minded introduction to quantum theory and
        entropy---mentioned earlier as the cure for anyone still itching at the
        sight of density operators.
        \href{https://www.cambridge.org/9780521875349}{[CUP link]}
\end{itemize}

If you would like to brush up on the basics---entanglement, density operators,
and how they evolve---you might consult
\href{https://qubit.guide}{the e-book}, still a work in progress, which I have
co-authored with Timothy Hosgood, Alastair Kay, and Chiara Macchiavello.
Approximately the same material is covered in my freely available
\href{https://www.youtube.com/c/ArturEkert}{video lectures} on YouTube.

\end{minipage}
\end{center}
]{Parting remarks}
\label{sec:further-reading}


\clearpage
\backpart[
\begin{center}
 \begin{minipage}{0.85\textwidth}
 \small
This is a miscellany of technical results, derivations, and assorted loose ends that never quite earned a place in the main text. Think of them as outtakes: lightly edited, occasionally raw, and---I confess---repetitive here and there.
\end{minipage}
\end{center}
]{Technical debris}

\section{Statistical distance}

The \emph{statistical distance}---also called the total variation
distance---measures how easily two probability distributions can be told
apart. For two distributions $p$ and $q$ on a finite set $\mathcal{X}$ it is
defined as
\[
  \Delta(p,q) \;=\; \frac{1}{2}\sum_{x\in\mathcal{X}}\bigl|p(x)-q(x)\bigr|,
\]
and takes values between $0$ and $1$. But what does it mean? Suppose you are given a single sample $x$ chosen with equal probability either from $p$ or from $q$; you must say which. Once you see $x$, the best you can do is obvious---bet on whichever distribution made $x$ more likely. Averaged over the sample, this optimal strategy wins with probability

\[
  P_{\mathrm{guess}}
  \;=\; \frac{1}{2}\sum_{x\in\mathcal{X}}\max\{p(x),q(x)\}.
\]
To see what this is, use the little identity
$\max\{a,b\}=\tfrac12\bigl(a+b+|a-b|\bigr)$ together with
$\sum_x p(x)=\sum_x q(x)=1$:
\[
  P_{\mathrm{guess}}
  \;=\; \frac{1}{2}\sum_{x}\frac{p(x)+q(x)+|p(x)-q(x)|}{2}
  \;=\; \frac{1}{2}\Bigl(1+\tfrac{1}{2}\sum_{x}|p(x)-q(x)|\Bigr),
\]
which is nothing other than
\[
  P_{\mathrm{guess}} \;=\; \tfrac{1}{2}\bigl(1+\Delta(p,q)\bigr).
\]
So the statistical distance is precisely your \emph{advantage over a coin
flip}---the bias $2P_{\mathrm{guess}}-1$ of the best possible test, twice the margin by which it beats blind guessing. If $p$ and $q$ are identical, $\Delta=0$:
the sample betrays nothing and you are back to a coin toss,
$P_{\mathrm{guess}}=\tfrac12$. If they never overlap, $\Delta=1$: a single
sample names its source with certainty, $P_{\mathrm{guess}}=1$.

For us the reference distribution is the uniform one. A key drawn from $p$ is \emph{$\varepsilon$-close to uniform} on $\{0,1\}^n$ when
\[
  \frac{1}{2}\sum_{x\in\{0,1\}^n}
  \left|\,p(x)-\frac{1}{2^n}\,\right|
  \;\le\; \varepsilon ,
\]
and such a key is, for every practical purpose, as good as a perfectly random one: no test on earth distinguishes it from an ideal uniform key with advantage greater than $\varepsilon$. 

\paragraph{The quantum version.}
Replace the two distributions by two quantum states $\rho$ and $\sigma$, and
the story repeats almost word for word. The part of the statistical distance
is now played by the \emph{trace distance},
\[
  \Delta(\rho,\sigma) 
    \;=\; \tfrac{1}{2}\,\Tr\,|\rho-\sigma|,
  \qquad |X|:=\sqrt{X^{\dagger}X}.
\]
It again lies in $[0,1]$ and reduces to the classical statistical distance
whenever $\rho$ and $\sigma$ are diagonal in a common basis.

Again, suppose you are given $\rho$ or $\sigma$ with equal prior
probability, and you may apply \emph{any} measurement you like to the single
copy you receive. The optimal one, due to Helstrom, is to measure in the
eigenbasis of $\rho-\sigma$ and guess $\rho$ when the eigenvalue is positive,
$\sigma$ when it is negative, and toss a coin when it is zero. It returns the
very same bound,
\[
  P_{\mathrm{guess}} \;=\; \tfrac{1}{2}\bigl(1+\Delta(\rho,\sigma)\bigr).
\]
Equivalently, the trace distance is the largest classical statistical distance
that any measurement can squeeze out of the two states,
\[
  \Delta(\rho,\sigma) \;=\; \max_{\{M_x\}}\;
    \tfrac{1}{2}\sum_x\bigl|\,\Tr(M_x\rho)-\Tr(M_x\sigma)\,\bigr|.
\]

\paragraph{Qubits and their Bloch vectors.}
Every density operator of a qubit can be written compactly in terms of a
real three-dimensional \emph{Bloch vector} $\vec s\in\mathbb{R}^3$,
\[
  \rho=\half\bigl(\id+\vec s\cdot\vec\sigma\bigr),
  \qquad
  \vec\sigma=(\sigma_x,\sigma_y,\sigma_z),
\]
where the prefactor $\half$ fixes $\Tr\rho=1$, since $\Tr\id=2$ and each
Pauli matrix is traceless. The condition $\rho\ge 0$ turns out to be exactly
$\|\vec s\|\le 1$, so the set of all qubit states fills the \emph{Bloch
ball}: pure states lie on its surface $\|\vec s\|=1$, genuinely mixed states
in the interior, and the maximally mixed state $\rho=\half\id$ sits at the
centre $\|\vec s\|=0$. The Bloch ball is therefore a faithful picture of
every state of a single qubit.

\ex{Show that the trace norm of the difference between two qubit density
operators equals the Euclidean distance between their Bloch vectors. That
is, for
\[
  \rho=\half\bigl(\id+\vec r\cdot\vec\sigma\bigr),
  \qquad
  \sigma=\half\bigl(\id+\vec s\cdot\vec\sigma\bigr),
\]
prove that
\[
  \Tr|\rho-\sigma|=\|\vec r-\vec s\| .
\]
\emph{Hint:} the difference $\rho-\sigma=\half(\vec r-\vec s)\cdot\vec\sigma$
is traceless, so its two eigenvalues are $\pm\half\|\vec r-\vec s\|$, and the
trace norm $\Tr|\rho-\sigma|$ is the sum of their absolute values.

Combining this with $P_{\mathrm{guess}}=\tfrac{1}{2}\bigl(1+\Delta(\rho,\sigma)\bigr)$ and $\Delta(\rho,\sigma)=\tfrac{1}{2}\Tr|\rho-\sigma|$, use the Bloch picture to decide which pairs of qubit states can be told apart with certainty.
}

\section{Fine's Theorem}
\label{sec:finethm}
The set of local hidden-variable (LHV) behaviours is usually defined as the family of conditional probability distributions that admit a decomposition
\begin{equation}
P(a,b \mid x,y)
= \sum_{\lambda} p(\lambda)\,
  P(a \mid x,\lambda)\,
  P(b \mid y,\lambda),
\end{equation}
where $\lambda$ is a shared hidden variable distributed according to $p(\lambda)$, and the local response functions $P(a \mid x,\lambda)$ and $P(b \mid y,\lambda)$ are in general probabilistic. A key simplification, due to Arthur Fine, is that any such local randomness can always be absorbed into the hidden variable~$\lambda$. Consequently, every LHV behaviour can be written as a convex combination of \emph{deterministic} local strategies,
\begin{equation}
P(a,b \mid x,y)
= \sum_{\lambda} p(\lambda)\,
  D_{\lambda}(a,b \mid x,y),
\end{equation}
where $D_{\lambda}(a,b \mid x,y)=D_{\lambda}(a \mid x)\,D_{\lambda}(b \mid y)$ takes only the values $0$ or $1$. Each deterministic response function is the evaluation of a Boolean function, and $\lambda$ selects which pair of Boolean functions is evaluated. For example, in the $(2,2,2)$ Bell scenario, $\lambda$ can be taken to be the four-bit string $\lambda=\bigl(a(0),\,a(1),\,b(0),\,b(1)\bigr)$: the first two bits specify Alice's deterministic response function $a(x)$, and the remaining two bits specify Bob's function $b(y)$.

To see explicitly how local randomness can be absorbed into $\lambda$, consider a single non-deterministic behaviour of Alice's box. Input $x=0$ generates outputs $0$ and $1$ with probabilities $p$ and $1-p$, while input $x=1$ generates outputs $0$ and $1$ with probabilities $q$ and $1-q$. Without loss of generality, assume $q>p$. Read column-wise, the diagram below is nothing more than a pictorial representation of these two conditional distributions.
\begin{center}
\begin{tikzpicture}[xscale=0.48,yscale=0.4,line join=round]
  \fill[black!12] (0,0) rectangle (3,2);
  \fill[black!12] (3,0) rectangle (6,6);
  \node[font=\footnotesize] at (1.5,1) {$a=0$};
  \node[font=\footnotesize] at (4.5,3) {$a=0$};
  \node[font=\footnotesize] at (1.5,5) {$a=1$};
  \node[font=\footnotesize] at (4.5,7) {$a=1$};
  \draw[thick] (0,0) rectangle (3,8);
  \draw[thick] (3,0) rectangle (6,8);
  \foreach \y in {0,2,6,8}
    \draw[densely dashed,black!55] (-1.3,\y) -- (6.3,\y);
  \foreach \y/\lbl in {0/$0$,2/$p$,6/$q$,8/$1$}
    \node[left,font=\small] at (-1.3,\y) {\lbl};
  \node[below,font=\small] at (1.5,-0.25) {$x=0$};
  \node[below,font=\small] at (4.5,-0.25) {$x=1$};
  \node[right,font=\small] at (6.3,1)
    {the constant function $a(x)=0$ with probability $p$};
  \node[right,font=\small] at (6.3,4)
    {the negation $a(x)=1-x$ with probability $q-p$};
  \node[right,font=\small] at (6.3,7)
    {the constant function $a(x)=1$ with probability $1-q$};
\end{tikzpicture}
\end{center}
The two grey vertical bars show the probabilities of output $a=0$ for inputs $x=0$ (left column) and $x=1$ (right column); the complementary white regions correspond to output $a=1$. Crucially, the same behaviour can be reproduced by reading the diagram \emph{row-wise} instead. Each horizontal strip cuts across both columns and therefore corresponds to a deterministic Boolean function $a(x)$, and the height of the strip is the probability with which that function is selected. The three strips and their probabilities are labelled on the right of the diagram; choosing these three functions with the indicated probabilities reproduces exactly the original conditional probabilities $P(a\mid x)$.

Operationally, Alice's box can be pre-programmed with a hidden input $\lambda$ that selects which deterministic Boolean function to evaluate. This simple example captures the essence of Fine's theorem: any local randomness in the response functions can be shifted into the external hidden variable~$\lambda$, so that when analysing LHV models it is sufficient to consider deterministic boxes and their convex combinations.

\section{Hardy paradox}
\label{sec:notes-hardy}
In 1992, \href{https://en.wikipedia.org/wiki/Lucien_Hardy}{Lucien Hardy} gave a strikingly simple refutation of local realism in which no inequality appears at all---only a handful of probabilities that are forced to vanish. In the $(2,2,2)$ scenario, consider a behaviour $P(a,b\mid x,y)$ that satisfies the three constraints
\[
P(0,0\mid 0,0) \;=\; 0,
\qquad
P(0,1\mid 1,0) \;=\; 0,
\qquad
P(1,0\mid 0,1) \;=\; 0.
\]
Hardy's observation is that any LHV behaviour obeying these three constraints is automatically forced to satisfy the fourth,
\[
P(0,0\mid 1,1) \;=\; 0.
\]
Conversely, any quantum behaviour that respects the three Hardy constraints while assigning $P(0,0\mid 1,1) > 0$ is---without the need for any Bell inequality---nonlocal.

\begin{mybox}
\[
\setlength{\arraycolsep}{5pt}
P=\left[\begin{array}{@{\,}cc|cc@{\,}}
0 & \bullet & \bullet & \bullet \\[4pt]
\bullet & \bullet & 0 & \bullet \\[4pt]
\hline \\[-8pt]
\bullet & 0 & \,?\, & \bullet \\[4pt]
\bullet & \bullet & \bullet & \bullet
\end{array}\right]
\]
The behaviour $P(a,b\mid x,y)$ displayed as a $4\times 4$ table, with outer rows and columns indexed by the inputs $x,y$ and inner rows and columns by the outputs $a,b$. The three entries marked $0$ are Hardy's zero-probability constraints; the entry marked $?$ is $P(0,0\mid 1,1)$, which any local behaviour must set to zero but which quantum theory can make positive.
\end{mybox}

The proof is essentially a closer inspection of LHV strategies. The three Hardy constraints imply
\begin{align*}
P(0,0\mid 0,0)=0 \;&\Longrightarrow\; a(0)=1 \;\text{or}\; b(0)=1,\\
P(0,1\mid 1,0)=0 \;&\Longrightarrow\; a(1)=1 \;\text{or}\; b(0)=0,\\
P(1,0\mid 0,1)=0 \;&\Longrightarrow\; a(0)=0 \;\text{or}\; b(1)=1.
\end{align*}
Suppose, for a contradiction, that some deterministic strategy \emph{also} produces outputs $(0,0)$ on input $(1,1)$, so that $a(1)=0$ and $b(1)=0$. The second disjunction then forces $b(0)=0$, the third forces $a(0)=0$, and together these contradict the first. No such deterministic strategy exists. Since every local behaviour is a convex mixture of deterministic ones and each of the three zero constraints must hold on every vertex of the mixture, it follows that
\[
P(0,0\mid 1,1) \;=\; 0 \qquad\text{for every } P\in\mathcal L.
\]

Quantum theory disagrees. A concrete realisation that satisfies all three Hardy constraints yet assigns positive probability to the ``forbidden'' event $(0,0\mid 1,1)$ is
\begin{align*}
\ket{\psi} &\;=\; \sqrt{\tfrac{1-\alpha^{2}}{2}}\bigl(\ket{01}+\ket{10}\bigr) + \alpha\ket{11},\\[2pt]
A_0 \;=\; B_0 &\;=\; Z,\\[2pt]
A_1 \;=\; B_1 &\;=\; -\bigl(2\alpha\,X + \sqrt{1-4\alpha^{2}}\,Z\bigr),
\end{align*}
with
\[
\alpha \;:=\; \sqrt{\sqrt{5}-2}.
\]
A direct calculation confirms the three Hardy constraints and gives
\[
P(0,0\mid 1,1) \;=\; \frac{5\sqrt{5}-11}{2} \;\approx\; 0.0902.
\]
This value is, in fact, the maximum attainable in quantum theory, and---strikingly---it is reached by a \emph{non-maximally} entangled state rather than by a Bell pair: maximal entanglement is not optimal here. Geometrically, the corresponding behaviour is an example of an extreme point of $\mathcal Q$ that is not exposed.

\section{The importance of being extreme and exposed}
\label{sec:being-extreme}

The sets of local $\mathcal{L}$, quantum $\mathcal{Q}$, and no-signalling $\mathcal{N}$ behaviours are all convex: for any two behaviours $A, B$ in a given set, every convex combination $C = p A + (1-p) B$, with $0 \le p \le 1$, also belongs to it. Geometrically, $C$ lies on the line segment from $A$ to $B$, dividing it in the ratio $p:(1-p)$, and can be implemented operationally by tossing a biased coin and picking $A$ with probability $p$ and $B$ with probability $1-p$. The convexity of $\mathcal{L}$ and $\mathcal{N}$ is automatic: both are polytopes, that is, convex hulls of finitely many vertices. Showing that $\mathcal{Q}$ is convex requires a small move: we must allow the Hilbert spaces inside the boxes to be of arbitrary, possibly enlarged, dimension. Indeed, if quantum behaviours $Q$ and $Q'$ admit realisations $(\rho, A_x, B_y)$ and $(\rho', A'_x, B'_y)$ respectively, then $p Q + (1-p) Q'$ is realised by
\[
\bigl(\, p\rho \oplus (1-p)\rho',\; A_x \oplus A'_x,\; B_y \oplus B'_y \,\bigr),
\]
acting on the direct-sum Hilbert space of the two contributing realisations.

Convex sets have a particularly useful property: every point in a convex set can be written as a convex combination of points on its boundary. Among these, the points that cannot themselves be expressed as convex combinations of other points in the set are called its \href{https://en.wikipedia.org/wiki/Extreme_point}{extreme points}. The \href{https://en.wikipedia.org/wiki/Krein-Milman_theorem}{Krein--Milman theorem} states that any compact convex set in a finite-dimensional space is exactly the \href{https://en.wikipedia.org/wiki/Convex_hull}{convex hull} of its extreme points.
\begin{center}
\begin{tikzpicture}[scale=3]
\draw [fill=blue!15] (0,0)--(0.5,0.8)--(1,0)--(0,0);
\node[dot, minimum size=1.5mm, label=below left:{$A$}]  (A) at (0,0) {};
\node[dot, minimum size=1.5mm, label=below right:{$B$}] (B) at (1,0) {};
\node[dot, minimum size=1.5mm, label=above:{$C$}]  (C) at (0.5,0.8) {};
\begin{scope}[xshift=50]
\draw (0,0)--(1,0);
\draw [rounded corners=9mm,fill=blue!15] (0,0)--(0.5,1)--(1,0);
\node[dot, minimum size=1.5mm, label=below left:{$A$}]  (A) at (0,0) {};
\node[dot, minimum size=1.5mm, label=below right:{$B$}] (B) at (1,0) {};
\node[dot, minimum size=1.5mm, label=left:{$E$}]  (D) at (0.35,0.7) {};
\node[dot, minimum size=1.5mm, label=right:{$D$}]  (C) at (0.65,0.7) {};
\draw [line width=2pt, rounded corners=9mm] (C.center) -- (0.5,1) -- (D.center);
\end{scope}
\end{tikzpicture}
\end{center}
For example, the (filled) triangle on the left is the convex hull of its three extreme points, $A$, $B$ and $C$. The triangle with the rounded top corner is also the convex hull of its extreme points, but it has infinitely many of them: the two points $A$ and $B$, together with all points on the curve connecting $D$ and $E$. Convex sets with a finite number of extreme points are relatively easy to describe; they are \emph{polytopes} with extreme points at their corners. This is the case for both local and no-signalling behaviours. The quantum set is a different story. It is a convex set, sandwiched between the local and no-signalling polytopes, yet its boundary is remarkably intricate: curved in some regions, flat in others, and occasionally sharply pointed.  The extreme quantum behaviours reside on this boundary, whose detailed structure remains only partially understood.

Every exposed point is extreme, but the converse need not hold: there exist extreme points that are not exposed by any functional. An exposed point is an extreme point that can be singled out by a supporting line (or hyperplane) touching the set at that point only and nowhere else. In our previous figure, the points $A$, $B$, and all points on the curved boundary connecting $D$ and $E$ (except for $D$ and $E$ themselves) are exposed. By contrast, the points $D$ and $E$, where the boundary transitions from a flat segment to a curved one, are not exposed: any supporting line touching $D$ or $E$ necessarily also touches the entire adjacent flat edge.

\section{Hyperplanes, half-spaces and polytopes}
\[
\begin{tikzpicture}[scale=1]
\begin{scope}[rotate=-30]
\filldraw[blue!20, opacity=0.5] (-2,-2) rectangle (2,0.5);
\draw [thick, ->] (0,-2)--(1.7,0.4);
\foreach \y in {-1.5, -1, -0.5, 0, 0.5, 1, 1.5} {\draw[thin] (-2,\y) -- (2,\y);}
\draw [thick, ->, red] (0,-2)--(0,1.4) node [above,yshift=5] {$\vec F$};
\draw[thick,black] (-2,0.5) -- (2,0.5) node[right,xshift=5] {$\vec F \cdot \vec P = c$};
\fill[black] (1.8,0.5) circle (2.5pt) node [above,xshift=1,yshift=2] {$\vec P$};
\node at (2,-0.5) [right,xshift=5] {$\vec F \cdot \vec P < c$};
\node at (2, 1.5) [right,xshift=5] {$\vec F \cdot \vec P > c$};
\node[dot, minimum size=1.5mm, label=below:{}]  (O) at (0,-2) {};
\end{scope}
\begin{scope}[xshift=7cm,yshift=-1.3cm]
\clip (-1,-1) rectangle (4.2, 3.2);
\fill[blue!15] (0,0) -- (3,0) -- (0.6,1.2) -- cycle;
\draw[thick] (-1, 0)   -- (4.2, 0);
\draw[thick] (-0.48,-0.96) -- (1.5, 3);
\draw[thick] (-1, 2.0)     -- (4.2,-0.6);
\fill (0,   0  ) circle (2pt) node[below, xshift=2pt, yshift=-4pt] {$V_1$};
\fill (3,   0  ) circle (2pt) node[below, yshift=-4pt]             {$V_2$};
\fill (0.6, 1.2) circle (2pt) node[left,  xshift=-5pt]             {$V_3$};
\end{scope}
\end{tikzpicture}
\]

Intersecting half-spaces gives polytopes. Equivalently, a polytope can
be described in two dual languages: by its facets or by its vertices.

The \emph{H-representation} describes the polytope as an intersection of
half-spaces,
\[
   \vec F_k\cdot \vec P \le c_k, \qquad k=1,\ldots,N,
\]
where $\vec F_k$ is the outward normal to the $k$-th supporting
hyperplane. This is the external description: the polytope is carved out
by the inequalities that bound it.

The \emph{V-representation} describes the same polytope as the convex
hull of its vertices,
\[
   \text{polytope}=\operatorname{conv}\{V_1,\ldots,V_m\}.
\]
This is the internal description: the polytope is built up from its
extreme points.

For bounded polytopes these two descriptions are equivalent, but they
are useful in different ways. The H-representation is natural when the
constraints come first, as with positivity, no-signalling, or Bell
inequalities. The V-representation is natural when one wants to identify
the extremal behaviours from which all others are obtained by mixing.

For example, the set of all LHV behaviours is a polytope. In its V-representation it is the convex hull of the $16$ deterministic behaviours $D_k$,
\[
\mathcal{L} = \operatorname{conv}\{D_1,\ldots,D_{16}\}.
\]
Notice that for any $k$,
\begin{align*}
\vec S \cdot \vec D_k &= A_0B_0 + A_0B_1 + A_1B_0 - A_1B_1\\
                       &= A_0\,(B_0 + B_1) + A_1\,(B_0 - B_1) \;=\; \pm 2.
\end{align*}
This is because $A_x, B_y \in \{-1,+1\}$: one of the brackets $B_0\pm B_1$ vanishes and the other equals $\pm 2$, while the accompanying $A_x$ is itself $\pm 1$. Any LHV behaviour $\vec P$ is a convex combination of deterministic behaviours $D_k$, hence 
\[
-2 \;\le\; \vec S\cdot \vec P \;\le\; 2.
\]
This is the CHSH inequality and it now has a clear geometric interpretation;  it tells us that all the LHV behaviours lie between the parallel hyperplanes $\vec S\cdot \vec P = \pm 2$. These hyperplanes are two facets of $\mathcal L$. The remaining facets are defined by the variants of the CHSH inequality and the positivity conditions. To get the other three equivalent CHSH inequalities shift the minus sign to one of the remaining correlators. Equivalently, take the CHSH condition, $a\oplus b = xy$, written as $A_xB_y=(-1)^{xy}$,  and move the ``special'' input pair $x=1,y=1$ around, that is, let the condition $a\oplus b =1$,  ($A_xB_y= -1$), be satisfied by one of the four possible input pairs and the condition $a\oplus b =0$  ($A_xB_y= 1$) by the remaining three. This leads to four Bell functionals specified by the four orthogonal vectors,
\begin{align*}
S_1=(0,0,0,0,1,1,1,-1), & \quad S_2=(0,0,0,0,1,1,-1,1),  \\
S_3=(0,0,0,0,1,-1,1,1),  & \quad S_4=(0,0,0,0,-1,1,1,1),
\end{align*}
which define essentially eight CHSH inequalities $\pm\; \vec S_k\cdot \vec P \leq 2$, with eight bounding hyperplanes that  give eight facets of $\mathcal{L}$. When there is no need to differentiate between these nonlocal behaviours we use $S\equiv S_1$.

\begin{mybox}
\[
\begin{tikzpicture}[scale=1]
\node (C) [draw, fill=blue!20, opacity=0.5, minimum size=3cm] {$$};
\node (D1) [label=above right:{$$}, dot, minimum size=2mm] at ( 1.5, 1.5) {};
\node (D2) [label=above left:{$$},  dot, minimum size=2mm] at (-1.5, 1.5) {};
\node (D3) [label=below right:{$$}, dot, minimum size=2mm] at ( 1.5,-1.5) {};
\node (D4) [label=below left:{$$},  dot, minimum size=2mm] at (-1.5,-1.5) {};
\draw[thick] (-2.5, 1.5) -- (2.5, 1.5);
\draw[thick] (-2.5,-1.5) -- (2.5,-1.5);
\draw[thick] (-1.5,-2.5) -- (-1.5,2.5);
\draw[thick] ( 1.5,-2.5) -- ( 1.5,2.5);
\node at ( 0,-2) {$S_1\cdot P<-2$};
\node at ( 0, 2) {$ S_1 \cdot P>2$};
\node at (-2.7,0) {$S_2\!\cdot P<-2$};
\node at ( 2.6,0) {$2 < S_2\!\cdot P$};
\end{tikzpicture}
\]
A two-dimensional cartoon of the local polytope, showing four of its CHSH facets. The two Bell functionals $\vec S_1 = (0,0,0,0,\,1,1,1,-1)$ and $\vec S_2 = (0,0,0,0,\,1,1,-1,1)$ define two pairs of parallel hyperplanes: $\vec S_1 \cdot \vec P = \pm 2$ (horizontal) and $\vec S_2\!\cdot \vec P = \pm 2$ (vertical). The LHV behaviours lie in the rectangle sandwiched between them. The four black dots represent deterministic behaviours.
\end{mybox}
 A further $16$ facets come from the requirement that the joint probabilities be non-negative: it follows from \eqref{eq:behavpar} that $P(a,b\mid x,y)\ge 0$ is equivalent to
\begin{equation}
\label{eq:posmc}
1 \pm \av{A_x} \pm \av{B_y} \pm \av{A_x B_y} \;\geq\; 0,
\end{equation}
for every $x,y\in\{0,1\}$, with the sign in front of $\av{A_x B_y}$ equal to the product of the other two. Altogether we have $8+16=24$ hyperplanes carving out $24$ facets of the local polytope.

We can therefore describe $\mathcal{L}$ either in the H-representation (CHSH inequalities together with positivity) or in the V-representation (convex hull of the $16$ deterministic behaviours). The H-representation is the more useful one for detecting violations of locality. Suppose we have performed a Bell experiment and determined the eight components of the behaviour $P$ with high statistical accuracy. This gives us a point in~$\mathbb{R}^8$. Does this point belong to~${\mathcal{L}}$? Evaluating $\vec S\cdot \vec P$ on a candidate behaviour tells us on which side of the hyperplane it lies; a point on the ``wrong'' side violates the CHSH inequality and so cannot be local. This is why showing $\vec P \notin \mathcal L$ is usually much easier than showing $\vec P \in \mathcal L$: one violated inequality suffices to rule out locality, whereas certifying locality requires checking that $\vec P$ lies on the right side of all $24$ supporting hyperplanes. 

Let us just state---and you are encouraged to work this out yourself---that the no-signalling set is also a polytope. It can be defined in terms of its vertices as 
\[
\mathcal{N} = \operatorname{conv}\{D_1,\ldots,D_{16},\,S_1,\ldots,S_8\},
\]
the $S_k$ being the eight nonlocal vertices identified above (eight because $\pm S_k$ are two different vertices). It can also be defined by the $16$ half-spaces corresponding to the $16$ positivity conditions~\eqref{eq:posmc}. So $\mathcal N$ has $24$ vertices in its V-representation and $16$ facets in its H-representation. The maximum value of the CHSH functional, $\vec S\cdot \vec P$, must be reached at one of the vertices because, by convexity, the value of the CHSH functional on any behaviour inside the no-signalling polytope is a convex sum of the values at its vertices. Checking the values at the vertices, which are $0$, $\pm 2$ and $\pm 4$, we conclude that the no-signalling bound is
\[
\max_{P \in \mathcal{N}} \, S\cdot P = 4.
\]

The quantum bound, in this case known as the Tsirelson bound, requires a different approach simply because the set of quantum behaviours is not a polytope.

\section{SOS or Tsirelson revisited}
\label{sec:notes-sos}

The cleanest derivation of the Tsirelson bound---essentially Tsirelson's own---is a sum-of-squares trick. Define the Hermitian operators
\[
L_0 \;=\; A_0 \otimes \id \,-\, \id \otimes \frac{B_0 + B_1}{\sqrt{2}}, \qquad
L_1 \;=\; A_1 \otimes \id \,-\, \id \otimes \frac{B_0 - B_1}{\sqrt{2}}.
\]
A direct expansion of $L_0^2+L_1^2$---the $A\otimes B$ cross-terms collapse to $-\sqrt 2\,S$, while the $\id\otimes B^2$ pieces combine through $\tfrac12\bigl[(B_0{+}B_1)^2+(B_0{-}B_1)^2\bigr]=B_0^2+B_1^2$---yields the algebraic identity
\begin{equation}
\label{eq:sos}
S \;=\; \frac{1}{\sqrt{2}}\left[(A_0^2+A_1^2)\otimes\id \,+\, \id\otimes(B_0^2+B_1^2)\right] \,-\, \frac{1}{\sqrt{2}}(L_0^2+L_1^2),
\end{equation}
which we rearrange as
\begin{align*}
4\,\id\otimes\id - \sqrt{2}\,S \;=\;& (\id - A_0^2)\otimes\id + (\id - A_1^2)\otimes\id \\
& + \id\otimes(\id - B_0^2) + \id\otimes(\id - B_1^2) \\
& + L_0^2 + L_1^2.
\end{align*}

Two remarks on generality. First, no assumption is made about the dimensions of the Hilbert spaces---they may be any finite size. Second, we do not require the measurements to be projective: it is enough that $\|A_x\|\le 1$ and $\|B_y\|\le 1$, equivalently $A_x^2\le\id$ and $B_y^2\le\id$, so that $\id-A_x^2$ and $\id-B_y^2$ are positive semidefinite. Together with $L_0^2+L_1^2\ge 0$, every term on the right-hand side is positive, hence
\[
4\,\id\otimes\id \,-\, \sqrt{2}\,S \;\ge\; 0,
\]
so the spectrum of $S$ is bounded above by $2\sqrt{2}$. This is the Tsirelson bound.

\begin{remark}
Given two Hermitian operators \(X, Y\) acting on the same Hilbert space, we write \(X \geq Y\) to mean \(X - Y \geq 0\), that is, $X-Y$ is positive semidefinite. If one of the operators is proportional to the identity, this inequality is equivalent to a bound on the spectrum of the other operator. In our particular case of the CHSH operator, inequality
\[
\lambda \id - S \geq 0,
\]
for all choices of  $A_x$ and $B_y$, implies that the largest eigenvalue of $S$ can be at most $\lambda$.
\end{remark}

\subsubsection{\texorpdfstring{$\av{S}=2\sqrt{2}$}{<S>=2sqrt(2)}, so what?}
\label{sec:notes-sowhat}

Suppose now that some bipartite state $\rho$ saturates the Tsirelson bound, $\Tr(\rho\, S) = 2\sqrt{2}$. Then
\[
\Tr\!\bigl[\rho\,(4\,\id\otimes\id - \sqrt{2}\,S)\bigr] \;=\; 0,
\]
and since the right-hand side of the previous identity is a sum of positive operators, each summand must individually have zero expectation in $\rho$. Equivalently, every state vector $\ket{\psi}$ in the support of $\rho$ is annihilated by each summand, giving
\[
A_x^2\otimes\id\,\ket{\psi}=\ket{\psi}, \qquad
\id\otimes B_y^2\,\ket{\psi}=\ket{\psi},
\]
together with $L_0\ket{\psi}=L_1\ket{\psi}=0$, that is,
\[
A_0\otimes\id\,\ket{\psi} \;=\; \id\otimes\frac{B_0+B_1}{\sqrt{2}}\,\ket{\psi}, \qquad
A_1\otimes\id\,\ket{\psi} \;=\; \id\otimes\frac{B_0-B_1}{\sqrt{2}}\,\ket{\psi}.
\]
The first two relations say that, on the support of $\rho$, the measurements are \emph{projective}: $A_x^2 = \id$ and $B_y^2 = \id$.

To squeeze more out of this, apply $\id\otimes\frac{B_0+B_1}{\sqrt{2}}$ to both sides of the first $L$-relation. Using $A_0^2=\id$ on the left, this gives
\[
\id\otimes\tfrac{1}{2}(B_0+B_1)^2\,\ket{\psi} \;=\; \ket{\psi},
\]
and similarly $\id\otimes\tfrac{1}{2}(B_0-B_1)^2\,\ket{\psi}=\ket{\psi}$. Subtracting, the squares cancel and only the cross term survives,
\[
\id\otimes \{B_0,B_1\}\,\ket{\psi} \;=\; 0,
\]
so $B_0$ and $B_1$ \emph{anticommute} on the support of Bob's reduced state. The CHSH expression is symmetric under swapping Alice and Bob, so the same holds for Alice. We have therefore extracted the algebraic constraints
\[
A_x^2 = \id, \quad B_y^2 = \id, \quad \{A_0, A_1\} = 0, \quad \{B_0, B_1\} = 0.
\]

These constraints are extremely rigid. Two anticommuting Hermitian involutions on a Hilbert space $\mathcal{H}_A$ generate a copy of the Pauli algebra: there is a decomposition $\mathcal{H}_A \equiv \mathbb{C}^2 \otimes \mathcal{H}_A'$ and a basis in which
\[
A_0 \;=\; Z\otimes\id, \qquad A_1 \;=\; X\otimes\id.
\]
The same holds for Bob, but for the CHSH problem it is convenient to rotate Bob's basis so that
\[
B_0 \;=\; \tfrac{1}{\sqrt{2}}(Z+X)\otimes\id, \qquad
B_1 \;=\; \tfrac{1}{\sqrt{2}}(Z-X)\otimes\id.
\]
This is a standard result in representation theory, but it can also be derived directly using Jordan's lemma, which is the approach we take in Section~\ref{sec:jordan}.

In other words, the single number $\av{S}=2\sqrt{2}$ pins down both the state and the measurements up to local isometries: you see the Tsirelson bound and you know what is really going on inside the boxes.

\section{Tsirelson bound for qubits}
\label{sec:notes-tsirelson-qubits}

Our derivation of the Tsirelson bound was completely general: no assumption was made about the dimension of the underlying Hilbert space. However, every extreme quantum behaviour can be realised by projective measurements on qubits in a pure bipartite state, so it is instructive to examine the two-qubit case explicitly.

The two-qubit CHSH operator $S$ is a $4\times 4$ Hermitian matrix, a linear combination of tensor products of Pauli matrices. We are after its largest eigenvalue, which is invariant under local unitary conjugation, so we may rotate each side independently. Apply a local unitary on Alice's side so that $A_0 = Z$ and $A_1$ lies in the $x$--$z$ plane; do the same on Bob's side. This brings the observables to the canonical form

\[
\begin{tikzpicture}[scale=0.5]
  \draw [->,secondary,rotate=90] (0,0) -- (2.5,0) node [above] {$A_0$};
  \draw [->,secondary,rotate=50] (0,0) -- (2.5,0) node [right] {$A_1$};
  \draw[-,secondary,thick,rotate=50] (1.3,0) arc[start angle=0, end angle=40,radius=1.3];
  \node[] at (70:1.9) {$\alpha$};
  \draw[thick] (0,0) circle (2.5);
  \begin{scope}[shift={(10,0)}]
    \draw [->,primary,rotate=90] (0,0) -- (2.5,0) node [above] {$B_0$};
    \draw [->,primary,rotate=-15] (0,0) -- (2.5,0) node [below right] {$B_1$};
    \draw[-,secondary,thick,rotate=-15] (1.3,0) arc[start angle=0, end angle=105,radius=1.3];
    \node[] at (35:1.9) {$\beta$};
    \draw[thick] (0,0) circle (2.5);
  \end{scope}
\end{tikzpicture}
\]

\begin{equation*}
\begin{array}{lccl}
A_0 = Z, &\qquad &\qquad & B_0 = Z,\\
A_1 = \cos\alpha\, Z + \sin\alpha\, X, &\qquad &\qquad & B_1 = \cos\beta\, Z + \sin\beta\, X,
\end{array}
\end{equation*}
where $\alpha, \beta\in[0,\pi]$ are the angles subtended by each observer's pair of Pauli vectors.

Since $S$ is a linear combination of tensor products of $X$ and $Z$---both of which anticommute with $Y$---the operator $S$ anticommutes with both $Y\otimes\id$ and $\id\otimes Y$. Hence if $S\ket v = \lambda\ket v$ then $S(\id\otimes Y)\ket v = -\lambda\,(\id\otimes Y)\ket v$, so the four eigenvalues of $S$ come in pairs $\pm\lambda$. It therefore suffices to determine $S^2$.

With these parameters $[A_0,A_1] = 2i\sin\alpha\,Y$ and $[B_0,B_1] = 2i\sin\beta\,Y$, so
\[
[A_0,A_1]\otimes[B_0,B_1] \;=\; -\,4\sin\alpha\sin\beta\;Y\otimes Y,
\]
and Eq.~\eqref{eq:S2} gives
\[
S^2 \;=\; 4\,\id\otimes\id \;+\; 4\sin\alpha\sin\beta\;Y\otimes Y.
\]
The operator $Y\otimes Y$ has eigenvalues $\pm 1$, each with multiplicity two: the $+1$ eigenspace is spanned by $\{\ket{\tilde 0\tilde 0}, \ket{\tilde 1\tilde 1}\}$, or equivalently by the Bell states $\{\ket{\Phi^-}, \ket{\Psi^+}\}$, while the $-1$ eigenspace is spanned by $\{\ket{\tilde 0\tilde 1}, \ket{\tilde 1\tilde 0}\}$, or equivalently by $\{\ket{\Phi^+}, \ket{\Psi^-}\}$; here $\{\ket{\tilde 0}, \ket{\tilde 1}\}$ is the eigenbasis of the Pauli $Y$ operator. The two distinct eigenvalues of $S^2$ are therefore
\[
4\bigl(1 + \sin\alpha\sin\beta\bigr) \qquad\text{and}\qquad 4\bigl(1 - \sin\alpha\sin\beta\bigr),
\]
each doubly degenerate. Combined with the $\pm\lambda$ pairing established above, the four eigenvalues of $S$ are
\[
\pm\,2\sqrt{1+\sin\alpha\sin\beta}, \qquad \pm\,2\sqrt{1-\sin\alpha\sin\beta},
\]
and the largest of them,
\[
\|S\| \;=\; 2\sqrt{1+\sin\alpha\sin\beta},
\]
is maximised when $\sin\alpha\sin\beta = 1$, i.e.\ when $\alpha = \beta = \pi/2$. In that case the two observables in each box anticommute---their Pauli vectors are perpendicular---and $\|S\|$ reaches the Tsirelson bound $2\sqrt{2}$.

\ex{
The eigenvalues and eigenvectors of $S$ can also be found directly. First show that $S$ does not mix the two-dimensional subspaces spanned by $\{\ket{\Phi^-}, \ket{\Psi^+}\}$ and $\{\ket{\Phi^+}, \ket{\Psi^-}\}$, and then diagonalise $S$ in each subspace separately. Show that the eigenvectors of $S$ can be written as
\begin{alignat*}{2}
  \ket{\psi_+^{(+)}}
    &= \cos\frac{\gamma_+}{2}\, \ket{\Phi^-} + \sin\frac{\gamma_+}{2}\, \ket{\Psi^+}, &\qquad
  \ket{\psi_+^{(-)}}
    &= -\sin\frac{\gamma_+}{2}\, \ket{\Phi^-} + \cos\frac{\gamma_+}{2}\, \ket{\Psi^+}, \\[4pt]
  \ket{\psi_-^{(+)}}
    &= \cos\frac{\gamma_-}{2}\, \ket{\Phi^+} + \sin\frac{\gamma_-}{2}\, \ket{\Psi^-}, &\qquad
  \ket{\psi_-^{(-)}}
    &= -\sin\frac{\gamma_-}{2}\, \ket{\Phi^+} + \cos\frac{\gamma_-}{2}\, \ket{\Psi^-},
\end{alignat*}
with corresponding eigenvalues
\[
S \ket{\psi_+^{(\pm)}} = \pm 2\sqrt{1+\sin\alpha\sin\beta}\, \ket{\psi_+^{(\pm)}}, \qquad
S \ket{\psi_-^{(\pm)}} = \pm 2\sqrt{1-\sin\alpha\sin\beta}\, \ket{\psi_-^{(\pm)}}.
\]
Here the angles $\gamma_\pm$ are determined (up to multiples of $2\pi$) by
\[
  \tan\gamma_+ = \frac{\sin\alpha + \sin\beta - \sin(\alpha+\beta)}
                      {1 + \cos\alpha + \cos\beta - \cos(\alpha+\beta)}, \qquad
  \tan\gamma_- = \frac{-\sin\alpha + \sin\beta + \sin(\alpha-\beta)}
                      {1 + \cos\alpha + \cos\beta - \cos(\alpha-\beta)}.
\]
Show that in the $Y\otimes Y$ eigenbasis the eigenstates of $S$ can be written as

\[
\ket{\psi_+^{(\pm)}}
= \frac{1}{\sqrt{2}} \Bigl(e^{-i\frac{\gamma_+}{2}} \ket{\tilde 0\tilde 0} \;\pm\; e^{+i\frac{\gamma_+}{2}} \ket{\tilde 1\tilde 1}
       \Bigr), \qquad
 \ket{\psi_-^{(\pm)}}
  = \frac{1}{\sqrt{2}} \Bigl(
         e^{+i\frac{\gamma_-}{2}} \ket{\tilde 0\tilde 1} \;\pm\; e^{-i\frac{\gamma_-}{2}} \ket{\tilde 1\tilde 0}
       \Bigr).
\]
Notice that the eigenvectors of the CHSH operator are maximally entangled.

Find the eigenvalues and the eigenstates for $\alpha=\beta=\frac{\pi}{2}$ and show that the canonical choice of both the state and the observables can be obtained by applying the local unitary $\id\otimes H R_y\!\left(\frac{\pi}{4}\right)$, where
\[
R_y\!\left(\frac{\pi}{4}\right)
= e^{-i\frac{\pi}{8}\sigma_y}
=
\begin{pmatrix}
\cos\frac{\pi}{8} & -\sin\frac{\pi}{8} \\[4pt]
\sin\frac{\pi}{8} & \ \cos\frac{\pi}{8}
\end{pmatrix}.
\]
and $H$ is the Hadamard gate.
}

\com{
Recall the homomorphism $\text{SU}(2) \to \text{SO}(3)$. Any conjugation of operator $A={\vec a}\cdot \vec\sigma$ by  \( U \in \text{SU}(2) \) induces rotation of the Pauli vector $\vec a$,
\[
U ({\vec a}\cdot \vec\sigma)\, U^\dagger =\big( R\, {\vec a}\big)\cdot\vec\sigma
\]
where $R\in \text{SO}(3)$ is a rotation matrix, with components $R_{ij} = \frac{1}{2} \Tr[\sigma_i U \sigma_j U^\dagger]$.  A unitary operator that induces an anticlockwise rotation by an angle $\theta$ around the axis $\vec{n}$ (a unit vector) can be expressed as
\[
U =  e^{i \frac{\theta}{2} \, \vec{n} \cdot \vec{\sigma}}  = \cos\left(\frac{\theta}{2}\right) \, \id + i \sin\left(\frac{\theta}{2}\right) \, \vec{n} \cdot \vec{\sigma}.
\]
}

\section{Jordan's Lemma} \label{sec:jordan}
\noindent {\bf Jordan's Lemma.}
Let $A,B$ be Hermitian unitaries on a finite-dimensional Hilbert space $\mathcal{H}$, so $A^{2}=B^{2}=\id$. Then $\mathcal{H}$ decomposes as an orthogonal direct sum of subspaces of dimension at most $2$, 
\[
{\mathcal H} = \bigoplus_k {\mathcal H}_k,
\]
each invariant under both $A$ and $B$. In other words, we can always find a basis in $\mathcal H$ in which both $A$ and $B$ have block-diagonal form,
\[
  \setlength{\arraycolsep}{1pt}
  \setlength{\delimitershortfall}{0pt}
  \newcommand*{\myfbox}[1]{
    \fcolorbox{red}{red!20!white}{$#1$}
  }
  A=\begin{bmatrix}
    \,\myfbox{A_1} & 0 & 0 & 0\,  \\
    \,0 & \myfbox{A_2} & 0 & 0\, \\
    \,0 & 0 & \myfbox{A_3} & 0\, \\
        \,0 & 0 & 0 & \pm 1\, \\
  \end{bmatrix}\quad,\quad
   B=\begin{bmatrix}
    \,\myfbox{B_1} & 0 & 0 & 0\,  \\
    \,0 & \myfbox{B_2} & 0 & 0\, \\
    \,0 & 0 & \myfbox{B_3} & 0\, \\
        \,0 & 0 & 0 & \pm 1\, \\
  \end{bmatrix}
\]
where $A_k$ and $B_k$ are $2\times 2$ matrices acting within $\mathcal H_k$. Note that some of the invariant subspaces are one-dimensional, spanned by joint eigenvectors with eigenvalues $\pm 1$.

\begin{proof}
The product $U=AB$ is unitary, since $U^{\dagger}U = BAAB = \id$, hence normal and diagonalisable in an orthonormal eigenbasis with unit-modulus eigenvalues. Let $\ket{u}$ be an eigenvector of $U$ with eigenvalue $e^{i\varphi}$. Then
\[
  U\bigl(A\ket{u}\bigr) \;=\; A(BA)\ket{u} \;=\; A\,U^{-1}\ket{u} \;=\; e^{-i\varphi}\,A\ket{u},
\]
so $\ket{v}=A\ket{u}$ is an eigenvector of $U$ with eigenvalue $e^{-i\varphi}$. For $\varphi \neq 0,\pi$ the two eigenvalues differ, so $\ket{u}$ and $\ket{v}$ lie in orthogonal eigenspaces. They span a two-dimensional subspace which is invariant under $A$ by construction, and under $B$ because
\[
  B\ket{u} \;=\; A(AB)\ket{u} \;=\; e^{i\varphi}\,\ket{v},
  \qquad
  B\ket{v} \;=\; (BA)\ket{u} \;=\; U^{-1}\ket{u} \;=\; e^{-i\varphi}\ket{u}.
\]

For $\varphi = 0$ or $\pi$ one has $AB = \pm \id$ on the corresponding eigenspace, hence $B = \pm A$ there, and any eigenbasis of $A$ restricted to that eigenspace block-diagonalises both with one-dimensional blocks.
Taking the orthogonal direct sum over all eigenvalues of $U$ yields the claimed decomposition.

 In the subspace spanned by $\ket{u}$ and $\ket{v}$ the operator $A$ acts as the Pauli $X$ (a bit flip) and $B$ as $\cos\varphi\,X+\sin\varphi\,Y$:
\[
A=\begin{bmatrix}
0 & 1\\
1 & 0
\end{bmatrix}= X,\qquad
B=\begin{bmatrix}
0 & e^{-i\varphi}\\
e^{i\varphi} & 0
\end{bmatrix} = \cos\varphi\; X + \sin\varphi \; Y.
\]

Since the eigenvectors of a unitary operator span the whole Hilbert space, we have
\[
A= \bigoplus_k X_k, \qquad B=\bigoplus_k \cos\varphi_k\; X_k+\sin\varphi_k\;Y_k
\]
where $X_k$ and $Y_k$ are the usual Pauli matrices defined in the span of $\ket{u}$ and $\ket{v}$ with the conventional choice $Z=\ket{u}\!\bra{u}-\ket{v}\!\bra{v}$.

Note that if within each subspace we change the basis from $\{\ket{u},\ket{v}\}$ to $\bigl\{\tfrac{1}{\sqrt 2}(\ket{u}+\ket{v}),\,\tfrac{i}{\sqrt 2}(\ket{v}-\ket{u})\bigr\}$ then $A$ and $B$ can be written as
\[
A= \bigoplus_k Z_k, \qquad B=\bigoplus_k \cos\varphi_k\; Z_k+\sin\varphi_k\;X_k.
\]
This follows from
\[
\tilde HX_k\tilde H^\dagger=Z_k, \qquad \tilde H Y_k \tilde H^\dagger=X_k,
\]
where
\[
\tilde H = \frac{1}{\sqrt 2} \begin{bmatrix}
1 & 1\\
i & -i
\end{bmatrix}.
\]
The $\tilde H$ operator transforms the Pauli eigenbases in a cycle $Z\rightarrow Y\rightarrow X\rightarrow Z$,
\[
\tilde H X\tilde H^\dagger =Z,\quad \tilde H Z\tilde H^\dagger =Y, \quad \tilde H Y\tilde H^\dagger =X.
\]
Any one-dimensional $\mathcal H_k$ is spanned by a joint eigenvector of $A$ and $B$ with eigenvalues $\pm 1$, that is, in this eigenspace the two operators act as the identity up to a sign, $B=\pm A$. This proves Jordan's lemma in full generality.
\end{proof}

To put Jordan's lemma to work in a Bell scenario, take our generic matrices $A$ and $B$ to be $A_0$ and $A_1$ on Alice's side, and $B_0$ and $B_1$ on Bob's side. Alice's Hilbert space decomposes as $\bigoplus {\mathcal H}_k$ and Bob's as $\bigoplus {\mathcal H}_l$ which gives us a direct sum of tensor product spaces ${\mathcal H}_k\otimes {\mathcal H}_l$ pertaining to a pair of qubits. 

On each two-dimensional block $\mathcal H_k$ the pair acts as $Z_k$ and $\cos\varphi_k\,Z_k+\sin\varphi_k\,X_k$, so Alice's side decomposes into a direct sum of qubits, each seeing a pair of Pauli measurements parameterised by a single angle $\varphi_k$. The same applies to Bob. In the special case of anticommuting observables---$\{A_0,A_1\}=0$, as at the Tsirelson bound---every $\varphi_k=\pi/2$, and a single unitary on each side rotates all blocks simultaneously onto the canonical pair $(A_0,A_1)=(Z,X)$.

In summary:

\begin{idea}
Any behaviour \( \mathcal{P} = P(a,b\mid x,y) \) arising from measurements on a state \( \rho \in B(\mathcal{H}_A \otimes \mathcal{H}_B) \), where the dimensions \( \dim(\mathcal{H}_A) \) and \( \dim(\mathcal{H}_B) \) are finite but otherwise arbitrary, can always be expressed as a convex combination:
\[
\mathcal{P} = \sum_k w_k \mathcal{P}_k,
\]
where each behaviour \( \mathcal{P}_k \) arises from Pauli measurements on \( \mathcal{H}_{k_A} \otimes \mathcal{H}_{k_B} \) with
$
\dim(\mathcal{H}_{k_A}) \leq 2, \quad \dim(\mathcal{H}_{k_B}) \leq 2,
$
that is, Pauli measurements on pairs of qubits. Furthermore, by convexity, it is sufficient to consider the case where each \( \mathcal{P}_k \) arises from measuring a pure state.

\end{idea}

\end{document}